\pdfoutput=1
\documentclass[10pt,aps,prl,twocolumn,superscriptaddress,longbibliography,floatfix]{revtex4-2}

\usepackage{graphicx}
\usepackage{amsmath}
\usepackage{amssymb}
\usepackage{amsfonts}
\usepackage{mathtools}
\usepackage{amsthm}
\usepackage{bm}
\usepackage{physics}
\usepackage{hyperref}
\usepackage{enumerate}

\theoremstyle{plain}
\newtheorem{theorem}{Theorem}
\newtheorem{corollary}{Corollary}
\theoremstyle{plain}
\newtheorem{lemma}{Lemma}
\newtheorem{proposition}{Proposition}

\theoremstyle{definition}
\newtheorem{definition}{Definition}

\theoremstyle{remark}
\newtheorem{remark}{Remark}

\newcommand{\Ftwo}{{\mathbb{F}_2}}
\newcommand{\Z}{\mathbb{Z}}
\newcommand{\ringB}{R_{\polyG}}
\newcommand{\polyEta}{\eta}
\newcommand{\polyG}{\Lambda}
\newcommand{\coordW}{w}
\newcommand{\symGroup}{G}
\newcommand{\bondAlg}{\mathcal{B}}
\newcommand{\fullAlg}{\mathcal{A}}
\newcommand{\kwDual}{\mathrm{KW}}
\newcommand{\stringOrderSet}{{\mathcal{L}_\psi}}
\newcommand{\projIndex}{M_\psi}
\newcommand{\groupAvg}{\mathbb{E}_G}
\newcommand{\etabar}{\overline{\eta}}
\newcommand{\PsiSeven}{\lvert\Psi_{\mathrm{SPT}}\rangle}
\newcommand{\casP}{P}
\newcommand{\Hsym}{H_{\mathrm{SPT}}}
\newcommand{\ktMap}{\mathrm{KT}}
\DeclareMathOperator{\Ad}{Ad}

\newcommand{\Fp}{{\mathbb{F}_p}}
\newcommand{\graphSet}{\operatorname{graph}}
\newcommand{\abar}{\overline{a}}
\newcommand{\rbar}{\overline{r}}
\newcommand{\halfR}{\mathfrak{M}_R}
\newcommand{\halfRaux}{\mathfrak{M}_{R}^{\prime}}
\newcommand{\qT}{q_T}
\newcommand{\SLtwo}{\mathrm{SL}_2}
\DeclareMathOperator{\supp}{supp}
\newcommand{\polyEtaPoly}{\tilde{\eta}}
\newcommand{\kwDualR}{\mathrm{KW}_R}

\newcounter{lettersec}

\newcommand{\letterhead}[2]{\par\smallskip\refstepcounter{lettersec}\label{#2}\emph{#1.---}}
\usepackage{orcidlink}

\makeatletter
\let\SMthmheadplain\thmhead@plain
\let\SMthmhead\thmhead
\def\thmhead@plain#1#2#3{\thmname{#1}\thmnumber{\@ifnotempty{#1}{ }\@upn{#2}}\thmnote{ {\bfseries\boldmath(#3)}}}
\let\thmhead\thmhead@plain
\makeatother

\begin{document}

\title{Lieb--Schultz--Mattis theorem for Kramers--Wannier self-dual qubit chains}

\author{Jie-Yu Zhang\orcidlink{0000-0003-4414-7680}}\thanks{These authors contributed equally.}
\author{Xiang-You Huang\orcidlink{0009-0008-4701-1424}}\thanks{These authors contributed equally.}
\author{Peng Ye\orcidlink{0000-0002-6251-677X}}
\email{yepeng5@mail.sysu.edu.cn}
\affiliation{
    Guangdong Provincial Key Laboratory of Magnetoelectric Physics and Devices, State Key Laboratory of Optoelectronic Materials and Technologies, and
    School of Physics, Sun Yat-sen University, Guangzhou, 510275, China}
\date{\today}

\begin{abstract}
The Lieb--Schultz--Mattis (LSM) theorem constrains infrared phases of quantum many-body systems from ultraviolet details such as symmetry and lattice translation. Here, we prove a necessary and sufficient geometric LSM theorem for qubit chains with arbitrary finite-range Hamiltonians invariant under unit translation and Kramers--Wannier (KW) self-duality, which exchanges single-site $X_j$ operators with multispin Pauli-$Z$ clusters $O_j$: whether an obstruction exists depends solely on the explicit form of $O_j$. A unique gapped $\kwDual$-symmetric ground state is allowed if and only if $O_j$ is a site-centered palindrome with either no central $Z$ or an even number of $Z$ pairs at odd distances from the center. For every unobstructed cluster, we construct an explicit self-dual symmetry-protected topological (SPT) Hamiltonian. Without a central $Z$, its ground state is a stabilizer state, whereas with a central $Z$, self-duality forbids any pure translation-invariant Pauli stabilizer state, so any featureless phase is a non-stabilizer SPT phase. For obstructed clusters, the LSM obstruction arises from either forbidden self-dual sets of string order parameters or a $\Z_2$ 't~Hooft anomaly revealed by generalized Kennedy--Tasaki transformations. For contiguous clusters, this yields a period-$8$ law: the obstruction holds for lengths $2$ to $6$ but vanishes at length $7$, where our exact model and numerical simulations establish an extended non-stabilizer SPT phase. We also extend this framework to larger unit cells, multiple clusters, and clusters beyond pure $Z$.
\end{abstract}

\maketitle
\let\SMaddcontentsline\addcontentsline
\renewcommand{\addcontentsline}[3]{}

The Lieb--Schultz--Mattis (LSM) theorem~\cite{Lieb1961,Affleck1986} constrains infrared phases of quantum many-body systems from ultraviolet details such as symmetry and lattice translation alone, forbidding a unique gapped symmetric ground state. Extended to higher dimensions~\cite{Oshikawa2000,Hastings2004}, discrete symmetries~\cite{OgataTasaki2019,OgataTachikawaTasaki2021,YaoOshikawa2021}, and quantum anomalies~\cite{Cheng2016,Cho2017,ElseThorngren2020,ChengSeiberg2023,Aksoy2024}, LSM constraints have recently entered the realm of \emph{non-invertible} symmetries~\cite{McGreevy2023,Shao2023}. The best-known example is Kramers--Wannier (KW) duality~\cite{Kramers1941} of the 1D transverse-field Ising model (TFIM), acting on operators symmetric under the uniform spin flip $\prod_j X_j$ via $\kwDual(X_j) = O_j$ and $\kwDual(O_j) = X_{j+1}$ with $O_j = Z_j Z_{j+1}$~\cite{SeibergShao2024,Seiberg2024}. For any \emph{self-dual} Hamiltonian invariant under $\kwDual$ and unit translation, self-duality imposes an LSM obstruction forbidding any \emph{featureless} (unique gapped $\kwDual$-symmetric) ground state on an infinite chain~\cite{Levin2020,Seiberg2024}: because $\kwDual$ exchanges the paramagnet with the spontaneous symmetry-breaking phase of the spin-flip symmetry $\symGroup$ ($\symGroup$-SSB), any featureless self-dual phase must be a symmetry-protected topological (SPT) phase~\cite{ChenGuWen2011,Pollmann2010} (absent in 1D for $\symGroup \cong \Z_2$), whereas paramagnet--$\symGroup$-SSB coexistence spontaneously breaks self-duality ($\kwDual$-SSB)~\cite{Seiberg2024}.

\begin{figure}[t]
\centering
\setlength{\unitlength}{0.00411523\columnwidth}%
\newcommand{\figref}[2]{\put(211,#1){\makebox(0,0)[l]{\fontfamily{ptm}\fontsize{7}{7}\selectfont\cite{#2}}}}%
\begin{picture}(243,112)\hypersetup{pdfborder={0 0 0}}%
\put(0,0){\includegraphics[width=\columnwidth]{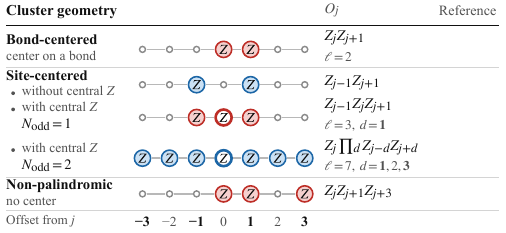}}%
\figref{88.2}{Levin2020,Seiberg2024}%
\figref{71.2}{Seifnashri2024,LiBi2026}%
\figref{55.4}{LiBi2026}%
\end{picture}
\caption{Cluster geometry defining $\kwDual$ self-dualities. Representative clusters $O_j$ aligned by offset from site $j$ (bold odd offsets counted by $N_{\mathrm{odd}}$; red: LSM obstruction; blue: SPT phase allowed).}
\label{fig:poly_dict}
\end{figure}

\begin{figure*}[t]
\centering
\includegraphics[width=\linewidth]{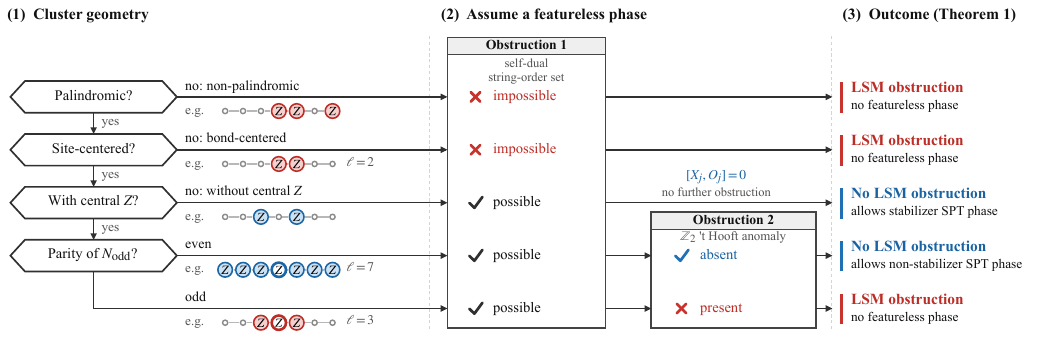}
\caption{Theorem~\ref{thm:main} and the structure of its proof. (1)~Cluster geometries fall into five classes, each defining $\kwDual$. (2)~A featureless phase is ruled out by two obstructions: a self-dual set of string order parameters is impossible, or a central-$Z$ cluster with odd $N_{\mathrm{odd}}$ leads to a $\Z_2$ 't~Hooft anomaly under translation [Fig.~\ref{fig:mod8_examples}]. (3)~The outcome depends solely on the geometry of $O_j$. Known cases: obstructions at $\ell = 2$~\cite{Levin2020,Seiberg2024}, $3$~\cite{LiBi2026}, $4$~\cite{Li2024}, and a stabilizer SPT phase for $Z_{j-1}Z_{j+1}$~\cite{Seifnashri2024,LiBi2026}.}
\label{fig:fig1}
\end{figure*}

Beyond the Ising chain, the study of \emph{spatially modulated} symmetries~\cite{Sala2022,Han2024,Lam2024,Pace2025} has motivated a growing variety of 1D self-dual models~\cite{Pace2024,Cao2024,Li2024,LiBi2026} analyzed case by case, with contrasting outcomes: obstructions to featureless phases arise for $\ell$ contiguous $Z$ operators at $\ell = 2$~\cite{Levin2020,Seiberg2024}, $3$~\cite{LiBi2026}, and $4$~\cite{Li2024}, as well as in qudit self-dualities~\cite{Cao2024,Li2024,LiBi2026,Pace2025,Ning2026} and other modulated symmetries~\cite{Pace2025,Pace2026b,Anakru2026,Ning2026}. In contrast, removing the central $Z$ at $\ell = 3$ yields $O_j = Z_{j-1}Z_{j+1}$, which allows a self-dual stabilizer SPT phase~\cite{Seifnashri2024,LiBi2026}. What unified mechanisms govern these contrasting outcomes, and can one tell directly from the microscopic duality when arbitrary self-dual Hamiltonians have an LSM obstruction or allow an SPT phase?

In this Letter, we unify all such dualities by describing each through a finite contiguous or discontiguous Pauli-$Z$ \emph{cluster} $O_j$ of two or more $Z$ operators, transforming as $O_j \mapsto O_{j+1}$ under unit translation, which simultaneously fixes the modulated symmetry $\symGroup$ and the duality $\kwDual$ [Fig.~\ref{fig:poly_dict}]. We establish a necessary and sufficient LSM criterion determined solely by the geometry of $O_j$. Two geometric features matter: (i)~$O_j$ is \emph{palindromic} if it reads the same to the left and right of a bond or site center; and (ii)~if it is palindromic and site-centered, it consists of pairs $Z_{j-d}Z_{j+d}$ ($d \ge 1$) around site $j$, with or without $Z_j$, where $N_{\mathrm{odd}}$ counts the pairs with odd $d$.

{\interlinepenalty=10000
\begin{theorem}[Self-dual LSM theorem]
\label{thm:main}
Consider an infinite qubit chain, the duality $\kwDual$ defined by a cluster $O_j$, and all finite-range self-dual Hamiltonians invariant under unit translation.\par\nobreak\smallskip\noindent
\textbf{If} $O_j$ is palindromic and site-centered, with either (i)~no central $Z$ or (ii)~a central $Z$ and even $N_{\mathrm{odd}}$,\par\nobreak\smallskip\noindent
\textbf{then} at least one of these Hamiltonians has a gapped ground state that is unique and $\kwDual$-symmetric, i.e., $\kwDual$ allows a featureless phase.\par\nobreak\smallskip\noindent
\textbf{Otherwise,} none of them does, i.e., $\kwDual$ imposes an LSM obstruction.
\end{theorem}}

Theorem~\ref{thm:main} is both necessary and sufficient [Fig.~\ref{fig:fig1}]. For every unobstructed cluster, we construct an explicit self-dual SPT Hamiltonian. Without a central $Z$, its ground state is a stabilizer graph state~\cite{Hein2004}; with a central $Z$, however, no pure translation-invariant $\symGroup$-symmetric Pauli stabilizer state is $\kwDual$-symmetric, so any featureless phase of these even-$N_{\mathrm{odd}}$ clusters is necessarily a non-stabilizer SPT phase.

Whenever Theorem~\ref{thm:main} forbids a featureless phase, the obstruction arises from two mechanisms (detailed below): (i)~for non-palindromic or bond-centered clusters, $\kwDual$ forbids a self-dual set of string order parameters across $\symGroup$; and (ii)~for site-centered clusters with a central $Z$, odd $N_{\mathrm{odd}}$ yields a $\Z_2$ 't~Hooft anomaly upon a generalized Kennedy--Tasaki transformation.

In condensed matter systems, the most common case is a cluster of $\ell$ contiguous $Z$ operators, for which Theorem~\ref{thm:main} immediately resolves all $\ell$ at once. For even $\ell$, the cluster is bond-centered; for odd $\ell$, it is site-centered with a central $Z$ and pairs at distances $d = 1, \dots, (\ell-1)/2$, giving $N_{\mathrm{odd}} = 1, 1, 2, 2, 3, 3, \dots$ for $\ell = 3, 5, 7, 9, 11, 13, \dots$, and hence:

\begin{corollary}[Period-$8$ law for contiguous $O_j$]
\label{cor:odd_l}
In the setting of Theorem~\ref{thm:main}, when $O_j$ consists of $\ell \ge 2$ contiguous $Z$ operators, $\kwDual$ allows a featureless phase if and only if
\begin{equation}
  \ell \equiv \pm 1 \pmod 8.
  \label{eq:mod8}
\end{equation}
\end{corollary}

Thus, after five consecutive obstructed cases ($\ell = 2$ to $6$), the obstruction vanishes at $\ell = 7$, where we construct an exact non-stabilizer self-dual SPT parent Hamiltonian and show numerically below that this SPT phase extends over a finite range of self-dual Hamiltonians. Our proof builds on our earlier higher-order cellular automata (HOCA) approach~\cite{Zhang2024,Zhang2026} to generate the modulated symmetry of each cluster, and combines it with finite-field polynomials~\cite{Haah2013} and a $C^*$-algebraic framework~\cite{Bratteli1987,Bratteli1997} on half-infinite chains~\cite{Matsui2013,Ogata2021}. The core derivations, constructions, and numerical method are summarized in the End Matter, with full proofs and extensions in the Supplemental Material (SM)~\cite{SM}.

\letterhead{Modulated symmetries and self-dual Hamiltonians}{sec:setup}%
To understand why cluster geometry governs Theorem~\ref{thm:main}, we now specify how $O_j$ fixes both the symmetry group $\symGroup$ and the duality $\kwDual$. For a site-centered cluster, $\kwDual(X_j) = O_j$ and $\kwDual(O_j) = X_j$. For a cluster centered on bond $(j, j+1)$, $\kwDual(X_j) = O_j$ and $\kwDual(O_j) = X_{j+1}$ (as in the TFIM), while for a non-palindromic cluster, preserving commutation relations requires spatial reflection, $\kwDual(X_j) = O_{-j}$ and $\kwDual(O_j) = X_{-j}$~\cite{Pace2024}. The operators on which $\kwDual$ acts are those symmetric under the group $\symGroup$ of all spin flips that commute with every $O_j$. Thus each group element flips an even number of spins in every cluster, with two examples shown below.
\par\vspace{3pt}\noindent\includegraphics[width=\columnwidth]{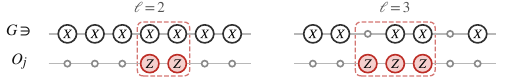}\par\vspace{2pt}\noindent
For $\ell = 2$, $\symGroup$ is generated by $\prod_j X_j$, which is both \emph{global} (acting along the entire chain) and \emph{uniform} (acting identically on every site). For longer clusters, $\symGroup$ remains global but is spatially modulated~\cite{Sala2022,Pace2024,Pace2025} (e.g., period three at $\ell = 3$), generated site by site by a $(0{+}1)$D HOCA~\cite{Zhang2024}. In general, if the outermost $Z$ operators of $O_j$ are separated by distance $s$, this HOCA recurrence determines $\symGroup \cong \Z_2^s$ from any $s$ consecutive sites, yielding $s$ independent generators. Self-dual Hamiltonians in Theorem~\ref{thm:main} are sums of $\symGroup$-symmetric terms, on which $\kwDual$ acts. A state is \emph{$\kwDual$-symmetric} if $\kwDual$ preserves all $\symGroup$-symmetric expectation values, as holds for every unique gapped ground state of a self-dual Hamiltonian.

\begin{figure}[!hb]
\centering
\includegraphics[width=\columnwidth]{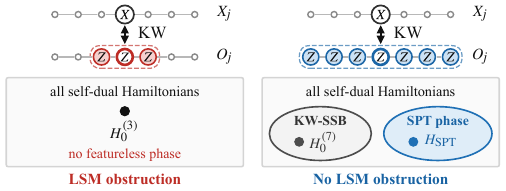}
\caption{Self-dual Hamiltonian spaces for $\ell = 3$ (obstructed) and $\ell = 7$ (unobstructed, hosting $\kwDual$-SSB at $H_0^{(7)}$ and SPT order at $\Hsym$ [Eq.~\eqref{eq:Hsym_def}]).}
\label{fig:duality_space}
\end{figure}

Note that $O_j$ does not fix a unique Hamiltonian. For $\ell$ contiguous $Z$ operators [Fig.~\ref{fig:duality_space}], the simplest self-dual model is $H_0^{(\ell)} = -\sum_j (O_j + X_j)$~\cite{Turban1982,Penson1982}. By Corollary~\ref{cor:odd_l}, $\kwDual$ forbids a featureless ground state for $2 \le \ell \le 6$, consistent with prior studies of $H_0^{(\ell)}$ finding a gapless critical point or a first-order transition~\cite{KolbPenson1986,AlcarazBarber1987,Udupa2023,Penson1982,Igloi1986,Angles1998}. At $\ell = 7$, Theorem~\ref{thm:main} allows SPT, $\kwDual$-SSB, and gapless phases. Thus the self-dual Hamiltonian space hosts both the SPT model $\Hsym$ [Eq.~\eqref{eq:Hsym_def}] and $H_0^{(7)}$, where coexisting paramagnetic and $\symGroup$-SSB ground states at a first-order transition~\cite{Igloi1986} realize $\kwDual$-SSB~\cite{Seiberg2024} (shown numerically below).

\begin{figure*}[t]
\centering
\includegraphics[width=\linewidth]{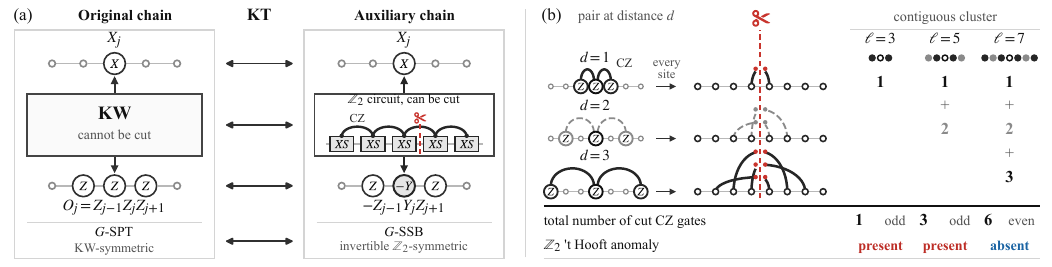}
\caption{Generalized Kennedy--Tasaki (KT) transformation and $\Z_2$ 't~Hooft anomaly for site-centered clusters with a central $Z$. (a)~Illustrated at $\ell = 3$, KT preserves $X_j$, maps $O_j = Z_{j-1}Z_jZ_{j+1}$ to $-Z_{j-1}Y_jZ_{j+1}$, and turns $\kwDual$ into a finite-depth $\Z_2$ circuit of on-site $XS$ [$S = \mathrm{diag}(1, i)$] and controlled-$Z$ ($\mathrm{CZ}$) gates that can be cut across a boundary (dashed line), mapping translation-invariant $\kwDual$-symmetric $\symGroup$-SPT states to $\Z_2$-symmetric $\symGroup$-SSB states. (b)~Each $Z$ pair at distance $d$ yields $d$ cut $\mathrm{CZ}_{j,j+d}$ gates. Columns sum $d$ for contiguous clusters (central $Z$ open), with an odd sum signaling the $\Z_2$ 't~Hooft anomaly.}
\label{fig:mod8_examples}
\end{figure*}

\letterhead{Two obstruction mechanisms}{sec:mechanism}%
We now explain the two obstruction mechanisms behind Theorem~\ref{thm:main} [Figs.~\ref{fig:fig1} and~\ref{fig:mod8_examples}]. The first arises from the incompatibility between $\kwDual$ and $\symGroup$ under unit translation, forbidding a self-dual set of string order parameters; when it is absent, a second obstruction can arise from $\kwDual$ and unit translation, as a $\Z_2$ 't~Hooft anomaly upon a generalized Kennedy--Tasaki (KT) transformation.

\textbf{Obstruction~1: String order parameter.} A featureless self-dual phase is a $\symGroup$-SPT phase with nonlocal string order parameters formed by truncated modulated $X$-strings and endpoint $Z$ operators~\cite{denNijs1989,Kennedy1992,Kennedy1992b,Pollmann2012}. Each $X$-string in $\symGroup$ fixes a unique endpoint $Z$ pattern encoding its projective edge action, and $\kwDual$ requires a one-to-one correspondence between $\symGroup$ and these endpoint $Z$ patterns compatible with unit translation (shown in the End Matter). Because the correspondence is one-to-one, the alternating edge commutation form is nondegenerate, so all $s$ generators must group into anticommuting pairs forming $s/2$ edge qubits, which is impossible for bond-centered clusters since their span $s$ is always odd. For non-palindromic clusters, the endpoint $Z$ patterns are mirror images of $\symGroup$ obeying a different unit translation rule, so reflection duality $\kwDual$ admits no one-to-one correspondence compatible with unit translation. Both regimes therefore admit no self-dual set of string order parameters [Fig.~\ref{fig:fig1}].

In Fig.~\ref{fig:poly_dict}, this obstruction rules out bond-centered clusters, including $Z_j Z_{j+1}$ ($\ell = 2$~\cite{Levin2020,Seiberg2024}) and all even-$\ell$ contiguous clusters ($\ell = 4$~\cite{Li2024}), and non-palindromic ones such as $Z_j Z_{j+1} Z_{j+3}$, while site-centered palindromes evade it.

\textbf{Obstruction~2: $\Z_2$ 't~Hooft anomaly.} Without a central $Z$, $X_j$ and $O_j$ commute and no further obstruction arises [Fig.~\ref{fig:fig1}]. With a central $Z$, however, a $\Z_2$ 't~Hooft anomaly can still occur depending on the parity of $N_{\mathrm{odd}}$. We probe this anomaly by introducing a boundary cut in the infinite chain. Since $\kwDual$ acts only on $\symGroup$-symmetric operators and cannot be restricted to a half-chain, we generalize the KT transformation~\cite{Kennedy1992,Kennedy1992b,LiOshikawaZheng2023}, mapping $\symGroup$-SPT string order parameters to local $\symGroup$-SSB order parameters on an auxiliary qubit chain~\cite{Seifnashri2024,LiBi2026}. There, $\kwDual$ becomes an invertible finite-depth $\Z_2$ circuit of on-site $XS$ [$S = \mathrm{diag}(1, i)$] and distance-$d$ controlled-$Z$ ($\mathrm{CZ}$) gates that can be cut [Fig.~\ref{fig:mod8_examples}(a)]. Each $Z$ pair at distance $d$ contributes $d$ cut $\mathrm{CZ}$ gates, so the total count has the parity of $N_{\mathrm{odd}}$, and an odd count signals the 1D boundary $\Z_2$ 't~Hooft anomaly of the nontrivial 2D $\Z_2$ SPT phase~\cite{Chen2011,Levin2012,ElseNayak2014}. For contiguous clusters, $\ell = 3$ ($d = 1$), $\ell = 5$ ($d = 1, 2$), and $\ell = 7$ ($d = 1, 2, 3$) yield $1$, $1 + 2 = 3$, and $1 + 2 + 3 = 6$ cut gates [Fig.~\ref{fig:mod8_examples}(b)]. Every allowed self-dual set of string order parameters admits an analogous KT transformation with the same anomaly parity, mapping a translation-invariant $\kwDual$-symmetric SPT state to a pure auxiliary-chain $\symGroup$-SSB state that retains the split property (limited half-chain entanglement)~\cite{Matsui2013,Ogata2021} and, by translation invariance, is invariant under the $\Z_2$ circuit. Since an anomalous $\Z_2$ symmetry forbids any pure invariant split state~\cite{KapustinSopenko2025}, odd $N_{\mathrm{odd}}$ imposes an LSM obstruction [Figs.~\ref{fig:fig1} and~\ref{fig:mod8_examples}(b); End Matter].

In Fig.~\ref{fig:poly_dict}, this anomaly rules out $Z_{j-1} Z_j Z_{j+1}$ ($\ell = 3$~\cite{LiBi2026}) and contiguous $\ell = 5, 11, 13, \dots$ [$\ell \equiv \pm 3 \pmod 8$], leaving $Z_{j-1} Z_{j+1}$~\cite{Seifnashri2024,LiBi2026} and $\ell = 7$ ($N_{\mathrm{odd}} = 2$) unobstructed.

\emph{Self-dual SPT construction.} When neither obstruction occurs, we construct an exact $\kwDual$-symmetric SPT state and self-dual Hamiltonian [Figs.~\ref{fig:fig1} and~\ref{fig:mod8_examples}; End Matter].

Without a central $Z$, palindromicity makes the terms $X_j O_j$ mutually commuting and self-dual, so $-\sum_j X_j O_j$ has a 1D stabilizer graph state~\cite{Hein2004} as its unique gapped ground state [Fig.~\ref{fig:fig1}]. For instance, $O_j = Z_{j-1}Z_{j+1}$ recovers $-\sum_j Z_{j-1}X_jZ_{j+1}$~\cite{Seifnashri2024,LiBi2026}.

For clusters with a central $Z$, the same construction fails: $X_j$ and $O_j$ anticommute, so the Hermitian product $iX_j O_j$ (e.g., $Z_{j-1}Y_jZ_{j+1}$ at $\ell = 3$) flips sign under $\kwDual$; more generally, no pure translation-invariant $\symGroup$-symmetric Pauli stabilizer state is $\kwDual$-symmetric~\cite{SM}. When $N_{\mathrm{odd}}$ is even, we construct an exact non-stabilizer SPT state $\PsiSeven$ in two steps. First, on the auxiliary chain, a finite-depth diagonal circuit of three-qubit controlled-controlled-$Z$ ($\mathrm{CCZ}$) and single-qubit $S$ and $T = \mathrm{diag}(1, e^{i\pi/4})$ gates maps the $\Z_2$ circuit back to the uniform spin flip, because conjugating $\mathrm{CCZ}_{k,l,n}$ ($k < l < n$) by spin flips generates three $\mathrm{CZ}$ gates of even total length and combinations of triangles match any set of $\mathrm{CZ}$ lengths with even $N_{\mathrm{odd}}$. For example, at $\ell = 7$, a single commuting layer of $\mathrm{CCZ}_{k,k+1,k+3}$ gates supplies lengths $\{1, 2, 3\}$. Second, applying the inverse of this diagonal circuit to $|{+}\rangle^{\otimes\Z}$ produces a $\Z_2$-symmetric auxiliary state, which maps back through the inverse KT transformation [Fig.~\ref{fig:mod8_examples}(a)] to $\PsiSeven$. As in the Affleck--Kennedy--Lieb--Tasaki (AKLT) model~\cite{Affleck1987}, the projector $\mathcal{P}_j$ onto the local support of $\PsiSeven$ on a sufficiently long interval from $j$ is $\symGroup$-symmetric, yielding the self-dual Hamiltonian
\begin{equation}
  \Hsym = \sum_{j\in\Z}\big[(\mathbf{1} - \mathcal{P}_j) + \kwDual(\mathbf{1} - \mathcal{P}_j)\big].
  \label{eq:Hsym_def}
\end{equation}
Both nonnegative terms vanish on $\PsiSeven$. Because $\PsiSeven$ is an injective matrix product state (MPS), parent-Hamiltonian theorems~\cite{Fannes1992,PerezGarcia2007,Ogata2016,Ogata2017} guarantee that it is the unique gapped ground state of $\Hsym$.

\begin{figure*}[t]
\centering
\includegraphics[width=\linewidth]{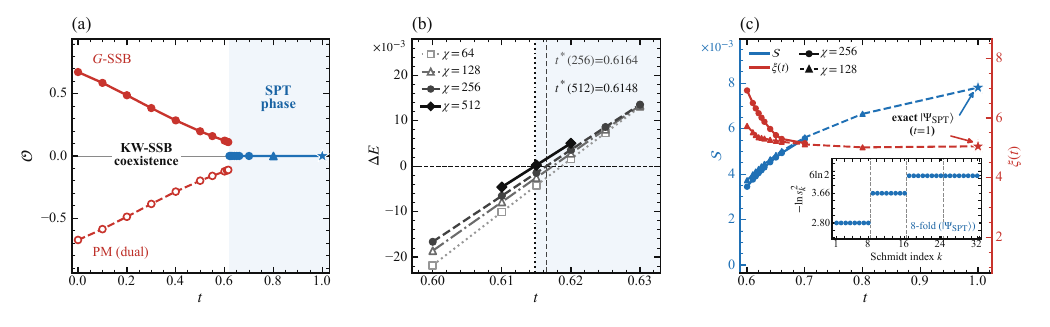}
\caption{Phase diagram of $H(t)$ [Eq.~\eqref{eq:H_interp}] at $\ell = 7$ from VUMPS (bond dimension $\chi$). (a)~Order parameter $\mathcal{O}$ in PM (open, direct at $t = 0$, by $\kwDual$ for $t > 0$), $\symGroup$-SSB (filled), and SPT states; $\chi$ symbols follow~(c); stars mark $\PsiSeven$ ($t = 1$). (b)~Energy-density difference $\Delta E$ ($\symGroup$-SSB minus SPT), crossing zero at $t^*(\chi)$ (marked for $\chi = 256, 512$). (c)~String order parameter $\mathcal{S}$ and correlation length $\xi(t)$; inset: entanglement spectrum $-\ln s_k^2$ vs.\ Schmidt index $k = 1, \dots, 32$ of $\PsiSeven$ ($40$ values).}
\label{fig:vumps}
\end{figure*}

\letterhead{Self-dual SPT phase at \mbox{$\ell = 7$}}{sec:witness_vumps}%
For Eq.~\eqref{eq:Hsym_def} at $\ell = 7$ (modulated symmetry $\symGroup \cong \Z_2^6$ of period~$7$, $12$-site $\mathcal{P}_j$, MPS $\PsiSeven$ of bond dimension $40$), stability theorems~\cite{Michalakis2013,Nachtergaele2022} extend the SPT phase around $\Hsym$ in the thermodynamic limit of commensurate periodic rings. We examine how far this phase extends toward $H_0^{(7)}$ along the self-dual path
\begin{equation}
  H(t) = (1-t)H_0^{(7)} + t\Hsym
  \label{eq:H_interp}
\end{equation}
between the two points in Fig.~\ref{fig:duality_space}. At $t = 1$, the ground state $\PsiSeven$ and its correlation functions are known exactly. Just as the AKLT chain is one solvable point of the Haldane phase, $\Hsym$ is one solvable point of the SPT phase, whose extent we determine via variational uniform matrix product states (VUMPS)~\cite{ZaunerStauber2018} up to bond dimension $\chi = 512$ [Fig.~\ref{fig:vumps}; End Matter].

The two endpoints $t = 0$ and $t = 1$ differ in whether self-duality is spontaneously broken, detected by $\mathcal{O} = \langle O_j\rangle - \langle X_j\rangle$, which is odd under $\kwDual$ and vanishes in every $\kwDual$-symmetric state. At $t = 0$, two types of ground states coexist: the paramagnetic (PM) state with $\langle X_j\rangle > \langle O_j\rangle$ ($\mathcal{O} < 0$), and the $\symGroup$-SSB states with $\langle O_j\rangle > \langle X_j\rangle$ ($\mathcal{O} > 0$). Since $\kwDual$ exchanges the PM and $\symGroup$-SSB states, they are degenerate, and their coexistence realizes $\kwDual$-SSB up to a transition point $t^*$ [Fig.~\ref{fig:vumps}(a)]. Near $t^* \approx 0.61$, $\mathcal{O}$ drops sharply to zero, and the energy-density difference $\Delta E$ crosses zero with a finite slope [Fig.~\ref{fig:vumps}(b)], consistent with a first-order transition.

For $t > t^*$, self-duality is preserved, and the chain lies in the same SPT phase as $\PsiSeven$: the string order parameter $\mathcal{S}$ (defined in the End Matter) is nonzero and the correlation length $\xi$ is finite [Fig.~\ref{fig:vumps}(c)]. In this featureless self-dual phase, the self-dual set of string order parameters fixes the projective action of $\symGroup$ at an edge (see End Matter). In a suitable basis of $\symGroup$, its six generators act projectively as three pairs (anticommuting within each pair and commuting between pairs), forming the Pauli $X, Z$ of three edge qubits. Each half-chain entanglement level therefore has at least $2^3 = 8$-fold degeneracy, seen as eightfold multiplets of $-\ln s_k^2$ (ordered Schmidt values $s_k$, Schmidt index $k$)~\cite{ChenGuWen2011,Pollmann2010} at $t = 1$ [Fig.~\ref{fig:vumps}(c) inset]. Across $t > t^*$, this eightfold degeneracy persists, confirming that the SPT phase extends from $t = 1$ down to $t^* \approx 0.61$.

\letterhead{Discussion and outlook}{sec:outlook}%
We have established a necessary and sufficient LSM criterion for translation-invariant $\kwDual$ self-dual qubit chains: the obstruction depends solely on the geometry of $O_j$ [Theorem~\ref{thm:main}]. Crucially, for site-centered clusters this obstruction relies on lattice translation: self-duality alone always allows SPT phases, and an LSM obstruction arises only when unit translation leaves none of them invariant~\cite{LiBi2026,SM}.

Beyond Theorem~\ref{thm:main}, we discuss extensions~\cite{SM}: in multisite unit cells, bond-centered clusters stay obstructed, while larger cells can lift odd-$\ell$ obstructions (e.g., shifted $\kwDual$ at $\ell = 3$~\cite{Li2024}); multiple clusters share an effective cluster's $\symGroup$ (reducing to Theorem~\ref{thm:main} if nontrivial); and centered mixed-$X/Z$ clusters reduce to $Z$ clusters or stay obstructed. Extensions to qudit chains appear elsewhere.

Open directions include (i)~$\kwDual$-protected SPT distinctions beyond $\symGroup$ (multiple phases, edge modes, circuit connectivity~\cite{Seifnashri2024,InamuraOhyama2024,Cao2026}), (ii)~$\kwDual$-enriched criticality~\cite{LiHuangCao2025} and obstructed phases beyond $\ell = 3$, and (iii)~self-dualities with higher-dimensional subsystem symmetries~\cite{You2018} via HOCA~\cite{Zhang2024,Zhang2026}.

\begin{acknowledgments}
This work was in part supported by the National
Natural Science Foundation of China (NSFC) under
Grant~No.~12474149, Research Center for Magnetoelectric Physics of Guangdong Province under Grant~No.~2024B0303390001, and Guangdong Provincial Key
Laboratory of Magnetoelectric Physics and Devices under Grant~No.~2026B1212170049.
\end{acknowledgments}

\clearpage
\onecolumngrid
\begin{center}
\textbf{\large End Matter}
\end{center}
\vspace{4pt}
\twocolumngrid
\newcounter{emapp}
\renewcommand{\theemapp}{\Alph{emapp}}
\newcommand{\emappendix}[2]{%
  \refstepcounter{emapp}\label{#2}%
  \setcounter{equation}{0}%
  \renewcommand{\theequation}{\Alph{emapp}\arabic{equation}}%
  \renewcommand{\theHequation}{\Alph{emapp}\arabic{equation}}%
  \par\medskip\emph{Appendix~\theemapp: #1.---}%
}
\emappendix{Uniqueness of SPT string order parameter and first obstruction}{app:string_order}%
We identify finite-support binary configurations $a, b \in \Ftwo[x^{\pm 1}] \subset \Ftwo^{\Z}$ with Laurent polynomials~\cite{Haah2013}, writing finite-range Pauli products as $X(a) := \prod_j X_j^{a_j}$ and $Z(b) := \prod_j Z_j^{b_j}$, and formal spin-flip symmetries as $X(k)$ for $k \in \Ftwo^{\Z}$.
Unit translation $\tau$ acts on $\Ftwo^{\Z}$ by $(\tau k)_j = k_{j-1}$, which is multiplication by $x$ on $\Ftwo[x^{\pm 1}]$.

A cluster $O_j = Z(\polyEta x^j)$ is a product of Pauli-$Z$ operators labeled by $\polyEta(x) = \sum_{d=r_{\min}}^{r_{\max}} \eta_d x^d \in \Ftwo[x^{\pm 1}]$ with $r_{\min} \le 0 \le r_{\max}$, $\eta_{r_{\min}} = \eta_{r_{\max}} = 1$, and span $s = r_{\max} - r_{\min} \ge 1$.
Setting $\etabar(x) := \polyEta(x^{-1})$, a cluster is palindromic if $\etabar = x^r \polyEta$ for some $r \in \Z$ and non-palindromic otherwise.
We align site-centered palindromes to $r_{\min} = -r_{\max} = -m$ ($\etabar = \polyEta$, even span $s = 2m$, $\polyEta(x) = \polyG(\coordW)$ with $\coordW = x + x^{-1}$) and bond-centered palindromes on bond $(j, j+1)$ to $r_{\min} = -m$, $r_{\max} = m + 1$ ($\etabar = x^{-1}\polyEta$, odd span $s = 2m+1$).
Acting on $\Ftwo^{\Z}$ via $\etabar(\tau)$ and $\polyEta(\tau)$, the modulated symmetry group $\symGroup$ and reflected symmetry group $\symGroup^*$ are
\begin{equation}
  \symGroup = \ker\etabar \subset \Ftwo^{\Z}, \qquad \symGroup^* = \ker\polyEta \subset \Ftwo^{\Z}\,.
  \label{eq:em_poly_setup}
\end{equation}
Therefore, $g \in \symGroup$ satisfies $\etabar g = 0$, which corresponds to an order-$s$ HOCA~\cite{Zhang2024}.
Both $\symGroup$ and $\symGroup^*$ have order $2^s$ and we have $\symGroup^* = \symGroup$ if $\polyEta$ is palindromic.
In the quasi-local operator algebra $\fullAlg$, the bond algebra $\bondAlg = \fullAlg^{\symGroup}$ of $\symGroup$-symmetric operators is generated by $X(a)$ and $Z(\polyEta r)$ for finite-support $a, r \in \Ftwo[x^{\pm 1}]$.

Let $\psi$ be any pure, $\symGroup$- and $\tau$-invariant state obeying the split property across every cut, as holds for the unique gapped ground state of any $\symGroup$- and $\tau$-invariant finite-range Hamiltonian~\cite{Matsui2013,Ogata2021}.
For $g \in \symGroup$, $h \in \symGroup^*$, and $j_1 < j_2$, a string order parameter of $\psi$ is the expectation value of $D^{(L)}_{j_1} S^{[j_1,j_2]}_{g,h} D^{(R)}_{j_2} \in \bondAlg$, with the string operator
\begin{equation}
  S^{[j_1,j_2]}_{g,h} = X(g\mathbf{1}_{[j_1,j_2]})\, Z\big(\polyEta(h\mathbf{1}_{[j_1,j_2]})\big) \in \bondAlg\,,
  \label{eq:em_dressed_string}
\end{equation}
where $\mathbf{1}_{[j_1,j_2]}$ is the indicator function of $[j_1,j_2]$ truncating $g$ and $h$ to $[j_1,j_2]$, and $D^{(L)}_{j_1}, D^{(R)}_{j_2} \in \bondAlg$ are uniformly norm-bounded $\symGroup$-symmetric endpoint operators of uniformly bounded support around $j_1$ and $j_2$.
Because $\polyEta h = 0$, the nonzero $Z$ operators are supported only in a distance-$s$ interval around $j_1$ and $j_2$.
Each end carries $\symGroup$-charge $(-1)^{\casP(k,h)}$ under conjugation by $X(k)$, where $\casP(k,h) = \langle k, \polyEta(h\mathbf{1}_{[0,\infty)})\rangle \in \Ftwo$ ($\langle a, b\rangle = \sum_j a_j b_j \bmod 2$) is independent of the cut, $\tau$-invariant, and nondegenerate on $\symGroup \times \symGroup^*$.
In the Gelfand--Naimark--Segal (GNS) representation~\cite{Bratteli1987} $\pi_\psi$, the unitary symmetries can be written as $U(g) = U_L(g) \otimes U_R(g)$ across a cut $(j_0 - 1, j_0)$, with $U_R(g)$ in the right half-chain algebra. Then we have
\begin{equation}
  U_R(g)\, U_R(k) = (-1)^{c_\psi(g,k)}\, U_R(k)\, U_R(g)\,.
  \label{eq:em_half_comm}
\end{equation}
Here, $c_\psi(g,k) \in \Ftwo$ is independent of the cut, $\tau$-invariant, alternating ($c_\psi(g,g) = 0$), and uniquely specifies the $H^2(\symGroup, U(1))$ cohomology class of $\psi$~\cite{Ogata2021}.
For $j_1 \ll j_0 \ll j_2$, splitting $D^{(L)}_{j_1} S^{[j_1,j_2]}_{g,h} D^{(R)}_{j_2} = A_{j_1} B_{j_2}$ across $j_0$ ($A_{j_1} \in \fullAlg_{<j_0}$, $B_{j_2} \in \fullAlg_{\ge j_0}$) gives a norm-bounded operator $W_R = U_R(g)^\dagger\pi_\psi(B_{j_2})$, which cancels the bulk $X$-string, commutes with operators left of the right end, and acquires a sign $(-1)^{c_\psi(k,g) + \casP(k,h)}$ under conjugation by $U_R(k)$.
As $j_2 \to \infty$, $W_R$ commutes with every fixed local operator, so in a pure state it converges weakly along a subsequence to a scalar multiple of the identity.
If $|\psi(D^{(L)}_{j_1} S^{[j_1,j_2]}_{g,h} D^{(R)}_{j_2})|$ does not decay to zero as $j_2 \to \infty$, this scalar must be nonzero and hence invariant under conjugation by every $U_R(k)$, giving
\begin{equation}
  \casP(k, h) = c_\psi(k, g) \qquad \forall k \in \symGroup.
  \label{eq:em_selection}
\end{equation}
Using nondegeneracy of $\casP$, Eq.~\eqref{eq:em_selection} fixes a unique $\tau$-commuting linear map $\projIndex\colon \symGroup \to \symGroup^*$ with $h = \projIndex g$ (the converse follows from Kaplansky density~\cite{Bratteli1987}).
Therefore we obtain a unique set $\stringOrderSet = \{(g, \projIndex g) : g \in \symGroup\}$ of string order parameters for $\psi$.

Now we impose $\kwDual$-symmetry of $\psi$, and $\stringOrderSet$ is preserved under the duality. For a bond-centered cluster, $\kwDual(X_j) = O_j$ and $\kwDual(O_j) = X_{j+1}$ map $(g, h) \mapsto (\tau h, g)$ up to $\symGroup$-symmetric endpoint operators, forcing $\projIndex \tau \projIndex = \mathbf{1}$. Hence $\projIndex$ is invertible, making $c_\psi(k,g) = \casP(k, \projIndex g)$ a nondegenerate alternating form on $\Ftwo^s$.
However, any nondegenerate alternating form on $\Ftwo^s$ pairs each nonzero $e_1$ with some $f_1$ obeying $c_\psi(e_1, f_1) = 1$, and remains nondegenerate on the $(s-2)$-dimensional subspace $\{g \in \symGroup : c_\psi(g, e_1) = c_\psi(g, f_1) = 0\}$.
Therefore, $s$ must be even, contradicting the odd $s$ of a bond-centered cluster.
For a non-palindromic cluster, reflection duality $\kwDual(X_j) = O_{-j}$ and $\kwDual(O_j) = X_{-j}$ maps $(g, h) \mapsto (\overline{h}, \overline{g})$ with $(\overline{g})_j = g_{-j}$, giving $\projIndex(\overline{\projIndex g}) = \overline{g}$.
Thus $\projIndex\colon \ker\etabar \to \ker\polyEta$ is a bijection satisfying $\projIndex \tau = \tau \projIndex$, so every $h = \projIndex g \in \ker\polyEta$ ($g \in \ker\etabar$) obeys $\etabar(\tau) h = \projIndex(\etabar(\tau) g) = 0$. Dividing $\etabar = q\polyEta + c$ with $\operatorname{span}(c) < s$ then gives $c(\tau) h = 0$ for all $h \in \ker\polyEta$, which forces $c = 0,\,\etabar = x^r\polyEta$ and leads to a contradiction.
For a site-centered cluster, $\kwDual(X_j) = O_j$ and $\kwDual(O_j) = X_j$ map $(g, h) \mapsto (h, g)$, giving $\projIndex^2 = \mathbf{1}$ (always solved by $\projIndex = \mathbf{1}$), and together with $c_\psi(k,g) = c_\psi(g,k)$ forcing $\projIndex = u \in \ringB = \Ftwo[\coordW]/(\polyG(\coordW))$ (acting via $\coordW = \tau + \tau^{-1}$) with $u^2 = 1$ when $\polyG(0) = 1$. Therefore, the first obstruction is absent for the site-centered case (full proofs in SM Secs.~\ref{sm:setup} and~\ref{sm:thm1_nec}~\cite{SM}).

\emappendix{Generalized KT transformation, 't~Hooft anomaly, and non-Clifford construction}{app:kt_ccz}%
For a site-centered cluster with a central $Z$ ($\eta_0 = \polyG(0) = 1$) and $Z$ pairs at distances $d \in \mathcal{D}$, we map $\kwDual$ to an invertible circuit that can be cut on an auxiliary qubit chain with Pauli operators $\{X'_j, Y'_j, Z'_j\}$, algebra $\fullAlg'$, and bond algebra $\bondAlg'$ via the locality- and $\tau$-preserving $\ktMap$ transformation
\begin{equation}
  \ktMap\big[X(a) Z(\polyEta r)\big] = \overline{\zeta(r)}\, X'(a+r) Z'(\polyEta r),
  \label{eq:em_kt}
\end{equation}
where $\zeta(r) = i^{|r|}(-1)^{\sum_{k<l}\eta_{l-k} r_k r_l}$ ($|r| = \sum_j r_j \in \Z$).
This $\ktMap$ is a $*$-isomorphism preserving products and Hermiticity, giving $\ktMap(X_j) = X'_j$ and $\ktMap(O_j) = -Y'_j \prod_{d\in\mathcal{D}} Z'_{j-d} Z'_{j+d}$. It maps $\kwDual$ into a finite-depth $\Z_2$ circuit via $\ktMap \circ \kwDual = \tilde{\alpha} \circ \ktMap$, with
\begin{equation}
  \tilde{\alpha} = \Ad\!\Big[\Big(\prod_{k\in\Z} X'_k S'_k\Big) \prod_{d\in\mathcal{D}}\prod_{k\in\Z} \mathrm{CZ}_{k,k+d}\Big],
  \label{eq:em_alpha}
\end{equation}
where $S'_k = \mathrm{diag}(1,i)$ and $\Ad(Q)(O) := Q O Q^\dagger$.
To see the anomaly, we restrict $\tilde{\alpha}$ to the right half-chain $j \ge 0$, omitting for each $d \in \mathcal{D}$ the $d$ gates $\mathrm{CZ}_{j-d, j}$ ($0 \le j < d$) crossing the cut.
Then $\tilde{\alpha}_R^2 = \Ad(V_R)$ with the boundary operator $V_R = \prod_{d\in\mathcal{D}}\prod_{j=0}^{d-1} Z'_j$.
Because $\tilde{\alpha}_R(Z'_j) = -Z'_j$, we obtain
\begin{equation}
  \tilde{\alpha}_R(V_R) = (-1)^{\sum_{d\in\mathcal{D}} d} V_R = (-1)^{N_{\mathrm{odd}}} V_R,
  \label{eq:em_anomaly}
\end{equation}
which defines the 't~Hooft anomaly $\lambda = (-1)^{N_{\mathrm{odd}}}$~\cite{ElseNayak2014} (with $\lambda = +1$ for on-site $\Z_2$ symmetries).

To deduce the LSM obstruction from $\lambda$, we first consider $u = 1$ ($\projIndex = \mathbf{1}$) from Appendix~\ref{app:string_order}. In this case, $\ktMap$ maps $\symGroup$-SPT string order parameters to local $\symGroup$-SSB order parameters on $\fullAlg'$, so $\psi|_{\bondAlg}\circ\ktMap^{-1}$ extends from $\bondAlg'$ to $|\symGroup|$ distinct pure, split $\symGroup$-SSB states related to one another by $X'(g)$.
Among these states, $\polyG(0) = 1$ makes $\tau - \mathbf{1}$ invertible on $\symGroup$, guaranteeing a unique $\tau$- and $\tilde{\alpha}$-invariant state $\rho_*$.
By the split property in the GNS representation $\pi_{\rho_*}$, $\tilde{\alpha}_R$ is implemented by a right half-chain unitary $W$~\cite{Ogata2021,KapustinSopenko2025}.
We obtain $W^2 \propto \pi_{\rho_*}(V_R)$ through purity and $\tilde{\alpha}_R^2 = \Ad(V_R)$, so $W$ commuting with $W^2$ forces $\tilde{\alpha}_R(V_R) = V_R$ and $\lambda = +1$.
Thus the central-$Z$ site-centered case with odd $N_{\mathrm{odd}}$ is obstructed.
Any $u \ne 1$ ($u^2 = 1$) reduces to the same criterion via an adapted KT transformation and shear reduction (SM Secs.~\ref{sm:setup} and~\ref{sm:thm1_nec}~\cite{SM}).

We turn to the SPT construction when the obstruction is absent (even $N_{\mathrm{odd}}$).
First, we transform $\tilde{\alpha}$ to the on-site symmetry $\Ad(\prod_k X'_k)$ via a finite-depth diagonal circuit $U$.
To cancel the $\mathrm{CZ}$ gates in $\tilde{\alpha}$, we use $\mathrm{CCZ}_{k,k+p,k+q}$ ($0 < p < q$) gates in $U$, as conjugating each gate by $\prod_k X'_k$ generates $\mathrm{CZ}_{k,k+p}\mathrm{CZ}_{k+p,k+q}\mathrm{CZ}_{k,k+q}$ (distances $p$, $q-p$, and $q$) together with $-Z'_k Z'_{k+p} Z'_{k+q}$.
Because $N_{\mathrm{odd}}$ is even, the $\mathrm{CZ}$ distances in $\tilde{\alpha}$ can be matched modulo $2$ by a finite family of triangles $\mathcal{T} = \{(p,q)\}$.
Then we use single-site $S'_k$ and $T'_k = \mathrm{diag}(1, e^{i\pi/4})$ gates to cancel the remaining $Z'$ and $S'$ factors, giving
\begin{equation}
  U = \Big(\prod_{k} (S'_k)^{\sigma_{\mathcal{T}}} T'_k\Big) \prod_{(p,q)\in\mathcal{T}}\prod_{k} \mathrm{CCZ}_{k,k+p,k+q}
  \label{eq:em_disentangler}
\end{equation}
with $\sigma_{\mathcal{T}} = |\mathcal{T}| \bmod 2$, obeying $\Ad(U)\circ\tilde{\alpha}\circ\Ad(U)^{-1} = \Ad(\prod_k X'_k)$.
Second, we construct the exact pure, $\tau$- and $\symGroup$-invariant state $\psi$ by projecting any $O \in \fullAlg$ onto $\bondAlg$ via $\groupAvg(O) = |\symGroup|^{-1}\sum_{h\in\symGroup} X(h) O X(h)$.
The expectation value of an operator is obtained through $\omega_+ = \bigotimes_{j\in\Z} |{+}\rangle\langle{+}|_j$ as
\begin{equation}
  \psi(O) = \omega_+\big(U\,\ktMap[\groupAvg(O)]\,U^\dagger\big),
  \label{eq:em_pullback}
\end{equation}
which is $\kwDual$-symmetric because $U\,\ktMap[\kwDual(O)]\,U^\dagger = \Ad(\prod_k X'_k)(U\,\ktMap[O]\,U^\dagger)$ on $\bondAlg$ and $\omega_+$ is $\Ad(\prod_k X'_k)$-invariant. For $\ell = 7$ (distances $\{1, 2, 3\}$), choosing $\mathcal{T} = \{(1, 3)\}$ gives $U = \prod_k (S'_k T'_k)\prod_k \mathrm{CCZ}_{k,k+1,k+3}$.
This produces the minimal uniform MPS $\PsiSeven$ with bond dimension $\chi = 40$, injectivity length $L_{\mathrm{inj}} = 11$, and $\psi(X_j) = \psi(O_j) = -2^{-7/2}$, whose $12$-site local projector $\mathcal{P}_j$ ($\mathbf{1} - \mathcal{P}_j$) has rank $1600$ ($2496$) in Eq.~\eqref{eq:Hsym_def} (full construction in SM Sec.~\ref{sm:thm1_suf}~\cite{SM}).

\emappendix{VUMPS method and SPT diagnostics}{app:vumps}%
We use VUMPS~\cite{ZaunerStauber2018} to numerically determine the phase diagram of $H(t)$ [Eq.~\eqref{eq:H_interp}] with details in SM Sec.~\ref{sm:numerics}~\cite{SM}. Each Hamiltonian $H(t)$ for $t > 0$ is represented as a translation-invariant matrix product operator (MPO) with relative singular-value cutoff $10^{-13}$, yielding bond dimension $D_{\mathrm{MPO}} = 6868$ at $t = 1$ and $6874$ for $0 < t < 1$.
In this MPO, the exact $\chi = 40$ ground state $\PsiSeven$ at $t = 1$ has energy density $|e| < 10^{-15}$; its correlation length is $\xi = -1/\ln|\lambda_2/\lambda_1| \approx 5.049$, where $\lambda_1$ and $\lambda_2$ are the two eigenvalues of largest magnitude of the single-site MPS transfer matrix.
Linear interpolation of the energy-density difference $\Delta E$ ($\symGroup$-SSB minus SPT) locates $t^*(\chi)$, giving $t^*(512) = 0.6148$ with iterative energy variations shifting this crossing by less than $10^{-5}$ [Fig.~\ref{fig:vumps}(b)].
Along the path, we compute $\mathcal{O}$ for $\symGroup$-SSB and SPT states, obtaining PM directly at $t = 0$ and by $\kwDual$ duality ($\mathcal{O}^{\mathrm{PM}} = -\mathcal{O}^{\mathrm{SSB}}$) for $0 < t < t^*$ [Fig.~\ref{fig:vumps}(a)].

To identify the SPT phase for $t > t^*$, we attach $\symGroup$-symmetric endpoint operators $D^{(L)}_{j_1} = O_a$ and $D^{(R)}_{j_2} = O_b$ to the self-dual string operator $S^{[j_1,j_2]}_{g,g}$ in Eq.~\eqref{eq:em_dressed_string} ($h = g \in \symGroup$ on $I = [j_1, j_2]$) and calculate its string order parameter
\begin{equation}
\begin{aligned}
  \mathcal{S}
  &= |\langle O_a\, S^{[j_1,j_2]}_{g,g}\, O_b\rangle| \\
  &= |\langle O_a\, X(g\mathbf{1}_I)\, Z(\polyEta(g\mathbf{1}_I))\, O_b\rangle|.
\end{aligned}
  \label{eq:em_string_orders}
\end{equation}
For $\ell = 7$, we choose the generator $g \in \symGroup$ with $g_j = 1$ for $j \equiv 0, 1 \pmod 7$ ($g_j = 0$ otherwise), whose translates span $\symGroup$, and the interval $I = [0, 55]$, which gives $Z(\polyEta(g\mathbf{1}_I)) = Z_{-3} Z_{53}$.
We set $O_a = O_{-1}$ and $O_b = O_{50}$, giving $\mathcal{S}$ rising monotonically to the exact value $2^{-7}$ at $t = 1$ [Fig.~\ref{fig:vumps}(c)].
We also verify the eightfold entanglement spectrum degeneracy along the SPT branch ($\chi = 128$ in $t \in [0.60, 0.80]$ and $\chi = 256$ in $t \in [0.60, 0.70]$, including the metastable states just below $t^*$).
For descending normalized half-chain Schmidt values $s_k$, the relative splitting $\delta_{\mathrm{deg}} = \max_{0 \le n < 4} (s_{8n+1} - s_{8n+8})/s_{8n+1}$ of the leading four eightfold multiplets ($k = 1, \dots, 32$) satisfies $\delta_{\mathrm{deg}} \le 1.4 \times 10^{-6}$.

\clearpage
\onecolumngrid
\linespread{1.2}\selectfont
\emergencystretch=1.5em
\makeatletter
\let\thmhead@plain\SMthmheadplain
\let\thmhead\SMthmhead
\let\addcontentsline\SMaddcontentsline
\global\let\@FMN@list\@empty
\makeatother
\setcounter{theorem}{0}
\setcounter{corollary}{0}
\setcounter{footnote}{0}
\begin{center}
{\large\bfseries Supplemental Material for:\\ Lieb--Schultz--Mattis theorem for Kramers--Wannier self-dual qubit chains\par}
\medskip
Jie-Yu Zhang, Xiang-You Huang, and Peng Ye\par
\smallskip
{\small\itshape Guangdong Provincial Key Laboratory of Magnetoelectric Physics and Devices, State Key Laboratory of Optoelectronic Materials and Technologies, and School of Physics, Sun Yat-sen University, Guangzhou, 510275, China\par}
\end{center}

\setcounter{secnumdepth}{3}
\setcounter{tocdepth}{2}
\setcounter{section}{0}
\setcounter{equation}{0}
\setcounter{figure}{0}
\setcounter{table}{0}
\renewcommand{\thesection}{S\arabic{section}}
\renewcommand{\thesubsection}{S\arabic{section}.\arabic{subsection}}
\renewcommand{\theequation}{S\arabic{section}.\arabic{equation}}
\makeatletter\renewcommand{\p@subsection}{}\@addtoreset{equation}{section}\makeatother
\renewcommand{\thefigure}{S\arabic{figure}}
\renewcommand{\thetable}{S\arabic{table}}
\renewcommand{\thetheorem}{S\arabic{theorem}}
\renewcommand{\thelemma}{S\arabic{lemma}}
\renewcommand{\theproposition}{S\arabic{proposition}}
\renewcommand{\thecorollary}{S\arabic{corollary}}
\renewcommand{\theconjecture}{S\arabic{conjecture}}
\renewcommand{\thedefinition}{S\arabic{definition}}
\renewcommand{\theexample}{S\arabic{example}}
\renewcommand{\theremark}{S\arabic{remark}}
\renewcommand{\theHsection}{S\arabic{section}}
\renewcommand{\theHsubsection}{S\arabic{section}.\arabic{subsection}}
\renewcommand{\theHequation}{S\arabic{section}.\arabic{equation}}
\renewcommand{\theHfigure}{S\arabic{figure}}
\renewcommand{\theHtable}{S\arabic{table}}
\renewcommand{\theHtheorem}{S\arabic{theorem}}
\renewcommand{\theHlemma}{S\arabic{lemma}}
\renewcommand{\theHproposition}{S\arabic{proposition}}
\renewcommand{\theHcorollary}{S\arabic{corollary}}
\renewcommand{\theHconjecture}{S\arabic{conjecture}}
\renewcommand{\theHdefinition}{S\arabic{definition}}
\renewcommand{\theHexample}{S\arabic{example}}
\renewcommand{\theHremark}{S\arabic{remark}}

\tableofcontents
\clearpage

\noindent This Supplemental Material is organized into two parts. Part~I (Secs.~\ref{sm:setup} and~\ref{sm:thm1_suf}) develops the self-dual LSM framework and explicit constructions of featureless self-dual SPT phases, covering the $(0{+}1)$D HOCA generation of modulated symmetries, polynomial and circuit reductions, stabilizer graph states, non-Clifford controlled-controlled-$Z$ ($\mathrm{CCZ}$) constructions, and parent Hamiltonians. Part~II (Secs.~\ref{sm:thm1_nec}--\ref{sm:numerics}) provides the operator-algebraic necessity proofs of Theorem~\ref{thm:main} together with the deferred proof of Proposition~\ref{prop:mixed_xz_reduction}(3d) and the full string-order set identification from Part~I, applies the resulting string-order and anomaly framework to removing obstructions on enlarged unit cells or under shifted dualities, connects these results to categorical symmetries and prior lattice LSM theorems, and presents the VUMPS parameters, convergence criteria, and numerical details for Main Text Fig.~\ref{fig:vumps}, including entanglement spectrum degeneracy and finite-$\chi$ behavior near the phase boundary at $\ell = 7$. Readers focused on the general criterion, explicit SPT constructions, literature comparisons, or numerical verification may read Part~I and Secs.~\ref{sm:prior_work}--\ref{sm:numerics} before turning to the operator-algebraic derivations in Secs.~\ref{sm:thm1_nec} and~\ref{sm:unit_cell}. Table~\ref{tab:sm_map} summarizes the goal and cross-section prerequisites of each section.

\begingroup
\small
\renewcommand{\arraystretch}{1.12}
\begin{table}[!htbp]
\caption{\label{tab:sm_map}Two-part overview of the Supplemental Material. Notation follows the Main Text and Secs.~\ref{sm:setup} and~\ref{sm:thm1_nec}.}
\begin{ruledtabular}
\begin{tabular}{lp{11.8cm}p{4.3cm}}
Section & Goal and content & Prerequisites \\
\hline
\multicolumn{3}{l}{\emph{Part~I. Self-Dual LSM Framework and SPT Constructions}} \\
\ref{sm:setup} & How to determine the LSM regime of a finite-range $\tau$-invariant Pauli-$Z$ cluster chain, including generating modulated symmetries via $(0{+}1)$D HOCA (Sec.~\ref{sec:hoca_modulated}, Fig.~\ref{fig:hoca_generation}), representing clusters by polynomials, reducing multiple Pauli-$Z$ clusters by $\gcd$, fixing for $\polyG(0) = 1$ the unique translation-invariant quadratic refinement $\qT$ and mapping $\kwDual$ to a finite-depth invertible $\Z_2$ circuit via $\ktMap$ (Sec.~\ref{sec:theta_qca}), and reducing centered mixed-$X/Z$ exchanges $X_j \leftrightarrow \pm O_j$ with $O_0 \propto X(\mu)Z(\nu)$ via local Clifford circuits when $\gcd(\nu, 1+\mu) = 1$ or establishing obstruction otherwise & None. Proof of Prop.~\ref{prop:mixed_xz_reduction}(3d) is in Sec.~\ref{sm:thm1_nec} \\
\ref{sm:thm1_suf} & How to construct a featureless self-dual SPT phase whenever $\polyG(0)\polyG'(0)=0$ in Theorem~\ref{thm:main}, using stabilizer graph states for $\polyG(0)=0$, constructing non-stabilizer SPT states beyond Pauli stabilizers at $\polyG(0)=1$ via a non-Clifford $\mathrm{CCZ}$ circuit and injective MPS such as $\PsiSeven$ at $\ell = 7$, and assembling stable parent Hamiltonians $\Hsym$ & Sec.~\ref{sm:setup}. Full string-order set in Cor.~\ref{cor:witness_string_order} (Sec.~\ref{sm:thm1_nec}) \\
\hline
\multicolumn{3}{l}{\emph{Part~II. Necessity Proofs, Removing Obstructions, Categorical Context, and Numerical Verification}} \\
\ref{sm:thm1_nec} & Why no self-dual Hamiltonian can admit a unique gapped ground state under the obstruction conditions of Theorem~\ref{thm:main}, proving mandatory string order parameters, Corollary~\ref{cor:witness_string_order}, shear reduction of repeated factors, the anomaly index formula $\lambda(\alpha_{u,R}) = (-1)^{\polyG'(0)} = (-1)^{N_{\mathrm{odd}}}$, the contradiction with the split property, odd span and non-palindromic obstructions, and the deferred proof of Prop.~\ref{prop:mixed_xz_reduction}(3d) & Sec.~\ref{sm:setup}, plus Sec.~\ref{sm:thm1_suf} for Cor.~\ref{cor:witness_string_order} \\
\ref{sm:unit_cell} & How to remove an LSM obstruction by enlarging the unit cell when $\gcd(n,\ell) > 1$ for contiguous odd-$\ell$ site-centered clusters under centered $\kwDual$ or by shifting $\kwDual$ on even unit cells & Secs.~\ref{sm:setup}, \ref{sm:thm1_suf}, and~\ref{sm:thm1_nec} \\
\ref{sm:prior_work} & How unit translation selects $h = 0$ and the unique translation-invariant quadratic refinement $\qT$ for $\polyG(0) = 1$ in comparison with categorical TY symmetries, how $\mathrm{Rep}(D_8)$ and short cluster examples are included in Theorem~\ref{thm:main}, and comparison with prior lattice LSM results, modulated symmetry obstructions, and qudit duality anomaly criteria & Secs.~\ref{sm:setup}--\ref{sm:unit_cell} \\
\ref{sm:numerics} & VUMPS parameters, convergence criteria, and numerical details for Main Text Fig.~\ref{fig:vumps}, entanglement spectrum degeneracy, and finite-$\chi$ behavior near the phase boundary along the $\ell = 7$ self-dual path $H(t)$ & Secs.~\ref{sm:setup} and~\ref{sm:thm1_suf} \\
\end{tabular}
\end{ruledtabular}
\end{table}
\endgroup

\clearpage
\part{Self-Dual LSM Framework and SPT Constructions}
\section{Self-Dual Chains, Modulated Symmetries, Polynomials, and the Generalized KT Transformation}
\label{sm:setup}

In this section, we develop the algebraic and circuit setup underlying Theorem~\ref{thm:main} and Main Text Figs.~\ref{fig:poly_dict} and~\ref{fig:fig1}. We consider qubit chains with Kramers--Wannier (KW) self-dualities~\cite{SM-Pace2024} and spatially modulated symmetries~\cite{SM-Sala2022,SM-Han2024,SM-Lam2024,SM-Pace2025}, generated on the lattice by $(0{+}1)$D higher-order cellular automata (HOCAs)~\cite{SM-Zhang2024}. Following the Main Text, a featureless phase has a unique gapped ground state on the infinite chain, which necessarily preserves translation, $\symGroup$, and $\kwDual$. For any cluster of span $s \ge 1$, such a ground state cannot be a product paramagnet and must belong to a nontrivial SPT phase.

\paragraph*{Cluster Laurent polynomial and duality map.}
We represent a cluster $O_j = \prod_r Z_{j+r}^{\eta_r}$ by the Laurent polynomial $\polyEta(x) = \sum_r \eta_r x^r$ with coefficients in $\Ftwo = \{0, 1\}$~\cite{SM-Haah2013}, where each factor $Z_{j+r}$ contributes a monomial $x^r$. The span $s$ is the distance between the outermost $Z$ operators. A cluster is palindromic if $\polyEta(x^{-1}) = x^k \polyEta(x)$ for some integer $k$. Its reflection center lies on a site for even $s$ and on a bond for odd $s$.

The Main Text introduces $\kwDual$ as the exchange of $X_j$ and $O_j$, whose precise form depends on the geometry of the cluster. For site-centered clusters, $\kwDual(X_j) = O_j$ and $\kwDual(O_j) = X_j$, so that $\kwDual^2$ is the identity. For bond-centered clusters of odd span $s = 2m + 1$, aligning $O_j$ symmetrically on bond $(j, j+1)$ with $r_{\min} = -m$, $r_{\max} = m + 1$, and $\etabar = x^{-1}\polyEta$ gives $\kwDual(X_j) = O_j$ and $\kwDual(O_j) = X_{j+1}$, so that $\kwDual^2 = \tau$, and Theorem~\ref{thm:odd_span_sm} in Sec.~\ref{sec:odd_span_proof} covers every shift $\kwDual_k = \tau^k \circ \kwDual$. For non-palindromic clusters, the exchange preserves commutation relations only together with a spatial reflection~\cite{SM-Pace2024}, $\kwDualR(X_j) = O_{-j}$ and $\kwDualR(O_j) = X_{-j}$ (Sec.~\ref{sec:nonpalindromic_dr}). In all cases, $\kwDual$ acts only on operators that are symmetric under the group $\symGroup$ of spin flips that commute with every $O_j$. Throughout this Supplemental Material, saying that a cluster, polynomial, or chain imposes an LSM obstruction or allows a featureless phase refers to the duality it defines, and we distinguish the reflection duality $\kwDualR$ for non-palindromic clusters where the Main Text writes $\kwDual$ uniformly.

\subsection{\texorpdfstring{General Classification Criterion and $(0{+}1)$D HOCA Generation of Modulated Symmetries}{General Classification Criterion and (0+1)D HOCA Generation of Modulated Symmetries}}
\label{sec:classification_procedure}
\label{sec:hoca_modulated}

Matching Main Text Fig.~\ref{fig:fig1}, we determine the LSM regime of any finite-range translation-invariant Pauli-$Z$ cluster chain or centered mixed-$X/Z$ exchange in four steps, illustrated by four representative examples in Table~\ref{tab:running_examples}.
\begin{enumerate}\setlength{\itemsep}{1pt}\setlength{\parskip}{0pt}
    \item \emph{Extract $\polyEta(x) \in \Ftwo[x^{\pm 1}]$.} Represent $O_j = \prod_r Z_{j+r}^{\eta_r}$ by $\polyEta(x) = \sum_r \eta_r x^r$. Multiple Pauli-$Z$ clusters reduce to $\polyEta = \gcd_\alpha \eta^{(\alpha)}$, where $\polyEta = 1$ gives the degenerate case of span $s = 0$ with trivial $\symGroup$ and local Hadamard duality $X_j \leftrightarrow Z_j$, while commutation-preserving centered mixed-$X/Z$ exchanges $X_j \leftrightarrow \pm O_j$ with mutually commuting Hermitian $O_j$ and $O_0 \propto X(\mu) Z(\nu)$ ($\nu \neq 0$) reduce via a local Clifford circuit to $\polyEta = \nu$ if $\gcd(\nu, 1 + \mu) = 1$, and otherwise impose an LSM obstruction under $\tau$ [Proposition~\ref{prop:mixed_xz_reduction}(3)].
    \item \emph{Check palindromicity and whether the span is even or odd.} Set $s = r_{\max} - r_{\min} \ge 1$. A non-palindromic polynomial $\polyEta$, obeying $\etabar \ne x^k\polyEta$ for all $k \in \Z$, imposes an LSM obstruction under $\tau$ and the reflection duality $\kwDualR$ [Theorem~\ref{thm:main}], as well as its shifts $\kwDual_{R,k} = \kwDualR \circ \tau^k$. A palindromic polynomial $\polyEta$ of odd span $s = 2m + 1$ imposes an LSM obstruction on every $n$-site unit cell [Theorem~\ref{thm:main} for $n = 1$ and Theorem~\ref{thm:odd_span_sm} in general].
    \item \emph{Evaluate $\polyG(0)\polyG'(0)$ for palindromic even span $s = 2m \ge 2$.} Center $\polyEta(x) = \polyG(\coordW)$ in $\coordW = x + x^{-1}$ [Eq.~\eqref{eq:reciprocal_E}], so that $O_j = Z_j^{\polyG(0)}\prod_{d \in \mathcal{D}} Z_{j-d} Z_{j+d}$. Then determine whether a central $Z$ is present, given by $\polyG(0) = \eta_0$, and evaluate the number of odd distances modulo $2$, given by $\polyG'(0) \equiv N_{\mathrm{odd}} = |\{d \in \mathcal{D} : d \text{ odd}\}| \pmod 2$.
    \item \emph{Identify the phase or obstruction.} By Theorem~\ref{thm:main}, a chain with $\polyG(0) = 0$ admits a stabilizer SPT phase (Sec.~\ref{sm:thm1_suf}). A chain with $\polyG(0) = 1$ and $\polyG'(0) = 0$ admits a non-stabilizer SPT phase realized by an exact MPS and parent Hamiltonian $\Hsym$ (Sec.~\ref{sm:thm1_suf}). A chain with $\polyG(0) = \polyG'(0) = 1$ imposes an LSM obstruction under $\tau$ (Sec.~\ref{sm:thm1_nec}), and removing the obstruction on enlarged unit cells or under shifted dualities is analyzed in Sec.~\ref{sm:unit_cell}.
\end{enumerate}

\begin{table}[htb]
\caption{\label{tab:running_examples}Representative examples. The Pauli-$Z$ cluster $O_j$ is the operator exchanged with $X_j$ by the duality, $\polyEta(x)$ is its cluster Laurent polynomial, and $\polyG(\coordW)$ is the corresponding reduced cluster polynomial written in the reciprocal coordinate $\coordW = x + x^{-1}$ [Eq.~\eqref{eq:reciprocal_E}]. The quantity $\polyG'(0)$ is the formal derivative of $\polyG$ over $\Ftwo$ at $\coordW = 0$, namely the coefficient of $\coordW$. The last column summarizes Theorem~\ref{thm:main}, under which a finite-range $\tau$-invariant self-dual Hamiltonian with a unique gapped ground state exists if and only if $\polyG(0)\polyG'(0) = 0$.}
\begin{ruledtabular}
\begin{tabular}{llllccl}
Cluster & Operator $O_j$ & $\polyEta(x)$ & $\polyG(\coordW)$ & $\polyG(0)$ & $\polyG'(0)$ & Regime \\
\hline
$\ell = 3$ & $Z_{j-1}Z_jZ_{j+1}$ & $x^{-1}+1+x$ & $1+\coordW$ & $1$ & $1$ & LSM obstruction \\
$\ell = 5$ & $Z_{j-2}Z_{j-1}Z_jZ_{j+1}Z_{j+2}$ & $x^{-2}+x^{-1}+1+x+x^2$ & $1+\coordW+\coordW^2$ & $1$ & $1$ & LSM obstruction \\
$\ell = 7$ & $Z_{j-3}\cdots Z_{j+3}$ & $x^{-3}+\dots+x^{3}$ & $1+\coordW^2+\coordW^3$ & $1$ & $0$ & Allows SPT phase \\
Cluster ($\polyG = \coordW$) & $Z_{j-1}Z_{j+1}$ & $x^{-1}+x$ & $\coordW$ & $0$ & $1$ & Allows SPT phase \\
\end{tabular}
\end{ruledtabular}
\end{table}

\begin{figure*}[t]
    \centering
    \includegraphics[width=\textwidth]{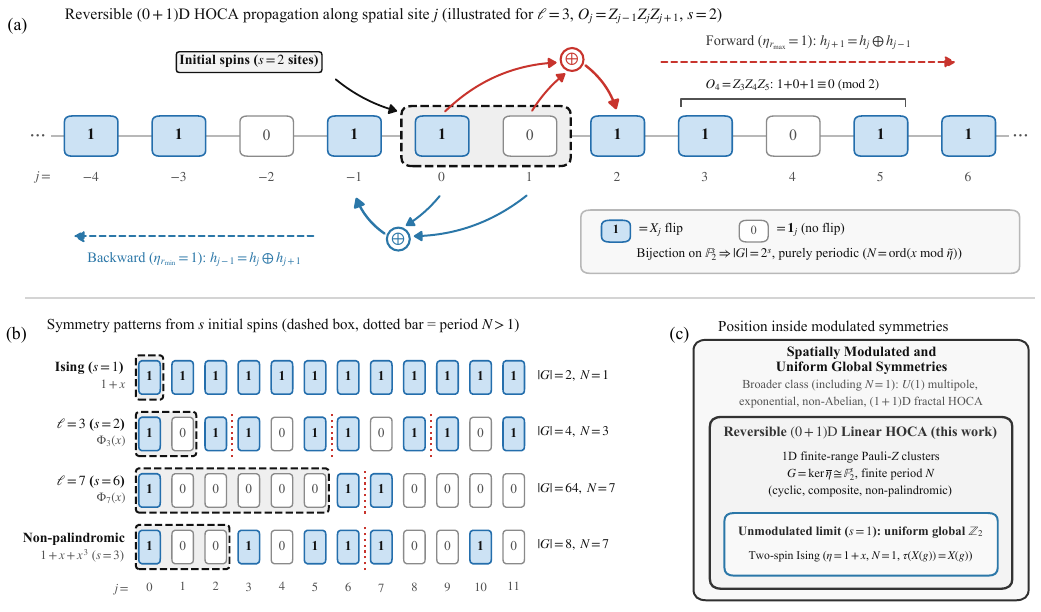}
    \caption{\label{fig:hoca_generation}Generation of spatially modulated symmetries by a reversible $(0{+}1)$D higher-order cellular automaton (HOCA)~\cite{SM-Zhang2024} and its scope inside general modulated symmetries~\cite{SM-Sala2022,SM-Pace2024,SM-Pace2025}. (a)~Explicit bidirectional recurrence for the $\ell = 3$ cluster $O_j = Z_{j-1}Z_jZ_{j+1}$ of span $s = 2$. Choosing any two initial spins $(h_0, h_1)$, marked by the dashed box and illustrated for $(1,0)$, fixes all sites to the right via the forward modulo $2$ recurrence relation $h_{j+1} = h_j \oplus h_{j-1}$ in red and all sites to the left via the backward relation $h_{j-1} = h_j \oplus h_{j+1}$ in blue, ensuring an even overlap on every cluster support. For example, $O_4$ acts on sites $3$, $4$, and $5$ with even overlap. (b)~Aligned symmetry patterns on sites $j = 0, \dots, 11$ generated from $s$ initial spins. The gray label in each row gives the cluster polynomial up to a translation, with $\Phi_3(x) = 1 + x + x^2$ and $\Phi_7(x) = 1 + x + \dots + x^6$. The first row shows the two-spin Ising cluster with uniform global $\Z_2$ symmetry, $s = 1$, and $N = 1$. The second row shows $\ell = 3$ with $s = 2$ and $N = 3$. The third row shows $\ell = 7$ with $s = 6$ and $64$ symmetry patterns with common period $N = 7$. The fourth row shows the non-palindromic cluster $1 + x + x^3$ with $s = 3$ and maximal period $N = 7$. Vertical dotted bars mark the least common period $N > 1$. (c)~Relation to general modulated symmetries. Reversible $(0{+}1)$D linear HOCAs over $\Ftwo$ generate the spin-flip symmetry group of any finite-range Pauli-$Z$ cluster chain of span $s \ge 1$, producing periodic modulated symmetries for $s \ge 2$ within the broader class of spatially modulated symmetries together with the uniform global $\Z_2$ symmetry at $s = 1$.}
\end{figure*}

\paragraph*{Commutation as a reversible $(0{+}1)$D HOCA linear recurrence.}
For any finite-range Pauli-$Z$ cluster $O_j = \prod_{r=r_{\min}}^{r_{\max}} Z_{j+r}^{\eta_r}$ of span $s = r_{\max} - r_{\min} \ge 1$ with $\eta_{r_{\min}} = \eta_{r_{\max}} = 1$, a spin-flip operator $X(h) = \prod_{i \in \Z} X_i^{h_i}$ with $h \in \Ftwo^{\Z}$ commutes with every $O_j$ if and only if each cluster support contains an even number of flipped sites, namely
\begin{equation}
    \sum_{r=r_{\min}}^{r_{\max}} \eta_r h_{j+r} = 0 \pmod 2 \qquad (\forall\, j \in \Z).
    \label{eq:hoca_commutation}
\end{equation}
Because both endpoints satisfy $\eta_{r_{\min}} = \eta_{r_{\max}} = 1$, Eq.~\eqref{eq:hoca_commutation} determines both the rightmost and leftmost spin-flip values uniquely from the $s$ adjacent values via
\begin{equation}
    h_{j+r_{\max}} = \sum_{r=r_{\min}}^{r_{\max}-1} \eta_r h_{j+r}, \qquad
    h_{j+r_{\min}} = \sum_{r=r_{\min}+1}^{r_{\max}} \eta_r h_{j+r} \qquad (\mathrm{mod}\ 2).
    \label{eq:hoca_update}
\end{equation}
The recurrence runs in both directions because both endpoint coefficients are $1$~\cite{SM-Pace2024,SM-Li2024}. Following the HOCA terminology of Ref.~\cite{SM-Zhang2024}, we treat the 1D site index $j \in \Z$ as a discrete step so that Eq.~\eqref{eq:hoca_update} defines a bidirectionally reversible order-$s$ $(0{+}1)$D linear higher-order cellular automaton (HOCA) over $\Ftwo$ [Fig.~\ref{fig:hoca_generation}(a)]. Three consequences follow.
\begin{enumerate}\setlength{\itemsep}{1pt}\setlength{\parskip}{0pt}
    \item \emph{Group order $|\symGroup| = 2^s$.} Any initial spin-flip configuration $(h_0, \dots, h_{s-1}) \in \Ftwo^s$ on $s$ consecutive sites determines $h_j$ uniquely for all $j \in \Z$, giving $\symGroup \cong \Ftwo^s$.
    \item \emph{Pure periodicity and ring commensurability.} Advancing by one site permutes the finite space $\Ftwo^s$ of initial configurations bijectively, so every symmetry pattern is purely periodic and the symmetry group $\symGroup$ has least common period $N$ equal to the multiplicative order of $x$ modulo $\polyEtaPoly(x) = x^{-r_{\min}}\polyEta(x)$ in $\Ftwo[x]$. All $2^s$ elements are preserved on a ring of length $L$ if and only if $N \mid L$.
    \item \emph{Palindromic versus non-palindromic clusters.} As a convolution, Eq.~\eqref{eq:hoca_commutation} reads $(\etabar * h)_j = 0$ with $\etabar(x) = \polyEta(x^{-1})$, so $\symGroup = \ker\etabar$. Palindromic clusters, which satisfy $\etabar = x^r\polyEta$, obey $\ker\etabar = \ker\polyEta$. By contrast, non-palindromic clusters have different forward and backward coefficients with $\ker\etabar \ne \ker\polyEta$, requiring the reflection duality $\kwDualR$ (Sec.~\ref{sec:nonpalindromic_dr}).
\end{enumerate}

Figure~\ref{fig:hoca_generation}(b) illustrates Eq.~\eqref{eq:hoca_update} on four representative clusters, namely Ising ($s = 1$, $N = 1$), $\ell = 3$ ($s = 2$, $N = 3$), $\ell = 7$ ($s = 6$, $N = 7$), and the non-palindromic cluster $1 + x + x^3$ ($s = 3$, $N = 7$). Together, these reversible $(0{+}1)$D linear HOCAs generate the uniform $\Z_2$ symmetry at $s = 1$ and periodic spatially modulated symmetries for all $s \ge 2$ [Fig.~\ref{fig:hoca_generation}(c)].

\subsection{Polynomial Representation of Clusters, Modulated Symmetries, and the Bond Algebra}
\label{sec:coordinate_ring}
\label{sec:bond_subalgebra}

We now convert Eq.~\eqref{eq:hoca_commutation} into the Laurent polynomial and quotient ring formalism~\cite{SM-Haah2013,SM-Schlingemann2008}, characterize the bond algebra $\bondAlg$~\cite{SM-Cobanera2011,SM-Lootens2023} and the $\gcd$ reduction for multiple Pauli-$Z$ clusters, and define the centered duality $\kwDual$.

\paragraph*{Operators, commutation, and the coordinate quotient ring $\ringB$.}
On the infinite qubit chain $j \in \Z$, finite Pauli products span the local algebra $\fullAlg_{\mathrm{loc}}$, whose norm completion is the quasi-local $C^*$-algebra $\fullAlg$. We label finite Pauli products by Laurent polynomials $a(x) = \sum_j a_j x^j$ and $b(x) = \sum_j b_j x^j$ in $\Ftwo[x, x^{-1}]$ as
\begin{equation}
    X(a) = \prod_{j \in \Z} X_j^{a_j}, \qquad Z(b) = \prod_{j \in \Z} Z_j^{b_j}.
    \label{eq:pauli_poly_def}
\end{equation}
Under this notation, multiplying two Pauli-$X$ operators or two Pauli-$Z$ operators corresponds to polynomial addition, $X(a)X(a') = X(a+a')$ and $Z(b)Z(b') = Z(b+b')$, while unit translation $\tau \in \mathrm{Aut}(\fullAlg)$ acts as multiplication by $x$, namely $\tau(X(a)) = X(xa)$ and $\tau(Z(b)) = Z(xb)$. With $\abar(x) = a(x^{-1})$ and $[x^0](\cdot)$ denoting the constant term, $X(a)$ and $Z(b)$ satisfy
\begin{equation}
    X(a) Z(b) = (-1)^{\langle a, b \rangle} Z(b) X(a), \qquad
    \langle a, b \rangle = \sum_{j \in \Z} a_j b_j = [x^0]\big[\abar(x) b(x)\big] \pmod 2,
    \label{eq:pauli_commutation}
\end{equation}
which extends whenever one sequence is infinite and the other finite.

For a site-centered palindromic cluster, $O_j = Z(x^j\polyEta)$ is built from $1$, when present, and symmetric pairs $x^d + x^{-d}$. Each such pair is a monic polynomial of degree $d$ in $\coordW = x + x^{-1}$ via the recursion over $\Ftwo$,
\begin{equation}
    x^{d} + x^{-d} = \coordW\,\big[x^{d-1} + x^{-(d-1)}\big] + \big[x^{d-2} + x^{-(d-2)}\big] \quad (d \ge 2).
    \label{eq:dickson_recursion}
\end{equation}
For example, $x^2 + x^{-2} = \coordW^2$ and $x^3 + x^{-3} = \coordW^3 + \coordW$. Setting $p_d(\coordW) := x^d + x^{-d}$ (with $p_0 = 0$ and $p_1 = \coordW$), induction on Eq.~\eqref{eq:dickson_recursion} shows that every $p_d$ has zero constant term, so $[\coordW^1]p_d = [\coordW^1]p_{d-2}$ for all $d \ge 3$, with values $1$ at $d = 1$ and $0$ at $d = 2$. Hence $[\coordW^1]p_d \equiv d \pmod 2$ for every $d \ge 1$. Consequently, any site-centered palindromic polynomial $\polyEta(x)$ of even span $2m$ can be written uniquely as a polynomial $\polyG(\coordW) \in \Ftwo[\coordW]$ of degree $m$ (Definition~\ref{def:coord_ring_b}), giving $\polyG'(0) = [\coordW^1]\polyG = \#\{d \in \mathcal{D} : d \text{ odd}\} \pmod 2$ for the distance set $\mathcal{D}$ below.

\begin{definition}[Coordinate Quotient Ring $\ringB$]
\label{def:coord_ring_b}
Consider a palindromic shifted cluster polynomial $\polyEtaPoly(x) = \sum_{j=0}^{2m}\tilde{\eta}_j x^j \in \Ftwo[x]$ of even span $2m$ obeying $\tilde{\eta}_{2m-j} = \tilde{\eta}_j$ over $\{0, \dots, 2m\}$, with $m \ge 1$ and $\tilde{\eta}_0 = \tilde{\eta}_{2m} = 1$. Its centered form $\polyEta(x) = x^{-m}\polyEtaPoly(x) = \sum_{d=-m}^{m} \eta_d x^d \in \Ftwo[x, x^{-1}]$, with coefficients $\eta_d = \tilde{\eta}_{d+m}$ and equivalently $\polyEtaPoly(x) = x^m\polyEta(x)$, satisfies
\begin{equation}
    \etabar(x) = \polyEta(x^{-1}) = \polyEta(x) = \eta_0 + \sum_{d \in \mathcal{D}} (x^d + x^{-d}) = \polyG(\coordW), \qquad \coordW = x + x^{-1},
    \label{eq:reciprocal_E}
\end{equation}
where $\mathcal{D} = \{d \in \{1, \dots, m\} : \eta_d = 1\}$ is the distance set and, by Eq.~\eqref{eq:dickson_recursion}, $\polyG \in \Ftwo[\coordW]$ has degree $m$. The coordinate quotient ring is
\begin{equation}
    \ringB = \Ftwo[\coordW] / (\polyG(\coordW)),
    \label{eq:B_def}
\end{equation}
the ring of polynomials in $\coordW$ in which $\polyG(\coordW)$ is set to zero.
\end{definition}

Thus $O_j = Z_j^{\eta_0}\prod_{d \in \mathcal{D}} Z_{j-d} Z_{j+d}$ with $\polyG(0) = \eta_0$. Here $\polyG'(0)$ denotes the formal derivative of $\polyG$ over $\Ftwo$ at $\coordW = 0$, computed from $(\coordW^k)' = k\coordW^{k-1} \bmod 2$, which equals the coefficient of $\coordW$ in $\polyG(\coordW)$. For the clusters $\ell = 3, 5, 7$ in Table~\ref{tab:running_examples}, the coordinate quotient rings $\ringB$ are the finite fields $\mathbb{F}_2$, $\mathbb{F}_4$, and $\mathbb{F}_8$, respectively.

\paragraph*{Modulated symmetry group and primary decomposition.}
For site-centered palindromic clusters with $\etabar = \polyEta$, Eq.~\eqref{eq:hoca_commutation} expresses the modulated symmetry group as
\begin{equation}
    \symGroup = \ker \polyEta = \Big\{h \in \Ftwo^{\Z} : (\polyEta * h)_j = \sum_{k \in \Z} \eta_{j-k} h_k = 0 \ \forall j \in \Z\Big\} \cong \Ftwo^{2m},
    \label{eq:G_kernel_def}
\end{equation}
acting on $\fullAlg$ by the automorphism $\beta_h = \mathrm{Ad}(X(h))$, so that $\beta_h(X_j) = X_j$ and $\beta_h(Z_j) = (-1)^{h_j} Z_j$. The same convention applies throughout this Supplemental Material to every infinite product of finite-range gates. Throughout this Supplemental Material, $g, h, k \in \symGroup$ denote symmetry patterns, $\polyG \in \Ftwo[\coordW]$ denotes the reduced cluster polynomial, and $\tau$ denotes unit translation acting by $(\tau h)_j = h_{j-1}$. Since $\coordW = \tau + \tau^{-1}$ acts on $\symGroup$ with $\polyG(\coordW) h = 0$, $\symGroup$ is an $\ringB$-module. Coprime factors of $\polyG$ split $\ringB$ and $\symGroup$ into independent blocks, whereas repeated irreducible factors produce local rings with nonzero nilpotent elements~\cite{SM-Lang2002}.

\begin{lemma}[Primary Decomposition of Modulated Symmetry Group]
\label{lem:primary_decomp}
Given the factorization of the reduced cluster polynomial $\polyG(\coordW) = \prod_{i=1}^k f_i(\coordW)^{e_i}$ into irreducible factors over $\Ftwo$, the coordinate quotient ring $\ringB$ [Definition~\ref{def:coord_ring_b}, Eq.~\eqref{eq:B_def}] and modulated symmetry group $\symGroup$ [Eq.~\eqref{eq:G_kernel_def}] decompose as
\begin{equation}
    \ringB \cong \bigoplus_{i=1}^k \Ftwo[\coordW] / \big(f_i(\coordW)^{e_i}\big), \qquad \symGroup = \bigoplus_{i=1}^k \symGroup_i, \qquad \symGroup_i = \{h \in \symGroup : f_i(\coordW)^{e_i} h = 0\} = \ker\big(f_i(\coordW)^{e_i}|_{\symGroup}\big),
    \label{eq:B_artin_decomp}
\end{equation}
with $\symGroup_i = \pi_i \symGroup$ for polynomial idempotents $\pi_i \in \ringB$ satisfying $\pi_i \pi_j = \delta_{ij}\pi_i$ and $\sum_i \pi_i = 1$.
\end{lemma}

\begin{proof}
Since the polynomials $f_i^{e_i} \in \Ftwo[\coordW]$ share no common factors, the Chinese Remainder Theorem~\cite{SM-Lang2002} gives the ring isomorphism, and because the complementary products $\prod_{j \ne i} f_j^{e_j}$ have overall greatest common divisor $1$, B\'ezout's identity gives polynomials $p_i(\coordW)$ with $\sum_i \pi_i = 1$ for $\pi_i := p_i \prod_{j \ne i} f_j^{e_j} \in \ringB$, which satisfy $\pi_i \pi_j = \delta_{ij}\pi_i$. Acting on $\symGroup$, these idempotents decompose $\symGroup = \bigoplus_i \pi_i \symGroup$. Because $\polyG \mid f_i^{e_i}\pi_i$, we have $\pi_i \symGroup \subseteq \ker(f_i^{e_i}|_{\symGroup})$. Conversely, if $f_i^{e_i} h = 0$ for $h \in \symGroup$, then $\pi_j h = 0$ for all $j \ne i$, so $h = \pi_i h$ and hence $\symGroup_i = \pi_i \symGroup$.
\end{proof}

\paragraph*{Bond algebra, $\gcd$ reduction for multiple clusters, and centered duality $\kwDual$.}

\begin{definition}[Bond Algebra]
\label{def:bond_subalgebra}
For any nonzero cluster Laurent polynomial $\polyEta(x) = \sum_{r=r_{\min}}^{r_{\max}} \eta_r x^r \in \Ftwo[x, x^{-1}]$ ($\eta_{r_{\min}} = \eta_{r_{\max}} = 1$, span $s = r_{\max} - r_{\min} \ge 0$) with symmetry group $\symGroup = \ker\etabar$, the bond algebra is the algebra of $\symGroup$-invariant operators $\bondAlg = \fullAlg^{\symGroup} = \{O \in \fullAlg : \beta_h(O) = O \ \forall h \in \symGroup\}$ inside the full qubit-chain algebra $\fullAlg$ (Sec.~\ref{sec:coordinate_ring}). Its local algebra $\bondAlg_{\mathrm{loc}}$ is generated by $X(a)$ and $Z(\polyEta r)$ for finite-support $a, r \in \Ftwo[x, x^{-1}]$. On an interval $I = [j_1, j_2]$, $\bondAlg_I = \fullAlg_I^{\symGroup}$ is spanned by $X(a)Z(\polyEta r)$ with $\mathrm{supp}(a) \subset I$ and $\mathrm{supp}(r) \subset [j_1 - r_{\min}, j_2 - r_{\max}]$ (specializing to $[j_1 + m, j_2 - m]$ for site-centered even-span $\polyEta$), and $\bondAlg_{\ge 0} = \fullAlg_{\ge 0}^{\symGroup}$.
\end{definition}

That Definition~\ref{def:bond_subalgebra} includes all symmetric local operators follows in three steps for any nonzero $\polyEta$ of span $s = r_{\max} - r_{\min} \ge 0$. First, because distinct Pauli products are linearly independent and $\beta_h(X(a)Z(b)) = (-1)^{\langle h, b\rangle} X(a)Z(b)$, symmetry requires $\langle h, b\rangle = 0$ for all $h \in \symGroup = \ker\etabar$. Second, every $b = \polyEta r$ satisfies $\langle h, \polyEta r\rangle = \langle \etabar * h, r\rangle = 0$. Third, for $s = 0$ the monomial $\polyEta$ is invertible in $\Ftwo[x, x^{-1}]$ so $b = \polyEta(\polyEta^{-1} b)$ trivially. For $s \ge 1$, since $\eta_{r_{\min}} = \eta_{r_{\max}} = 1$, Euclidean division by $\polyEta$ in $\Ftwo[x, x^{-1}]$ decomposes $b = \polyEta r + c$ with $c$ supported on $s$ consecutive sites, where $\langle h, c\rangle = 0$ for all $h \in \ker\etabar$ (whose restriction to any $s$ consecutive sites surjects onto $\Ftwo^s$ by Sec.~\ref{sec:classification_procedure}) implies $c = 0$. The interval support bound follows because $\eta_{r_{\min}} = \eta_{r_{\max}} = 1$ fixes the endpoints of $\mathrm{supp}(\polyEta r)$ to $\min\mathrm{supp}(r) + r_{\min}$ and $\max\mathrm{supp}(r) + r_{\max}$.

For a Hamiltonian containing multiple Pauli-$Z$ clusters $Z(\eta^{(\alpha)} x^j)$ with $d = \gcd_\alpha \eta^{(\alpha)}$ in $\Ftwo[x, x^{-1}]$, a spin flip $h$ commutes with all clusters if and only if $\overline{\eta^{(\alpha)}} * h = 0$ for every $\alpha$, giving $\bigcap_\alpha \ker\overline{\eta^{(\alpha)}} = \ker\overline{d}$. Indeed, each $\eta^{(\alpha)}$ is a multiple of $d$, and B\'ezout's identity $d = \sum_\alpha c_\alpha \eta^{(\alpha)}$ gives both the reverse inclusion and equality of the $Z$-exponent ideals $\sum_\alpha \eta^{(\alpha)}\Ftwo[x, x^{-1}] = d\Ftwo[x, x^{-1}]$. By the general-span bond-algebra proof above applied to $d$, the common symmetry group $\symGroup = \ker\overline{d}$ and the bond algebra $\bondAlg = \fullAlg^{\symGroup}$ generated by the $X_j$ and the clusters $Z(\eta^{(\alpha)} x^j)$ reduce to those of the single cluster Laurent polynomial $d$. Theorem~\ref{thm:main} then applies whenever the Hamiltonian is self-dual under the resulting duality associated with $d$. In the degenerate case $d = 1$, which has span $s = 0$, the symmetry group $\symGroup$ is trivial and the duality reduces to the on-site Hadamard exchange $X_j \leftrightarrow Z_j$, which admits the local product ground state of $-\sum_j (X_j + Z_j)$.

\begin{definition}[Centered Kramers--Wannier Duality $\kwDual$]
\label{def:centered_kw}
For a site-centered palindromic cluster $\polyEta(x) = \polyG(\coordW)$ of even span $2m \ge 2$ (Definition~\ref{def:coord_ring_b}, so $\etabar = \polyEta$), the centered duality $\kwDual\colon \bondAlg \to \bondAlg$ is the unique involutive, translation-commuting $*$-automorphism of $\bondAlg$ acting on generators by
\begin{equation}
    \kwDual\big(X(a)\big) = Z(\polyEta a), \qquad \kwDual\big(Z(\polyEta r)\big) = X(r).
    \label{eq:phi_generators}
\end{equation}
\end{definition}

For $a = r = x^j$, $\kwDual(X_j) = O_j$ and $\kwDual(O_j) = X_j$. Because palindromicity gives $\etabar = \polyEta$, we have $\langle \polyEta a, r\rangle = [x^0](\abar\polyEta r) = \langle a, \polyEta r\rangle$, so Eq.~\eqref{eq:phi_generators} preserves adjoints, products, and all commutation signs on $\bondAlg_{\mathrm{loc}}$, and extends uniquely by continuity (as each finite-dimensional $\bondAlg_I$ maps isometrically into $\bondAlg$) to an involutive, translation-commuting $*$-automorphism of $\bondAlg$ obeying $\kwDual^2 = \mathrm{id}_{\bondAlg}$.

On a periodic ring of length $L$ divisible by the least common period $N$ defined in Sec.~\ref{sec:classification_procedure}, so that $N \mid L$, the duality $\kwDual$ lifts to a non-invertible linear operator $D_L$ obeying $D_L^\dagger D_L = \sum_{g \in \symGroup_L} X(g) = |\symGroup_L| P_{\symGroup_L}$~\cite{SM-Pace2024}, where $\symGroup_L$ is the ring symmetry group and $P_{\symGroup_L}$ projects onto the $\symGroup_L$-symmetric subspace. Specifically, for site-centered clusters with $L > 2m$, let $E_L$ be the symmetric $L \times L$ circulant matrix over $\Ftwo$ representing cyclic multiplication by $\polyEta(x)$ modulo $x^L - 1$, with entries $(E_L)_{ij} = \eta_{(i-j)\bmod L}$, where $(i-j)\bmod L$ is taken in $(-L/2, L/2]$ and $\eta_d = 0$ for $|d| > m$. Then $Z(E_L u) = \prod_j O_j^{u_j}$ for $u \in \Ftwo^L$ and $\symGroup_L := \ker E_L \cong \symGroup$. The duality is realized explicitly by the Hermitian linear operator
\begin{align}
    &D_L := 2^{-L/2}\sum_{a, b \in \Ftwo^L} (-1)^{a^{\mathsf T} E_L b}\, \lvert b\rangle\langle a\rvert, \qquad D_L A = \kwDual(A)\, D_L, \nonumber \\
    &D_L X(g) = X(g)\, D_L = D_L, \qquad D_L^2 = \sum_{g \in \symGroup_L} X(g) = |\symGroup_L|\, P_{\symGroup_L},
    \label{eq:finite_ring_D}
\end{align}
for every $g \in \symGroup_L$ and every local operator $A \in \bondAlg_{\mathrm{loc}}$ once $L$ exceeds twice the support spans of $A$ and $\kwDual(A)$. Because $E_L^{\mathsf T} = E_L$, $D_L$ is Hermitian, and summing over the intermediate computational basis state in $D_L^2$ restricts to $a + b \in \ker E_L = \symGroup_L$. Shifting $a$ or $b$ gives the intertwining relations $D_L X(u) = Z(E_L u) D_L$ and $D_L Z(E_L r) = X(r) D_L$, hence $D_L A = \kwDual(A) D_L$. In particular, for any symmetry $g \in \symGroup_L = \ker E_L$, the dual Pauli-$Z$ operator cancels completely because $Z(E_L g) = \mathbf{1}$, leaving $D_L X(g) = Z(E_L g) D_L = D_L$, and $X(g) D_L = D_L$ follows by Hermiticity. Because $|\symGroup_L| = 2^{2m} \ge 4$, $D_L$ annihilates every nontrivial $\symGroup_L$ charge sector and has rank $2^{L - 2m}$, confirming that it is non-invertible and obeys the finite-ring fusion relation. We relate this algebra to Tambara--Yamagami fusion categories in Sec.~\ref{sm:prior_work}.

\subsection{\texorpdfstring{Mapping Non-Invertible KW Duality to a Finite-Depth Invertible $\Z_2$ Circuit via Generalized KT}{Mapping Non-Invertible KW Duality to a Finite-Depth Invertible Z2 Circuit via Generalized KT}}
\label{sec:defect_pairing}
\label{sec:theta_qca}

For site-centered even-span clusters $\polyEta(x) = \polyG(\coordW)$, we now construct the two key algebraic tools used throughout Parts~I and~II, namely the cut pairing $\casP$ with its unique translation-invariant quadratic refinement $\qT$ for $\polyG(0) = 1$, and the generalized Kennedy--Tasaki transformation $\ktMap$ mapping $\kwDual$ to a finite-depth invertible $\Z_2$ circuit $\tilde{\alpha}$ on an auxiliary qubit chain.

To define $\casP$, take a finite segment $X(h\mathbf{1}_{[0, L]}) \in \bondAlg_{\mathrm{loc}}$ with $h \in \symGroup$ and $L \ge 2m$. Applying Eq.~\eqref{eq:phi_generators} gives $\kwDual(X(h\mathbf{1}_{[0, L]})) = Z(\polyEta(h\mathbf{1}_{[0, L]}))$, where all bulk factors cancel because $\polyEta * h = 0$, leaving disjoint local Pauli-$Z$ endpoint operators near $j = 0$ and $j = L$. The $L$-independent left-end factor near $j = 0$ is $Z(\polyEta(h\mathbf{1}_{[0,\infty)}))$, and conjugating this cut operator by a second symmetry $g \in \symGroup$ produces a sign $(-1)^{\casP(g, h)}$.

\begin{lemma}[Cut Pairing $\casP$]
\label{lem:defect_pairing}
For elements $g, h$ of the modulated symmetry group $\symGroup = \ker \polyEta$ [Eq.~\eqref{eq:G_kernel_def}], the cut pairing across $j = 0$, a symplectic form analogous to the Wronskian for solutions of a linear recurrence, is
\begin{equation}
    \casP(g, h) = \langle g, \polyEta(h \mathbf{1}_{[0, \infty)})\rangle = \sum_{i \ge 0 > j} \eta_{i-j} (g_j h_i + g_i h_j) \pmod 2.
    \label{eq:defect_pairing_def}
\end{equation}
This map $\casP\colon \symGroup \times \symGroup \to \Ftwo$ is alternating, satisfying $\casP(g, g) = 0$, symmetric, nondegenerate, translation-invariant with $\casP(\tau g, \tau h) = \casP(g, h)$, and independent of the partition point $j_0 \in \Z$.
\end{lemma}

\begin{proof}
\emph{Step 1. Second expression.} Let $v = \polyEta(h \mathbf{1}_{[0,\infty)})$. Since $\polyEta * h = 0$, we have $v_j = \sum_{i \ge 0} \eta_{j-i} h_i = \sum_{i < 0} \eta_{j-i} h_i$, supported in $[-m, m-1]$. Using the first formula for $j < 0$, the second for $j \ge 0$, and $\eta_{-d} = \eta_d$ gives Eq.~\eqref{eq:defect_pairing_def}.

\emph{Step 2. Symmetric and alternating.} In Eq.~\eqref{eq:defect_pairing_def}, exchanging $g$ and $h$ leaves each summand $g_j h_i + g_i h_j$ unchanged, and setting $g = h$ gives $2 g_j g_i \equiv 0 \pmod 2$.

\emph{Step 3. Cut independence and translation invariance.} Shifting the cut from $0$ to $1$ replaces $\mathbf{1}_{[0,\infty)}$ by $\mathbf{1}_{[0,\infty)} - x^0$, changing $\casP$ by $\langle g, \polyEta(h_0 x^0)\rangle = h_0(\polyEta * g)_0 = 0$. Translating both arguments shifts the cut.

\emph{Step 4. Nondegeneracy.} If $\casP(g, h) = 0$ for all $g \in \symGroup$, then $v = \polyEta r$ for some finite $r$ by the third step in Sec.~\ref{sec:bond_subalgebra}, so $\polyEta(h\mathbf{1}_{[0,\infty)} - r) = 0$. Since $h\mathbf{1}_{[0,\infty)} - r$ vanishes far to the left and $2m$ consecutive zeros require a solution of $\polyEta$ to vanish identically, $h\mathbf{1}_{[0,\infty)} = r$ has finite support. Hence $h$ vanishes far to the right and therefore $h = 0$.
\end{proof}

Only pairs of sites on opposite sides of the cut within distance $m$ contribute to Eq.~\eqref{eq:defect_pairing_def}. Moreover, translation invariance $\casP(\tau g, \tau h) = \casP(g, h)$ implies $\casP(\coordW g, h) = \casP(g, \coordW h)$ for $\coordW = \tau + \tau^{-1}$. For the primary submodules $\symGroup_i = \pi_i \symGroup$ of Lemma~\ref{lem:primary_decomp}, this gives $\casP(\pi_i g, \pi_j h) = \casP(g, \pi_i\pi_j h) = 0$ for $i \ne j$, so the summands $\symGroup_i$ are pairwise $\casP$-orthogonal and $\casP$ restricts to a nondegenerate pairing on each $\symGroup_i$.

\paragraph*{From the cut pairing to a quadratic refinement.}
A quadratic refinement of $\casP$ is a map $q\colon \symGroup \to \Ftwo$ obeying $q(g + h) - q(g) - q(h) = \casP(g, h)$.

\begin{lemma}[Uniqueness of Translation-Invariant Quadratic Refinement]
\label{lem:refinement_unique}
Assume that the reduced cluster polynomial satisfies $\polyG(0) = \eta_0 = 1$. Then $\tau - \mathbf{1}$ is invertible on the modulated symmetry group $\symGroup$. Consequently, (1)~there exists a unique quadratic refinement $\qT\colon \symGroup \to \Ftwo$ of the cut pairing $\casP$ (Lemma~\ref{lem:defect_pairing}), obeying $\qT(g+h) - \qT(g) - \qT(h) = \casP(g, h)$, that satisfies $\qT(\tau g) = \qT(g)$, and (2)~every other refinement takes the form $q(g) = \qT(g) + \casP(v, g)$ for a unique $v \in \symGroup$.
\end{lemma}

\begin{proof}
\emph{Step 1. Invertibility of $\tau - \mathbf{1}$.} A fixed pattern $\tau h = h$ is constant, and the constant pattern $h_j \equiv 1$ lies in $\symGroup$ only if $\polyEta(1) = \polyG(0) = 0$. Since $\polyG(0) = 1$, we have $\ker(\tau - \mathbf{1}) = \{0\}$ on the finite group $\symGroup$. When $\polyG(0) = 0$, the uniform flip lies in $\symGroup$ and the lemma fails.

\emph{Step 2. All refinements.} Because $\casP$ is alternating and nondegenerate, choosing a symplectic basis $\{e_a, f_a\}$ with $\casP(e_a, f_b) = \delta_{ab}$ and setting $q\big(\sum_a (\alpha_a e_a + \beta_a f_a)\big) = \sum_a \alpha_a \beta_a$ produces a quadratic refinement. Any two refinements differ by a linear map $\symGroup \to \Ftwo$, hence by $\casP(v, \cdot)$ for a unique $v \in \symGroup$ by nondegeneracy. This gives (2) once (1) holds.

\emph{Step 3. Translation invariance.} Choose any refinement $q$. By translation invariance of $\casP$, $\delta(g) := q(\tau g) - q(g)$ is additive, so $\delta(g) = \casP(v_0, g)$ for a unique $v_0 \in \symGroup$. Shifting to $q_v(g) = q(g) + \casP(v, g)$ gives $q_v(\tau g) - q_v(g) = \casP[v_0 + (\tau^{-1} - \mathbf{1})v,\, g]$, which vanishes for all $g$ if and only if $(\tau^{-1} - \mathbf{1})v = v_0$. By Step~1 this has the unique solution $v = (\tau - \mathbf{1})^{-1}\tau v_0$, giving $\qT = q_v$.
\end{proof}

\paragraph*{Generalized Kennedy--Tasaki transformation and auxiliary circuit representation.}
Throughout the remainder of this subsection, we assume $\polyG(0) = 1$. To lift the centered duality $\kwDual$ on $\bondAlg$ (Definition~\ref{def:centered_kw}) to an invertible circuit on a full Hilbert space, we generalize the Kennedy--Tasaki (KT) transformation~\cite{SM-Kennedy1992,SM-Kennedy1992b,SM-LiOshikawaZheng2023} to modulated symmetries (see also Refs.~\cite{SM-Seifnashri2024,SM-Li2024,SM-LiBi2026} for short clusters). This generalized KT transformation $\ktMap\colon \bondAlg \to \bondAlg'$ is a translation-equivariant $*$-isomorphism onto the bond algebra of an auxiliary qubit chain $\fullAlg'$. It preserves every interval support and maps $\kwDual$ to a finite-depth invertible $\Z_2$ circuit $\tilde{\alpha}$ of controlled-$Z$ ($\mathrm{CZ}$) and $X'S'$ gates (Lemma~\ref{lem:theta_iso}, Proposition~\ref{prop:clifford_intertwine}). Single-site auxiliary operators carry primes ($X'_j, Y'_j, Z'_j, S'_k, T'_k$), while the $\mathrm{CZ}$, controlled-controlled-$Z$ ($\mathrm{CCZ}$), and controlled-$S$ ($\mathrm{CS}$) gates and the circuits $Q, U$ acting on $\fullAlg'$ remain unprimed. In general, $\ktMap$ multiplies $Z(\polyEta r)$ by $X'(r)$ with the phase factor $\overline{\zeta(r)}$ of Definition~\ref{def:psi1_phase}, which preserves products and Hermiticity (Lemmas~\ref{lem:psi1_identities} and~\ref{lem:theta_iso}).

\begin{definition}[$\zeta$ Phase Function]
\label{def:psi1_phase}
For a finite-support sequence $r \in \Ftwo[x, x^{-1}]$ of weight $|r| = \sum_j r_j$, we specify $\zeta(r) \in \{\pm 1, \pm i\}$ via
\begin{equation}
    \zeta(r) = i^{|r|} (-1)^{\sum_{k < l} \eta_{l-k} r_k r_l}.
    \label{eq:psi1_def}
\end{equation}
\end{definition}

Here $|r|$ and the pair sum are evaluated as integers, giving $\zeta(x^j) = i$.

\begin{lemma}[Phase Function Identities]
\label{lem:psi1_identities}
Assume $\polyG(0) = \eta_0 = 1$. For finite-support $r, r' \in \Ftwo[x, x^{-1}]$, we have (1)~$\zeta(r+r') = \zeta(r)\zeta(r')(-1)^{\langle r, \polyEta r'\rangle}$ and (2)~$\zeta(r)^2 = (-1)^{|r|}$ together with $|\polyEta r| \equiv |r| \pmod 2$.
\end{lemma}

\begin{proof}
\emph{(1)} Since $|r+r'| = |r| + |r'| - 2\sum_k r_k r'_k$, the factors of $i$ contribute $(-1)^{\sum_k r_k r'_k}$, while the cross terms in the pair sum give $\sum_{k \ne l} \eta_{l-k} r_k r'_l$ by $\eta_{l-k} = \eta_{k-l}$. With $\eta_0 = 1$, they combine into $\sum_{k,l} \eta_{l-k} r_k r'_l = \langle r, \polyEta r'\rangle$.

\emph{(2)} Setting $r' = r$ in~(1) gives $\zeta(r)^2 = (-1)^{\langle r, \polyEta r\rangle} = (-1)^{\eta_0|r|} = (-1)^{|r|}$, and $|\polyEta r| \equiv \polyEta(1)|r| = \polyG(0)|r| = |r| \pmod 2$.
\end{proof}

\begin{lemma}[Generalized Kennedy--Tasaki Transformation $\ktMap$]
\label{lem:theta_iso}
Suppose $\polyG(0) = 1$. When a linear map $\ktMap\colon \bondAlg_{\mathrm{loc}} \to \bondAlg'_{\mathrm{loc}}$ on the bond algebra $\bondAlg$ (Definition~\ref{def:bond_subalgebra}) acts on local basis vectors using the $\zeta$ phase function (Definition~\ref{def:psi1_phase}) as
\begin{equation}
    \ktMap\big[X(a)Z(\polyEta r)\big] = \overline{\zeta(r)} X'(a+r) Z'(\polyEta r)
    \label{eq:theta_basis_def}
\end{equation}
it admits a unique extension to an isometric $*$-isomorphism $\ktMap\colon \bondAlg \to \bondAlg'$ strictly preserving every interval support, meaning $\ktMap(\bondAlg_I) = \bondAlg'_I$ for every interval $I \subset \Z$ along with $\ktMap(\bondAlg_{\ge 0}) = \bondAlg'_{\ge 0}$, and obeying translation equivariance $\ktMap \circ \tau = \tau' \circ \ktMap$.
\end{lemma}

Here $\bondAlg' = (\fullAlg')^{\symGroup}$ is the auxiliary bond algebra, with symmetry $\beta'_h = \mathrm{Ad}(X'(h))$ and translation $\tau'$. For $\ell = 3$, Eq.~\eqref{eq:theta_basis_def} gives $\ktMap(O_j) = -i X'_j Z'_{j-1} Z'_j Z'_{j+1} = -Z'_{j-1} Y'_j Z'_{j+1}$.

\begin{proof}
\emph{Products and adjoints.} By Lemma~\ref{lem:psi1_identities}(1), $\overline{\zeta(r+r')} = \overline{\zeta(r)\zeta(r')}(-1)^{\langle \polyEta r, r'\rangle}$, so the extra sign $(-1)^{\langle \polyEta r, r'\rangle}$ from multiplying $X'(a+r)Z'(\polyEta r)$ and $X'(a'+r')Z'(\polyEta r')$ matches Eq.~\eqref{eq:theta_basis_def}. Likewise, by Lemma~\ref{lem:psi1_identities}(2), $\zeta(r)(-1)^{\langle \polyEta r, r\rangle} = \zeta(r)(-1)^{|r|} = \overline{\zeta(r)}$, so $\ktMap(A^*) = \ktMap(A)^*$.

\emph{Locality and translation.} Because $[j_1+m, j_2-m] \subset [j_1, j_2]$, the bijection $(a, r) \mapsto (a + r, r)$ preserves $\mathrm{supp}(a) \subset [j_1, j_2]$ and $\mathrm{supp}(r) \subset [j_1+m, j_2-m]$, as well as the half-chain conditions $\mathrm{supp}(a) \subset [0, \infty)$ and $\mathrm{supp}(r) \subset [m, \infty)$, so $\ktMap(\bondAlg_I) = \bondAlg'_I$ and $\ktMap(\bondAlg_{\ge 0}) = \bondAlg'_{\ge 0}$. Every $*$-isomorphism between finite-dimensional $C^*$-algebras is isometric, so $\ktMap$ extends uniquely by continuity to $\bondAlg \to \bondAlg'$. Translation equivariance follows from $\zeta(xr) = \zeta(r)$.
\end{proof}

\begin{proposition}[Auxiliary Circuit Representation and Intertwining]
\label{prop:clifford_intertwine}
Assume $\polyG(0) = 1$. On the auxiliary algebra $\fullAlg'$, let $S'_k = \mathrm{diag}(1,i)$ and $\mathrm{CZ}_{k,k+d} = \mathrm{diag}(1,1,1,-1)$, and set $Q = \prod_{k \in \Z} S'_k \prod_{d \in \mathcal{D}} \prod_{k \in \Z} \mathrm{CZ}_{k, k+d}$. Let $\tilde{\alpha} \in \mathrm{Aut}(\fullAlg')$ be the finite-depth invertible $\Z_2$ circuit
\begin{equation}
    \tilde{\alpha} = \mathrm{Ad}\Big(\prod_{k \in \Z} X'_k \, Q\Big).
    \label{eq:alpha_qca_def}
\end{equation}
Then (1) $\tilde{\alpha} \circ \beta'_h = \beta'_h \circ \tilde{\alpha}$ for all $h \in \symGroup$, (2) $\tilde{\alpha}^2 = \mathrm{id}_{\fullAlg'}$, and (3) the generalized Kennedy--Tasaki transformation $\ktMap$ (Lemma~\ref{lem:theta_iso}) intertwines the centered duality $\kwDual$ (Definition~\ref{def:centered_kw}) on $\bondAlg$ with the auxiliary circuit $\tilde{\alpha}$ via
\begin{equation}
    \ktMap \circ \kwDual = \tilde{\alpha} \circ \ktMap.
    \label{eq:intertwining_relation}
\end{equation}
\end{proposition}

\begin{proof}
\emph{Action on generators.} $Q$ fixes every $Z'_j$ and sends $X'_j \mapsto i X'_j Z'(\polyEta x^j)$. Since $|\polyEta| = 1 + 2|\mathcal{D}|$ is odd, conjugating by $\prod_k X'_k$ multiplies $Z'(\polyEta x^j)$ by $(-1)^{|\polyEta|} = -1$, giving
\begin{equation}
    \tilde{\alpha}(X'_j) = -i\, X'_j Z'(\polyEta x^j) = \overline{\zeta(x^j)}\, X'_j Z'(\polyEta x^j), \qquad \tilde{\alpha}(Z'_j) = -Z'_j.
    \label{eq:alpha_action}
\end{equation}

\emph{(1)} For $h \in \symGroup$, $\beta'_h$ multiplies $\tilde{\alpha}(X'_j)$ by $(-1)^{(\polyEta * h)_j} = 1$ and leaves $X'_j$ fixed. On $Z'_j$, both orders give $-(-1)^{h_j} Z'_j$.

\emph{(2)} $\tilde{\alpha}^2(Z'_j) = Z'_j$ and $\tilde{\alpha}^2(X'_j) = (-i)^2 (-1)^{|\polyEta|} X'_j Z'(\polyEta x^j)^2 = X'_j$.

\emph{(3)} By Lemma~\ref{lem:psi1_identities}(1), the operators $\overline{\zeta(a)} X'(a) Z'(\polyEta a)$ multiply identically to $X'(a)$, so Eq.~\eqref{eq:alpha_action} extends to $\tilde{\alpha}(X'(a)) = \overline{\zeta(a)} X'(a) Z'(\polyEta a) = \ktMap(Z(\polyEta a)) = \ktMap(\kwDual(X(a)))$. On $Z(\polyEta r)$, Lemma~\ref{lem:psi1_identities}(2) gives
\begin{equation}
    \tilde{\alpha}(\ktMap(Z(\polyEta r))) = \overline{\zeta(r)}\big[\overline{\zeta(r)}X'(r)Z'(\polyEta r)\big](-1)^{|\polyEta r|}Z'(\polyEta r) = \overline{\zeta(r)}^2 (-1)^{|r|} X'(r) = X'(r) = \ktMap(\kwDual(Z(\polyEta r))).
\end{equation}
Since $X(a)$ and $Z(\polyEta r)$ generate $\bondAlg$, Eq.~\eqref{eq:intertwining_relation} holds on all of $\bondAlg$.
\end{proof}

\subsection{\texorpdfstring{Reducing Mixed-$X/Z$ Interactions to Pauli-$Z$ Clusters via Local Clifford Circuits}{Reducing Mixed-X/Z Interactions to Pauli-Z Clusters via Local Clifford Circuits}}
\label{sec:qca_reduction}

We next extend the Pauli-$Z$ framework to commutation-preserving centered mixed-$X/Z$ exchanges $X_j \leftrightarrow \pm O_j$, where $O_j = \tau^j(O_0)$ are mutually commuting finite-range Hermitian Pauli products with $O_0 \propto X(\mu) Z(\nu)$ and $\nu \ne 0$, via finite-depth Clifford quantum cellular automata (QCAs)~\cite{SM-Schlingemann2008}. For example, an on-site $\pi/2$ $X$ rotation maps $X_j \leftrightarrow Y_{j-1}Y_jY_{j+1}$ ($\mu = \nu = 1 + \coordW$) to the $\ell = 3$ Pauli-$Z$ duality, whereas $X_j \leftrightarrow Z_{j-1}X_jZ_{j+1}$ ($\mu = 1$, $\nu = \coordW$) is an invertible $\mathrm{CZ}$ symmetry rather than a reducible KW duality. In Proposition~\ref{prop:mixed_xz_reduction}, we show that such an exchange reduces to the Pauli-$Z$ duality $\kwDual$ with $\polyEta = \nu$ via a $\tau$-equivariant finite-depth Clifford QCA preserving $\symGroup$ when $\gcd(\nu, 1 + \mu) = 1$, and imposes an LSM obstruction under unit translation when $\gcd(\nu, 1 + \mu) \ne 1$.

\begin{proposition}[Clifford QCA Reduction of Centered Mixed-$X/Z$ Exchanges]
\label{prop:mixed_xz_reduction}
\begin{enumerate}
    \item \emph{QCA Covariance.} Fix a translation-invariant finite-depth QCA $\alpha \in \mathrm{Aut}(\fullAlg)$ of finite-range gates. All invertible QCAs used in this proposition have this form. A finite-range, $\symGroup$-symmetric, $\tau$-invariant self-dual Hamiltonian $H$ supports a pure, unique gapped $\symGroup$-symmetric ground state with the split property (Sec.~\ref{sm:thm1_nec}) under $(\symGroup, \kwDual, \tau)$ if and only if $\alpha(H)$ supports one under the conjugated symmetry and duality operators $(\alpha\circ\beta_h\circ\alpha^{-1}, \alpha\circ\kwDual\circ\alpha^{-1}, \tau)$ on $\alpha(\bondAlg)$ (Definition~\ref{def:bond_subalgebra}).
    \item \emph{$\SLtwo(\Ftwo[\coordW])$ Shear Realization.} Every matrix $M \in \SLtwo(\Ftwo[\coordW])$ factors into finite products of lower and upper shears $\mathsf{L}(c) = \big(\begin{smallmatrix} 1 & 0 \\ c & 1 \end{smallmatrix}\big)$ and $\mathsf{U}(c) = \big(\begin{smallmatrix} 1 & c \\ 0 & 1 \end{smallmatrix}\big)$ with $c \in \Ftwo[\coordW]$, and is realized on Pauli exponent columns $(a, b)^{\mathsf T}$ by a translation-invariant finite-depth Clifford circuit.
    \item \emph{Pauli Exchange $X_j \leftrightarrow \pm O_j$.} Let $\widetilde{\kwDual}\colon \bondAlg \to \bondAlg$ be an involution exchanging $X_j$ with a finite-range Hermitian Pauli operator $O_j = \tau^j(O_0)$ via $\widetilde{\kwDual}(X_j) = O_j$ and $\widetilde{\kwDual}(O_j) = X_j$, where $O_0 = \pm i^{n_{\mu\nu}} X(\mu) Z(\nu)$ with $\nu \ne 0$ and $n_{\mu\nu} = \sum_j \mu_j \nu_j \in \Z$, so that $\symGroup = \ker\overline{\nu}$ (which equals $\ker\nu$ once $\nu = \overline{\nu}$ below). Assume $[O_j, O_k] = 0$ and that $\widetilde{\kwDual}$ preserves commutation relations. The following statements hold.
    \begin{enumerate}
        \item Both polynomials are self-reciprocal, satisfying $\nu = \overline{\nu}$ and $\mu = \overline{\mu}$.
        \item Setting $\polyEta = \nu$, $m := \deg_\coordW \nu \ge 0$, $d_\mu := \deg_\coordW \mu$ for $\mu \ne 0$ ($d_\mu := 0$ for $\mu = 0$), and $K = \polyEta\mu$ with $K_0 = [x^0]K \in \{0, 1\}$, consider the map onto the auxiliary bond algebra $\bondAlg'$, equipped with primed Pauli operators $X'_j$ and $Z'_j$, given by
        \begin{equation}
            \ktMap_\mu\big[X(a)Z(\polyEta r)\big] = \overline{\zeta^{(\mu)}(r)}\, X'(a + \mu r)\, Z'(\polyEta r), \qquad \zeta^{(\mu)}(r) = i^{K_0 |r|} (-1)^{\sum_{k<l} K_{l-k} r_k r_l}.
            \label{eq:theta_mu_def}
        \end{equation}
        This map is a translation-equivariant $*$-isomorphism with interval-support expansion at most $\max(0, d_\mu - m)$ intertwining $\kwDual$ (understood as on-site Hadamard $X_j \leftrightarrow Z_j$ when $m = 0$) with $X'_j \leftrightarrow \pm O'_j$. It acts on $\bondAlg$ only and does \emph{not} in general preserve the existence of a unique gapped ground state.
        \item \emph{Coprime Clifford Reduction.} If $\gcd(\nu, 1 + \mu) = 1$ in $\Ftwo[\coordW]$, choose $p, q \in \Ftwo[\coordW]$ with $p(1 + \mu) + q\nu = 1$. The translation-invariant finite-depth Clifford circuit $V$, acting on Pauli exponent columns $(a, b)^{\mathsf T}$ via the symplectic matrix
        \begin{equation}
            M_V = \begin{pmatrix} p + \mu(1 + p) & q \\ \nu(1 + p) & p \end{pmatrix}, \qquad \det M_V = 1,
            \label{eq:coprime_reduction}
        \end{equation}
        maps $\bondAlg$ and $\symGroup = \ker\nu$ onto themselves, acting on $\symGroup$ as $h \mapsto (1 + \mu)h$, and, after composing on the right as $V \mapsto V \circ \mathrm{Ad}(\prod_k Z_k)$ if needed, satisfies $V \circ \kwDual \circ V^{-1} = \widetilde{\kwDual}$ with $\polyEta = \nu$.
        \item \emph{Obstruction Under Unit Translation and LSM Criterion.} Let $\widetilde{\kwDual}_k = \tau^k \circ \widetilde{\kwDual}$ for $k \in \Z$. If $\gcd(\nu, 1 + \mu) \ne 1$ in $\Ftwo[\coordW]$, then no pure, split, $\tau$-invariant, $\symGroup$-symmetric state $\psi$ on $\fullAlg$ obeys $\psi|_{\bondAlg} \circ \widetilde{\kwDual}_k = \psi|_{\bondAlg}$ for any $k \in \Z$, and no finite-range $\tau$-invariant, $\symGroup$-symmetric self-dual Hamiltonian $H = \sum_j \tau^j(\mathfrak{h}_0)$ with Hermitian local term $\mathfrak{h}_0 \in \bondAlg_{\mathrm{loc}}$ obeying $\widetilde{\kwDual}_k(\mathfrak{h}_0) - \mathfrak{h}_0 \in (\tau - \mathbf{1})\bondAlg_{\mathrm{loc}}$ has a unique gapped ground state. Writing $\nu(x) = \polyG(\coordW)$, a centered mixed-$X/Z$ exchange $X_j \leftrightarrow \pm O_j$ therefore admits a finite-range $\tau$-invariant self-dual Hamiltonian with a unique gapped ground state if and only if $\gcd(\nu, 1 + \mu) = 1$ and $\polyG(0)\polyG'(0) = 0$. When $\nu = 1$, we have $\polyG(0)\polyG'(0) = 0$ and $V^{-1}$ conjugates $\widetilde{\kwDual}$ to on-site Hadamard $X_j \leftrightarrow Z_j$, which is gapped by $-\sum_j(X_j + Z_j)$.
    \end{enumerate}
\end{enumerate}
\end{proposition}

\begin{proof}
\emph{Part (1).} A finite-depth QCA $\alpha$ preserves spectrum, locality, purity, and symmetry and duality covariance, mapping a ground state $\omega$ to $\omega' = \omega \circ \alpha^{-1}$, whose GNS representation is unitarily equivalent to $\pi_\omega \circ \alpha^{-1}$ on $\mathcal{H}_\omega$. Splitting the finite-depth gates of $\alpha^{-1}$ across any cut $(j_0 - 1, j_0)$ yields $\alpha^{-1} = \mathrm{Ad}(v)\circ(\alpha_L^{-1} \otimes \alpha_R^{-1})$ with a local unitary $v \in \fullAlg_{\mathrm{loc}}$ near the cut and $\alpha_R^{-1} \in \mathrm{Aut}(\fullAlg_{\ge j_0})$ (Sec.~\ref{sec:step3_levin_gu}), whence $\pi_{\omega'}(\fullAlg_{\ge j_0})'' \cong \pi_\omega(v)\,\pi_\omega(\fullAlg_{\ge j_0})''\,\pi_\omega(v)^*$. Unitary equivalence preserves type-I factorhood, so $\alpha$ preserves the split property across every cut (Sec.~\ref{sm:thm1_nec}; Ref.~\cite[Def.~1.15]{SM-Ogata2021}).

\emph{Part (2).} Because $\Ftwo[\coordW]$ is a Euclidean domain, repeated elementary row operations (adding a polynomial multiple of one row to the other via polynomial division with remainder) reduce the first column of any $M \in \SLtwo(\Ftwo[\coordW])$ to $\binom{1}{0}$ (using $\mathsf{U}(1)\mathsf{L}(1)\mathsf{U}(1) = \big(\begin{smallmatrix} 0 & 1 \\ 1 & 0 \end{smallmatrix}\big)$ if needed) and then $M$ to $\mathbf{1}_2$, factoring $M$ into finite products of lower shears $\mathsf{L}(c) = \big(\begin{smallmatrix} 1 & 0 \\ c & 1 \end{smallmatrix}\big)$ and upper shears $\mathsf{U}(c) = \big(\begin{smallmatrix} 1 & c \\ 0 & 1 \end{smallmatrix}\big)$ with $c \in \Ftwo[\coordW]$~\cite[Thm.~3.11 and Rem.~3.12]{SM-Schlingemann2008}. Expanding $c(\coordW) = c_0 + \sum_{d > 0} c_d (x^d + x^{-d})$ in the self-reciprocal basis, $\mathsf{L}(c)$ is realized by one commuting layer of $S_k^{c_0}$ and $\mathrm{CZ}_{k,k+d}$ for $d > 0$ with $c_d = 1$, while $\mathsf{U}(c)$ is its global-Hadamard conjugate. For each $d > 0$, partitioning $k \in \Z$ by the parity of $\lfloor k/d \rfloor$ splits the commuting gates $\mathrm{CZ}_{k,k+d}$ into two layers of disjoint gates, so every $M \in \SLtwo(\Ftwo[\coordW])$ is realized by a translation-invariant finite-depth Clifford circuit.

\emph{Part (3a).} Preserving commutation of $(X_j, O_k)$ versus $(O_j, X_k)$ gives $\nu_{j-k} = \nu_{k-j}$, so $\nu = \overline{\nu}$. The condition $[O_j, O_k] = 0$ gives $\overline{\mu}\nu = \overline{\nu}\mu = \nu\mu$, and canceling $\nu \ne 0$ gives $\mu = \overline{\mu}$.

\emph{Part (3b).} For $\mu = 1$ and $\polyG(0) = 1$, Eq.~\eqref{eq:theta_mu_def} reduces to $\ktMap$ in Eq.~\eqref{eq:theta_basis_def} and Definition~\ref{def:psi1_phase}. Because $K = \polyEta\mu$ is self-reciprocal, the same expansion as in Lemma~\ref{lem:psi1_identities} (Sec.~\ref{sec:defect_pairing}), with $K_0 \in \{0, 1\}$ in place of $\eta_0 = 1$, gives $\zeta^{(\mu)}(r+r') = \zeta^{(\mu)}(r)\zeta^{(\mu)}(r')(-1)^{\langle \polyEta r, \mu r'\rangle}$ and $\zeta^{(\mu)}(r)^2 = (-1)^{K_0|r|} = (-1)^{\langle \polyEta r, \mu r\rangle}$. Repeating the proof of Lemma~\ref{lem:theta_iso} with $a + \mu r$ in place of $a + r$ shows that $\ktMap_\mu$ is a translation-equivariant $*$-isomorphism with interval-support expansion at most $\max(0, d_\mu - m)$, intertwining $\kwDual$ with $X'_j \leftrightarrow (-i)^{K_0} X'(\mu x^j) Z'(\polyEta x^j) = \pm O'_j$. To see that $\ktMap_\mu$ does not in general preserve the existence of a unique gapped ground state, take $\polyG = \coordW$ and $\mu = 1$, where $\ktMap_1$ maps the stabilizer $X_j Z_{j-1}Z_{j+1}$ to $Z'_{j-1}Z'_{j+1}$, sending the unique gapped stabilizer graph state to a fourfold symmetry-broken mixture.

\emph{Part (3c).} From $q\nu = 1 + p(1 + \mu)$ we have $\det M_V = 1$, so $M_V \in \SLtwo(\Ftwo[\coordW])$ defines a finite-depth Clifford circuit $V$ by Part~(2). Both $M_V$ and $M_V^{-1} = \big(\begin{smallmatrix} p & q \\ \nu(1 + p) & p + \mu(1 + p) \end{smallmatrix}\big)$ keep $Z$-labels in $\nu\Ftwo[x^{\pm 1}]$, preserving $\bondAlg$. On $h \in \ker\nu$, the action $M_V\binom{h}{0} = \binom{(1+\mu)h}{0}$ is invertible with inverse $p$, preserving $\symGroup$. On bond coordinates $(a, r)$ of $X(a)Z(\nu r)$, the maps $\kwDual$, $\widetilde{\kwDual}$, and $V$ act by $\big(\begin{smallmatrix} 0 & 1 \\ 1 & 0 \end{smallmatrix}\big)$, $N_b = \big(\begin{smallmatrix} \mu & 1 + \mu^2 \\ 1 & \mu \end{smallmatrix}\big)$, and $M_b = \big(\begin{smallmatrix} p + \mu(1 + p) & q\nu \\ 1 + p & p \end{smallmatrix}\big)$, which obey $N_b M_b = M_b \big(\begin{smallmatrix} 0 & 1 \\ 1 & 0 \end{smallmatrix}\big)$. Any translation-invariant minus sign in $V \circ \kwDual \circ V^{-1}(X_j) = -O_j$ is removed by composing on the right as $V \mapsto V \circ W$ with $W = \mathrm{Ad}(\prod_k Z_k)$. Indeed, $W$ preserves $\bondAlg$ and $\symGroup$, gives $W\kwDual W^{-1}(X_j) = -Z(\nu x^j)$ and $W\kwDual W^{-1}(Z(\nu x^j)) = -X_j$, and thus multiplies $V\kwDual V^{-1}(X_j)$ by $(-1)^{|p| + |1+p|} = -1$, because $1 + p$ flips only the constant coefficient of $p$, making $|p| + |1+p|$ odd.

\emph{Part (3d).} Because the obstruction argument relies on the selection rule for string operators and the uniqueness lemma developed in Part~II, the proof of Part~(3d) is deferred to the end of Sec.~\ref{sec:odd_span_proof}.
\end{proof}
\section{\texorpdfstring{Constructing Self-Dual SPT Phases [Sufficiency of Theorem~\ref{thm:main}]}{Constructing Self-Dual SPT Phases [Sufficiency of Theorem 1]}}
\label{sm:thm1_suf}

In this section, we prove the sufficiency half of Theorem~\ref{thm:main} whenever $\polyG(0)\polyG'(0) = 0$ [Eq.~\eqref{eq:reciprocal_E}], supporting Main Text Eq.~(\ref{eq:Hsym_def}) and Fig.~\ref{fig:fig1}. For $\polyG(0) = 0$, we construct a $\kwDual$-symmetric stabilizer symmetry-protected topological (SPT) graph state with a commuting parent Hamiltonian (Sec.~\ref{sec:graph_state_branch}). For $\polyG(0) = 1$ and $\polyG'(0) = 0$, where $\polyG'(0) \equiv N_{\mathrm{odd}} \pmod 2$ by Eq.~\eqref{eq:dickson_recursion}, we rule out $\tau$-invariant $\kwDual$-symmetric Pauli stabilizer states, construct a non-stabilizer injective matrix product state (MPS) via a $\mathrm{CCZ} + \pi/8$ circuit, and prove uniqueness and gap stability for its Fannes--Nachtergaele--Werner (FNW) parent Hamiltonian $\Hsym$ (Secs.~\ref{sec:trivially_gapped_witness_branch}--\ref{sec:parent_hamiltonian_comparison}).

\subsection{\texorpdfstring{Constructing Stabilizer Graph States for Clusters without a Central $Z$ ($\polyG(0)=0$)}{Constructing Stabilizer Graph States for Clusters without a Central Z (Lambda(0)=0)}}
\label{sec:graph_state_branch}

When $\polyG(0) = \eta_0 = 0$, the operators $X_j$ and $O_j$ act on disjoint supports and commute, so $K_j = X_j O_j$ are mutually commuting self-dual stabilizers whose ground state is a nontrivial $\symGroup$-SPT stabilizer graph state by Lemma~\ref{lem:L1_summary}(4). For example, $\polyG = \coordW$ gives $K_j = Z_{j-1} X_j Z_{j+1}$ (Table~\ref{tab:running_examples}).

\begin{proposition}[Stabilizer Graph State and Commuting Hamiltonian without a Central $Z$ ($\polyG(0) = 0$)]
\label{prop:graph_state_g0}
Suppose the reduced cluster polynomial satisfies $\polyG(0) = \polyEta(1) = \eta_0 = 0$. At every site $j \in \Z$, set
\begin{equation}
    K_j = i^{\eta_0} X_j Z(\polyEta e_j) = X_j \prod_{d \in \mathcal{D}} (Z_{j-d} Z_{j+d}) \in \bondAlg,
    \label{eq:K_j_def}
\end{equation}
where $\bondAlg = \fullAlg^{\symGroup}$ is the bond algebra (Definition~\ref{def:bond_subalgebra}), $\polyEta$ is the cluster Laurent polynomial (Sec.~\ref{sec:coordinate_ring}), and $e_j = x^j$ is the unit sequence at site $j$, so that $Z(\polyEta e_j) = O_j$. The following properties hold.
\begin{enumerate}
    \item Every $K_j$ is Hermitian and squares to unity, $K_j^2 = \mathbf{1}$, and distinct generators commute, with $[K_j, K_l] = 0$ for any $j, l \in \Z$.
    \item The commuting Hamiltonian $H = -\sum_{j\in\Z} K_j$ is self-dual, being $\tau$-, $\symGroup$-, and $\kwDual$-invariant under the symmetry group $\symGroup$ and centered duality $\kwDual$ of Definition~\ref{def:centered_kw}. It possesses a unique infinite-volume Bratteli--Robinson ground state $\psi_0$ with GNS spectral gap $\Delta = 2$, and its finite-volume restrictions have a uniform spectral gap $\Delta = 2$ on every finite open interval $I$ with $|I| \ge 2m + 1$ and on every periodic ring $\Z_L$ with $L > 2m$.
    \item The ground state $\psi_0$ is the infinite-chain stabilizer graph state obtained from the product state $\omega_+ = \bigotimes_{j\in\Z} |{+}\rangle\langle {+}|_j$ via the finite-depth Clifford circuit $C_{\polyEta} = \prod_{d \in \mathcal{D}} \prod_{k\in\Z} \mathrm{CZ}_{k, k+d}$, defined on any local operator $O$ by
    \begin{equation}
        \psi_0(O) = \big(\omega_+ \circ \operatorname{Ad}(C_{\polyEta})\big)(O) = \omega_+\big(C_{\polyEta} O C_{\polyEta}^\dagger\big).
        \label{eq:graph_state_def}
    \end{equation}
\end{enumerate}
\end{proposition}

On any local operator $O \in \fullAlg_{\mathrm{loc}}$, only finitely many mutually commuting Hermitian gates $\mathrm{CZ}_{k, k+d}$ fail to commute with $O$, so $\operatorname{Ad}(C_{\polyEta})$ is a well-defined local $*$-automorphism of $\fullAlg$ and Eq.~\eqref{eq:graph_state_def} is the infinite-chain counterpart of $C_{\polyEta}|{+}\rangle^{\otimes\Z}$.

\begin{proof}
\emph{Step 1. $K_j$ is a Hermitian involution.} Because $\eta_0 = 0$, $Z(\polyEta e_j)$ omits site $j$ and commutes with $X_j$, so their product is a Hermitian involution.

\emph{Step 2. $K_j$ and $K_l$ commute.} By Eq.~\eqref{eq:pauli_commutation} and the palindromic relation $\eta_{j-l} = \eta_{l-j}$, the operators $K_j$ and $K_l$ commute with sign $(-1)^{\langle e_j, \polyEta e_l\rangle + \langle e_l, \polyEta e_j \rangle} = (-1)^{\eta_{j-l} + \eta_{l-j}} = 1$.

\emph{Step 3. Ground state and spectral gaps.} Since $\mathrm{CZ}_{k,l}$ maps $X_k \mapsto X_k Z_l$ and fixes $Z$, the involutive $*$-automorphism $\operatorname{Ad}(C_{\polyEta})$ preserves $\fullAlg_{\mathrm{loc}}$ and swaps $X_j \leftrightarrow K_j$ for every $j \in \Z$. It therefore conjugates the bulk derivation $\delta_H(O) = i\sum_{j\in\Z}[-K_j, O]$ of $H$ to $\delta_{H_X}(O) = i\sum_{j\in\Z}[-X_j, O]$ for $H_X = -\sum_{j\in\Z} X_j$. Thus $\psi'$ is an infinite-volume Bratteli--Robinson ground state of $H$, meaning $-i\psi'(a^*\delta_H(a)) \ge 0$ for all $a \in \fullAlg_{\mathrm{loc}}$~\cite{SM-Bratteli1997}, if and only if $\omega' = \psi' \circ \operatorname{Ad}(C_{\polyEta})$ is one of $H_X$. Testing $b = Z_j(\mathbf{1} - X_j)/2$ gives $-\omega'(\mathbf{1} - X_j) \ge 0$, forcing $\omega'(X_j) = 1$ for all $j$. By Cauchy--Schwarz, $\omega'(X(a)Z(b)) = \delta_{b,0}$, so $\omega' = \omega_+$ and $\psi_0 = \omega_+ \circ \operatorname{Ad}(C_{\polyEta})$ is the unique infinite-volume ground state. Moreover, $\operatorname{Ad}(C_{\polyEta})$ intertwines the GNS representation of $\psi_0$ with that of $\omega_+$, where $\sum_j(\mathbf{1} - X_j)$ has spectrum $2\Z_{\ge 0}$ and gap $\Delta = 2$. On any finite open interval $I$ with $|I| \ge 2m + 1$, let $I_{\mathrm{bulk}} = \{j \in I : [j-m, j+m] \subseteq I\} \ne \emptyset$ and $C_{\polyEta, I} = \prod_{d \in \mathcal{D}}\prod_{\{k, k+d\} \subset I} \mathrm{CZ}_{k, k+d}$. Every gate touching $I_{\mathrm{bulk}}$ lies in $C_{\polyEta, I}$, so $C_{\polyEta, I}^\dagger H_I C_{\polyEta, I} = -\sum_{j \in I_{\mathrm{bulk}}} X_j$, giving open-boundary gap $\Delta = 2$ (with $2^{2m}$-fold edge degeneracy). Similarly, on any periodic ring $\Z_L$ with $L > 2m$, the shifts $j \pm d \bmod L$ are distinct for all $d \in \mathcal{D}$, so the periodic circuit $C_{\polyEta, \Z_L}$ conjugates $H_{\Z_L}$ to $-\sum_{j \in \Z_L} X_j$, giving a unique ground state and gap $\Delta = 2$.

\emph{Step 4. Self-duality.} Because $\tau(K_j) = K_{j+1}$, $H$ is $\tau$-invariant. For every $h \in \symGroup$, $X(h) K_j X(h) = (-1)^{(\polyEta * h)_j} K_j = K_j$. Under $\kwDual$ (Definition~\ref{def:centered_kw}),
\begin{equation}
    \kwDual(K_j) = \kwDual(X_j)\kwDual(Z(\polyEta e_j)) = Z(\polyEta e_j) X_j = (-1)^{\eta_0} K_j = K_j ,
\end{equation}
using $\eta_0 = 0$, so $\kwDual(H) = H$. Uniqueness of $\psi_0$ implies $\tau$- and $\symGroup$-invariance. On $\bondAlg$, $\operatorname{Ad}(C_{\polyEta})(X(a)Z(\polyEta r)) = \pm X(a)Z(\polyEta(a + r))$, so $\psi_0(X(a)Z(\polyEta r)) = 0$ for $r \ne a$ (since $\polyEta \ne 0$ in $\Ftwo[x, x^{-1}]$). For $r = a$, we have $\kwDual(X(a)Z(\polyEta a)) = (-1)^{\langle a, \polyEta a\rangle} X(a)Z(\polyEta a) = X(a)Z(\polyEta a)$ (since $\eta_0 = 0$ and $\eta_{-d} = \eta_d$), giving $\psi_0|_{\bondAlg} \circ \kwDual = \psi_0|_{\bondAlg}$.
\end{proof}

\subsection{\texorpdfstring{Constructing Non-Stabilizer SPT States via Non-Clifford $\mathrm{CCZ}$ Circuits}{Constructing Non-Stabilizer SPT States via Non-Clifford CCZ Circuits}}
\label{sec:trivially_gapped_witness_branch}
\label{sec:l7_benchmark}

When $\polyG(0) = 1$, the operators $X_j$ and $O_j$ anticommute on site $j$, excluding stabilizer graph states. We first prove the Pauli stabilizer obstruction under unit translation, then construct the $\mathrm{CCZ} + \pi/8$ disentangling circuit and the pullback injective MPS for $\polyG'(0) = 0$, and finally specialize to $\ell = 7$.

\paragraph*{Obstruction to $\tau$-invariant Pauli stabilizer states at $\polyG(0) = 1$.}

No pure, $\symGroup$- and $\kwDual$-symmetric Pauli stabilizer state invariant under unit translation exists whenever $\polyG(0) = 1$. For a $\tau$-invariant state $\psi$ on $\fullAlg$ (Sec.~\ref{sec:coordinate_ring}), let
\begin{equation*}
    \mathcal{G}_{\mathrm{stab}} = \big\{P \in \fullAlg_{\mathrm{loc}} : P = \pm i^{\langle a, b\rangle} X(a)Z(b) \text{ for some } (a, b) \in R^2 \text{ and } \psi(P) = 1\big\},
\end{equation*}
where $R = \Ftwo[x, x^{-1}]$ and $\langle a, b\rangle$ is given in Eq.~\eqref{eq:pauli_commutation}. By Cauchy--Schwarz applied to $(\mathbf{1} - P_1)P_2$, any $P_1, P_2 \in \mathcal{G}_{\mathrm{stab}}$ satisfy $\psi(P_1 P_2) = \psi(P_2 P_1) = 1$, so $\mathcal{G}_{\mathrm{stab}}$ is a $\tau$-invariant abelian group excluding $-\mathbf{1}$. We call $\psi$ a pure translation-invariant Pauli stabilizer state if its label submodule $L = \{(a, b) \in R^2 : \pm i^{\langle a, b\rangle} X(a)Z(b) \in \mathcal{G}_{\mathrm{stab}}\}$ equals its symplectic orthogonal complement $L^\perp = \{(a', b') \in R^2 : \langle a, b'\rangle + \langle b, a'\rangle \equiv 0 \pmod 2 \ \forall (a, b) \in L\}$. Suppose such a $\psi$ is $\symGroup$-invariant [Eq.~\eqref{eq:G_kernel_def}] and $\kwDual$-symmetric on $\bondAlg$ (Definitions~\ref{def:bond_subalgebra}--\ref{def:centered_kw}). The following four steps yield a contradiction.
\begin{enumerate}
    \item \emph{Single generator.} Because elements of $L$ commute with all translates of one another, the Laurent pairing $\overline{a_1}b_2 + \overline{b_1}a_2$ [Eq.~\eqref{eq:pauli_commutation}] vanishes identically on $L$, making $L$ isotropic. Over the fraction field of the principal ideal domain (PID) $R$, this nondegenerate pairing on a two-dimensional space gives $\dim L + \dim L^\perp = 2$, so $L = L^\perp$ forces rank~$1$ and hence $L = R\,(a, b)$ over the PID $R$. Moreover, $\gcd(a, b) = 1$ in $R$, because writing $(a, b) = f\,(a', b')$ with $f \ne 0$ gives $\overline{f}f(\overline{a'}b' + \overline{b'}a') = 0$, hence $\overline{a}b' + \overline{b}a' = 0$ and $(a', b') \in L^\perp = L$, forcing $f$ to be a unit $x^k$.
    \item \emph{Cluster $Z$-part.} Invariance $\psi(P) = \psi(\beta_h(P)) = (-1)^{\langle h, b\rangle}\psi(P)$ implies $\langle h, b \rangle = 0$ for all $h \in \symGroup$, so $b = \polyEta r$ by step~3 of Sec.~\ref{sec:bond_subalgebra}, with $\gcd(a, r) = 1$.
    \item \emph{Self-duality implies $r = a$.} Any Hermitian Pauli product $\widetilde{P}$ with $|\psi(\widetilde{P})| = 1$ commutes with $\mathcal{G}_{\mathrm{stab}}$, so its label lies in $L$. Applying this to $\kwDual(P) = \pm i^{\langle a, \polyEta r\rangle} Z(\polyEta a) X(r)$, which has label $(r, \polyEta a)$, implies $(r, a) = c\,(a, r)$ for some $c \in R$. Since $\polyEta$ is not a unit in $R$ and $\gcd(a, \polyEta r) = 1$, we have $a \ne 0$. Hence $a = c^2 a$ gives $(c + 1)^2 = 0$, so $c = 1$, $r = a$, and $\gcd(a, a) = 1 \Rightarrow a = x^k$. Up to signs, $\mathcal{G}_{\mathrm{stab}}$ is generated by $K_j = i^{\eta_0} X_j Z(\polyEta e_j)$.
    \item \emph{Contradiction.} For $\eta_0 = 1$,
    \begin{equation}
        \kwDual(K_j) = i\, Z(\polyEta e_j) X_j = (-1)^{\eta_0} K_j = -K_j ,
        \label{eq:K_phi_odd}
    \end{equation}
    which implies $\psi(K_j) = 0$ and contradicts $\psi(K_j) = \pm 1$.
\end{enumerate}
This obstruction holds for every $\polyG$ with $\polyG(0) = 1$, including polynomials with repeated irreducible factors and shifted dualities $\tau^k \circ \kwDual$ at unit-cell size $n = 1$. For $\eta_0 = 0$, the same steps show that the stabilizer graph state of Proposition~\ref{prop:graph_state_g0} is the unique Pauli stabilizer candidate up to the global sign choice $\psi(K_j) = \pm 1$ for all $j \in \Z$.

\paragraph*{Non-Clifford $\mathrm{CCZ}+\pi/8$ disentangling circuit.}
For $\polyG(0) = 1$ and $\polyG'(0) = 0$, the generalized Kennedy--Tasaki transformation $\ktMap$ intertwines $\kwDual$ with $\tilde{\alpha} = \operatorname{Ad}[(\prod_k X'_k) Q]$, where $Q = \prod_k S'_k \prod_{d \in \mathcal{D}}\prod_k \mathrm{CZ}_{k,k+d}$ multiplies $|s\rangle$ by $\zeta(s)$ [Proposition~\ref{prop:clifford_intertwine}(3)]. Because a triangle $\{k, k+p, k+q\}$ with $0 < p < q$ has edge lengths $p$, $q-p$, and $q$ summing to $2q$, every triangle carries an even number of odd edges, matching $\polyG'(0) = 0$ and allowing a diagonal $\mathrm{CCZ} + \pi/8$ circuit to cancel $Q$.

\begin{proposition}[Disentangling Circuit]
\label{prop:disentangler}
Let $\polyG(0) = 1$ and $\polyG'(0) = 0$. One can always choose a finite triangle family $\mathcal{T} = \{(p, q)\}$ satisfying $0 < p < q$ so that their edge multisets $\{p, q-p, q\}$ sum modulo $2$ to $\mathcal{D}$. Define a finite-depth diagonal unitary of interaction radius $r_{\mathrm{int}} = \max_{(p,q)\in\mathcal{T}} q$ acting on $\fullAlg'$ by
\begin{equation}
    U = \Big(\prod_{k\in\Z} S'_k\Big)^{\sigma_{\mathcal{T}}} \prod_{(p,q)\in\mathcal{T}} \prod_{k\in\Z} \mathrm{CCZ}_{k, k+p, k+q} \prod_{k\in\Z} T'_k,
    \label{eq:disentangling_U}
\end{equation}
with the parity $\sigma_{\mathcal{T}} = |\mathcal{T}| \bmod 2 \in \{0,1\}$ of the number of triangles, the diagonal three-qubit gate $\mathrm{CCZ}_{j,k,l} = \mathrm{diag}(1,1,1,1,1,1,1,-1)$, the single-site phase gate $S'_k = \mathrm{diag}(1, i)$, and the $\pi/8$ gate $T'_k = \mathrm{diag}(1, e^{i\pi/4})$. Conjugation by $\Gamma = \operatorname{Ad}(U) \in \operatorname{Aut}(\fullAlg')$ removes the phases from $\tilde{\alpha}$, reducing it to a uniform spin flip,
\begin{equation}
    \Gamma \circ \tilde{\alpha} \circ \Gamma^{-1} = \operatorname{Ad}\Big(\prod_{k\in\Z} X'_k\Big).
    \label{eq:disentangling_identity}
\end{equation}
\end{proposition}

For $\ell = 7$, choosing $\mathcal{T} = \{(1, 3)\}$ with $\sigma_{\mathcal{T}} = 1$ gives Eq.~\eqref{eq:l7_circuit}. For the minimal case with a repeated factor, $\mathcal{D} = \{2\}$ and $\polyG = (1 + \coordW)^2$, the single triangle $\mathcal{T} = \{(1, 2)\}$ has edges $\{1, 1, 2\} \equiv \{2\}$.

\begin{proof}
\emph{Step 1. Triangle family.} Modulo $2$ as multisets, $(1, 2)$ produces $\{1, 1, 2\} \equiv \{2\}$, the triangle $(d/2, d)$ produces $\{d\}$ for every even $d \ge 4$, and the sum $(2, t+2) + (1, 2)$ produces $\{t, t+2\}$ for every odd $t \ge 1$. Because $\polyG'(0) = 0$, the odd elements of $\mathcal{D}$ can be grouped into pairs $\{a, b\} \equiv \{a, a+2\} + \dots + \{b-2, b\}$. Combining these elementary triangles and canceling duplicate triangles gives a finite family $\mathcal{T}$.

\emph{Step 2. Identity on a ring.} On a ring of length $L > 2r_{\mathrm{int}}$, write $U|s\rangle = u(s)|s\rangle$, $Q|s\rangle = \zeta(s)|s\rangle$, and $\bar{s} = \mathbf{1} - s$. Then $U (\prod_k X'_k) Q U^\dagger |s\rangle = \overline{u(s)}\,\zeta(s)\,u(\bar{s})\,|\bar{s}\rangle$, so Eq.~\eqref{eq:disentangling_identity} holds if and only if $u(\bar{s})\overline{u(s)}\zeta(s)$ is independent of $s$. Collecting the four contributions gives the following factors.
\begin{itemize}
    \item The $T'$ layer contributes $e^{i\pi(L - 2|s|)/4} = e^{i\pi L/4}\, i^{-|s|}$.
    \item The $S'^{\sigma_{\mathcal{T}}}$ layer contributes $i^{\sigma_{\mathcal{T}} L} (-1)^{\sigma_{\mathcal{T}} |s|}$.
    \item By the three-qubit identity $X^{\otimes 3}\,\mathrm{CCZ}_{k,l,n}\,X^{\otimes 3} = -\,\mathrm{CCZ}_{k,l,n}\,Z_k Z_l Z_n\,\mathrm{CZ}_{k,l}\mathrm{CZ}_{l,n}\mathrm{CZ}_{k,n}$, coming from $(1-a)(1-b)(1-c) - abc \equiv 1 + a + b + c + ab + bc + ca \pmod 2$, the $\mathrm{CCZ}$ layers contribute an $s$-independent sign times $(-1)^{|\mathcal{T}|\,|s|}(-1)^{\sum_{d \in \mathcal{D}}\sum_k s_k s_{k+d}}$ by the choice of $\mathcal{T}$.
    \item The circuit $Q$ contributes $\zeta(s) = i^{|s|}(-1)^{\sum_{d\in \mathcal{D}}\sum_k s_k s_{k+d}}$.
\end{itemize}
Both $i^{\pm|s|}$ and the quadratic signs cancel, leaving a constant times $(-1)^{(\sigma_{\mathcal{T}} + |\mathcal{T}|)|s|} = 1$, since $\sigma_{\mathcal{T}} \equiv |\mathcal{T}| \pmod 2$. Note that $T'$ gates are essential to cancel $i^{|s|}$.

\emph{Step 3. Infinite chain.} Because both sides of Eq.~\eqref{eq:disentangling_identity} are finite-depth circuits of range $\le r_{\mathrm{int}}$, with $m \le r_{\mathrm{int}}$, their action on any local operator supported on an interval $I$ depends only on gates within distance $4r_{\mathrm{int}}$ of $I$ and therefore coincides with the ring identity of Step~2. Continuity then extends the identity to $\fullAlg'$.
\end{proof}

\paragraph*{Pullback state, purity, string order parameters, and injective MPS representation.}
Using the conditional expectation $\groupAvg(O) = |\symGroup|^{-1}\sum_{h\in\symGroup}\beta_h(O)$ averaging over $\symGroup$ onto $\bondAlg$ (Sec.~\ref{sec:bond_subalgebra}, Definition~\ref{def:bond_subalgebra}) and $\ktMap$ (Lemma~\ref{lem:theta_iso}), we construct the pullback of $\omega'_0 = \omega_+ \circ \Gamma$ to the physical chain, where $\omega_+ = \bigotimes_{j\in\Z} |{+}\rangle\langle{+}|_j$ is the product state on the auxiliary chain $\fullAlg'$ as in Proposition~\ref{prop:graph_state_g0}.

\begin{proposition}[Exact $\kwDual$-Symmetric SPT State]
\label{prop:witness_state}
Assume a site-centered even-span cluster with $\polyG(0) = 1$ and $\polyG'(0) = 0$, and let $U$ and $\Gamma = \operatorname{Ad}(U)$ be the disentangling circuit of Proposition~\ref{prop:disentangler} with interaction radius $r_{\mathrm{int}}$. Let $\omega_+ = \bigotimes_{j\in\Z} |{+}\rangle\langle{+}|_j$ denote the product state on the auxiliary chain $\fullAlg'$ (as in Proposition~\ref{prop:graph_state_g0}), define $\omega'_0 = \omega_+ \circ \Gamma$ by $\omega'_0(O') = \omega_+(U O' U^\dagger)$, corresponding to the state $U^\dagger |{+}\rangle^{\otimes\Z}$ in the Schr\"odinger picture, and define the state $\psi$ on the full chain $\fullAlg$ for any local operator $O \in \fullAlg$ by
\begin{equation}
    \psi(O) = (\omega'_0 \circ \ktMap \circ \groupAvg)(O) = \omega_+\big(U\,\ktMap[\groupAvg(O)]\,U^\dagger\big).
    \label{eq:witness_state_def}
\end{equation}
Five properties hold. (1) The state $\psi$ is $\tau$-invariant, $\symGroup$-symmetric, and $\kwDual$-symmetric, meaning $\psi|_{\bondAlg} \circ \kwDual = \psi|_{\bondAlg}$. (2) It is a pure state on $\fullAlg$. (3) For every $g \in \symGroup$, it exhibits nonzero long-range diagonal string order parameters, meaning that truncated $X(g)$ strings with matching $Z$-cluster endpoints and bounded symmetric endpoint operators retain expectation values bounded away from zero at arbitrarily large separation. (4) It has a finite correlation length $\xi < \infty$, and the reduced density matrix $\rho_I$ on any finite interval $I$ has rank at most $|\symGroup|\, 2^{2r_{\mathrm{int}}}$. (5) After blocking finitely many sites, $\psi$ is a translation-invariant injective MPS.
\end{proposition}

For contiguous clusters of odd length $\ell = 2m+1$, the derivative $\polyG'(0) \equiv m(m+1)/2 \pmod 2$ vanishes if and only if $\ell \equiv \pm 1 \pmod 8$, so the construction applies exactly to those $\ell$.

\begin{proof}
\emph{(1)} $\ktMap$, $\Gamma$, and $\omega_+$ commute with translation, so $\psi$ is $\tau$-invariant, and $\groupAvg$ enforces $\symGroup$-invariance. On $\bondAlg$, by the intertwining relation $\ktMap \circ \kwDual = \tilde{\alpha} \circ \ktMap$ of Proposition~\ref{prop:clifford_intertwine} and Eq.~\eqref{eq:disentangling_identity}, we have
\begin{equation*}
    \psi|_{\bondAlg} \circ \kwDual = \omega_+ \circ \Gamma \circ \tilde{\alpha} \circ \ktMap = \omega_+ \circ \operatorname{Ad}\Big(\prod_k X'_k\Big) \circ \Gamma \circ \ktMap = \omega_+ \circ \Gamma \circ \ktMap = \psi|_{\bondAlg},
\end{equation*}
since every $X'_k$ fixes $|{+}\rangle$. \emph{(2)--(5)} follow from Lemmas~\ref{lem:witness_purity} and~\ref{lem:schmidt_bound}.
\end{proof}

\begin{lemma}[Purity and String Order Parameters of the State $\psi$]
\label{lem:witness_purity}
Whenever $k \in \symGroup \setminus \{0\}$ in the symmetry group $\symGroup$, the state $\omega'_0 \circ \beta'_k$ shifted by $\beta'_k$ and the state $\omega'_0$ are disjoint. Consequently, $\psi$ exhibits nonzero long-range diagonal string order parameters for every $g \in \symGroup$ and is pure over the full qubit-chain algebra $\fullAlg$.
\end{lemma}

Here $\beta'_k = \operatorname{Ad}(X'(k))$, and two pure states are disjoint when their Gelfand--Naimark--Segal (GNS) representations are inequivalent (Sec.~\ref{sm:thm1_nec}).

\begin{proof}
\emph{Step 1. Disjointness.} Set $a_j = \Gamma^{-1}(X'_j) = U^\dagger X'_j U$, so $\omega'_0(a_j) = \omega_+(X'_j) = 1$. Because every gate of $U$ touching site $j$ lies inside the finite interval $J = [j - r_{\mathrm{int}}, j + r_{\mathrm{int}}]$ and all other gates cancel in $u(s + e_j)\,\overline{u(s)}$ and $u(s + k)\,\overline{u(s + k + e_j)}$, we obtain
\begin{equation*}
    \omega'_0 \circ \beta'_k(a_j) = \frac{1}{2^{|J|}} \sum_{s \in \{0,1\}^{J}} u(s + e_j)\,\overline{u(s + k + e_j)}\,u(s + k)\,\overline{u(s)} .
\end{equation*}
For any $j \in \operatorname{supp}(k)$, only site $j$ contributes to the $T'$- and $S'^{\sigma_{\mathcal{T}}}$-layer phases, where the four configurations take values $1 - s_j, s_j, 1 - s_j, s_j$ at site $j$. This produces $e^{i\pi(2 - 4s_j)/4} = i(-1)^{s_j}$ from $T'$ and $(-1)^{\sigma_{\mathcal{T}}}$ from $S'^{\sigma_{\mathcal{T}}}$. The $\mathrm{CCZ}$ layers contribute $(-1)^{F(s)}$, where $F$ is the second difference of a multilinear cubic polynomial in the directions $e_j$ and $k$, hence independent of $s_j$. Thus the summand is $(-1)^{s_j}$ times a function independent of $s_j$, giving $\omega'_0 \circ \beta'_k(a_j) = 0$.

Because $k \ne 0$ is periodic, $\operatorname{supp}(k)$ contains sites $j$ arbitrarily far from any fixed finite region, with $\omega'_0(a_j) = 1$ and $\omega'_0 \circ \beta'_k(a_j) = 0$. Suppose for contradiction that the two pure states $\omega'_0$ and $\omega'_0 \circ \beta'_k$ are not disjoint. Then their irreducible GNS representations are unitarily equivalent, so $\omega'_0 \circ \beta'_k(\cdot) = \langle \xi, \pi_{\omega'_0}(\cdot)\xi\rangle$ for a unit vector $\xi$ in the GNS Hilbert space $\mathcal{H}_{\omega'_0}$ of $\omega'_0$ with cyclic vector $\Omega_{\omega'_0}$. By cyclicity, we may choose a local operator $b \in \fullAlg'_{\mathrm{loc}}$ such that $\xi' = \pi_{\omega'_0}(b)\Omega_{\omega'_0}$ is a unit vector obeying $\|\xi - \xi'\| < 1/4$. Since $\|a_j\| = 1$, Cauchy--Schwarz gives $|\omega'_0 \circ \beta'_k(a_j) - \omega'_0(b^* a_j b)| \le 2\|\xi - \xi'\| < 1/2$ for every $j$. However, $U b U^\dagger$ is supported within distance $r_{\mathrm{int}}$ of $\operatorname{supp}(b)$ while $U a_j U^\dagger = X'_j$, so for any $j \in \operatorname{supp}(k)$ with $\operatorname{dist}(j, \operatorname{supp}(b)) > r_{\mathrm{int}}$ the product state $\omega_+$ factorizes $\omega'_0(b^* a_j b) = \omega_+(U b^* b U^\dagger)\,\omega_+(X'_j) = \|\xi'\|^2 \cdot 1 = 1$, contradicting $|\omega'_0 \circ \beta'_k(a_j) - \omega'_0(b^* a_j b)| < 1/2$. Hence $\omega'_0 \circ \beta'_k$ and $\omega'_0$ are disjoint.

\emph{Step 2. Purity on $\bondAlg'$.} Let $\mathbb{E}'_G(O) = |\symGroup|^{-1}\sum_{h\in\symGroup} \beta'_h(O)$ and $\hat{\omega} = \omega'_0 \circ \mathbb{E}'_G = |\symGroup|^{-1}\sum_k \omega'_0 \circ \beta'_k$. A state $\omega$ is pure if and only if every positive linear functional $\phi$ obeying $0 \le \phi \le c_{\mathrm{RN}}\,\omega$ for some constant $c_{\mathrm{RN}} > 0$ is a scalar multiple of $\omega$. If a positive functional $\phi$ on $\bondAlg'$ obeys $0 \le \phi \le c_{\mathrm{RN}}\,\omega'_0|_{\bondAlg'}$, then $\tilde{\phi} = \phi \circ \mathbb{E}'_G$ is positive, $\symGroup$-invariant, and satisfies $0 \le \tilde{\phi} \le c_{\mathrm{RN}}\hat{\omega}$. By the operator Radon--Nikodym theorem~\cite[Thm.~2.3.19]{SM-Bratteli1987}, $\tilde{\phi}(O') = \langle\Omega_{\hat{\omega}}, T\,\pi_{\hat{\omega}}(O')\Omega_{\hat{\omega}}\rangle$ for a positive operator $T$ commuting with $\pi_{\hat{\omega}}(\fullAlg')$. Because the GNS representation of $\hat{\omega}$ is the direct sum of the irreducible and pairwise inequivalent GNS representations of $\omega'_0 \circ \beta'_k$ (Step~1), by Schur's lemma, $T$ acts as a nonnegative scalar on each summand, giving $\tilde{\phi} = \sum_k c_k\,\omega'_0 \circ \beta'_k$ with $c_k \ge 0$. Since every $\beta'_k$ acts trivially on $\bondAlg'$ and $\mathbb{E}'_G(b) = b$ on $\bondAlg'$, we obtain $\phi(b) = \tilde{\phi}(b) = \big(\sum_k c_k\big)\omega'_0(b) = \phi(\mathbf{1})\,\omega'_0(b)$ for every $b \in \bondAlg'$. Hence $\omega'_0|_{\bondAlg'}$ and $\psi|_{\bondAlg} = \omega'_0|_{\bondAlg'} \circ \ktMap$ (Lemma~\ref{lem:theta_iso}) are pure.

\emph{Step 3. String order parameters and purity on $\fullAlg$.} Let $\widehat{\symGroup} = \operatorname{Hom}(\symGroup, \{\pm 1\})$ be the group of symmetry charges (group homomorphisms $\varphi\colon \symGroup \to \{\pm 1\}$), and call an operator $a \in \fullAlg'$ of charge $\varphi$ if $\beta'_h(a) = \varphi(h)a$ for all $h \in \symGroup$. Let $\Sigma \subseteq \widehat{\symGroup}$ be the set of charges $\varphi$ carried by some local $a \in \fullAlg'$ with $\omega'_0(a) \ne 0$. It is a subgroup, because if $a$ and $b$ qualify and $N_{\mathrm{m}}$ is a large multiple of the least common period of $\symGroup$, then $a\,\tau'^{N_{\mathrm{m}}}(b)$ has charge $\varphi\varphi'$ and $\omega'_0[a\,\tau'^{N_{\mathrm{m}}}(b)] = \omega'_0(a)\omega'_0(b) \ne 0$ by finite correlation range $2r_{\mathrm{int}}$. If some $k \ne 0$ had $\varphi(k) = 1$ for all $\varphi \in \Sigma$, decomposing local operators into charge components would give $\omega'_0 \circ \beta'_k = \omega'_0$, which contradicts Step~1. Hence $\Sigma = \widehat{\symGroup}$.

For each $g \in \symGroup$, set $v_g = \polyEta(g \mathbf{1}_{[0, \infty)})$, which is supported in $[-m, m - 1]$ by Lemma~\ref{lem:defect_pairing} and defines the finite operator $Z'(v_g)$ carrying charge $h \mapsto (-1)^{\langle h, v_g\rangle} = (-1)^{\casP(h, g)}$. Let $N_{\mathrm{m}} > 2m$ be a large multiple of the least common period $N$ of $\symGroup$ (Sec.~\ref{sec:classification_procedure}), so that $\tau^{N_{\mathrm{m}}} g = g$ and $x^{N_{\mathrm{m}}} v_g = \polyEta(g \mathbf{1}_{[N_{\mathrm{m}}, \infty)})$. Adding the two endpoint vectors over $\Ftwo$ gives $(1 + x^{N_{\mathrm{m}}}) v_g = \polyEta r$ with $r = g \mathbf{1}_{[0, N_{\mathrm{m}})}$, and hence $Z'(v_g)\,\tau'^{N_{\mathrm{m}}}(Z'(v_g)) = Z'(\polyEta r)$. By Lemma~\ref{lem:theta_iso},
\begin{equation*}
    \ktMap^{-1}\big(Z'(\polyEta r)\big) = \zeta(r)\, X(r) Z(\polyEta r) = \zeta(r)\, X(g \mathbf{1}_{[0, N_{\mathrm{m}})}) Z\big(\polyEta(g \mathbf{1}_{[0, N_{\mathrm{m}})})\big),
\end{equation*}
which is a truncated string $X(g \mathbf{1}_{[0, N_{\mathrm{m}})})$ with $Z$ clusters only at its ends, so both the bulk $X$-string and the endpoint $Z$-clusters correspond to the same symmetry pattern $g$. Because $\Sigma = \widehat{\symGroup}$, there exists a local operator $a \in \fullAlg'_{\mathrm{loc}}$ with $\omega'_0(a) \ne 0$ carrying the same charge as $Z'(v_g)$. Setting the symmetric endpoint operators $c_L = a Z'(v_g) \in \bondAlg'_{\mathrm{loc}}$ and $c_R = Z'(v_g) a \in \bondAlg'_{\mathrm{loc}}$ gives $a = c_L Z'(v_g) = Z'(v_g) c_R$ and therefore $a\,\tau'^{N_{\mathrm{m}}}(a) = c_L\, Z'(\polyEta r)\,\tau'^{N_{\mathrm{m}}}(c_R)$. Pulling back through $\ktMap^{-1}$ produces uniformly bounded symmetric diagonal strings $b_{N_{\mathrm{m}}} = \ktMap^{-1}[a\,\tau'^{N_{\mathrm{m}}}(a)] = \zeta(r)\,\ktMap^{-1}(c_L)\,X(g\mathbf{1}_{[0, N_{\mathrm{m}})}) Z(\polyEta(g\mathbf{1}_{[0, N_{\mathrm{m}})}))\,\tau^{N_{\mathrm{m}}}(\ktMap^{-1}(c_R)) \in \bondAlg$ for each $g \in \symGroup$ obeying $\lim_{N_{\mathrm{m}}} |\psi(b_{N_{\mathrm{m}}})| = |\omega'_0(a)|^2 > 0$. By absorbing the finitely many offsets in each residue class modulo $N$ into finite-range endpoint operators, the same positive lower bound holds at all sufficiently large separations.

For each charge $\varphi \in \widehat{\symGroup}$, let $\fullAlg_\varphi = \{O \in \fullAlg : \beta_h(O) = \varphi(h)O \text{ for all } h \in \symGroup\}$. In the separable GNS space $\mathcal{H}$ of $\psi$ with cyclic vector $\Omega$, the orthogonal charge sectors $\mathcal{H}_\varphi = \overline{\pi(\fullAlg_\varphi)\Omega}$ span $\mathcal{H}$ and are invariant under $\pi(\bondAlg)$. By Step~2, the neutral sector $\mathcal{H}_1$ is irreducible under $\pi(\bondAlg)$, and choosing a local unitary $V_\varphi$ of charge $\varphi$ gives $\mathcal{H}_\varphi = \pi(V_\varphi)\mathcal{H}_1$, so every $\mathcal{H}_\varphi$ is irreducible. For $\varphi \ne \varphi'$, pick $g \in \symGroup$ with $\varphi(g) = -\varphi'(g)$ and form the uniformly bounded centered strings $b_{2kN} = \ktMap^{-1}[\tau'^{-kN}(a)\,\tau'^{kN}(a)] \in \bondAlg$ for $g$, with phases $e^{i\theta_k}$ chosen so that $\psi(e^{i\theta_k} b_{2kN}) = |\psi(b_{2kN})| \to c := |\omega'_0(a)|^2 > 0$. By weak operator topology (WOT) sequential compactness on bounded balls in $\mathcal{H}$, a subsequence obeys $\pi(e^{i\theta_{k_j}} b_{2k_j N}) \to T \in \pi(\bondAlg)''$. Because the endpoints of $b_{2k_j N}$ escape to $\pm\infty$ while its bulk acts as $X(g)$, every local $O \in \bondAlg_{\mathrm{loc}}$ commutes with $b_{2k_j N}$ for large $j$, giving $T \in \pi(\bondAlg)' \cap \pi(\bondAlg)''$. By Schur's lemma on $\mathcal{H}_1$, we have $T|_{\mathcal{H}_1} = c\,\mathbf{1}_{\mathcal{H}_1}$. For every $\tilde{\varphi} \in \widehat{\symGroup}$, from the bulk relation $V_{\tilde{\varphi}}^* b_{2k_j N} V_{\tilde{\varphi}} = \tilde{\varphi}(g)\, b_{2k_j N}$ for large $j$, taking the WOT limit gives $\pi(V_{\tilde{\varphi}})^* T \pi(V_{\tilde{\varphi}}) = \tilde{\varphi}(g)\,T$, so $T|_{\mathcal{H}_{\tilde{\varphi}}} = \tilde{\varphi}(g) c\,\mathbf{1}_{\mathcal{H}_{\tilde{\varphi}}}$. Any $\pi(\bondAlg)$-intertwiner $W\colon \mathcal{H}_\varphi \to \mathcal{H}_{\varphi'}$ also intertwines $T \in \pi(\bondAlg)''$, so $\varphi(g)c = -\varphi'(g)c \ne 0$ implies $W = 0$. The irreducible sectors $\mathcal{H}_\varphi$ are therefore pairwise inequivalent, and by Schur's lemma we have $\pi(\bondAlg)' = \{\sum_\varphi c_\varphi P_\varphi\}$ with orthogonal projections $P_\varphi$ onto $\mathcal{H}_\varphi$. Commuting with $\pi(V_{\tilde{\varphi}})$ for all $\tilde{\varphi} \in \widehat{\symGroup}$ equates all $c_\varphi$, giving $\pi(\fullAlg)' = \mathbb{C}\mathbf{1}$, so $\psi$ is pure.
\end{proof}

Once the full string-order set is defined in Sec.~\ref{sec:step1_l1}, it follows from Corollary~\ref{cor:witness_string_order} that $\psi$ also obeys the split property and admits no nondiagonal string-order pairs.

\begin{lemma}[Finite Schmidt Rank and Injective MPS]
\label{lem:schmidt_bound}
On any finite interval $I$, the state $\psi$ has reduced density matrix $\rho_I$ of rank $\operatorname{rank}\rho_I \le K = |\symGroup| 2^{2r_{\mathrm{int}}}$, and hence Schmidt rank at most $K$ across any cut. Finite blocking converts its exact translation-invariant MPS into injective form, guaranteeing exponential clustering.
\end{lemma}

\begin{proof}
\emph{Step 1. Rank on the auxiliary chain.} Because $U^\dagger|{+}\rangle^{\otimes}$ applies diagonal gates of range $\le r_{\mathrm{int}}$ to a product state, only gates crossing a cut contribute, giving Schmidt rank $\le 2^{r_{\mathrm{int}}}$ per cut and hence $\operatorname{rank}\rho'_I \le 2^{2r_{\mathrm{int}}}$ for any interval $I$.

\emph{Step 2. Symmetrization.} Averaging $\hat{\rho}_I = |\symGroup|^{-1}\sum_h X'(h|_I)\rho'_I X'(h|_I) \in \bondAlg'_I$ obeys $\operatorname{rank}\hat{\rho}_I \le |\symGroup| 2^{2r_{\mathrm{int}}} = K$ and $\operatorname{tr}(\hat{\rho}_I b') = \omega'_0(b')$ for all $b' \in \bondAlg'_I$.

\emph{Step 3. Rank-preserving pullback.} For $|I| \ge 2m$, the restriction $h \mapsto h|_I$ is injective on $\symGroup$, so the $|\symGroup|$ operators $X(h|_I)$ have joint eigenspaces of equal dimension $d_I = 2^{|I|}/|\symGroup|$, giving $\bondAlg_I \cong \bigoplus_{|\symGroup|} M_{d_I}$, and likewise for $\bondAlg'_I$. Because $\ktMap$ (Lemma~\ref{lem:theta_iso}) sends Pauli products to Pauli products and $\mathbf{1} \mapsto \mathbf{1}$, it is a trace-preserving $*$-isomorphism between direct sums of full matrix algebras, hence permutes blocks and acts by unitary conjugation inside each, preserving rank and positivity. Setting $\rho_I = \ktMap^{-1}(\hat{\rho}_I) \in \bondAlg_I$, we have $\psi(a) = \omega'_0(\ktMap(\groupAvg(a))) = \operatorname{tr}[\hat{\rho}_I\,\ktMap(\groupAvg(a))] = \operatorname{tr}[\rho_I\groupAvg(a)] = \operatorname{tr}(\rho_I a)$ for all $a \in \fullAlg_I$, so $\operatorname{rank}\rho_I = \operatorname{rank}\hat{\rho}_I \le K$. For $|I| < 2m$, the bound holds trivially since $2^{|I|} < |\symGroup|$.

\emph{Step 4. Split property, finite Schmidt rank, and injectivity.} Because $\operatorname{rank}\rho_I \le K$, we have $S(\rho_I) \le \log K$ for every finite interval $I$. By Ref.~\cite[Thm.~1.5]{SM-Matsui2013}, $\psi$ satisfies the split property across any cut, so its GNS triple takes the form $(\mathcal{H}_L \otimes \mathcal{H}_R, \pi_L \otimes \pi_R, \Omega)$ with irreducible half-chain representations $\pi_L$ of $\fullAlg_{< 0}$ and $\pi_R$ of $\fullAlg_{\ge 0}$~\cite[Prop.~1.18]{SM-Ogata2021}. For local $A_i \in \fullAlg_I$ on a common interval $I \subset (-\infty, 0)$ and $B_j \in \fullAlg_{\ge 0}$, the support projection $P_I$ of $\rho_I$ obeys $\operatorname{rank} P_I \le K$, $\pi(P_I)\Omega = \Omega$, and $[P_I, B_j] = 0$, so the correlation matrix $C_{ij} = \langle\Omega, \pi(P_I A_i P_I)\pi(B_j)\Omega\rangle$ factors through $P_I \fullAlg_I P_I$ and has $\operatorname{rank} C \le K^2$. By Kaplansky density and continuity of $(K^2 + 1) \times (K^2 + 1)$ minors, this bound extends to all bounded half-chain operators in $B(\mathcal{H}_L)$ and $B(\mathcal{H}_R)$. Evaluating $C$ on the $r^2$ matrix units of $r$ nonzero Schmidt components of $\Omega$ yields a diagonal matrix of rank $r^2$, forcing $r \le K$. Thus the right half-chain reduced density matrix $\rho$ has rank $r \le K$ and finite-rank support projection $P$. By $\tau$-invariance, since $\pi_R(\fullAlg_{\ge 1})'' = \pi_R(\fullAlg_{\{0\}})'$ is a factor, $\pi_R \circ \tau$ is quasi-equivalent to $\pi_R$~\cite[Thms.~1.5--1.6]{SM-Ogata2021}. The right shift therefore extends uniquely to a normal unital injective endomorphism $\Xi(x) = \sum_\mu S_\mu x S_\mu^*$ of $B(\mathcal{H}_R)$, implemented by Cuntz isometries $S_\mu$ obeying $S_\mu^* S_\nu = \delta_{\mu\nu}\mathbf{1}$ and $\pi_R(e_{\mu\nu} \otimes \mathbf{1}_{\ge 1}) = S_\mu S_\nu^*$ on site $0$ (with local dimension $d = 2$, or $d = 2^n$ on an $n$-site unit cell)~\cite[Thm.~2.7, Sec.~2.3]{SM-Ogata2021},~\cite[Sec.~3]{SM-Matsui2013}. From $\rho = \sum_\mu S_\mu^* \rho S_\mu$, we obtain $(\mathbf{1} - P)\rho(\mathbf{1} - P) = \sum_\mu [\rho^{1/2} S_\mu(\mathbf{1} - P)]^*[\rho^{1/2} S_\mu(\mathbf{1} - P)] = 0$, hence $P S_\mu (\mathbf{1} - P) = 0$. Setting $A_\mu = P S_\mu P \in B(P\mathcal{H}_R) \cong M_r(\mathbb{C})$ and $\rho_P = P\rho P$ gives $\sum_\mu A_\mu A_\mu^* = P$ and $\psi(e_{\mu_1\nu_1} \otimes \dots \otimes e_{\mu_l\nu_l}) = \operatorname{Tr}[\rho_P\, A_{\mu_1}\cdots A_{\mu_l} A_{\nu_l}^* \cdots A_{\nu_1}^*]$, defining a purely generated $C^*$-finitely correlated state. In its minimal standard representation~\cite{SM-Fannes1992,SM-Fannes1994}, purity excludes nontrivial periodic decompositions and fixes the bond algebra to $M_\chi(\mathbb{C})$, with minimal Kraus matrices $B_\mu \in M_\chi(\mathbb{C})$ obeying $\sum_\mu B_\mu B_\mu^* = \mathbf{1}_\chi$, faithful fixed point $\rho_{\min} > 0$, and primitive transfer matrix $\mathbb{E}_{\mathbf{1}}(x) = \sum_\mu B_\mu x B_\mu^*$, guaranteeing exponential clustering~\cite[Thm.~1.5, Props.~2.4 and~3.7]{SM-Fannes1994}. Because $\mathbb{E}_{\mathbf{1}}^L \to \operatorname{Tr}(\rho_{\min}\,\cdot\,)\mathbf{1}_\chi$, its Choi matrix converges to $\mathbf{1}_\chi \otimes \rho_{\min}^{\mathsf T} > 0$ and has full rank $\chi^2$ for all $L \ge L_{\mathrm{inj}}$, so length-$L$ products $B_{\mu_1}\cdots B_{\mu_L}$ span $M_\chi(\mathbb{C})$ and finite blocking yields an injective MPS~\cite{SM-PerezGarcia2007}. Invertibility of $\rho_{\min}$ and $\mathbf{1}_\chi$ then fixes $\operatorname{rank}\rho_I = \chi^2 \le K$ for $|I| \ge L_{\mathrm{inj}}$.
\end{proof}

\paragraph*{Explicit $\ell = 7$ injective MPS with $\chi = 40$.}
Specializing the construction of Proposition~\ref{prop:witness_state} to $\ell = 7$ gives the exact injective MPS $\PsiSeven$ discussed in the Main Text. Here $r_{\mathrm{int}} = 3$ and $|\symGroup| = 64$ give the upper bound $K = 4096$, whereas the actual rank of the reduced density matrix $\rho_I$ is $1600 = 40^2$.

\begin{figure}[t]
\centering
\includegraphics[width=\linewidth]{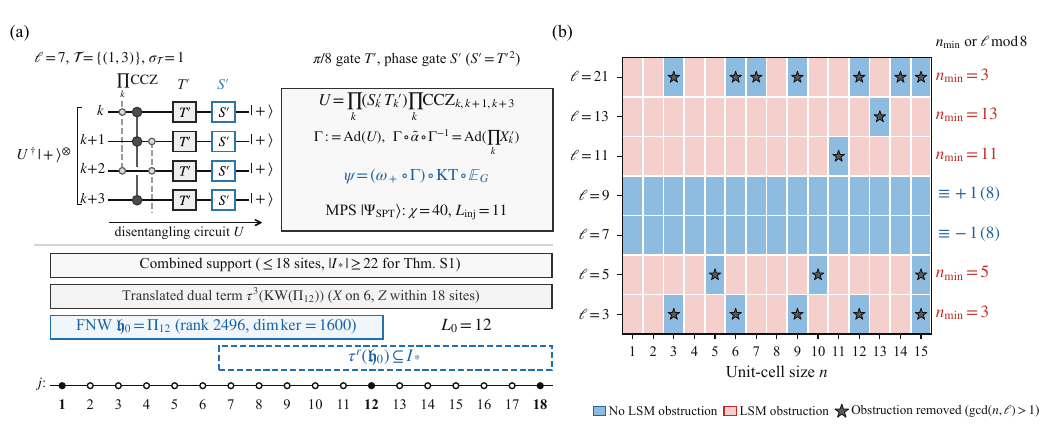}
\caption{(a)~Left-to-right construction for $\ell = 7$, showing the auxiliary $S'/T'/\mathrm{CCZ}_{k, k+1, k+3}$ disentangling circuit $U$ [Eq.~\eqref{eq:l7_circuit}] implementing $\Gamma = \operatorname{Ad}(U)$, the exact $\chi = 40$ injective MPS $\PsiSeven$ with injectivity length $L_{\mathrm{inj}} = 11$, and the Fannes--Nachtergaele--Werner (FNW) parent projector $\mathfrak{h}_0 = \mathbf{1} - \mathcal{P}_0 = \Pi_{12}$ at interval length $L_0 = 12$ together with its dual image $\kwDual(\Pi_{12})$ (shown as the translated dual term $\tau^3(\kwDual(\Pi_{12}))$) forming $\Hsym$ (Proposition~\ref{prop:parent_comparison}). An $18$-site interval contains both $\mathfrak{h}_0$ and $\tau^3(\kwDual(\Pi_{12}))$, while for Ogata Condition~6 (Theorem~\ref{thm:thm1_ogata_cond6}) we take a comparison interval $|I_*| \ge 22$. On the bottom site axis $j = 1, \dots, 18$, filled circles mark the interval endpoints $j = 1, 12, 18$ of $\mathfrak{h}_0$ and the $18$-site combined support, open circles mark the remaining sites, and $\tau^3(\kwDual(\Pi_{12}))$ acts by Pauli-$X$ on at most $6$ sites within $j = 7, \dots, 12$ and by Pauli-$Z$ within all $18$ sites. The dashed box shows one of the translates $\tau^r(\mathfrak{h}_0)$ contained in $I_*$. (b)~Unit-cell table for contiguous clusters of odd length $\ell$ under centered $\kwDual$. The centered duality allows a featureless phase on an $n$-site unit cell when $\ell \equiv \pm 1 \pmod 8$, and for the other odd $\ell$ enlarging the unit cell to $n$ sites removes the LSM obstruction precisely when $\gcd(n,\ell) > 1$, with minimal unit-cell size $n_{\min}$ equal to the least prime divisor of $\ell$. For example, $n_{\min} = 3$ for the composite length $\ell = 21 = 3 \times 7$. Existence for $\gcd(n,\ell) > 1$ is proved by an explicit $n$-periodic circuit in Propositions~\ref{prop:supercell_general} and~\ref{prop:sublattice} of Sec.~\ref{sm:unit_cell}.}
\label{fig:mps_supercell}
\end{figure}

\begin{proposition}[Injective MPS Construction for the $\ell = 7$ Cluster]
\label{prop:mps_inj_l7}
Take the contiguous $\ell = 7$ cluster duality class specified by the shifted cluster polynomial (Definition~\ref{def:coord_ring_b}) $\polyEtaPoly(x) = \Phi_7(x) = \sum_{j=0}^6 x^j$, cluster Laurent polynomial $\polyEta(x) = x^{-3}\polyEtaPoly(x) = \polyG(\coordW)$ in $\coordW = x + x^{-1}$, reduced cluster polynomial $\polyG(\coordW) = \coordW^3 + \coordW^2 + 1$ [Eq.~\eqref{eq:reciprocal_E}], and distance set $\mathcal{D} = \{1, 2, 3\}$, satisfying $\polyG(0) = 1$ and $\polyG'(0) = 0$. It exhibits three exact features, shown schematically in Fig.~\ref{fig:mps_supercell}(a).
\begin{enumerate}
    \item By Proposition~\ref{prop:disentangler}, the disentangling circuit reduces to the single triangle $\mathcal{T} = \{(1, 3)\}$ with $\sigma_{\mathcal{T}} = 1$,
    \begin{equation}
        U = \prod_{k\in\Z} (S'_k T'_k) \prod_{k\in\Z} \mathrm{CCZ}_{k, k+1, k+3}.
        \label{eq:l7_circuit}
    \end{equation}
    \item On the qubit chain, the state $\psi$ of Proposition~\ref{prop:witness_state} is the exact state $\PsiSeven$, represented by a minimal uniform MPS of bond dimension $\chi = 40$. It obeys $\psi(X_j) = \psi(O_j) = -2^{-7/2}$, confirming its non-stabilizer character.
    \item Blocking to length $L_{\mathrm{inj}} = 11$ achieves injectivity, with reduced density matrix rank $\operatorname{rank}\rho_I = 2^{|I|}$ for $|I| \le 10$ and $\operatorname{rank}\rho_I = 1600 = \chi^2$ for all $|I| \ge 11$.
\end{enumerate}
\end{proposition}

\begin{proof}
\emph{Item 1.} The single triangle $(1, 3)$ has edge lengths $\{1, 2, 3\} = \mathcal{D}$, so taking $\mathcal{T} = \{(1, 3)\}$ with $\sigma_{\mathcal{T}} = 1$ in Proposition~\ref{prop:disentangler} gives Eq.~\eqref{eq:l7_circuit}. \emph{Items 2--3.} On the auxiliary chain, $U^\dagger |{+}\rangle^{\otimes\Z}$ multiplies $|s\rangle$ by $\prod_k \zeta_8^{-3s_k}(-1)^{s_k s_{k+1} s_{k+3}}$ with $\zeta_8 = e^{i\pi/4}$. Across any cut $abc \mid def$, the three crossing $\mathrm{CCZ}$ gates produce the $8 \times 8$ boundary phase matrix $F_{abc, def} = (-1)^{abd + bce + cdf}$. Direct inspection gives $F_{abc,001} = F_{abc,000}$, $F_{abc,011} = F_{abc,010}$, and $F_{abc,111} = F_{abc,100} + F_{abc,101} - F_{abc,110}$, while the five columns $\{000, 010, 100, 101, 110\}$ are linearly independent modulo $17$, so $\operatorname{rank} F = 5$. Because exterior gates are diagonal on $|{+}\rangle^{\otimes}$, distinct exterior boundary triples $(abc, def)$ remain orthogonal after tracing out the exterior of an interval $I$ of length $L \ge 6$. Hence the auxiliary reduced density matrix $\rho'_I$ has exact range spanned by the $2^L \times 25$ matrix $M$ combining the interior phase $\zeta_8^{-3|s|}(-1)^{\sum_j s_j s_{j+1} s_{j+3}}$ with five independent left rows and five independent right columns of $F$, giving $\operatorname{rank}\rho'_I \le 25$. Averaging over the $64$ symmetry patterns and applying the isometric isomorphism of Lemma~\ref{lem:schmidt_bound} (Step~3) gives the uniform upper bound $\operatorname{rank}\rho_I \le 64 \times 25 = 1600$. Decomposing $\sum_{g \in \symGroup} X'(g_I)\operatorname{Ran} M$ into the $64$ characters of $\symGroup$ produces $64$ blocks of size $2^{L-6} \times 25$ over $\Z[\zeta_8]$. Under the ring homomorphism $\Z[\zeta_8] \to \mathbb{F}_{17}$ sending $\zeta_8 \mapsto 2$ (since $2^4 \equiv -1 \pmod{17}$), exact elimination modulo $17$ shows that every block attains rank $\min(2^{L-6}, 25)$ for $L = 6, \dots, 11$, so each block has a nonzero minor of that order in $\Z[\zeta_8]$ and hence over $\mathbb{C}$. Thus $\operatorname{rank}\rho_I = 2^L$ for $L \le 10$ (with $L < 6$ full rank by partial trace from $L = 6$) and $\operatorname{rank}\rho_I = 1600$ at $|I| = 11$. By Lemma~\ref{lem:schmidt_bound} (Step~4), the minimal injective MPS representation has invertible boundary fixed points, so $\operatorname{rank}\rho_I$ equals the dimension of the span of the length-$|I|$ products $B_{\mu_1}\cdots B_{\mu_{|I|}}$ in $M_\chi(\mathbb{C})$, which is at most $\chi^2$ for every $|I|$ and equals $\chi^2$ for all sufficiently large $|I|$. Combining $1600 = \operatorname{rank}\rho_I \le \chi^2$ at $|I| = 11$ with the uniform bound $\chi^2 = \operatorname{rank}\rho_I \le 1600$ at large $|I|$ fixes $\chi = 40$. Because $\operatorname{rank}\rho_I = 1024 < 1600 = \chi^2$ at $|I| = 10$, $\operatorname{rank}\rho_I = 1600 = \chi^2$ at $|I| = 11$, and spanning $M_\chi(\mathbb{C})$ persists from length $L$ to $L + 1$ via $\sum_\mu B_\mu B_\mu^* = \mathbf{1}_\chi$, we conclude that $L_{\mathrm{inj}} = 11$ and $\operatorname{rank}\rho_I = 1600$ for all $|I| \ge 11$. Direct averaging of $U X'_j U^\dagger$ on $|{+}\rangle^{\otimes}$ gives $\psi(X_j) = \cos(3\pi/4)\cdot 2^{-3} = -2^{-7/2}$.
\end{proof}

\subsection{Constructing Self-Dual Parent Hamiltonians and Proving Infinite-Volume Gap Stability}
\label{sec:parent_hamiltonian_comparison}

We now assemble a local, frustration-free, self-dual parent Hamiltonian $\Hsym$ for the injective MPS $\psi$ (Proposition~\ref{prop:parent_comparison}), give an explicit evaluation of its matrix elements, and prove infinite-volume uniqueness (Theorem~\ref{thm:thm1_ogata_cond6}), sufficiency (Theorem~\ref{thm:thm1_sufficiency}), and uniform gap stability (Theorem~\ref{thm:thm1_stability}).

We construct a frustration-free parent Hamiltonian via the Fannes--Nachtergaele--Werner (FNW) construction~\cite{SM-Fannes1992,SM-PerezGarcia2007}, symmetrized under $\kwDual$. For an injective MPS with injectivity length $L_{\mathrm{inj}}$, let $A^s = \overline{B_s}$ denote the entrywise complex conjugates of the minimal Kraus matrices $B_s \in M_\chi(\mathbb{C})$ from Lemma~\ref{lem:schmidt_bound} (Step~4), so that the reduced density matrix $(\rho_I)_{\boldsymbol{\nu},\boldsymbol{\mu}} = \psi(e_{\boldsymbol{\mu}\boldsymbol{\nu}}) = \operatorname{Tr}[\rho_{\min} B_{\boldsymbol{\mu}} B_{\boldsymbol{\nu}}^*] = \operatorname{Tr}[\rho_{\min}^{\mathsf T} A^{\boldsymbol{\nu}}(A^{\boldsymbol{\mu}})^\dagger]$ has range equal to the $L_0$-site ket MPS subspace $\mathcal{V}_{L_0}$ spanned by $\sum_s \operatorname{tr}(B A^{s_1}\cdots A^{s_{L_0}})\lvert s_1\cdots s_{L_0}\rangle$ for $B \in M_\chi(\mathbb{C})$, with orthogonal projector $\mathcal{P}_0 = P_{\mathcal{V}_{L_0}}$. We set $\mathfrak{h}_0 = \mathbf{1} - \mathcal{P}_0$, matching $\mathbf{1} - \mathcal{P}_j = \tau^j(\mathfrak{h}_0)$ in Main Text Eq.~(\ref{eq:Hsym_def}), and define $H_{\mathrm{par}} = \sum_j \tau^j(\mathfrak{h}_0)$.

\begin{proposition}[Parent Hamiltonian Comparison]
\label{prop:parent_comparison}
Let the reduced cluster polynomial satisfy $\polyG(0) = 1$, $\polyG'(0) = 0$, and let $\psi$ be the state of Proposition~\ref{prop:witness_state}. Choose an FNW projector $\mathfrak{h}_0 = \mathbf{1} - \mathcal{P}_0 = \mathbf{1} - P_{\mathcal{V}_{L_0}}$ in the bond algebra $\bondAlg$ (Definition~\ref{def:bond_subalgebra}) with $L_0 \ge L_{\mathrm{inj}} + 1$, form its dual image $\mathfrak{h}_1 = \kwDual(\mathfrak{h}_0) \in \bondAlg$ under the centered duality $\kwDual$ (Definition~\ref{def:centered_kw}), and assemble
\begin{equation}
    \Hsym = H_{\mathrm{par}} + \kwDual(H_{\mathrm{par}}) = \sum_{j\in\Z} \tau^j(\mathfrak{h}_0 + \mathfrak{h}_1).
    \label{eq:H_sym_def}
\end{equation}
Then $\Hsym$ is self-dual, positive, and frustration-free. Choose a comparison interval $I_*$ that contains the supports of $\mathfrak{h}_0$ and $\mathfrak{h}_1$ and satisfies $|I_*| \ge \max\{2L_{\mathrm{inj}}, \log_2(\chi^2 + 1)\}$, so that the open-boundary gap bound of Ref.~\cite[Thm.~1.18, Prop.~3.1]{SM-Ogata2016}, the FNW GNS gap bound~\cite[Sec.~6]{SM-Fannes1992}, and Lemma~4.22 of Ref.~\cite{SM-Ogata2017} all apply. For $k = 0, 1$, let $J_k$ denote the set of offsets $r$ with $\operatorname{supp}(\tau^r \mathfrak{h}_k) \subseteq I_*$, with counts $n_k = |J_k|$, and form
\begin{equation}
    b_* = \sum_{k=0}^1 \frac{1}{n_k} \sum_{r \in J_k} \tau^r(\mathfrak{h}_k), \qquad q_* = \mathbf{1} - P_{I_*},
\end{equation}
where $P_{I_*}$ projects onto the MPS space $\mathcal{V}_{I_*}$ of the interval. Restricted to $I_*$, these obey $\ker b_* = \operatorname{Ran} P_{I_*}$ and the two-sided bound $c\,q_* \le b_* \le C\,q_*$ for suitable scalars $c, C > 0$. Consequently, for any finite open interval $I_{\mathrm{fin}} \subset \Z$ with $|I_{\mathrm{fin}}| \ge |I_*|$, the open-boundary sums $H_{b,I_{\mathrm{fin}}} = \sum_{j : I_* + j \subseteq I_{\mathrm{fin}}} \tau^j(b_*)$ and $H_{q,I_{\mathrm{fin}}} = \sum_{j : I_* + j \subseteq I_{\mathrm{fin}}} \tau^j(q_*)$ have identical kernels and a uniform gap bound $\Delta(H_{b,I_{\mathrm{fin}}}) \ge c\,\Delta_q > 0$, where $\Delta_q > 0$ is the uniform open-boundary gap of $H_{q,I_{\mathrm{fin}}}$. Furthermore, within the GNS representation of $\psi$,
\begin{equation}
    \Hsym \ge H_{\mathrm{par}} \ge \gamma(\mathbf{1} - |\Omega\rangle\langle\Omega|), \qquad \gamma > 0.
    \label{eq:gns_gap_inequality}
\end{equation}
\end{proposition}

For the $\ell = 7$ state $\PsiSeven$ (Proposition~\ref{prop:mps_inj_l7}) at interval length $L_0 = 12$, we have $\dim\mathcal{V}_{12} = 40^2 = 1600$ inside $2^{12} = 4096$, so $\mathfrak{h}_0 = \mathbf{1} - \mathcal{P}_0 = \Pi_{12}$ has $\operatorname{rank}(\Pi_{12}) = 4096 - 1600 = 2496$ and a kernel of dimension $1600$. Expanding $\Pi_{12} \in \bondAlg_{[0,11]}$ in $X(a)Z(\polyEta r)$ with $a \subset [0, 11]$ and $r \subset [3, 8]$, its dual $Z(\polyEta a)X(r)$ acts by Pauli-$X$ on at most $6$ sites within $[3, 8]$ and by Pauli-$Z$ on at most $18$ sites within $[-3, 14]$, giving $\kwDual(\Pi_{12})$ a support of at most $18$ sites and span at most $17$ [Fig.~\ref{fig:mps_supercell}(a)]. Thus $18$ consecutive sites contain both supports, while for Theorem~\ref{thm:thm1_ogata_cond6} we take a comparison interval of length $|I_*| \ge 22$.

\begin{proof}
\emph{Step 1. $\mathfrak{h}_0$ and $\mathfrak{h}_1$ are projections annihilating $\psi$.} Since $\psi$ is $\symGroup$-invariant, its reduced density matrices $\rho_I$ and hence $P_{\mathcal{V}_{L_0}}$ and $\mathfrak{h}_0$ lie in $\bondAlg$. Since $\kwDual$ is a $*$-automorphism of $\bondAlg$ and $\psi$ is $\kwDual$-symmetric, $\mathfrak{h}_1 = \kwDual(\mathfrak{h}_0) \in \bondAlg$ is a projection with $\psi(\mathfrak{h}_1) = \psi(\mathfrak{h}_0) = 0$. Thus $\Hsym$ is positive, frustration-free, symmetric, $\tau$-invariant, and self-dual, since $\kwDual^2 = \mathrm{id}_{\bondAlg}$.

\emph{Step 2. Kernel of $b_*$.} Every translate of $\mathfrak{h}_0$ in $I_*$ vanishes on $\mathcal{V}_{I_*} = \operatorname{Ran}P_{I_*}$. For every $r \in J_1$, the translate $\tau^r(\mathfrak{h}_1)$ is supported inside $I_*$ with $|I_*| \ge L_{\mathrm{inj}}$, and the conditions $\tau^r(\mathfrak{h}_1) \ge 0$ and $\operatorname{tr}[\rho_{I_*}\tau^r(\mathfrak{h}_1)] = 0$ imply $\tau^r(\mathfrak{h}_1)\rho_{I_*} = 0$. By injectivity, $\operatorname{Ran}\rho_{I_*} = \mathcal{V}_{I_*}$, so $\tau^r(\mathfrak{h}_1)$ annihilates $\mathcal{V}_{I_*}$. Conversely, the translates of $\mathfrak{h}_0$ alone already have common kernel $\mathcal{V}_{I_*}$ by the FNW intersection property for $L_0 \ge L_{\mathrm{inj}} + 1$~\cite{SM-Fannes1992,SM-PerezGarcia2007}. Hence $\ker b_* = \operatorname{Ran}P_{I_*}$.

\emph{Step 3. Comparison.} On the finite-dimensional interval $I_*$, $b_* \ge 0$ and $q_* \ge 0$ share the same kernel, giving $c\,q_* \le b_* \le C\,q_*$, where $c$ is the smallest nonzero eigenvalue of $b_*$ and $C = \|b_*\|$. By Ref.~\cite[Thm.~1.18, Prop.~3.1]{SM-Ogata2016}, since $|I_*| \ge \max\{2L_{\mathrm{inj}}, \log_2(\chi^2 + 1)\}$, there is a threshold $N_* \ge |I_*|$ such that the open-boundary sum $H_{q,I_{\mathrm{fin}}}$ has a uniform spectral gap for all $|I_{\mathrm{fin}}| \ge N_*$. For each of the finitely many lengths $|I_*| \le |I_{\mathrm{fin}}| < N_*$, we have $2^{|I_{\mathrm{fin}}|} \ge 2^{|I_*|} > \chi^2 = \dim \mathcal{V}_{I_{\mathrm{fin}}}$, so $H_{q,I_{\mathrm{fin}}} \neq 0$ has a positive spectral gap, and taking the minimum over these lengths gives a uniform open-boundary gap $\Delta_q > 0$ for all $|I_{\mathrm{fin}}| \ge |I_*|$. Summing translates gives $c\,H_{q,I_{\mathrm{fin}}} \le H_{b,I_{\mathrm{fin}}} \le C\,H_{q,I_{\mathrm{fin}}}$ with common kernel on every open interval $I_{\mathrm{fin}}$ with $|I_{\mathrm{fin}}| \ge |I_*|$, so $\Delta(H_{b,I_{\mathrm{fin}}}) \ge c\,\Delta_q > 0$. The weights $1/n_k$ give every $\tau^j(\mathfrak{h}_k)$ unit total weight in $\sum_j \tau^j(b_*)$, so it generates the same bulk derivation as $\Hsym$.

\emph{Step 4. GNS gap.} Set $b_{0*} = n_0^{-1}\sum_{r \in J_0}\tau^r(\mathfrak{h}_0)$ on $I_*$. By Step~2, $\ker b_{0*} = \mathcal{V}_{I_*}$, so $b_{0*} \ge c_0 q_*$ for its smallest nonzero eigenvalue $c_0 > 0$, while $\sum_j \tau^j(b_{0*})$ generates the same bulk derivation as $H_{\mathrm{par}}$. In the GNS space of $\psi$, $\pi(\mathfrak{h}_1)\Omega = \pi(b_{0*})\Omega = \pi(q_*)\Omega = 0$ gives $\sum_j \psi(a^*[\tau^j \mathfrak{h}_1, a]) = \sum_j \|\pi(\tau^j \mathfrak{h}_1)^{1/2}\pi(a)\Omega\|^2 \ge 0$ and $\sum_j \psi(a^*[\tau^j(b_{0*} - c_0 q_*), a]) \ge 0$, so $\Hsym \ge H_{\mathrm{par}} \ge c_0 \sum_j \tau^j(q_*)$, which is gapped above $\Omega$~\cite{SM-Fannes1992}, giving Eq.~\eqref{eq:gns_gap_inequality}.
\end{proof}

\paragraph*{\texorpdfstring{Explicit evaluation of the matrix elements of $\Hsym$.}{Explicit evaluation of the matrix elements of H\_SPT.}}
The Hamiltonian in Eq.~\eqref{eq:H_sym_def} is a sum of translates of one projector $\mathfrak{h}_0$ and its dual $\kwDual(\mathfrak{h}_0)$. The following steps compute all matrix elements of both terms directly from the circuit $U$, without constructing MPS tensors. Fix the interval $I_0 = [0, L_0 - 1]$ with $L_0 \ge \max\{L_{\mathrm{inj}} + 1, 2m\}$. At $\ell = 7$, we have $m = 3$, $L_0 = 12$, and $I_0 = [0, 11]$.

As an operator basis we use $\sigma_{a,r} := i^{\langle a, \polyEta r\rangle} X(a) Z(\polyEta r)$ with $\operatorname{supp}(a) \subseteq I_0$ and $\operatorname{supp}(r) \subseteq [m, L_0 - 1 - m]$, where the modulo $2$ inner product $\langle a, \polyEta r\rangle \in \{0, 1\}$ is that of Eq.~\eqref{eq:pauli_commutation}. These $2^{2L_0 - 2m}$ strings are Hermitian, square to $\mathbf{1}$, satisfy $2^{-L_0}\operatorname{tr}(\sigma_{a,r}\sigma_{a',r'}) = \delta_{a,a'}\delta_{r,r'}$, and span $\bondAlg_{I_0}$ (Definition~\ref{def:bond_subalgebra}). At $\ell = 7$, $a$ is a subset of twelve sites, $r$ is a subset of $\{3, \dots, 8\}$, and there are $2^{18}$ strings.
\begin{enumerate}\setlength{\itemsep}{1pt}\setlength{\parskip}{0pt}
    \item \emph{Phases of the circuit.} The circuit $U$ is diagonal, $U|t\rangle = u(t)|t\rangle$. At $\ell = 7$, from Eq.~\eqref{eq:l7_circuit} we have
    \begin{equation}
        u(t) = \prod_{k} \exp\!\Big[\frac{i\pi}{4}\big(3t_k + 4\,t_k t_{k+1} t_{k+3}\big)\Big], \qquad t_k \in \{0, 1\}.
        \label{eq:recipe_phase}
    \end{equation}
    \item \emph{Expectation values.} By Proposition~\ref{prop:witness_state} and Lemma~\ref{lem:theta_iso}, we have
    \begin{equation}
        \psi(\sigma_{a,r}) = i^{\langle a, \polyEta r\rangle}\,\overline{\zeta(r)}\;\frac{1}{2^{|J|}} \sum_{t \in \{0,1\}^{J}} \overline{u(t)}\,u(t + a + r)\,(-1)^{\langle \polyEta r, t\rangle},
        \label{eq:recipe_expectation}
    \end{equation}
    with addition modulo $2$ and $\zeta(r)$ from Eq.~\eqref{eq:psi1_def}. The support interval $J$ contains all sites within distance $r_{\mathrm{int}}$ of $I_0$, because gates farther away cancel between $\overline{u(t)}$ and $u(t + a + r)$. At $\ell = 7$, $J = [-3, 14]$ and the sum has $2^{18}$ terms. For instance, $\psi(X_j) = \psi(O_j) = -2^{-7/2}$.
    \item \emph{Reduced density matrix.} All other Pauli strings on $I_0$ have vanishing expectation value by $\symGroup$ symmetry, so
    \begin{equation}
        \langle s + a|\rho_{I_0}|s\rangle = \frac{1}{2^{L_0}} \sum_{r} \psi(\sigma_{a,r})\, i^{\langle a, \polyEta r\rangle} (-1)^{\langle \polyEta r, s\rangle}.
        \label{eq:recipe_rho}
    \end{equation}
    \item \emph{Projector.} Diagonalize $\rho_{I_0}$ and let $\mathcal{P}_0$ project onto its eigenvectors with nonzero eigenvalue. Then $\mathfrak{h}_0 = \mathbf{1} - \mathcal{P}_0$. Although the $Z$-basis matrix $\rho_{I_0}$ of Eq.~\eqref{eq:recipe_rho} is not itself block diagonal, rotating to a joint eigenbasis of the symmetry restrictions $\{X(h|_{I_0}) : h \in \symGroup\}$ (for example, into the Pauli-$X$ basis via single-site Hadamard gates $H^{\otimes L_0}$) puts $\rho_{I_0}$ into block-diagonal form with $|\symGroup|$ blocks of dimension $2^{L_0 - 2m}$ (Step~3 of Lemma~\ref{lem:schmidt_bound}). One then transforms $\mathfrak{h}_0$ back to the $Z$ basis before using the Pauli matrices of Item~5 (or evaluates the traces in the same eigenbasis). At $\ell = 7$, this yields $64$ blocks of size $64 \times 64$ and total rank $1600$.
    \item \emph{Dual term.} Expand $\mathfrak{h}_0 = \sum_{a,r} c_{a,r}\,\sigma_{a,r}$ with real coefficients $c_{a,r} = 2^{-L_0}\operatorname{tr}(\mathfrak{h}_0\,\sigma_{a,r})$. By Definition~\ref{def:centered_kw} and palindromicity, $\kwDual(\sigma_{a,r}) = (-1)^{\langle a, \polyEta r\rangle}\,\sigma_{r,a}$, which acts on $[-m, L_0 - 1 + m]$. The matrix elements of the dual term are therefore
    \begin{equation}
        \langle s + r|\kwDual(\mathfrak{h}_0)|s\rangle = \sum_{a} c_{a,r}\,(-i)^{\langle a, \polyEta r\rangle} (-1)^{\langle \polyEta a, s\rangle}.
        \label{eq:recipe_dual}
    \end{equation}
    At $\ell = 7$, this term is supported within the $18$ sites $[-3, 14]$ and flips only sites in $[3, 8]$.
    \item \emph{Full Hamiltonian.} Summing over translations gives
    \begin{equation}
        \Hsym = \sum_{j \in \Z} \sum_{a, r} c_{a,r}\,\Big[\tau^j(\sigma_{a,r}) + (-1)^{\langle a, \polyEta r\rangle}\,\tau^j(\sigma_{r,a})\Big].
        \label{eq:H_sym_pauli}
    \end{equation}
    On a periodic ring of $L \ge L_0 + 2m$ sites, the same terms with site labels modulo $L$ define the finite-ring Hamiltonian. At $\ell = 7$ and $L \ge 22$, we have $L \ge 2L_{\mathrm{inj}} = 22$ and $L_0 = 12 > L_{\mathrm{inj}}$, so by Theorem~10 of Ref.~\cite{SM-PerezGarcia2007} the periodic MPS is the unique ground state of $H_{\mathrm{par}}$ with zero energy. Because each dual term $\tau^j(\kwDual(\mathfrak{h}_0))$ acts within an $18$-site arc $J$ strictly contained in $\Z_L$, fixing the remaining spins leaves the periodic MPS amplitude on $J$ inside $\mathcal{V}_J = \operatorname{Ran}\rho_J$, where $\tau^j(\kwDual(\mathfrak{h}_0))$ vanishes as in Step~2 of Proposition~\ref{prop:parent_comparison}. Since $\Hsym \ge H_{\mathrm{par}} \ge 0$, it follows that the periodic MPS is also the unique ground state of $\Hsym$ with zero energy for all $L \ge 22$.
\end{enumerate}
At $\ell = 7$, these relations fix all finite-range Pauli coefficients $c_{a,r}$ of $\Hsym$ in Eq.~\eqref{eq:H_sym_pauli} directly from the circuit $U$.

\paragraph*{Infinite-volume uniqueness, proof of sufficiency, and gap stability.}
Recall that a Bratteli--Robinson ground state of $\Hsym$ obeys $-i\psi'[a^*\delta(a)] \ge 0$ for all local $a \in \fullAlg_{\mathrm{loc}}$~\cite{SM-Bratteli1997}, where the bulk derivation $\delta(a) = i\sum_{j \in \Z}[\tau^j(\mathfrak{h}_0 + \mathfrak{h}_1), a]$ (and analogously for any finite-range interaction) has only finitely many nonzero terms for local $a$, so the inequality reads $\psi'(a^*[\Hsym, a]) \ge 0$. Condition~6 of Ogata~\cite[Def.~4.21]{SM-Ogata2017} requires (a) a unique state annihilating every interaction term and (b) quasi-equivalence to it for every state annihilating all terms outside some finite $[-M, M]$.

\begin{theorem}[Condition 6 Transfer for Infinite-Volume Uniqueness]
\label{thm:thm1_ogata_cond6}
Under the comparison representation of $\Hsym$ on $I_*$ constructed in Proposition~\ref{prop:parent_comparison}, the state $\psi$ is unique over the entire set of Bratteli--Robinson ground states of $\Hsym$ in the infinite volume.
\end{theorem}

\begin{proof}
\emph{Step 1. Condition~6 for $q_*$.} Rescaling the injective MPS tensor so that its transfer matrix has spectral radius $1$ shows that it belongs to ClassA of Ref.~\cite{SM-Ogata2016} with $k_L = k_R = 0$ and $l_B = L_{\mathrm{inj}}$ by Defs.~1.13--1.14 and Rem.~1.16 there, since length-$l$ products span $M_\chi$ for all $l \ge L_{\mathrm{inj}}$. Then $\sum_j \tau^j(q_*)$ is Ogata's $H_{m,B}$ with $m = |I_*|$. It satisfies Condition~6 by Ref.~\cite[Lem.~4.22]{SM-Ogata2017}, where we use Lemmas~3.17 and~3.25 of Ref.~\cite{SM-Ogata2016}, and has a uniform open-boundary gap by Ref.~\cite[Thm.~1.18, Prop.~3.1]{SM-Ogata2016} whenever $|I_*| \ge \max\{2L_{\mathrm{inj}}, \log_2(\chi^2+1)\}$. For example, at $\ell = 7$, where $\chi = 40$ and $L_{\mathrm{inj}} = 11$, this sufficient threshold is met by $|I_*| \ge 22$.

\emph{Step 2. Transfer to $b_*$ and uniqueness.} By Proposition~\ref{prop:parent_comparison}, we have $c\,q_* \le b_* \le C\,q_*$ with $0 < c \le C$, so $\psi'(\tau^j b_*) = 0 \Leftrightarrow \psi'(\tau^j q_*) = 0$ for every state $\psi'$ and shift $j$. Since Condition~6 depends only on which terms a state annihilates, it transfers to $b_*$. Together with the uniform open-boundary gap of $b_*$ (Proposition~\ref{prop:parent_comparison}), it follows from Corollary~5.6 of Ref.~\cite{SM-Ogata2017} that $\sum_j \tau^j(b_*)$ has a unique Bratteli--Robinson ground state, namely $\psi$. Because $\Hsym$ defines the same derivation, $\psi$ is also the unique Bratteli--Robinson ground state of $\Hsym$.
\end{proof}

\begin{theorem}[Sufficiency for Site-Centered Clusters]
\label{thm:thm1_sufficiency}
Suppose the reduced cluster polynomial satisfies $\polyG(0)\polyG'(0) = 0$. Then two results hold. (1) There is a pure, $\tau$- and $\symGroup$-invariant SPT state $\psi$ defined on the full qubit-chain algebra $\fullAlg$ satisfying $\psi|_{\bondAlg} \circ \kwDual = \psi|_{\bondAlg}$ on the bond algebra $\bondAlg$ under the centered duality $\kwDual$. (2) An explicit frustration-free, finite-range, self-dual parent Hamiltonian realizes $\psi$ as its sole infinite-volume Bratteli--Robinson ground state, with a uniform open-boundary gap and a gap in the GNS representation of $\psi$.
\end{theorem}

\begin{proof}
\emph{Case $\polyG(0) = 0$.} By Proposition~\ref{prop:graph_state_g0}, we obtain the pure, $\tau$-invariant, $\symGroup$- and $\kwDual$-symmetric stabilizer graph state $\psi_0 = \omega_+ \circ \operatorname{Ad}(C_{\polyEta})$ and the frustration-free, commuting, self-dual parent Hamiltonian $\sum_{j\in\Z} (\mathbf{1} - K_j)$, which shares the bulk derivation $\delta_H$ of $-\sum_{j\in\Z} K_j$ and thus realizes $\psi_0$ as its unique infinite-volume Bratteli--Robinson ground state with GNS gap $\Delta = 2$, together with a uniform spectral gap $\Delta = 2$ on every finite open interval $I$ with $|I| \ge 2m + 1$ and every periodic ring $\Z_L$ with $L > 2m$. Being a finite-depth circuit of range $m$ on $\omega_+$, the state $\psi_0$ has reduced density matrix rank at most $2^{2m}$ on every finite interval and is therefore split and an injective MPS after blocking by Step~4 of Lemma~\ref{lem:schmidt_bound}. Finally, for every $g \in \symGroup$ and $j_1 < j_2$, the string operator $S^{[j_1,j_2]}_{g,g} = X(g\mathbf{1}_{[j_1,j_2]})Z(\polyEta(g\mathbf{1}_{[j_1,j_2]})) = \pm \prod_{j=j_1}^{j_2} K_j^{g_j}$ [Eq.~\eqref{eq:dressed_string_def}] satisfies $|\psi_0(S^{[j_1,j_2]}_{g,g})| = 1$, and by Lemma~\ref{lem:L1_summary}(4) (Sec.~\ref{sm:thm1_nec}) self-duality forces $M_{\psi_0}^2 = \mathbf{1}$ (in fact $M_{\psi_0} = \mathbf{1}$ by Corollary~\ref{cor:witness_string_order}), so $c_{\psi_0} = \casP$ is nondegenerate on $\symGroup \cong \Ftwo^{2m}$ ($m \ge 1$, Lemma~\ref{lem:defect_pairing}), establishing nontrivial $\symGroup$-SPT order.

\emph{Case $\polyG(0) = 1$, $\polyG'(0) = 0$.} By Proposition~\ref{prop:witness_state} and Lemmas~\ref{lem:witness_purity}--\ref{lem:schmidt_bound}, we obtain the pure injective MPS $\psi$ for any distance set $\mathcal{D}$ with $\polyG'(0) = 0$, regardless of factorization. By Proposition~\ref{prop:parent_comparison}, we obtain $\Hsym$ and its gaps (for the direct open-boundary truncation $H_{\mathrm{SPT},I}$ on any interval $|I| \ge |I_*|$, every raw term enters $H_{b,I}$ with weight at most $1$ and annihilates $\mathcal{V}_I$, so $H_{\mathrm{SPT},I} \ge H_{b,I} \ge c\,H_{q,I}$ with the same kernel $\mathcal{V}_I$ and uniform open-boundary gap), and by Theorem~\ref{thm:thm1_ogata_cond6}, infinite-volume Bratteli--Robinson uniqueness follows~\cite{SM-Bratteli1997}.
\end{proof}

\begin{theorem}[Thermodynamic and Dynamical Stability]
\label{thm:thm1_stability}
For any site-centered cluster with $\polyG(0) = 1$ and $\polyG'(0) = 0$, adding any sufficiently small perturbation of fixed finite range to $\Hsym$ keeps the ground state unique and the spectral gap uniformly open on all sufficiently large periodic rings, without any symmetry assumption. Let $N$ be the least common period of $\symGroup$, and consider commensurate rings of length $L \in 2N\Z$ perturbed by a sufficiently small $\symGroup$-, $\tau$-, and $\kwDual$-invariant interaction of fixed finite range (or a sequence of such interactions uniformly bounded within the stability radius and converging locally in $F$-norm). As $L \to \infty$ along $2N\Z$, the unique perturbed ring ground states converge weak-$*$ to a pure, $\tau$-invariant, $\symGroup$- and $\kwDual$-symmetric infinite-volume Bratteli--Robinson ground state with a simple GNS zero eigenvalue and a uniform bulk gap. Moreover, this limiting state is connected to $\psi$ by a $\symGroup$-equivariant quasi-local spectral flow automorphism, so the gapped self-dual SPT phase persists across an open neighborhood of $\Hsym$.
\end{theorem}

\begin{proof}
\emph{Step 1. Gap stability.} Set $R := |I_*|$ and take a periodic ring $\Z_L$ with $L > \max\{2L_{\mathrm{inj}}, R\}$. Because each $\tau^j(\mathfrak{h}_k)$ enters $\Hsym = \sum_{j \in \Z_L} \tau^j(b_*)$ with unit weight and $c\,q_* \le b_* \le C\,q_*$ (Proposition~\ref{prop:parent_comparison}), $\Hsym$ is frustration-free with exact MPS ground spaces $\mathcal{V}_I$ on proper intervals of length $|I| \ge R$. It therefore satisfies local topological quantum order (LTQO)~\cite[App.~B, Thm.~B.2]{SM-Nachtergaele2022} and Local-Gap $c\,\Delta_q > 0$ (Proposition~\ref{prop:parent_comparison}), with shorter balls of length $< R$ absorbed into the LTQO prefactor. From $\Hsym \ge H_{\mathrm{par}} \ge 0$ with $L_0 \ge L_{\mathrm{inj}} + 1$, we obtain a unique ring ground state $|\Omega_L(0)\rangle$ for $L \ge 2L_{\mathrm{inj}}$~\cite[Thm.~10]{SM-PerezGarcia2007}. To bound the periodic-ring gap of $H_{q,\Z_L} := \sum_{j \in \Z_L}\tau^j(q_*)$ for $L \ge R^2$, partition $\Z_L$ into $M := \lfloor L/R \rfloor$ blocks $B_a$ of length $R$ or $R + 1$, define $H_a := \sum_{j : I_* + j \subseteq B_a \cup B_{a+1}} \tau^j(q_*)$, and set $\tilde{q}_a := \mathbf{1} - P_{\ker H_a}$ and $\tilde{H}_M := \sum_{a \in \Z_M} \tilde{q}_a$. Since $\Delta_q\,\tilde{q}_a \le H_a \le (R+3)\tilde{q}_a$ (Proposition~\ref{prop:parent_comparison}) and each translate $I_* + j$ lies in one or two pairs $B_a \cup B_{a+1}$, we have $\frac{1}{2}\Delta_q\,\tilde{H}_M \le H_{q,\Z_L} \le (R+3)\tilde{H}_M$ with common kernel. Fix an integer $K > (R+3)/\Delta_q$ and take $L \ge \max\{2L_{\mathrm{inj}}, R^2, 2KR\}$ (so $M \ge 2K \ge 4$). On each proper open arc $W_a := \bigcup_{s=0}^K B_{a+s}$, the sum $\tilde{H}_{W_a} := \sum_{s=0}^{K-1} \tilde{q}_{a+s}$ obeys $(R+3)^{-1} H_{q,W_a} \le \tilde{H}_{W_a} \le 2\Delta_q^{-1} H_{q,W_a}$, hence $\tilde{H}_{W_a}^2 \ge \gamma_0\,\tilde{H}_{W_a}$ with $\gamma_0 := \Delta_q/(R+3)$. Because projectors $\tilde{q}_a, \tilde{q}_b$ at cyclic distance $d \ge 2$ have disjoint supports and satisfy $\tilde{q}_a\tilde{q}_b \ge 0$, expanding $(K-1)\tilde{H}_M^2 - \sum_{a\in\Z_M} \tilde{H}_{W_a}^2$ cancels $d = 1$ pairs and leaves nonnegative coefficients on $d \ge 2$ pairs, giving $(K-1)\tilde{H}_M^2 \ge \sum_{a\in\Z_M} \tilde{H}_{W_a}^2 - \tilde{H}_M \ge (K\gamma_0 - 1)\tilde{H}_M$ and thus the uniform periodic-ring gap $\Delta(\Hsym|_{\Z_L}) \ge \frac{1}{2}c\,\Delta_q\,(K\gamma_0 - 1)/(K-1) > 0$. By primitivity of the MPS transfer matrix, $|\langle\Omega_L(0)|A|\Omega_L(0)\rangle - \psi(A)| \le C'\|A\|\lambda^{L-|I|}$ ($\lambda < 1$) on intervals $I \subset \Z_L$, yielding linearly growing periodic-ring indistinguishability radii alongside LTQO and uniform open and periodic gaps~\cite[Secs.~6.3.1--6.3.2, App.~B]{SM-Nachtergaele2022}. By Ref.~\cite[Sec.~6.3.2, Thm.~6.12]{SM-Nachtergaele2022} and Ref.~\cite[Thm.~1]{SM-Michalakis2013}, the unique ring ground state and a uniform spectral gap $\gamma > 0$ persist under every sufficiently small perturbation of fixed finite range, symmetric or not.

\emph{Step 2. Symmetry and thermodynamic limit.} Let $N \ge 1$ be the least common period of $\symGroup$ (Sec.~\ref{sec:classification_procedure}), and take rings $\Z_{L_k}$ of length $L_k = 2kN \ge \max\{2L_{\mathrm{inj}}, R^2, 2KR\}$ exceeding twice the support spans of $\mathfrak{h}_0$, $\mathfrak{h}_1$, the perturbation terms, their dual images, and any local coboundary $b \in \bondAlg_{\mathrm{loc}}$ entering $\kwDual(v_0) - v_0 = \tau(b) - b$. On $\Z_{L_k}$, the Hermitian duality operator $D_{L_k}$ of Eq.~\eqref{eq:finite_ring_D} satisfies $D_{L_k} A = \kwDual(A) D_{L_k}$ for every local $A \in \bondAlg_{\mathrm{loc}}$ once $L_k$ exceeds twice the support spans of $A$ and $\kwDual(A)$, together with $D_{L_k}^2 = |\symGroup_{L_k}| P_{\symGroup_{L_k}}$, where $P_{\symGroup_{L_k}} = |\symGroup_{L_k}|^{-1}\sum_{g \in \symGroup_{L_k}} X(g)$ projects onto the $\symGroup_{L_k}$-symmetric subspace. At $t = 0$, group the $\symGroup$-invariant injective MPS into $N$-site blocks $I$. Since $\mathbb{E}_{\mathbf{1}}^N$ remains primitive even when $N < L_{\mathrm{inj}}$, by Ref.~\cite[Thm.~2.9, Sec.~2.4]{SM-Ogata2021} we have $X(g)|_I A^{[N]}_\sigma = \lambda_g V_g A^{[N]}_\sigma V_g^\dagger$ for a unitary $V_g \in M_\chi(\mathbb{C})$ and $|\lambda_g| = 1$. Applying $X(g)^2 = \mathbf{1}$ gives $A^{[N]}_\sigma = \lambda_g^2 V_g^2 A^{[N]}_\sigma (V_g^2)^\dagger$. Over $r$ blocks with $rN \ge L_{\mathrm{inj}}$, matrix products span $M_\chi(\mathbb{C})$ by injectivity, so $X = \lambda_g^{2r} V_g^2 X (V_g^2)^\dagger$ for all $X \in M_\chi(\mathbb{C})$. Setting $X = \mathbf{1}_\chi$ yields $\lambda_g^{2r} = 1$; the identity for arbitrary $X \in M_\chi(\mathbb{C})$ then implies that $V_g^2$ commutes with every matrix and is therefore scalar, and substituting back into one $N$-site block fixes $\lambda_g^2 = 1$. Over $2k$ periods, $|\Omega_{L_k}(0)\rangle$ therefore obeys $X(g)|\Omega_{L_k}(0)\rangle = \lambda_g^{2k}|\Omega_{L_k}(0)\rangle = |\Omega_{L_k}(0)\rangle$, hence $P_{\symGroup_{L_k}}|\Omega_{L_k}(0)\rangle = |\Omega_{L_k}(0)\rangle$. Scaling the $\symGroup$-, $\tau$-, and $\kwDual$-invariant perturbation by $t \in [0, 1]$ within the stability radius of Step~1 yields $H_{L_k}(t)$ commuting with $\tau$, $X(g)$, and $D_{L_k}$, with continuous unique ground state $|\Omega_{L_k}(t)\rangle$. By continuity of discrete $\pm 1$ eigenvalues, $P_{\symGroup_{L_k}}|\Omega_{L_k}(t)\rangle = |\Omega_{L_k}(t)\rangle$ for all $t \in [0, 1]$. Thus $\|D_{L_k}|\Omega_{L_k}(t)\rangle\|^2 = |\symGroup_{L_k}| > 0$, forcing $D_{L_k}|\Omega_{L_k}(t)\rangle = \lambda_{L_k}(t)|\Omega_{L_k}(t)\rangle$ with $|\lambda_{L_k}(t)|^2 = |\symGroup_{L_k}|$. For every local $A \in \bondAlg_{\mathrm{loc}}$ and large $k$, the ring state $\omega_t^{(L_k)}(\cdot) = \langle\Omega_{L_k}(t)|\cdot|\Omega_{L_k}(t)\rangle$ obeys
\begin{align*}
    \omega_t^{(L_k)}(\kwDual(A))
    &= |\symGroup_{L_k}|^{-1}\langle\Omega_{L_k}(t)|D_{L_k}^\dagger \kwDual(A) D_{L_k}|\Omega_{L_k}(t)\rangle \\
    &= |\symGroup_{L_k}|^{-1}\langle\Omega_{L_k}(t)|D_{L_k}^2 A|\Omega_{L_k}(t)\rangle = \omega_t^{(L_k)}(A),
\end{align*}
alongside $\symGroup_{L_k}$- and $\tau$-invariance. By Ref.~\cite[Sec.~7.2, Eqs.~(7.3)--(7.5), (7.15)]{SM-Nachtergaele2022}, the finite-ring spectral flows $\alpha_t^{(L_k)}$ satisfy $\omega_t^{(L_k)} = \omega_0^{(L_k)} \circ \alpha_t^{(L_k)}$ and converge strongly to a quasi-local $*$-automorphism $\alpha_t$ of $\fullAlg$, while $[H_{L_k}(t), A] \to [H(t), A]$ in norm for all $A \in \fullAlg_{\mathrm{loc}}$. Combining $\alpha_t^{(L_k)} \to \alpha_t$ with $\omega_0^{(L_k)} \to \psi$ from Step~1 gives weak-$*$ convergence $\omega_t^{(L_k)} \to \omega_t := \psi \circ \alpha_t$. Since $\psi$ is pure (Lemma~\ref{lem:witness_purity}) and $\alpha_t$ is a $*$-automorphism, $\omega_t$ is pure and retains $\tau$-invariance and $\symGroup$- and $\kwDual$-symmetry by weak-$*$ convergence. Passing to $k \to \infty$ from the uniform ring gap $\gamma > 0$ via Ref.~\cite[Thm.~7.4, Eqs.~(7.6)--(7.8)]{SM-Nachtergaele2022} and core density of $\fullAlg_{\mathrm{loc}}$~\cite[Thm.~6.2.4]{SM-Bratteli1997}, we obtain that $\omega_t$ is a Bratteli--Robinson ground state with a simple GNS zero eigenvalue and bulk gap at least $\gamma$. Because the generators of the spectral flow are built from $\symGroup$-invariant Hamiltonians~\cite[Sec.~2.4]{SM-Nachtergaele2022}, each $\alpha_t^{(L_k)}$ and hence $\alpha_t$ is $\symGroup$-equivariant, keeping $\omega_t$ in the same gapped self-dual SPT phase.
\end{proof}

\clearpage
\part{Necessity Proofs, Removing Obstructions, Categorical Context, and Numerical Verification}
\section{\texorpdfstring{Proving the LSM Obstructions via Operator-Algebraic Necessity of Theorem~\ref{thm:main}}{Proving the LSM Obstructions via Operator-Algebraic Necessity of Theorem 1}}
\label{sm:thm1_nec}

In this section, we prove the operator-algebraic necessity of Theorem~\ref{thm:main} for all three regimes, namely site-centered even-span chains with $\polyG(0) = \polyG'(0) = 1$ and arbitrary repeated factors, bond-centered odd-span chains on every unit cell (Theorem~\ref{thm:odd_span_sm}), and non-palindromic chains under unit translation and reflection duality $\kwDual_{R,k}$ (Proposition~\ref{prop:nonpalindromic_dr_proof}), together with the mixed-$X/Z$ obstruction deferred from Proposition~\ref{prop:mixed_xz_reduction}(3d). By Lemma~\ref{lem:uniqueness_duality}, any unique gapped infinite-volume ground state $\psi$ of a finite-range self-dual Hamiltonian is pure (its GNS commutant is $\pi_\psi(\fullAlg)' = \mathbb{C}\mathbf{1}$~\cite[Thm.~1.4]{SM-Ogata2021}), split across every cut (the right half-chain algebra $\pi_\psi(\fullAlg_{\ge j_0})''$ is a type-I factor $B(K_R)$, equivalently $\mathcal{H}_\psi = K_L \otimes K_R$~\cite[Def.~1.15, Prop.~1.18, Thm.~2.1]{SM-Ogata2021},~\cite[Cor.~1.6]{SM-Matsui2013}), invariant under $\tau^n$ (with $n = 1$ under unit translation) and $\symGroup$, and $\kwDual$-symmetric on $\bondAlg$. By Theorem~\ref{thm:thm1_necessity}, these four properties are incompatible whenever $\polyG(0)\polyG'(0) = 1$, whereas degenerate gapped phases such as SSB phases and $\mathrm{PM}$--$\mathrm{SSB}$ coexistence remain allowed. Notation follows Sec.~\ref{sm:setup}, with symmetry patterns $g, h, k, l \in \symGroup$, translation $\tau$, reduced cluster polynomial $\polyG \in \Ftwo[\coordW]$, string endpoints $j_1 < j_2$, and unit-cell size $n \ge 1$.

\subsection{Establishing Self-Dual String Order Parameters and Reducing Repeated Factors via Shear}
\label{sec:step1_l1}
\label{sec:step2_shear}

\paragraph*{String operators, end charge, and half-chain symmetries.}
Let $\polyEta \in \Ftwo[x, x^{-1}]$ (Sec.~\ref{sec:coordinate_ring}) have extremal exponents $r_{\min} \le 0 \le r_{\max}$ with nonzero coefficients and span $s = r_{\max} - r_{\min} \ge 1$, with $\symGroup = \ker\etabar$ and $\symGroup^* = \ker\polyEta$ of order $2^s$ ($\symGroup^* = \symGroup$ when $\polyEta$ is palindromic). For $g \in \symGroup$, $h \in \symGroup^*$, and $j_1 < j_2$, the string operator is
\begin{equation}
    S^{[j_1,j_2]}_{g,h} = X(g \mathbf{1}_{[j_1,j_2]})\, Z\big(\polyEta(h \mathbf{1}_{[j_1,j_2]})\big) \in \bondAlg, \qquad g \in \symGroup = \ker\etabar, \quad h \in \symGroup^* = \ker \polyEta .
    \label{eq:dressed_string_def}
\end{equation}
Because $\polyEta h = 0$, the $Z$ factor $\prod_{j=j_1}^{j_2} O_j^{h_j}$ acts only within distance $s$ of $j_1$ and $j_2$. The left end $Z(\polyEta(h\mathbf{1}_{[0,\infty)}))$ carries $\beta_k$-charge $(-1)^{\casP(k,h)}$ with $\casP(k, h) = \langle k, \polyEta(h \mathbf{1}_{[0,\infty)}) \rangle$ ($k \in \symGroup$, $h \in \symGroup^*$), generalizing the cut pairing of Eq.~\eqref{eq:defect_pairing_def}. Shifting the cut from $0$ to $1$ changes $\casP$ by $h_0(\etabar * k)_0 = 0$, so $\casP$ is independent of the cut and obeys $\casP(\tau k, \tau h) = \casP(k, h)$. Adapting Step~4 of Lemma~\ref{lem:defect_pairing} with $s$ consecutive zeros (using the arbitrary-span bond-algebra characterization in Sec.~\ref{sec:bond_subalgebra}) establishes right nondegeneracy of $\casP$, which implies two-sided nondegeneracy because $\dim_{\Ftwo}\symGroup = \dim_{\Ftwo}\symGroup^* = s$.

The string-order set $\stringOrderSet$ of a state $\psi$ consists of all pairs $(g, h) \in \symGroup \times \symGroup^*$ for which there exist $r_0 \ge 0$, $\delta > 0$, and symmetric endpoint operators $D^{(L)}_{j_1} \in \bondAlg_{[j_1-r_0, j_1+r_0]}$ and $D^{(R)}_{j_2} \in \bondAlg_{[j_2-r_0, j_2+r_0]}$ of norm $\le 1$ obeying $|\psi(D^{(L)}_{j_1} S^{[j_1,j_2]}_{g,h} D^{(R)}_{j_2})| \ge \delta$ for all $j_2 - j_1 \ge r_0$~\cite{SM-denNijs1989,SM-Pollmann2012}. When $\psi$ is pure, $\symGroup$-invariant, and split at every cut ($\mathcal{H}_\psi = K_L \otimes K_R$), the GNS symmetry unitaries $U(g)$ factorize across $(j_0 - 1, j_0)$ as $U(g) = U^{(j_0)}_L(g) \otimes U^{(j_0)}_R(g)$ with $U^{(j_0)}_R(g) \in \pi_\psi(\fullAlg_{\ge j_0})''$~\cite[Thms.~1.2--1.3, Sec.~2.5]{SM-Ogata2021}, fixed up to phases and obeying
\begin{equation}
    U^{(j_0)}_R(g)\, U^{(j_0)}_R(k) = (-1)^{c_\psi(g,k)}\, U^{(j_0)}_R(k)\, U^{(j_0)}_R(g), \qquad c_\psi(g, k) \in \Ftwo .
    \label{eq:half_implementer}
\end{equation}

\begin{lemma}[Endpoint Selection Rule]
\label{lem:L1_summary}
Let $\polyEta$, $\symGroup = \ker\etabar$, $\symGroup^* = \ker\polyEta$, and $\casP$ be defined as in this subsection. Let $\psi$ be a pure state on $\fullAlg$ that is split at every cut and invariant under every $\beta_g$ for $g \in \symGroup$, as well as under $\tau^n$ for some $n \ge 1$. Then the following statements hold.
\begin{enumerate}
    \item \emph{Half-chain symmetries.} By Eq.~\eqref{eq:half_implementer}, $c_\psi$ is an $\Ftwo$-bilinear form on $\symGroup$ with $c_\psi(g, g) = 0$, so $c_\psi$ is symmetric. It does not depend on the cut $j_0$, and $c_\psi(\tau^n g, \tau^n k) = c_\psi(g, k)$.
    \item \emph{Selection rule.} There is a unique linear map $\projIndex\colon \symGroup \to \symGroup^*$ with $\casP(k, \projIndex g) = c_\psi(k, g)$ for all $k, g \in \symGroup$. It commutes with $\tau^n$, and
    \begin{equation}
        \stringOrderSet = \graphSet(\projIndex) = \big\{(g, \projIndex g) : g \in \symGroup\big\}.
        \label{eq:graph_M_def}
    \end{equation}
    For $(g, \projIndex g)$ the endpoint operators can be chosen so that $|\psi(D^{(L)}_{j_1} S^{[j_1,j_2]}_{g,\projIndex g} D^{(R)}_{j_2})| \ge 1/2$ for all $j_2 - j_1 \ge r_0$.
    \item \emph{Zero diagonal.} $\casP(g, \projIndex g) = c_\psi(g, g) = 0$ for every $g \in \symGroup$. In particular, when $\symGroup^* = \symGroup$, which holds in both palindromic cases of Theorem~\ref{thm:main}, the form $(k, g) \mapsto \casP(k, \projIndex g)$ on $\symGroup$ is alternating.
    \item \emph{Site-centered even span.} If $\polyEta = \polyG(\coordW)$ is site-centered of even span, so that $\symGroup^* = \symGroup$, then $\casP(k, \projIndex g) = \casP(\projIndex k, g)$ for all $g, k$. If moreover $\psi|_{\bondAlg} \circ \kwDual = \psi|_{\bondAlg}$, then $\projIndex^2 = \mathbf{1}$.
    \item \emph{Unit translation with $\polyG(0) = 1$.} If, in addition to (4), $\polyG(0) = 1$, $n = 1$, and $\psi|_{\bondAlg} \circ \kwDual = \psi|_{\bondAlg}$, then $\projIndex$ acts as multiplication by an element of $\ringB$,
    \begin{equation}
        \projIndex = u \in \ringB = \Ftwo[\coordW]/(\polyG(\coordW)), \qquad u^2 = 1.
        \label{eq:M_in_B}
    \end{equation}
\end{enumerate}
\end{lemma}

\begin{proof}
\emph{Step 1. Part~1 and signs $c_\psi$.} Suppressing $j_0$, the commutator $U_R(g)U_R(k)U_R(g)^*U_R(k)^* \in \pi_\psi(\fullAlg_{\ge j_0})''$ implements $\mathrm{id}$ on the factor and is thus a scalar. Since $U_R(g)^2$ implements $\beta_g^2 = \mathrm{id}$ and is also a scalar, this commutator scalar squares to $1$ and equals $(-1)^{c_\psi(g,k)}$. Bilinearity follows from $U_R(k+k') \propto U_R(k)U_R(k')$, and since $U_R(g)$ commutes with itself, $c_\psi(g, g) = 0$, which implies symmetry over $\Ftwo$.

\emph{Step 2. Cut independence and translation.} The operator $\pi_\psi(X_{j_0}^{g_{j_0}})^* U^{(j_0)}_R(g)$ implements $\beta_g$ on $j \ge j_0 + 1$ and is proportional to $U^{(j_0+1)}_R(g)$. Because $X_{j_0}^{g_{j_0}}$ commutes with all $U^{(j_0)}_R(k)$, the form $c_\psi$ is independent of the cut. With the GNS translation unitary $V_{\tau^n}$ satisfying $V_{\tau^n}\Omega_\psi = \Omega_\psi$~\cite[Thm.~1.2]{SM-Ogata2021}, we have $V_{\tau^n} U^{(j_0)}_R(g) V_{\tau^n}^* \propto U^{(j_0+n)}_R(\tau^n g)$, giving $c_\psi(\tau^n g, \tau^n k) = c_\psi(g, k)$.

\emph{Step 3. The map $\projIndex$.} Nondegeneracy of $\casP$ uniquely defines $\projIndex g \in \symGroup^*$ via $\casP(k, \projIndex g) = c_\psi(k, g)$, and translation invariance of $\casP$ and $c_\psi$ gives $\tau^n\projIndex = \projIndex \tau^n$.

\emph{Step 4. Splitting a string.} For $j_2 - j_1 \ge s$ and cut $j_1 + r_{\max} \le j_0 \le j_2 + 1 + r_{\min}$, the condition $\polyEta h = 0$ factorizes $S^{[j_1,j_2]}_{g,h} = A_{j_1}B_{j_2}$ with
\begin{equation*}
    A_{j_1} = X(g\mathbf{1}_{[j_1,j_0)})\,Z\big(\polyEta(h\mathbf{1}_{[j_1,\infty)})\big) \in \fullAlg_{<j_0}, \qquad
    B_{j_2} = X(g\mathbf{1}_{[j_0,j_2]})\,Z\big(\polyEta(h\mathbf{1}_{(-\infty,j_2]})\big) \in \fullAlg_{\ge j_0},
\end{equation*}
each carrying $\beta_k$-charge $(-1)^{\casP(k,h)}$, with $Z$-supports in $[j_1+r_{\min}, j_1+r_{\max})$ and $[j_2+1+r_{\min}, j_2+r_{\max}]$, respectively. The unitaries $W_L = U^{(j_0)}_L(g)^*\pi_\psi(A_{j_1})$ and $W_R = U^{(j_0)}_R(g)^*\pi_\psi(B_{j_2})$ satisfy the following four properties.
(i)~$W_R$ commutes with $\pi_\psi(\fullAlg_{<j_2+1+r_{\min}})$ and $W_L$ commutes with $\pi_\psi(\fullAlg_{\ge j_1+r_{\max}})$.
(ii)~Conjugation by $U^{(j_0)}_{R,L}(k)$ multiplies $W_{R,L}$ by $(-1)^{c_\psi(k,g) + \casP(k,h)}$.
(iii)~Up to phases, $W_{R,L}$ are independent of $j_0$, as in Step~2.
(iv)~For symmetric $D^{(L)}, D^{(R)} \in \bondAlg$, $\psi(D^{(L)} S^{[j_1,j_2]}_{g,h} D^{(R)}) = e^{i\vartheta}\langle W_L^*\pi_\psi(D^{(L)})^*\Omega_\psi,\, W_R\pi_\psi(D^{(R)})\Omega_\psi\rangle$, since $U_L(g)U_R(g) \propto U(g)$ commutes with $\pi_\psi(D^{(L)})$ and fixes $\Omega_\psi$.

\emph{Step 5. Inclusion $(g, \projIndex g) \in \stringOrderSet$.} For $h = \projIndex g$, the split property identifies the commutant of the left half-chain algebra with the right half-chain algebra~\cite[Prop.~1.18]{SM-Ogata2021}, so properties~(i)--(ii) imply that $W_R$ lies in the $\symGroup$-invariant part of $\pi_\psi(\fullAlg_{\ge j_2+1+r_{\min}})''$, namely $\pi_\psi(\bondAlg_{\ge j_2+1+r_{\min}})''$, and analogously $W_L \in \pi_\psi(\bondAlg_{< j_1+r_{\max}})''$. By Kaplansky density (which provides strong-operator approximation by local operators within the unit ball), there exist symmetric local operators $D^{(R)}_{j_2} \in \bondAlg_{\ge j_2+1+r_{\min}}$ and $D^{(L)}_{j_1} \in \bondAlg_{< j_1+r_{\max}}$ with $\|D^{(R)}_{j_2}\|, \|D^{(L)}_{j_1}\| \le 1$ such that $\pi_\psi(D^{(R)}_{j_2})\Omega_\psi$ approximates $W_R^*\Omega_\psi$ and $\pi_\psi(D^{(L)}_{j_1})^*\Omega_\psi$ approximates $W_L\Omega_\psi$, each within $1/8$, giving $|\psi(D^{(L)}_{j_1} S^{[j_1,j_2]}_{g,h} D^{(R)}_{j_2})| \ge 1 - 1/4 - 1/64 > 1/2$ by~(iv). Choosing $N_{\mathrm{blk}} = \mathrm{lcm}(n, N)$ where $\tau^N = \mathbf{1}$ on $\symGroup, \symGroup^*$ and translating endpoint operators from $N_{\mathrm{blk}}$ residue classes gives a uniform $r_0$.

\emph{Step 6. No other pair.} If $(g, h) \in \stringOrderSet$, fix $j_1, j_0$ and let $j_2 \to \infty$. Because the operators $Y_{j_2} = W_R(j_2)\pi_\psi(D^{(R)}_{j_2})$ are uniformly bounded ($\|Y_{j_2}\| \le 1$), weak-operator compactness of bounded balls guarantees the existence of weak limit points. By~(i), any weak limit point of $Y_{j_2}$ commutes with $\pi_\psi(\fullAlg)$ and is a scalar $c_0$ by purity. By~(ii), conjugation by $U^{(j_0)}_R(k)$ multiplies $c_0$ by $\varphi(k) = (-1)^{c_\psi(k,g) + \casP(k,h)}$. If $\varphi(k) = -1$ for some $k$, then $0$ is the unique weak limit point of $Y_{j_2}$, forcing $Y_{j_2} \to 0$ weakly and hence $\psi(D^{(L)}_{j_1}S^{[j_1,j_2]}_{g,h}D^{(R)}_{j_2}) \to 0$ by~(iv), which contradicts the lower bound $|\psi(D^{(L)}_{j_1}S^{[j_1,j_2]}_{g,h}D^{(R)}_{j_2})| \ge \delta$. Hence $h = \projIndex g$, proving Eq.~\eqref{eq:graph_M_def}.

\emph{Step 7. Part~3.} $\casP(g, \projIndex g) = c_\psi(g, g) = 0$ by part~1.

\emph{Step 8. Part~4.} Symmetry of $c_\psi$ and $\casP$ gives $\casP(k, \projIndex g) = c_\psi(k, g) = c_\psi(g, k) = \casP(\projIndex k, g)$. By Eq.~\eqref{eq:phi_generators}, $\kwDual(S^{[j_1,j_2]}_{g,h}) = \pm S^{[j_1,j_2]}_{h,g}$ and $\kwDual$ maps local endpoint operators of bounded support to local endpoint operators of bounded support, so self-duality implies $(g, \projIndex g) \in \stringOrderSet \Rightarrow (\projIndex g, g) \in \stringOrderSet$, and therefore $\projIndex^2 = \mathbf{1}$.

\emph{Step 9. Part~5.} Let $h^\star \in \symGroup$ vanish on $[0, 2m-1)$ with $h^\star_{2m-1} = 1$. Within the window $[0, 2m-1]$, the shifted pattern $(\tau^{-i}h^\star)_j = h^\star_{j+i}$ ($0 \le i < 2m$) has its leftmost nonzero entry at site $2m - 1 - i$. Because these leading positions are all distinct, $\{\tau^{-i}h^\star\}_{i=0}^{2m-1}$ forms a basis of $\symGroup \cong \Ftwo^{2m}$, so every $\tau$-commuting map $\projIndex$ is a polynomial $p(\tau)$. Using $\tau^2 = \coordW\tau + \mathbf{1}$ with $\coordW = \tau + \tau^{-1}$ from Eq.~\eqref{eq:reciprocal_E}, every $p(\tau)$ reduces uniquely to $a(\coordW) + b(\coordW)\tau$ with $a, b \in \ringB$, matching the $|\symGroup| = 2^{2m}$ pairs. Writing $T^\dagger$ for the $\casP$-adjoint defined by $\casP(k, Tg) = \casP(T^\dagger k, g)$, translation invariance of $\casP$ (Lemma~\ref{lem:defect_pairing}) gives $\tau^\dagger = \tau^{-1} = \coordW + \tau$, so $[a(\coordW) + b(\coordW)\tau]^\dagger = [a(\coordW) + \coordW b(\coordW)] + b(\coordW)\tau$. Self-adjointness of $\projIndex$ gives $\coordW b(\coordW) = 0$ in $\ringB$. Since $\polyG(0) = 1$, the element $\coordW$ is invertible in $\ringB$, which implies $b = 0$ and $\projIndex = a(\coordW) =: u$ with $u^2 = 1$.
\end{proof}

In particular, by Lemma~\ref{lem:L1_summary}, no pure, split, $\tau^n$-invariant (for some $n \ge 1$) state in the trivial $\symGroup$-symmetric paramagnetic phase can be $\kwDual$-symmetric for any cluster with $s \ge 1$. Every such state has trivial $H^2(\symGroup, U(1))$ projective cocycle class and therefore $c_\psi = 0$, which implies $\projIndex = 0$ and contradicts the invertibility of $\projIndex$ required by $\kwDual$ self-duality [Lemma~\ref{lem:L1_summary}(4), with $\projIndex\tau^k\projIndex = \tau^k$ likewise forcing invertibility of $\projIndex$ under shifted even-span $\kwDual_k$, and analogously under $\kwDual_k$ and $\kwDual_{R,k}$ in Sec.~\ref{sec:odd_span_proof}].

Writing $u = 1 + \epsilon$ in $\ringB$ gives $\epsilon^2 = 0$. When $\polyG$ is square-free, $\ringB$ is a product of fields by Lemma~\ref{lem:primary_decomp}~\cite{SM-Lang2002}, which implies $\epsilon = 0$ and $u = 1$. When $\polyG$ has repeated factors $f_i^{e_i}$ with $e_i \ge 2$, nontrivial involutions $u \ne 1$ exist.

\paragraph*{Edge degeneracy and entanglement multiplets.}
Let $\psi$ be a $\kwDual$-symmetric state as in Lemma~\ref{lem:L1_summary}(4). Because $\casP$ is nondegenerate (Lemma~\ref{lem:defect_pairing}) and $\projIndex^2 = \mathbf{1}$, the form $c_\psi$ is nondegenerate, so $\symGroup \cong \Ftwo^{2m}$ admits a symplectic basis $\{e_a, f_a\}_{a=1}^m$ with $c_\psi(e_a, f_b) = \delta_{ab}$ and $c_\psi(e_a, e_b) = c_\psi(f_a, f_b) = 0$. Up to phases, $U_R(e_a)$ and $U_R(f_a)$ act as the Pauli $X$ and $Z$ operators of $m$ qubits, whose irreducible representations have dimension $2^m$. Because $U_R(g)$ commutes with the half-chain reduced density matrix, every entanglement level has multiplicity divisible by $2^m$~\cite{SM-Pollmann2010}, and after blocking $N$ sites into a unit cell (where $N$ is the period of $\symGroup$), an open-chain edge carries the same projective representation~\cite{SM-ChenGuWen2011} and is at least $2^m$-fold degenerate (eightfold for $\ell = 7$ with $m = 3$).

\begin{corollary}[Split Property and String-Order Set of SPT States]
\label{cor:witness_string_order}
For a site-centered even-span cluster, let $\psi$ be the state of Proposition~\ref{prop:witness_state}, or more generally any pure, $\symGroup$- and $\tau^n$-invariant state on $\fullAlg$ whose reduced density matrices $\rho_I$ on finite intervals $I$ have uniformly bounded rank and that exhibits nonzero long-range diagonal string order parameters, meaning $(g, g) \in \stringOrderSet$ for the string operators $S^{[j_1,j_2]}_{g,g}$ for every $g \in \symGroup$. Then $\psi$ satisfies the split property across every cut and obeys $\stringOrderSet = \graphSet(\mathbf{1})$.
\end{corollary}

\begin{proof}
A uniform bound $\operatorname{rank}\rho_I \le K$ on reduced density matrices over finite intervals bounds the entanglement entropy of every interval by $\log K$, so $\psi$ satisfies the split property across every cut~\cite[Thm.~1.5]{SM-Matsui2013}. For the state of Proposition~\ref{prop:witness_state}, this rank bound holds by Lemma~\ref{lem:schmidt_bound}, while purity and nonzero long-range diagonal string order parameters for every $g \in \symGroup$ hold by Lemma~\ref{lem:witness_purity}, so $(g, g) \in \stringOrderSet$ for all $g \in \symGroup$. By Lemma~\ref{lem:L1_summary}(1)--(2), $\stringOrderSet = \graphSet(\projIndex)$ for a single linear map $\projIndex\colon \symGroup \to \symGroup$. Because $(g, g) \in \stringOrderSet$ for every $g \in \symGroup$, we obtain $\projIndex = \mathbf{1}$ and $\stringOrderSet = \graphSet(\mathbf{1})$.
\end{proof}

\paragraph*{KT transformation adapted to $u$ and shear reduction.}
When $\polyG$ has repeated factors with $\polyG(0) = 1$ and $\projIndex = u \ne 1$ obeys $u^2 = 1$ in $\ringB$, the unmodified transformation $\ktMap$ need not cancel the bulk $X$-string in $S_{g, ug}$. Representing $u$ by $\tilde{u} \in \Ftwo[\coordW]$ with $\deg_\coordW \tilde{u} < m$, we construct an adapted transformation $\ktMap_u$ and auxiliary circuit $\alpha_u$ restoring endpoint localization (Proposition~\ref{prop:theta_u}) and conjugate its symplectic label matrix $M_u$ to shear normal form preserving $\polyG'(0)$ (Proposition~\ref{prop:shear_reduction}).

\begin{proposition}[Isomorphism and Clifford Lift Adapted to Class $u$]
\label{prop:theta_u}
Assume $\polyG(0) = 1$ and $u^2 = 1$ in $\ringB$, and let $\tilde{u} \in \Ftwo[\coordW]$ be the representative of $u$ with $\deg_{\coordW}\tilde{u} < m = \deg_{\coordW}\polyG$. Set $K = \tilde{u}\polyEta$, with constant term $K_0 = [x^0]K$, and $\kappa = (\tilde{u}^2 + 1)/\polyG \in \Ftwo[\coordW]$. Matching Eq.~\eqref{eq:theta_mu_def} at $\mu = \tilde{u}$, define
\begin{equation}
    \overline{\zeta^{(\tilde{u})}(r)} = i^{-K_0 |r|} (-1)^{\sum_{k<l} K_{l-k} r_k r_l}, \qquad \ktMap_u\big[X(a)Z(\polyEta r)\big] = \overline{\zeta^{(\tilde{u})}(r)}\, X'(a + \tilde{u}r)\, Z'(\polyEta r),
    \label{eq:theta_u_def}
\end{equation}
with $|r| = \sum_j r_j$. Then $\ktMap_u\colon \bondAlg \to \bondAlg'$ is a translation-equivariant $*$-isomorphism that preserves every interval and the half-chain, satisfying $\ktMap_u(\bondAlg_I) = \bondAlg'_I$ and $\ktMap_u(\bondAlg_{\ge 0}) = \bondAlg'_{\ge 0}$. Moreover there is a translation-invariant, finite-depth Clifford circuit $\alpha_u \in \operatorname{Aut}(\fullAlg')$ such that
\begin{equation}
    \alpha_u|_{\bondAlg'} = \ktMap_u \circ \kwDual \circ \ktMap_u^{-1}, \qquad \alpha_u^2 = \mathrm{id}_{\fullAlg'}, \qquad \alpha_u \beta'_h \alpha_u^{-1} = \beta'_{uh} \quad (\forall\, h \in \symGroup).
    \label{eq:alpha_u_props}
\end{equation}
\end{proposition}

For $u = 1$, $\ktMap_1 = \ktMap$ (Lemma~\ref{lem:theta_iso}) and $\alpha_1 = \tilde{\alpha}$ (Proposition~\ref{prop:clifford_intertwine}).

\begin{proof}
\emph{Steps 1--2. $*$-isomorphism and locality.} Comparing with Eq.~\eqref{eq:theta_mu_def}, $\ktMap_u = \ktMap_\mu$ at $\mu = \tilde{u}$ is a translation-equivariant $*$-isomorphism by Proposition~\ref{prop:mixed_xz_reduction}(3b). Because $\deg_\coordW \tilde{u} \le m - 1$, the inclusion $\supp(r) \subset [j_1 + m, j_2 - m]$ implies $\supp(\tilde{u}r) \subset [j_1 + 1, j_2 - 1] \subset [j_1, j_2]$, and the same holds on $[0, \infty)$. Both $\ktMap_u$ and $\ktMap_u^{-1}$ therefore preserve $\bondAlg_I$ and $\bondAlg_{\ge 0}$.

\emph{Steps 3--4. Label matrix and Clifford lift.} Evaluating $\ktMap_u \circ \kwDual \circ \ktMap_u^{-1}$ on $X'(b)Z'(\polyEta r)$ and using $r + \tilde{u}^2 r = \kappa\polyG r$ gives the Pauli label action
\begin{equation}
    M_u = \begin{pmatrix} \tilde{u} & \kappa \\ \polyG & \tilde{u} \end{pmatrix} \in \SLtwo(\Ftwo[\coordW]), \qquad \det M_u = \tilde{u}^2 + \kappa\polyG = 1, \qquad M_u^2 = \mathbf{1}_2.
    \label{eq:Gamma_u_def}
\end{equation}
By the Euclidean shear decomposition into finite-depth Clifford layers proved in Proposition~\ref{prop:mixed_xz_reduction}(2), $M_u$ is realized by a translation-invariant finite-depth Clifford circuit $\alpha_u^{(0)} \in \operatorname{Aut}(\fullAlg')$.

\emph{Steps 5--7. Signs, involution, and symmetry action.} On $\bondAlg'$, $\alpha_u^{(0)}$ and $\ktMap_u \circ \kwDual \circ \ktMap_u^{-1}$ differ by a multiplicative, translation-invariant sign $(-1)^{e_X|b| + e_Z|r|}$ preserving Hermiticity. Since $|\polyEta r| \equiv |r|$ by Lemma~\ref{lem:psi1_identities}(2), setting $\alpha_u := \alpha_u^{(0)} \circ \Ad(\prod_j X'^{\,e_Z}_j Z'^{\,e_X}_j)$ matches $\ktMap_u \circ \kwDual \circ \ktMap_u^{-1}$ on $\bondAlg'$. Since $M_u^2 = \mathbf{1}_2$, $\alpha_u^2$ acts on $(X'_j, Z'_j)$ by uniform signs $((-1)^p, (-1)^q)$. Evaluating $\alpha_u^2|_{\bondAlg'} = \mathrm{id}$ on $X'_0$ and on the cluster $Z'(\polyEta)$ acting on an odd number of sites implies $p = q = 0$, so $\alpha_u^2 = \mathrm{id}_{\fullAlg'}$. Finally, $M_u\binom{h}{0} = \binom{\tilde{u}h}{\polyEta h} = \binom{uh}{0}$ gives $\alpha_u\beta'_h\alpha_u^{-1} = \beta'_{uh}$.
\end{proof}

\begin{proposition}[Symplectic Shear Reduction]
\label{prop:shear_reduction}
Assume $\polyG(0) = 1$ and $u^2 = 1$ in $\ringB$ with $\deg_{\coordW}\tilde{u} < m$. Set $\gamma = \gcd(1 + \tilde{u}, \polyG)$ in $\Ftwo[\coordW]$, with $\gamma = \polyG$ when $\tilde{u} = 1$, and define $\hat{\polyG} = \gamma^2/\polyG$. Then the following statements hold.
\begin{enumerate}
    \item $\hat{\polyG}(\coordW)$ is a polynomial in $\Ftwo[\coordW]$.
    \item With the column $\mathbf{p} = (p_1, p_2)^{\mathsf T} = \big[(1+\tilde{u})/\gamma,\ \polyG/\gamma\big]^{\mathsf T}$, whose entries are coprime,
    \begin{equation}
        \hat{\polyG}\, \mathbf{p}\, (p_2, p_1) = \begin{pmatrix} 1 + \tilde{u} & (1+\tilde{u})^2/\polyG \\ \polyG & 1 + \tilde{u} \end{pmatrix} = M_u - \mathbf{1}_2.
        \label{eq:Gamma_u_factorization}
    \end{equation}
    \item There is $V = [\mathbf{p}, \mathbf{q}] \in \SLtwo(\Ftwo[\coordW])$ with
    \begin{equation}
        V^{-1} M_u V = \begin{pmatrix} 1 & \hat{\polyG} \\ 0 & 1 \end{pmatrix}.
        \label{eq:shear_normal_form}
    \end{equation}
    \item $\hat{\polyG}(0) = 1$ and $\hat{\polyG}'(0) = \polyG'(0)$ in $\Ftwo$.
\end{enumerate}
\end{proposition}

\begin{proof}
\emph{(1)} When $\tilde{u} = 1$, we have $\gamma = \polyG$ and $\hat{\polyG} = \polyG \in \Ftwo[\coordW]$. Otherwise $1 + \tilde{u} \ne 0$. Letting $v_f(P)$ denote the multiplicity with which an irreducible polynomial $f \in \Ftwo[\coordW]$ divides $P$, the relation $\polyG \mid (1 + \tilde{u})^2$ gives $2v_f(1 + \tilde{u}) \ge v_f(\polyG)$ for every irreducible $f$, hence $v_f(\gamma^2) = 2\min[v_f(1+\tilde{u}), v_f(\polyG)] \ge v_f(\polyG)$ and $\polyG \mid \gamma^2$.

\emph{(2)} Expanding $\hat{\polyG}\mathbf{p}(p_2, p_1)$ gives $\big(\begin{smallmatrix} 1+\tilde{u} & \kappa \\ \polyG & 1+\tilde{u}\end{smallmatrix}\big) = M_u - \mathbf{1}_2$ over $\Ftwo$, and $\gcd(p_1, p_2) = 1$ by definition of $\gamma$.

\emph{(3)} By B\'ezout's identity, there exists $\mathbf{q} = (q_1, q_2)^{\mathsf T}$ with $p_1 q_2 + p_2 q_1 = 1$, so that $\det V = 1$. By Eq.~\eqref{eq:Gamma_u_factorization}, $(M_u - \mathbf{1}_2)\mathbf{p} = 0$ and $(M_u - \mathbf{1}_2)\mathbf{q} = \hat{\polyG}\mathbf{p}$, giving Eq.~\eqref{eq:shear_normal_form}.

\emph{(4)} Since $\gamma \mid \polyG$ and $\polyG(0) = 1$, we have $\gamma(0) = 1$ and $\hat{\polyG}(0) = 1$. Differentiating $\polyG\hat{\polyG} = \gamma^2$ over $\Ftwo$ gives $\polyG'\hat{\polyG} + \polyG\hat{\polyG}' = (\gamma^2)' = 0$, and evaluating at $\coordW = 0$ gives $\hat{\polyG}'(0) = \polyG'(0)$.
\end{proof}

\subsection{Computing the Anomaly Index}
\label{sec:step3_levin_gu}
\label{sec:step4_readings}

\paragraph*{Half-chain factorization of a circuit and the anomaly index.}
Let $\alpha = \Ad(F_D \cdots F_1)$ be a finite-depth circuit of finite-range gates. Splitting each layer into gates $C_i$ that cross the cut between $-1$ and $0$ and gates $R_i = R_i^L \otimes R_i^R$ supported on a single half-chain, and commuting $C_i$ to the left via $R_i C_{i-1} R_i^*$, gives a factorization
\begin{equation*}
    \alpha = \Ad(v) \circ (\alpha_L \otimes \alpha_R),
\end{equation*}
where $v$ is a unitary localized near the cut and $\alpha_R$ retains only gates supported on $j \ge 0$.

If $\alpha^2 = \mathrm{id}$, then $\alpha_{\mathrm{split}} = \alpha_L \otimes \alpha_R$ obeys $\alpha_{\mathrm{split}}^2 = \Ad([v\alpha_{\mathrm{split}}(v)]^*)$. Because $\alpha_{\mathrm{split}}^2$ preserves each half-chain and $[v\alpha_{\mathrm{split}}(v)]^*$ is finite-range, it factors as $u_L \otimes u_R$ up to a phase, giving $\alpha_R^2 = \Ad(V_R)$ for a local unitary $V_R = u_R$ near the cut on the right. Comparing $\alpha_R^3 = \Ad(\alpha_R(V_R))\circ\alpha_R = \Ad(V_R)\circ\alpha_R$ implies $\alpha_R(V_R) = \lambda(\alpha_R) V_R$ with $\lambda(\alpha_R) \in \{+1, -1\}$, which is independent of the phase of $V_R$ since $\alpha_R^2(V_R) = V_R = \lambda^2 V_R$, so that
\begin{equation}
    \alpha_R^2 = \Ad(V_R), \qquad \alpha_R(V_R) = \lambda(\alpha_R)\, V_R, \qquad \lambda(\alpha_R) \in \{+1, -1\}.
    \label{eq:levin_gu_def}
\end{equation}
This anomaly index $\lambda(\alpha_R)$ characterizes the 1D boundary $\Z_2$ 't~Hooft anomaly of the nontrivial 2D $\Z_2$ SPT phase~\cite{SM-Chen2011,SM-Levin2012} and equals the normalized $H^3(\Z_2, U(1))$ cocycle $\omega_3(\mathfrak{g}, \mathfrak{g}, \mathfrak{g}) \in \{\pm 1\}$~\cite[Eqs.~(3)--(5)]{SM-ElseNayak2014},~\cite{SM-KapustinSopenko2025}, with $\lambda = +1$ for on-site symmetries ($V_R = \mathbf{1}$) and $\lambda = -1$ for anomalous boundary symmetries.

\begin{lemma}[Index Invariance under Translation-Invariant Finite-Depth Clifford Conjugation]
\label{lem:index_invariance}
Let $\alpha$ be a finite-depth circuit with $\alpha^2 = \mathrm{id}$. Its anomaly index $\lambda(\alpha_R)$ does not depend on the choice of the factorization $\alpha = \Ad(v)(\alpha_L \otimes \alpha_R)$, nor on the position of the cut, and it is unchanged if $\alpha$ is replaced by $C\alpha C^{-1}$ for any finite-depth circuit $C$. Consequently, if $C_V$ is a translation-invariant Clifford circuit realizing the label action $V$ of Proposition~\ref{prop:shear_reduction}, which exists by Proposition~\ref{prop:mixed_xz_reduction}(2), then $\lambda(\alpha_{u,R}) = \lambda(\alpha_{\hat{\polyG},R})$, where $\alpha_{\hat{\polyG}} = \Ad(\prod_k X'_k\, Q_{\hat{\polyG}})$ is the auxiliary circuit $\tilde{\alpha}$ of Proposition~\ref{prop:clifford_intertwine} built from the polynomial $\hat{\polyG}(\coordW)$ adapted to $u$ (with empty distance set $\mathcal{D} = \emptyset$ and $Q_1 = \prod_k S'_k$ in the degenerate case $\hat{\polyG} = 1$).
\end{lemma}

\begin{proof}
\emph{(a)--(c) Invariance of $\lambda$ (cf.\ Refs.~\cite{SM-KapustinSopenko2025} and~\cite[Eqs.~(3)--(5) and App.~B]{SM-ElseNayak2014}).} For~(a), any other factorization $\Ad(v')(\alpha'_L \otimes \alpha'_R)$ satisfies $\alpha'_R = \Ad(u_{\mathrm{cut}})\alpha_R$ with $u_{\mathrm{cut}}$ local near the cut via $v'^*v \propto u_L \otimes u_{\mathrm{cut}}$, giving $V'_R = u_{\mathrm{cut}}\alpha_R(u_{\mathrm{cut}})V_R$ and $\alpha'_R(V'_R) = u_{\mathrm{cut}}\alpha_R(u_{\mathrm{cut}})V_R u_{\mathrm{cut}} V_R^* \lambda V_R u_{\mathrm{cut}}^* = \lambda V'_R$. For~(b), shifting the cut from $(-1, 0)$ to $(0, 1)$ factors $\alpha_R = \Ad(u_{\mathrm{cut}})(\alpha_0^{\mathrm{site}} \otimes \alpha''_R)$ with $\alpha_0^{\mathrm{site}} = \Ad(u_0)$ acting on site $0$, so $\alpha_R = \Ad(u_{\mathrm{cut}} u_0)(\mathrm{id}_0 \otimes \alpha''_R)$ and part~(a) gives $\lambda(\alpha_R) = \lambda(\alpha''_R)$. For~(c), factoring $C = \Ad(u_C)(C_L \otimes C_R)$ gives $(C\alpha C^{-1})_R = C_R \alpha_R C_R^{-1}$, which maps $V_R \mapsto C_R(V_R)$ with unchanged $\lambda$.

\emph{(d) Reduction to $\alpha_{\hat{\polyG}}$.} By Eq.~\eqref{eq:shear_normal_form}, $C_V^{-1}\alpha_u C_V$ has upper triangular shear label action $\mathsf{U}(\hat{\polyG})$ in the notation of Proposition~\ref{prop:mixed_xz_reduction}(2), so conjugating it by global Hadamard gives a circuit $\check{\alpha}$ with lower triangular shear label action $\mathsf{L}(\hat{\polyG})$, matching $\alpha_{\hat{\polyG}}$. Hence $\check{\alpha} = \alpha_{\hat{\polyG}} \circ \Ad(P)$ with $P = \prod_j X'^{\,e_1}_j Z'^{\,e_2}_j$ for $e_1, e_2 \in \Ftwo$. Here $\check{\alpha}$ is an involution because it is conjugate to the involution $\alpha_u$ (Proposition~\ref{prop:theta_u}), while $\alpha_{\hat{\polyG}}$ is an involution by Proposition~\ref{prop:clifford_intertwine}(2) because $\hat{\polyG}(0) = 1$ (and directly $\alpha_1 = \Ad(\prod_k X'_k S'_k)$ when $\hat{\polyG} = 1$). Since $\check{\alpha}^2 = \Ad(\alpha_{\hat{\polyG}}(P)P)$ and $\mathsf{L}(\hat{\polyG})$ maps $(e_1\mathbf{1}, e_2\mathbf{1}) \mapsto (e_1\mathbf{1}, [e_2 + e_1]\mathbf{1})$, where we use $\hat{\polyG}(0) = 1$, the map $\check{\alpha}^2$ multiplies $X'(b)Z'(c)$ by $(-1)^{e_1|b|}$, which implies $e_1 = 0$. Conjugating $\check{\alpha} = \alpha_{\hat{\polyG}} \circ \Ad(\prod_j Z'^{\,e_2}_j)$ by $\Ad(W_X)$, where $W_X = \prod_j X'^{\,e_2}_j$, differs from $\alpha_{\hat{\polyG}}$ on any Pauli product $(b, c)$ by the sign $(-1)^{e_2(|c| + |b| + |c + \hat{\polyG}b|)} = 1$, since $|\hat{\polyG}b| \equiv |b|$, giving $\Ad(W_X)\,\check{\alpha}\,\Ad(W_X)^{-1} = \alpha_{\hat{\polyG}}$. By~(c), $\lambda(\alpha_{u,R}) = \lambda(\alpha_{\hat{\polyG},R})$.
\end{proof}

We now assume $\polyG(0) = 1$ and evaluate the anomaly index of $\tilde{\alpha}$ from Eq.~\eqref{eq:alpha_qca_def} together with its symmetry-twisted lifts $\alpha_h := \tilde{\alpha} \circ \beta'_h = \Ad[X'(z) Q]$ for $h \in \symGroup$ and $z := \mathbf{1} + h$, where the last equality uses $QX'(h)Q^* \propto X'(h)Z'(\polyEta h) = X'(h)$ from Eq.~\eqref{eq:alpha_action}.

\begin{proposition}[Closed Form of the Anomaly Exponent]
\label{prop:indicator_form}
Given $h \in \symGroup$, set $z = \mathbf{1} + h$, so that $\alpha_h = \tilde{\alpha} \circ \beta'_h = \Ad[X'(z)Q]$. Cut it between sites $-1$ and $0$, with right part $\alpha_{h,R} = \Ad[X'(z\mathbf{1}_{\ge 0}) Q_{\ge 0}]$, where $Q_{\ge 0} = \prod_{k\ge 0} S'_k \prod_{d \in \mathcal{D}} \prod_{k\ge 0} \mathrm{CZ}_{k,k+d}$ and $\mathcal{D}$ is the distance set from Eq.~\eqref{eq:reciprocal_E}. Then the following relations hold.
\begin{enumerate}
    \item $\alpha_{h,R}^2 = \Ad(Z'(v))$, where $v_k = 1 + \sum_{l=0}^{k+m} \eta_{l-k} z_l \pmod 2$ for $0 \le k < m$ and $v_k = 0$ for $k \ge m$.
    \item $\lambda(\alpha_{h,R}) = (-1)^{f(h)}$, with
    \begin{equation}
        f(h) = \sum_{k=0}^{m-1} z_k \Big(1 + \sum_{l=0}^{k+m} \eta_{l-k} z_l\Big) \pmod 2, \qquad z = \mathbf{1} + h.
        \label{eq:indicator_closed_form}
    \end{equation}
\end{enumerate}
\end{proposition}

\begin{proof}
Splitting the diagonal gates as $Q = Q_{<0} Q_{\mathrm{cut}} Q_{\ge 0}$ establishes the factorization $X'(z)Q = \big[X'(z)Q_{\mathrm{cut}}X'(z)^*\big]\,\allowbreak \big[X'(z\mathbf{1}_{<0})Q_{<0}\big]\,\allowbreak \big[X'(z\mathbf{1}_{\ge 0})Q_{\ge 0}\big]$. For $k \ge 0$, we have $\Ad(Q_{\ge 0})(X'_k) = i X'_k Z'(\eta_R e_k)$, where $(\eta_R e_k)_l = \eta_{l-k}$ for $l \ge 0$ and $0$ for $l < 0$, so
\begin{equation*}
    \alpha_{h,R}(X'_k) = i(-1)^{(\eta_R z)_k}\,X'_k Z'(\eta_R e_k), \qquad \alpha_{h,R}(Z'_k) = (-1)^{z_k} Z'_k, \qquad (\eta_R z)_k = \sum_{l \ge 0}\eta_{l-k} z_l .
\end{equation*}
Applying $\alpha_{h,R}$ twice gives $\alpha_{h,R}^2(X'_k) = (-1)^{1 + (\eta_R z)_k} X'_k$ and $\alpha_{h,R}^2(Z'_k) = Z'_k$, that is, $\alpha_{h,R}^2 = \Ad(Z'(v))$ with $v_k = 1 + (\eta_R z)_k$. For $k \ge m$, $(\eta_R z)_k = (\polyEta * (\mathbf{1} + h))_k = \polyG(0) + 0 = 1$, so $v_k = 0$ for $k \ge m$, and for $0 \le k < m$ the sum truncates to $l \le k + m$. Finally, $\alpha_{h,R}(Z'(v)) = \prod_{k < m} (-1)^{z_k v_k} Z'(v)$, giving Eq.~\eqref{eq:indicator_closed_form}.
\end{proof}

\begin{proposition}[Anomaly Exponent and Index Formula]
\label{prop:anomaly_index}
Let $\polyEta(x) = \polyG(\coordW)$ be site-centered and palindromic with $\polyG(0) = 1$, distance set $\mathcal{D}$, and $N_{\mathrm{odd}} = \#\{d \in \mathcal{D} : d \text{ odd}\}$. Then the following relations hold.
\begin{enumerate}
    \item The anomaly exponent $f\colon \symGroup \to \Ftwo$ of Eq.~\eqref{eq:indicator_closed_form} satisfies $f(h) = f(0) + \qT(h)$ for all $h \in \symGroup$, where $\qT$ is the unique translation-invariant quadratic refinement of $\casP$ (Lemma~\ref{lem:refinement_unique}).
    \item In $\Ftwo$,
    \begin{equation}
        f(0) \equiv \sum_{d \in \mathcal{D}} d \equiv N_{\mathrm{odd}} \equiv \polyG'(0) \pmod 2.
        \label{eq:f0_equals_gprime}
    \end{equation}
    \item For every involution $u \in \ringB$ with $u^2 = 1$, the anomaly index of the adapted auxiliary circuit $\alpha_u$ (Proposition~\ref{prop:theta_u}) is
    \begin{equation}
        \lambda(\alpha_{u,R}) = \lambda(\alpha_{\hat{\polyG},R}) = (-1)^{\hat{\polyG}'(0)} = (-1)^{\polyG'(0)} = (-1)^{N_{\mathrm{odd}}}.
        \label{eq:class_adapted_index}
    \end{equation}
\end{enumerate}
\end{proposition}

\begin{proof}
\emph{(1)} Set $q(h) := f(h) + f(0)$ in $\Ftwo$. In $D(h, h') := q(h + h') + q(h) + q(h') = f(h + h') + f(h) + f(h') + f(0)$, constant and linear terms in $h$ and $h'$ cancel, leaving
\begin{equation*}
    D(h, h') = \sum_{0 \le k < m}\Big(h_k\sum_{l \ge 0}\eta_{l-k}h'_l + h'_k\sum_{l \ge 0}\eta_{l-k}h_l\Big) = \sum_{k \ge 0}\sum_{l < 0}\eta_{k-l}(h_k h'_l + h'_k h_l) = \casP(h, h'),
\end{equation*}
where we used $\polyEta h = \polyEta h' = 0$ to replace $\sum_{l \ge 0}$ by $\sum_{l < 0}$, noted that terms with $k \ge m$ vanish, and applied Eq.~\eqref{eq:defect_pairing_def}. Because $\alpha_{\tau h} = \tau'\alpha_h\tau'^{-1}$, translating a factorization of $\alpha_h$ at $(-2, -1)$ yields one for $\alpha_{\tau h}$ at $(-1, 0)$, so $f(\tau h) = f(h)$ by Lemma~\ref{lem:index_invariance}. Thus $q$ is a translation-invariant quadratic refinement of $\casP$, so $q = \qT$ by Lemma~\ref{lem:refinement_unique}.

\emph{(2)} Setting $h = 0$ gives $z = \mathbf{1}$ in Eq.~\eqref{eq:indicator_closed_form}. Because $\eta_0 = \polyG(0) = 1$, the diagonal terms $l = k$ cancel the leading $1$, and off-diagonal pairs with $0 \le k, l < m$ cancel because $\eta_{l-k} = \eta_{k-l}$. Writing the remaining indices $m \le l \le k + m$ as $l = m + j$ ($0 \le j \le k$) and grouping by $d = m + j - k \in \{1, \dots, m\}$, each $d$ occurs for the $d$ indices $j = 0, \dots, d - 1$, giving $f(0) \equiv \sum_{k=0}^{m-1}\sum_{j=0}^{k}\eta_{m+j-k} = \sum_{d=1}^{m} d\,\eta_d = \sum_{d \in \mathcal{D}} d \equiv N_{\mathrm{odd}} \pmod 2$. Together with $\polyG'(0) \equiv N_{\mathrm{odd}} \pmod 2$ proved after Eq.~\eqref{eq:dickson_recursion} in Sec.~\ref{sec:coordinate_ring}, this gives Eq.~\eqref{eq:f0_equals_gprime}.

\emph{(3)} By Lemma~\ref{lem:index_invariance}, $\lambda(\alpha_{u,R}) = \lambda(\alpha_{\hat{\polyG},R})$. When $\deg_{\coordW}\hat{\polyG} \ge 1$, applying Proposition~\ref{prop:indicator_form} at $h = 0$ and Part~(2) to $\hat{\polyG}$ gives $\lambda(\alpha_{\hat{\polyG},R}) = (-1)^{\hat{\polyG}'(0)}$. In the degenerate case $\deg_{\coordW}\hat{\polyG} = 0$, where $\hat{\polyG} = 1$ and $\hat{\polyG}'(0) = 0$, the circuit $\alpha_{\hat{\polyG}} = \Ad(\prod_k X'_k S'_k)$ is on-site with $V_R = \mathbf{1}$, so $\lambda(\alpha_{\hat{\polyG},R}) = +1 = (-1)^{\hat{\polyG}'(0)}$ directly. Equation~\eqref{eq:class_adapted_index} then follows from Proposition~\ref{prop:shear_reduction}(4) and Part~(2).
\end{proof}

\subsection{Deriving the Obstruction Contradiction via Matsui's Split Property}
\label{sec:step5_contradiction}

Assuming $\polyG(0) = 1$, we now show that any pure, split, $\tau$-invariant, $\symGroup$- and $\kwDual$-symmetric state $\psi$ with class $u \in \ringB$ from Lemma~\ref{lem:L1_summary}(5) must satisfy $\lambda(\alpha_{u,R}) = +1$. Via $\ktMap_u$ (Proposition~\ref{prop:theta_u}), the state $\omega = \psi|_{\bondAlg} \circ \ktMap_u^{-1}$ is defined on $\bondAlg'$ and extends to pure states on $\fullAlg'$.

\begin{lemma}[Pure Extensions Form a Free $\symGroup$-Orbit]
\label{lem:pure_ext_orbit}
Suppose $\polyG(0) = 1$, and let $\psi$ be a pure, split state on $\fullAlg$, invariant under $\tau$ and $\symGroup$, with $\psi|_{\bondAlg} \circ \kwDual = \psi|_{\bondAlg}$ and with $u \in \ringB$ satisfying $u^2 = 1$ as in Lemma~\ref{lem:L1_summary}(5). Then $\psi|_{\bondAlg}$ and $\omega = \psi|_{\bondAlg} \circ \ktMap_u^{-1}$, defined on $O' \in \bondAlg'$ by $\omega(O') = \psi(\ktMap_u^{-1}(O'))$, are pure, so $\omega$ has pure extensions to $\fullAlg'$. Let $\omega'$ be one of them. Then the following statements hold.
\begin{enumerate}
    \item The pure extensions of $\omega$ to $\fullAlg'$ form a single free $\symGroup$-orbit of pairwise disjoint states,
    \begin{equation}
        \operatorname{Ext}(\omega) = \big\{\omega' \circ \beta'_k : k \in \symGroup\big\}.
        \label{eq:free_G_orbit}
    \end{equation}
    \item Exactly one $\rho_* \in \operatorname{Ext}(\omega)$ is $\tau'$-invariant.
    \item $\rho_* \circ \alpha_u = \rho_*$.
\end{enumerate}
\end{lemma}

\begin{proof}
\emph{Step 1. Purity of $\psi|_{\bondAlg}$ and existence of pure extensions.} In the GNS space of pure $\psi$, $\pi_\psi(\fullAlg)'' = B(\mathcal{H}_\psi)$ and $\symGroup$-averaging maps $B(\mathcal{H}_\psi)$ onto $\pi_\psi(\bondAlg)'' = U(\symGroup)'$, which acts irreducibly as $B(\mathcal{H}_0)$ on the $U(\symGroup)$-invariant subspace $\mathcal{H}_0 \ni \Omega_\psi$. Thus $\psi|_{\bondAlg}$ and $\omega = \psi|_{\bondAlg} \circ \ktMap_u^{-1}$ are pure. Because $\bondAlg' \subset \fullAlg'$ is a unital $C^*$-subalgebra, the pure state $\omega$ extends to a pure state $\omega'$ on $\fullAlg'$~\cite[Prop.~2.3.24]{SM-Bratteli1987}.

\emph{Step 2. Strings map to end pairs.} By Lemma~\ref{lem:L1_summary}(2),(5), for each $g \in \symGroup$ there are symmetric endpoint operators with $|\psi(D^{(L)}_{j_1} S^{[j_1,j_2]}_{g,ug} D^{(R)}_{j_2})| \ge 1/2$ for all $j_2 - j_1 \ge r_0$. Applying $\ktMap_u$ and using $g + \tilde{u}^2 g = \kappa\polyEta g = 0$ in the bulk gives $\ktMap_u(S^{[j_1,j_2]}_{g,ug}) = t\,a_{j_1} b_{j_2}$, where $a_{j_1}$ and $b_{j_2}$ are localized within distance $m$ of $j_1$ and $j_2$ and carry $\beta'_k$-charge $(-1)^{\casP(k, ug)}$ (Lemma~\ref{lem:defect_pairing}). Setting $A_{j_1} = \ktMap_u(D^{(L)}_{j_1}) a_{j_1}$ and $B_{j_2} = b_{j_2}\ktMap_u(D^{(R)}_{j_2})$ gives local operators of norm $\le 1$ and $\beta'_k$-charge $(-1)^{\casP(k, ug)}$ with $|\omega'(A_{j_1} B_{j_2})| \ge 1/2$.

\emph{Step 3. Single endpoint expectation.} Fixing $j_1$ and sending $j_2 \to \infty$, every weak limit point of $\pi_{\omega'}(B_{j_2})$ is a scalar $\zeta_g^{(R)}$ with $|\zeta_g^{(R)}| \le 1$ by purity of $\omega'$, so $|\omega'(A_{j_1})| \ge 1/2$. Sending $j_1 \to -\infty$, every weak limit point of $\pi_{\omega'}(A_{j_1})$ is a scalar $\zeta_g^{(L)}$ with $|\zeta_g^{(L)}| \ge 1/2$.

\emph{Step 4. Free disjoint orbit.} If a unitary $W$ intertwined $\pi_{\omega'}$ with $\pi_{\omega'} \circ \beta'_k$, applying it to $A_{j_1}$ and sending $j_1 \to -\infty$ would give $\zeta_g^{(L)} = (-1)^{\casP(k, ug)}\zeta_g^{(L)}$ for all $g \in \symGroup$. For $k \ne 0$, nondegeneracy of $\casP$ and invertibility of $u$ imply that there exists an element $g \in \symGroup$ with $\casP(k, ug) = 1$, which gives a contradiction. Thus $\{\omega' \circ \beta'_k\}$ are pairwise disjoint pure extensions.

\emph{Step 5. Exhaustiveness.} Let $\tilde{\omega}$ be any pure extension of $\omega$ and $\overline{\omega} = |\symGroup|^{-1}\sum_k \omega' \circ \beta'_k$, with GNS representation $(\overline{\mathcal{H}}, \overline{\pi}, \overline{\Omega})$. For every $A \in \fullAlg'$, we have $\overline{\omega}(A^*A) = \omega(\mathbb{E}'_G(A^*A)) = \tilde{\omega}(\mathbb{E}'_G(A^*A)) \ge |\symGroup|^{-1}\tilde{\omega}(A^*A)$, so $\tilde{\omega} \le |\symGroup|\,\overline{\omega}$. By the operator Radon--Nikodym theorem~\cite[Thm.~2.3.19]{SM-Bratteli1987}, there is a positive operator $T \in \overline{\pi}(\fullAlg')'$ with $\tilde{\omega}(C) = \langle\overline{\Omega}, T\,\overline{\pi}(C)\overline{\Omega}\rangle$ for all $C \in \fullAlg'$. By Step~4, $\overline{\pi} = \bigoplus_k (\pi_{\omega'} \circ \beta'_k)$ is a direct sum of irreducible and pairwise inequivalent representations, so by Schur's lemma, $T$ acts as a nonnegative scalar on each summand, giving $\tilde{\omega} = \sum_k p_k (\omega' \circ \beta'_k)$ with $p_k \ge 0$. By purity of $\tilde{\omega}$, only a single term is nonzero, giving $\tilde{\omega} = \omega' \circ \beta'_k$.

\emph{Steps 6--7. Unique $\rho_*$ and $\alpha_u$-invariance.} Because $\omega \circ \tau' = \omega$, we have $\omega' \circ \tau' = \omega' \circ \beta'_{k_0}$ for a unique $k_0$, so $(\omega' \circ \beta'_k) \circ \tau' = \omega' \circ \beta'_{k_0 + \tau^{-1}k}$. By Step~4 this equals $\omega' \circ \beta'_k$ if and only if $(\mathbf{1} - \tau^{-1})k = k_0$, which has a unique solution $k_*$ because $\tau - \mathbf{1}$ is invertible on $\symGroup$ (Lemma~\ref{lem:refinement_unique}), giving $\rho_* = \omega' \circ \beta'_{k_*}$. Finally, since $\alpha_u$ commutes with $\tau'$ and intertwines $\kwDual$, the state $\rho_* \circ \alpha_u$ is a $\tau'$-invariant pure extension of $\omega$, so $\rho_* \circ \alpha_u = \rho_*$ by~(2).
\end{proof}

\begin{lemma}[Auxiliary Right Half-Chain Algebra is a Type-I Factor]
\label{lem:halfchain_type1}
Assume $\polyG(0) = 1$, and let $\psi$ be a pure, split, $\symGroup$- and $\tau^n$-invariant ($n \ge 1$) state on $\fullAlg$ with string-order set $\stringOrderSet = \graphSet(u)$ for an invertible $u \in \ringB$. Let $\tilde{v} \in \Ftwo[\coordW]$ be the representative of $u^{-1}$ with $\deg_{\coordW}\tilde{v} < m$, so that $\ktMap_{\tilde{v}}$ [Eq.~\eqref{eq:theta_mu_def}] equals $\ktMap_u$ when $u^2 = 1$ (and $\ktMap$ when $u = 1$), and set $\omega = \psi|_{\bondAlg} \circ \ktMap_{\tilde{v}}^{-1}$. Then for every pure extension $\omega' \in \operatorname{Ext}(\omega)$ (in particular, under the hypotheses of Lemma~\ref{lem:pure_ext_orbit}, for its unique $\tau'$-invariant pure extension $\rho_*$), the auxiliary right half-chain algebra $\halfRaux = \pi_{\omega'}(\fullAlg'_{\ge 0})''$ is a type-I factor.
\end{lemma}

\begin{proof}
\emph{Step 1. Symmetric half-chain of $\psi$.} By the split property, $\mathcal{H}_\psi = K_L \otimes K_R$ with $\halfR = \pi_\psi(\fullAlg_{\ge 0})'' = \mathbf{1} \otimes B(K_R)$. Because $c_\psi(k, g) = \casP(k, ug)$ is nondegenerate (since $\casP$ is nondegenerate and $u$ is invertible), choosing a symplectic basis $\{e_a, f_a\}_{a=1}^m$ of $\symGroup \cong \Ftwo^{2m}$ and rescaling the basis generators by phases so that $U_R(e_a)^2 = U_R(f_a)^2 = \mathbf{1}$ turns the unitaries $U_R(g) \in \halfR$ of Eq.~\eqref{eq:half_implementer} into $m$ pairs of anticommuting Pauli operators generating a copy of $M_{2^m}(\mathbb{C})$, splitting $K_R = \mathbb{C}^{2^m} \otimes \widetilde{K}_R$ with $\operatorname{span}\{U_R(g) : g \in \symGroup\} = M_{2^m}(\mathbb{C}) \otimes \mathbf{1}$ and $\pi_\psi(\bondAlg_{\ge 0})'' = \halfR \cap U_R(\symGroup)' \cong B(\widetilde{K}_R)$, a type-I factor. Restricting to the $U(\symGroup)$-invariant subspace $\mathcal{H}_0 = \Pi_0 \mathcal{H}_\psi$ defines a nonzero weakly continuous $*$-homomorphism of the factor $B(\widetilde{K}_R)$, whose kernel is a proper weakly closed two-sided ideal and therefore zero, so $\pi_\psi(\bondAlg_{\ge 0})''\Pi_0$ on $\mathcal{H}_0$ is a type-I factor.

\emph{Step 2. Transport to $\omega'$.} Since $\deg_{\coordW}\tilde{v} \le m - 1$, Proposition~\ref{prop:mixed_xz_reduction}(3b) gives $\ktMap_{\tilde{v}}(\bondAlg_{\ge 0}) = \bondAlg'_{\ge 0}$ (as in Proposition~\ref{prop:theta_u}), and Steps~1--5 of Lemma~\ref{lem:pure_ext_orbit} apply verbatim with $\ktMap_{\tilde{v}}$ and $\tau^n$ (using only invertibility of $u$, and neither $n = 1$ nor $\tau'$-invariance), showing that $\overline{\pi} = \bigoplus_k (\pi_{\omega'} \circ \beta'_k)$ is a direct sum of pairwise disjoint irreducibles. Thus $\overline{\pi}(\fullAlg')'' = \bigoplus_k B(\mathcal{H}_{\omega'})$. Because $\symGroup$ permutes these $|\symGroup|$ summands transitively, averaging over $\symGroup$ extracts the diagonal subalgebra $\overline{\pi}(\bondAlg')''$ on which all $|\symGroup|$ components are equal. Hence $\pi_{\omega'}(\bondAlg')'' = B(\mathcal{H}_{\omega'})$ and $(\mathcal{H}_{\omega'}, \pi_{\omega'}|_{\bondAlg'}, \Omega_{\omega'})$ is unitarily equivalent to the GNS triple $(\mathcal{H}_0, \pi_\psi \circ \ktMap_{\tilde{v}}^{-1}|_{\mathcal{H}_0}, \Omega_\psi)$ of $\omega$. Since $\ktMap_{\tilde{v}}(\bondAlg_{\ge 0}) = \bondAlg'_{\ge 0}$, $\mathfrak{N}'_R = \pi_{\omega'}(\bondAlg'_{\ge 0})'' \cong B(\mathcal{H}_a) \otimes \mathbf{1}$ on $\mathcal{H}_{\omega'} = \mathcal{H}_a \otimes \mathcal{H}_b$.

\emph{Steps 3--4. Charged generators and trivial center.} Choosing $W_\varphi = Z'(v_\varphi)$ with $\supp(v_\varphi) \subset [0, 2m)$ realizing each symmetry character $\varphi \in \widehat{\symGroup} = \operatorname{Hom}(\symGroup, \{\pm 1\})$ with $W_\varphi W_{\varphi'} = W_{\varphi\varphi'}$, we have $\fullAlg'_{\ge 0} = \sum_\varphi \bondAlg'_{\ge 0} W_\varphi$. Since $\Ad(\pi_{\omega'}(W_\varphi))$ preserves $\mathfrak{N}'_R \cong B(\mathcal{H}_a)$, it equals $\Ad(Y_\varphi \otimes \mathbf{1})$~\cite[Thm.~1.3]{SM-Ogata2021}, giving $\pi_{\omega'}(W_\varphi) = Y_\varphi \otimes R_\varphi$. Because $W_\varphi W_{\varphi'} = W_{\varphi\varphi'}$ and $Y_\varphi Y_{\varphi'}$ implements the same automorphism of $\mathfrak{N}'_R$ as $Y_{\varphi\varphi'}$, we have $R_\varphi R_{\varphi'} \propto R_{\varphi\varphi'}$, so $\halfRaux = B(\mathcal{H}_a) \otimes \mathcal{R}$ with the finite-dimensional $*$-algebra $\mathcal{R} = \operatorname{span}\{R_\varphi : \varphi \in \widehat{\symGroup}\}$. Since $\pi_{\omega'}(\fullAlg'_{< 0})$ commutes with $\halfRaux = B(\mathcal{H}_a) \otimes \mathcal{R}$, any central element $\mathbf{1} \otimes z$ of $\halfRaux$ commutes with both $\pi_{\omega'}(\fullAlg'_{< 0})$ and $\pi_{\omega'}(\fullAlg'_{\ge 0})$, hence with $\pi_{\omega'}(\fullAlg')$, and is therefore a scalar by purity of $\omega'$. A finite-dimensional $*$-algebra with trivial center is a single full matrix algebra, so $\mathcal{R} \cong M_D(\mathbb{C})$ and $\halfRaux \cong B(\mathcal{H}_a) \otimes M_D(\mathbb{C})$ is a type-I factor. None of Steps~1--4 uses $n = 1$ or $\tau'$-invariance.
\end{proof}

\paragraph*{GNS-unitary extension to the weak closure.}
Whenever a pure extension $\omega' \in \operatorname{Ext}(\omega)$ is invariant under an involutive finite-depth circuit $\alpha \in \operatorname{Aut}(\fullAlg')$ ($\alpha^2 = \mathrm{id}_{\fullAlg'}$, such as $\alpha = \alpha_u$ on $\rho_*$ in Lemma~\ref{lem:pure_ext_orbit} or $\alpha = \alpha_h = \tilde{\alpha}\circ\beta'_h$ on $\omega'$ in Sec.~\ref{sm:unit_cell}), a GNS unitary $V_\alpha$ implements $\alpha$~\cite[Thm.~1.2]{SM-Ogata2021}. Factoring $\alpha = \Ad(v)(\alpha_L \otimes \alpha_R)$ (Sec.~\ref{sec:step3_levin_gu}) allows $\Ad(\pi_{\omega'}(v)^* V_\alpha)$ to extend $\alpha_R$ by weak continuity to a $*$-automorphism $\overline{\alpha}_R$ of the type-I factor $\halfRaux = \pi_{\omega'}(\fullAlg'_{\ge 0})''$ (Lemma~\ref{lem:halfchain_type1}) obeying $\overline{\alpha}_R^2 = \Ad(\pi_{\omega'}(V_R))$ and $\overline{\alpha}_R(\pi_{\omega'}(V_R)) = \lambda(\alpha_R)\,\pi_{\omega'}(V_R)$.

\begin{lemma}[Inner Automorphisms on Type-I Factors Have Trivial Index]
\label{lem:inner_aut_index}
Let $\mathfrak{M}$ be a type-I factor and $\alpha_R$ a $*$-automorphism of $\mathfrak{M}$ with $\alpha_R^2 = \Ad(V_R)$ for a unitary $V_R \in \mathfrak{M}$. Then $\alpha_R$ is inner and $\alpha_R(V_R) = V_R$, namely $\lambda(\alpha_R) = +1$.
\end{lemma}

For states with the split property, this is the $\Z_2$ case of the general $H^3(G, U(1))$ obstruction of Kapustin and Sopenko~\cite{SM-KapustinSopenko2025}, and we include the short proof below.

\begin{proof}
Every $*$-automorphism of $B(K)$ is a conjugation by a unitary~\cite[Thm.~1.3]{SM-Ogata2021}, so $\alpha_R = \Ad(W)$ with a unitary $W \in \mathfrak{M}$. Both $W^2$ and $V_R$ implement $\alpha_R^2$, so $W^2V_R^*$ is central and $W^2 = cV_R$ with $c \in U(1)$. Then $\alpha_R(V_R) = W(c^{-1}W^2)W^* = c^{-1}W^2 = V_R$.
\end{proof}

\begin{lemma}[Uniqueness Implies Duality Symmetry]
\label{lem:uniqueness_duality}
Let $H = \sum_{j \in \Z} \tau^{nj}(\mathfrak{h}_0)$ with finite-range Hermitian local term $\mathfrak{h}_0 \in \bondAlg_{\mathrm{loc}}$ be a Hamiltonian invariant under the translations $\tau^n$ for $n \ge 1$ and the symmetry group $\symGroup$ of a cluster Laurent polynomial $\polyEta$. Let $\theta$ be a $*$-automorphism of $\bondAlg$ satisfying $\theta \circ \tau^n = \tau^{\pm n} \circ \theta$, covering both $\theta = \kwDual_k = \tau^k \circ \kwDual$ with the plus sign and, for non-palindromic $\polyEta$, $\theta = \kwDual_{R,k} = \kwDualR \circ \tau^k$ with the minus sign, together with the local self-duality condition $\theta(\mathfrak{h}_0) - \mathfrak{h}_0 \in (\tau^n - \mathbf{1})\bondAlg_{\mathrm{loc}}$ (so that $H$ is invariant under $\theta$ as a formal sum). Suppose $H$ has an infinite-volume ground state $\psi$ that is unique among all infinite-volume ground states of $H$ on $\fullAlg$, with a nonzero spectral gap in its GNS representation. Then the following statements hold.
\begin{enumerate}
    \item $\psi$ is pure~\cite[Thm.~5.3.37]{SM-Bratteli1997}, split across every cut~\cite[Cor.~1.6]{SM-Matsui2013}, and invariant under $\tau^n$ and $\symGroup$.
    \item On the bond algebra $\bondAlg = \fullAlg^{\symGroup}$, $\psi|_{\bondAlg} \circ \theta = \psi|_{\bondAlg}$.
\end{enumerate}
\end{lemma}

\begin{proof}
\emph{(1)} The infinite-volume ground states, defined by $\psi'(A^*[H, A]) \ge 0$ for all local $A$, form a weak-$*$ closed face of the state space~\cite[Thm.~5.3.37]{SM-Bratteli1997} (meaning a subset closed under pointwise limits on local observables and containing the components of any convex decomposition of its members). Because the face contains only $\psi$, $\psi$ cannot be written as a nontrivial convex mixture and is therefore pure. By uniqueness, $\psi$ is invariant under $\tau^n$ and $\symGroup$, and a GNS spectral gap ensures the split property across every cut~\cite[Cor.~1.6]{SM-Matsui2013}.

\emph{(2)} With $\groupAvg\colon \fullAlg \to \bondAlg$ (Sec.~\ref{sec:bond_subalgebra}), the state $\psi^\theta := \psi \circ \theta \circ \groupAvg$, defined on $O \in \fullAlg$ by $\psi^\theta(O) = \psi(\theta(\groupAvg(O)))$, is a $\tau^n$-invariant state on $\fullAlg$. Writing $\theta(\mathfrak{h}_0) = \mathfrak{h}_0 + \tau^n(b_{\mathrm{cb}}) - b_{\mathrm{cb}}$ with $b_{\mathrm{cb}} \in \bondAlg_{\mathrm{loc}}$ gives $\psi^\theta(\tau^{nj} \mathfrak{h}_0) = \psi(\theta(\mathfrak{h}_0)) = \psi(\mathfrak{h}_0) = \psi(\tau^{nj} \mathfrak{h}_0)$, so $\psi^\theta$ has the same energy density per $n$-site unit cell as $\psi$. By the variational principle for translation-invariant states of finite-range interactions grouped into $n$-site unit cells~\cite[Thm.~6.2.58]{SM-Bratteli1997}, the ground state $\psi$ minimizes the energy density, so $\psi^\theta$ also minimizes the energy density and is therefore an infinite-volume ground state. Uniqueness implies $\psi^\theta = \psi$, hence $\psi|_{\bondAlg} \circ \theta = \psi|_{\bondAlg}$.
\end{proof}

\begin{theorem}[Necessity under Unit Translation for General $\polyG$]
\label{thm:thm1_necessity}
Let $\polyG \in \Ftwo[\coordW]$ be any polynomial of degree $m \ge 1$, possibly with repeated factors, satisfying $\polyG(0) = 1$ and $\polyG'(0) = 1$. Then the following statements hold.
\begin{enumerate}
    \item No pure, split, $\tau$-invariant, $\symGroup$-invariant state $\psi$ on $\fullAlg$ obeys $\psi|_{\bondAlg} \circ \kwDual = \psi|_{\bondAlg}$.
    \item No finite-range, $\tau$-invariant, $\symGroup$-symmetric self-dual Hamiltonian $H$ satisfying $\kwDual_k(\mathfrak{h}_0) - \mathfrak{h}_0 \in (\tau - \mathbf{1})\bondAlg_{\mathrm{loc}}$ for some $k \in \Z$, where $k = 0$ is the centered duality, has a unique gapped ground state.
\end{enumerate}
\end{theorem}

\begin{proof}
\emph{(1)} Suppose such a $\psi$ exists. By Lemmas~\ref{lem:L1_summary}(5), \ref{lem:pure_ext_orbit}, \ref{lem:halfchain_type1}, and~\ref{lem:inner_aut_index}, we obtain $u \in \ringB$ with $u^2 = 1$, a state $\rho_*$ satisfying $\rho_* \circ \alpha_u = \rho_*$, a type-I factor $\halfRaux$ on which $\overline{\alpha}_R$ acts, and $\lambda(\alpha_{u,R}) = +1$. This contradicts Proposition~\ref{prop:anomaly_index}(3), which gives $\lambda(\alpha_{u,R}) = (-1)^{\polyG'(0)} = -1$.

\emph{(2)} By Lemma~\ref{lem:uniqueness_duality} with $n = 1$ and $\theta = \kwDual_k$, together with $\tau$-invariance giving $\psi|_{\bondAlg} \circ \kwDual = \psi|_{\bondAlg} \circ \tau^{-k} \circ \kwDual_k = \psi|_{\bondAlg}$, any unique gapped ground state would satisfy~(1), contradicting the first part of the theorem. For contiguous odd $\ell = 2m + 1$ with $\mathcal{D} = \{1, \dots, m\}$, we have $\polyG(0) = 1$ and $N_{\mathrm{odd}} = \lfloor(m + 1)/2\rfloor \equiv m(m + 1)/2 = (\ell^2 - 1)/8 \pmod 2$, so by Proposition~\ref{prop:anomaly_index}(2) an obstruction occurs whenever $\ell \equiv 3, 5 \pmod 8$, while a featureless self-dual phase is constructed in Sec.~\ref{sm:thm1_suf} for $\ell \equiv \pm 1 \pmod 8$ (Corollary~\ref{cor:odd_l}).
\end{proof}

\subsection{\texorpdfstring{Proving Odd-Span, Non-Palindromic, and Mixed-$X/Z$ Obstructions}{Proving Odd-Span, Non-Palindromic, and Mixed-X/Z Obstructions}}
\label{sec:odd_span_proof}
\label{sec:nonpalindromic_dr}

\begin{theorem}[Odd-Span Obstruction]
\label{thm:odd_span_sm}
Let $\polyEta(x) = \sum_{d=-m}^{m+1} \eta_d x^d \in \Ftwo[x, x^{-1}]$ be palindromic, satisfying $\eta_{1-d} = \eta_d$ and $\eta_{-m} = \eta_{m+1} = 1$, with odd span $s = 2m + 1$ ($m \ge 0$), so that $\etabar(x) = x^{-1}\polyEta(x)$ and $\symGroup = \ker\etabar = \ker\polyEta$. Define the bond-centered duality on $\bondAlg$ by $\kwDual(X(a)) = Z(\polyEta a)$ and $\kwDual(Z(\polyEta r)) = X(xr)$, and set $\kwDual_k = \tau^k \circ \kwDual$ for $k \in \Z$. Then for every unit-cell size $n \ge 1$ and every $k \in \Z$, the following statements hold.
\begin{enumerate}
    \item No pure, split, $\symGroup$-invariant, $\tau^n$-invariant state $\psi$ obeys $\psi|_{\bondAlg} \circ \kwDual_k = \psi|_{\bondAlg}$.
    \item No self-dual Hamiltonian $H = \sum_{j \in \Z} \tau^{nj}(\mathfrak{h}_0)$ with finite-range Hermitian $\mathfrak{h}_0 \in \bondAlg_{\mathrm{loc}}$ and $\kwDual_k(\mathfrak{h}_0) - \mathfrak{h}_0 \in (\tau^n - \mathbf{1})\bondAlg_{\mathrm{loc}}$ has a unique gapped ground state.
\end{enumerate}
\end{theorem}

Here $\polyEta$ is centered on bond $(0, 1)$, so $\kwDual(X_j) = O_j$ and $\kwDual(O_j) = X_{j+1}$ obey $\kwDual^2 = \tau$, and Theorem~\ref{thm:odd_span_sm} applies to every shift $\kwDual_k = \tau^k \circ \kwDual$.

\begin{proof}
\emph{Step 1. Duality.} Using $\etabar = x^{-1}\polyEta$ (equivalently $\eta_{1-d} = \eta_d$), we have $\langle xr, \polyEta a \rangle = [x^0](x^{-1}\rbar\,\polyEta a) = [x^0](\rbar\,\etabar a) = [x^0](\overline{\polyEta r}\,a) = \langle a, \polyEta r \rangle$, so $\kwDual$ preserves commutation, adjoints, and products on $\bondAlg_{\mathrm{loc}}$ and extends to a $*$-automorphism of $\bondAlg$ obeying $\kwDual^2 = \tau$.

\emph{Steps 2--4. Invertibility of $\projIndex$.} Suppose $\psi$ satisfies~(1). Here $\symGroup^* = \symGroup \cong \Ftwo^s$ with nondegenerate pairing $\casP$ (Sec.~\ref{sec:step1_l1}), and by Lemma~\ref{lem:L1_summary} we obtain $\stringOrderSet = \graphSet(\projIndex)$ with alternating $c_\psi(l, g) = \casP(l, \projIndex g)$. Applying $\kwDual_k$ to Eq.~\eqref{eq:dressed_string_def} shifts the $X$-truncation by $k + 1$ and the $Z$-truncation by $k$, giving
\begin{equation*}
    \kwDual_k\big(S^{[j_1,j_2]}_{g,h}\big) = \pm\, X_{j_1+k}^{(\tau^{k+1}h)_{j_1+k}}\, S^{[j_1+k, j_2+k]}_{\tau^{k+1}h,\,\tau^k g}\, X_{j_2+k+1}^{(\tau^{k+1}h)_{j_2+k+1}},
\end{equation*}
where both endpoint factors lie in $\bondAlg$. By $\kwDual_k$-symmetry, $(g, \projIndex g) \in \graphSet(\projIndex)$ implies $(\tau^{k+1}\projIndex g, \tau^k g) \in \graphSet(\projIndex)$, so $\projIndex \tau^{k+1} \projIndex = \tau^k$ on $\symGroup$, making $\projIndex$ invertible (reducing to $\projIndex\tau\projIndex = \mathbf{1}$ at $k = 0$).

\emph{Steps 5--6. Odd-span obstruction and Hamiltonians.} Thus $c_\psi(l, g) = \casP(l, \projIndex g)$ is a nondegenerate alternating form on $\Ftwo^s$. Choosing a basis $\{e_1, \dots, e_s\}$ of $\symGroup \cong \Ftwo^s$, represent $c_\psi$ by the $s \times s$ binary matrix $A_{ij} = c_\psi(e_i, e_j)$, which satisfies $A_{ii} = 0$ and $A_{ij} = A_{ji}$ by the alternating property over $\Ftwo$. Lifting $A$ to an antisymmetric integer matrix $\hat{A}$ defined by $\hat{A}_{ii} = 0$, $\hat{A}_{ij} = A_{ij}$ for $i < j$, and $\hat{A}_{ij} = -A_{ji}$ for $i > j$ (which reduces to $A$ modulo $2$) gives $\det\hat{A} = \det(\hat{A}^{\mathsf T}) = \det(-\hat{A}) = -\det\hat{A}$ for odd $s$, so $\det\hat{A} = 0$ and hence $\det A = 0 \pmod 2$. This contradicts the nondegeneracy of $c_\psi$ and proves~(1). Part~(2) follows from Lemma~\ref{lem:uniqueness_duality} with $\theta = \kwDual_k$.
\end{proof}

\begin{proposition}[Obstruction under Unit Translation for Non-Palindromic Symmetry]
\label{prop:nonpalindromic_dr_proof}
Let $\polyEta(x) \in \Ftwo[x, x^{-1}]$ satisfy $\etabar(x) \ne x^r \polyEta(x)$ for all $r \in \Z$, with symmetry $\symGroup = \ker \etabar$ acting on $\bondAlg = \fullAlg^{\symGroup}$ generated by $X_j$ and $O_j = Z(\polyEta x^j)$, equivalently $X(a)$ and $Z(\polyEta r)$. Let $\kwDualR$ act on these generators by $\kwDualR(X_j) = O_{-j}$ and $\kwDualR(O_j) = X_{-j}$, equivalently $\kwDualR(X(a)) = Z(\polyEta\,\abar)$ and $\kwDualR(Z(\polyEta r)) = X(\rbar)$, and set $\kwDual_{R,k} = \kwDualR \circ \tau^k$ for $k \in \Z$. Then $\kwDual_{R,k}$ extends to a $*$-automorphism of $\bondAlg$ obeying $\kwDual_{R,k}^2 = \mathrm{id}_{\bondAlg}$ and $\kwDual_{R,k} \tau = \tau^{-1} \kwDual_{R,k}$, and the following statements hold.
\begin{enumerate}
    \item No pure, split, $\tau$-invariant, $\symGroup$-invariant state $\psi$ satisfies $\psi|_{\bondAlg} \circ \kwDual_{R,k} = \psi|_{\bondAlg}$.
    \item No finite-range $\tau$-invariant, $\symGroup$-symmetric self-dual Hamiltonian $H = \sum_{j \in \Z} \tau^j(\mathfrak{h}_0)$ with Hermitian $\mathfrak{h}_0 \in \bondAlg_{\mathrm{loc}}$ satisfying $\kwDual_{R,k}(\mathfrak{h}_0) - \mathfrak{h}_0 \in (\tau - \mathbf{1})\bondAlg_{\mathrm{loc}}$ has a unique gapped ground state. In particular, this excludes $\mathfrak{h}_0 = b + \kwDual_{R,k}(b)$ for any finite-range Hermitian $b \in \bondAlg_{\mathrm{loc}}$.
\end{enumerate}
\end{proposition}

\begin{proof}
\emph{Step 1. Automorphism properties and reduction to $k = 0$.} On generators, $\kwDualR(X(a)) = Z(\polyEta\,\abar)$ and $\kwDualR(Z(\polyEta r)) = X(\rbar)$ preserve adjoints and commutation via $\langle \polyEta\abar, \rbar\rangle = \langle \abar, \etabar\rbar\rangle = \langle a, \polyEta r\rangle$, and obey $\kwDualR^2 = \mathrm{id}_{\bondAlg}$ and $\kwDualR\tau = \tau^{-1}\kwDualR$, implying $\kwDual_{R,k}\tau = \tau^{-1}\kwDual_{R,k}$ and $\kwDual_{R,k}^2 = \mathrm{id}_{\bondAlg}$. Multiplying $\polyEta$ by $x^{-r_{\min}}$ shifts $k \mapsto k - r_{\min}$, so we may assume $r_{\min} = 0 < r_{\max}$ (Sec.~\ref{sec:step1_l1}). For a $\tau$-invariant state $\psi$, the condition $\psi|_{\bondAlg} \circ \kwDual_{R,k} = \psi|_{\bondAlg}$ reduces to $k = 0$ upon composing with $\tau^{-k}$.

\emph{Step 2. String map and selection rule.} Applying $\kwDualR$ to the string operator $S^{[j_1,j_2]}_{g,h} \in \bondAlg$ of Eq.~\eqref{eq:dressed_string_def}, with $g \in \symGroup = \ker\etabar$ and $h \in \symGroup^* = \ker\polyEta$, gives
\begin{equation}
    \kwDualR\big(S^{[j_1, j_2]}_{g, h}\big) = \pm X(\overline{h} \mathbf{1}_{[-j_2, -j_1]}) Z\big(\polyEta(\overline{g} \mathbf{1}_{[-j_2, -j_1]})\big) = \pm S^{[-j_2, -j_1]}_{\overline{h}, \overline{g}},
    \label{eq:dr_string_map}
\end{equation}
with $\overline{h} \in \symGroup$ and $\overline{g} \in \symGroup^*$. Suppose $\psi$ satisfies~(1) at $k = 0$. Because Lemma~\ref{lem:L1_summary}(2) in Sec.~\ref{sec:step1_l1} holds for arbitrary $\polyEta$ with the nondegenerate pairing $\casP$ between $\symGroup$ and $\symGroup^*$, we obtain $\stringOrderSet = \{(g, \projIndex g) : g \in \symGroup\}$ for a $\tau$-commuting linear map $\projIndex\colon \symGroup \to \symGroup^*$.

\emph{Step 3. Bijectivity of $\projIndex$.} Taking the adjoint of $\kwDualR(D^{(L)}_{j_1} S^{[j_1,j_2]}_{g,h} D^{(R)}_{j_2})$ and using $|\psi(A^*)| = |\psi(A)|$ together with Eq.~\eqref{eq:dr_string_map} maps the reflected symmetric endpoint operators $\kwDualR(D^{(R)}_{j_2})^*$ to the vicinity of $-j_2$ and $\kwDualR(D^{(L)}_{j_1})^*$ to the vicinity of $-j_1$, so $\kwDualR$-symmetry implies $(g, h) \in \stringOrderSet \Leftrightarrow (\overline{h}, \overline{g}) \in \stringOrderSet$. Setting $h = \projIndex g$ gives $\projIndex(\overline{\projIndex g}) = \overline{g}$ for all $g \in \symGroup$, which implies that $\projIndex$ is injective and hence a bijection because $|\symGroup| = |\symGroup^*| = 2^s$.

\emph{Step 4. Contradiction and Hamiltonians.} Because $\etabar(\tau) = 0$ on $\symGroup$ and $\projIndex$ is a $\tau$-equivariant surjection onto $\symGroup^* = \ker\polyEta$, we also have $\etabar(\tau) = 0$ on $\ker\polyEta$. Dividing $\etabar = q\polyEta + c$ with $\operatorname{span}(c) < \operatorname{span}(\polyEta)$ implies $c = 0$, because values on an interval of $\operatorname{span}(\polyEta)$ consecutive sites can be chosen arbitrarily in $\ker\polyEta$, so $\polyEta \mid \etabar$. Equal spans imply $\etabar = x^r\polyEta$ for some $r \in \Z$, which contradicts the assumption that $\polyEta$ is non-palindromic and proves~(1). Part~(2) follows from Lemma~\ref{lem:uniqueness_duality} with $n = 1$ and $\theta = \kwDual_{R,k}$.
\end{proof}

Together, Proposition~\ref{prop:nonpalindromic_dr_proof} and Theorems~\ref{thm:thm1_necessity} and~\ref{thm:odd_span_sm} complete the necessity direction of Theorem~\ref{thm:main}, which combined with Sec.~\ref{sm:thm1_suf} proves Theorem~\ref{thm:main}.

\paragraph*{Deferred proof of Proposition~\ref{prop:mixed_xz_reduction}(3d) for mixed-$X/Z$ obstructions.}
\label{par:mixed_xz_deferred_proof}
We conclude this section by proving the obstruction under unit translation deferred from Sec.~\ref{sec:qca_reduction} for the centered mixed-$X/Z$ exchange $\widetilde{\kwDual}$ ($X_j \leftrightarrow \pm O_j$ with $O_0 \propto X(\mu) Z(\nu)$) and its shifted versions $\widetilde{\kwDual}_k = \tau^k \circ \widetilde{\kwDual}$ [Proposition~\ref{prop:mixed_xz_reduction}(3)].

\begin{proof}[Proof of Proposition~\ref{prop:mixed_xz_reduction}(3d)]
Let $m = \deg_\coordW \nu \ge 0$ and $d_\mu = \max(0, \deg_\coordW \mu)$ (taking $d_\mu = 0$ when $\mu = 0$). When $m = 0$, namely $\nu = 1$, we have $\gcd(\nu, 1 + \mu) = 1$ trivially, so the obstruction condition $\gcd(\nu, 1 + \mu) \ne 1$ does not occur and Part~(3c) conjugates $\widetilde{\kwDual}$ to the on-site Hadamard duality $X_j \leftrightarrow Z_j$, for which $-\sum_j(X_j + Z_j)$ has a unique gapped ground state. We therefore assume $m \ge 1$ for the remainder of the proof. Recall from the proof of Proposition~\ref{prop:mixed_xz_reduction}(3c) that $\widetilde{\kwDual}$ acts on bond coordinates $(a, r)$ of $X(a)Z(\nu r)$ via the label matrix $N_b = \big(\begin{smallmatrix} \mu & 1 + \mu^2 \\ 1 & \mu \end{smallmatrix}\big)$. On string operators $S^{[j_1, j_2]}_{g, h} = X(g\mathbf{1}_{[j_1, j_2]}) Z(\nu(h\mathbf{1}_{[j_1, j_2]}))$ [Eq.~\eqref{eq:dressed_string_def}], the matrix $N_b$ gives, for $j_2 - j_1 > 2(2d_\mu + m)$,
\begin{equation*}
    \widetilde{\kwDual}\big(S^{[j_1, j_2]}_{g, h}\big) = e^{i\vartheta}\, D^{(L)}_{j_1}\, S^{[j_1, j_2]}_{\mu g + (1 + \mu^2)h,\, g + \mu h}\, D^{(R)}_{j_2}
\end{equation*}
with $\vartheta \in \mathbb{R}$ and symmetric unitary Pauli endpoint operators $D^{(L)}_{j_1}, D^{(R)}_{j_2} \in \bondAlg$ supported within $2d_\mu + m$ of $j_1$ and $j_2$.

Now assume $\gcd(\nu, 1 + \mu) \ne 1$, and let $\psi$ be a pure, split, $\tau$-invariant, $\symGroup$- and $\widetilde{\kwDual}_k$-symmetric state, and hence also $\widetilde{\kwDual}$-symmetric by $\tau$-invariance. By Lemma~\ref{lem:L1_summary}(2), we have $\stringOrderSet = \{(g, \projIndex g) : g \in \symGroup\}$ with $\projIndex$ commuting with $\tau$ and hence with $\Ftwo[\coordW]$. By $\widetilde{\kwDual}$-symmetry, $(\mu g + (1+\mu^2)\projIndex g,\, g + \mu\projIndex g) \in \stringOrderSet$, so $\projIndex(\mu g + (1+\mu^2)\projIndex g) = g + \mu\projIndex g$. Canceling $\mu\projIndex g \pmod 2$ leaves $(1 + \mu)^2 \projIndex^2 g = g$ for all $g \in \symGroup$. Taking $d = \gcd(\nu, 1 + \mu) \ne 1$, since $d \mid \nu$ every solution of the span-$(2\deg_\coordW d)$ linear recurrence $d g = 0$ [Eq.~\eqref{eq:hoca_update}] lies in $\symGroup = \ker\nu$, so $\ker(d|_{\symGroup}) = \{g \in \symGroup : d g = 0\}$ has dimension $2\deg_\coordW d \ge 2$. Any nonzero element $g \in \ker(d|_{\symGroup})$ satisfies $(1+\mu)g = 0$, which implies $g = \projIndex^2(1+\mu)^2 g = 0$ and contradicts $g \ne 0$. The obstruction for finite-range self-dual Hamiltonians follows from Lemma~\ref{lem:uniqueness_duality} with $n = 1$ and $\theta = \widetilde{\kwDual}_k$. Combining Proposition~\ref{prop:mixed_xz_reduction}(1), (3c), (3d), and the site-centered case of Theorem~\ref{thm:main} establishes the complete self-dual LSM criterion.
\end{proof}
\section{Removing LSM Obstructions by Enlarging the Unit Cell or Shifting Duality}
\label{sm:unit_cell}
\label{subsec:uc_subspace}
\label{subsec:uc_lifting}

In this section, we prove the unit-cell enlargement results and results for shifted dualities summarized in the Main Text Discussion, building on the string-order set $\stringOrderSet$ and anomaly exponent $f$ established in Sec.~\ref{sm:thm1_nec}. Specifically, we determine when enlarging the unit cell via $\tau \to \tau^n$ or shifting the centered duality from $\kwDual$ to $\kwDual_k = \tau^k \circ \kwDual$ (Definition~\ref{def:centered_kw}) removes a site-centered obstruction at $\polyG(0) = 1$. Throughout, $\polyG(0) = 1$, $\polyEtaPoly(x) = x^m\polyEta(x) \in \Ftwo[x]$ is the shifted cluster polynomial (Definition~\ref{def:coord_ring_b}), and $\tau$ denotes unit translation and its induced shift on $\symGroup = \ker\polyEta$ [Eq.~\eqref{eq:G_kernel_def}].

The symmetry patterns in $\symGroup$ that repeat after $n$ sites form the $n$-periodic subspace
\begin{equation}
    W_n := \{h \in \symGroup : \tau^n h = h\} = \ker\big((\tau^n - \mathbf{1})|_{\symGroup}\big).
\end{equation}
By Propositions~\ref{prop:indicator_form} and~\ref{prop:anomaly_index}, each symmetry-twisted lift $\alpha_h = \tilde{\alpha}\circ\beta'_h$ built from the auxiliary circuit $\tilde{\alpha}$ (Proposition~\ref{prop:clifford_intertwine}) has anomaly index $(-1)^{f(h)}$ with $f(h) = \polyG'(0) + \qT(h)$. At $n = 1$, only $h = 0$ is compatible with $\tau$-invariance, giving $f(0) = \polyG'(0)$. On an $n$-site unit cell, every $h \in W_n$ is compatible with $\tau^n$-invariance, and within $\stringOrderSet = \graphSet(\mathbf{1})$ removing the obstruction requires $f(h) = 0$.

\begin{proposition}[Removing Obstructions on General $n$-Site Unit Cells]
\label{prop:supercell_general}
Let $\polyG(0) = 1$, keep the centered duality $\kwDual$ fixed, and consider an $n$-site unit cell generated by $\tau^n$. Consider the following conditions.
\begin{enumerate}[(i)]
    \item There exists a pure split $\tau^n$-invariant, $\symGroup$- and $\kwDual$-symmetric state, with string-order set $\stringOrderSet = \graphSet(\mathbf{1})$, that is the unique infinite-volume Bratteli--Robinson ground state of a finite-range, gapped, $\tau^n$-invariant, $\symGroup$-symmetric, frustration-free self-dual parent Hamiltonian.
    \item[(i$'$)] There exists a pure split $\tau^n$-invariant, $\symGroup$- and $\kwDual$-symmetric state with string-order set $\stringOrderSet = \graphSet(\mathbf{1})$ (with no parent Hamiltonian assumed).
    \item Either $\polyG'(0) = 0$, or the subspace $W_n = \{h \in \symGroup : \tau^n h = h\}$ is not isotropic under $\casP$, meaning that $\casP$ does not vanish identically on $W_n$.
\end{enumerate}
Then conditions~(i), (i$'$), and~(ii) are equivalent, and each is equivalent to the existence of $h \in W_n$ with $f(h) = 0$.
\end{proposition}

The direction (ii)~$\Rightarrow$~(i) is proved below by an explicit $n$-periodic disentangling circuit.

\begin{proof}
\emph{Step 1. Condition~(i$'$) (and hence~(i)) requires some $h \in W_n$ with $f(h) = 0$.} Let $\psi$ be any pure, split, $\tau^n$-invariant, $\symGroup$- and $\kwDual$-symmetric state with $\stringOrderSet = \graphSet(\mathbf{1})$, let $\omega = \psi|_{\bondAlg}\circ\ktMap^{-1}$ on $\bondAlg'$ (Definition~\ref{def:bond_subalgebra}, Lemma~\ref{lem:theta_iso}), and let $\omega'$ be a pure extension of $\omega$ to $\fullAlg'$. For $\stringOrderSet = \graphSet(\mathbf{1})$, the pure extensions of $\omega$ form a single free orbit $\{\omega'\circ\beta'_k : k \in \symGroup\}$, by Steps~1--5 of Lemma~\ref{lem:pure_ext_orbit}(1), which hold without requiring $n = 1$. Since $\ktMap$ commutes with translation and obeys $\ktMap\circ\kwDual = \tilde{\alpha}\circ\ktMap$ (Proposition~\ref{prop:clifford_intertwine}), both $\omega'\circ\tau'^n$ and $\omega'\circ\tilde{\alpha}$ are pure extensions, so $\omega'\circ\tau'^n = \omega'\circ\beta'_{k_0}$ and $\omega'\circ\tilde{\alpha} = \omega'\circ\beta'_h$ for some $k_0, h \in \symGroup$. Because $\tilde{\alpha}$ commutes with $\tau'$ and every $\beta'_k$, evaluating $\omega'\circ\tilde{\alpha}\circ\tau'^n = \omega'\circ\tau'^n\circ\tilde{\alpha}$ gives $\omega'\circ\beta'_{k_0 + \tau^{-n}h} = \omega'\circ\beta'_{h + k_0}$, so freeness gives $\tau^n h = h$, namely $h \in W_n$. Since $(\beta'_h)^2 = \mathrm{id}$, the finite-depth involutive circuit $\alpha_h = \tilde{\alpha}\circ\beta'_h$ satisfies $\omega'\circ\alpha_h = \omega'$ (and fixes every member of the orbit because $\alpha_h$ commutes with every $\beta'_k$). By Lemma~\ref{lem:halfchain_type1} applied to $\omega'$, the algebra $\pi_{\omega'}(\fullAlg'_{\ge 0})''$ is a type-I factor. Using the GNS-unitary weak-continuity extension preceding Lemma~\ref{lem:inner_aut_index} (Sec.~\ref{sec:step5_contradiction}), $\omega'$-invariance extends $\alpha_{h,R}$ to a $*$-automorphism $\overline{\alpha}_{h,R}$ of $\pi_{\omega'}(\fullAlg'_{\ge 0})''$ obeying $\overline{\alpha}_{h,R}^2 = \Ad(\pi_{\omega'}(V_R))$ with $V_R = Z'(v)$ [Eq.~\eqref{eq:levin_gu_def}, Proposition~\ref{prop:indicator_form}], so $(-1)^{f(h)} = +1$, i.e., $f(h) = 0$, by Lemma~\ref{lem:inner_aut_index}.

\emph{Step 2. An $h \in W_n$ with $f(h) = 0$ exists if and only if (ii) holds.} If $\polyG'(0) = 0$, take $h = 0$. Let $\polyG'(0) = 1$, so $f = 1 + \qT$. If $W_n$ is non-isotropic under $\casP$, choose $v, g \in W_n$ with $\casP(v, g) = 1$. Then $\qT(v + g) = \qT(v) + \qT(g) + 1$, so $\qT = 1$, and hence $f = 0$, on at least one of $v, g, v + g$. Conversely, if $W_n$ is isotropic, then because $\tau - \mathbf{1}$ is invertible on $\symGroup$ (Lemma~\ref{lem:refinement_unique}) and preserves $W_n$, we have $W_n = (\tau - \mathbf{1})W_n$. Writing $u = \tau v + v$ with $v \in W_n$ gives $\qT(u) = \qT(\tau v) + \qT(v) + \casP(\tau v, v) = \casP(\tau v, v) = 0$, so $f \equiv 1$ on $W_n$.
\end{proof}

\paragraph*{Constructive proof of (ii) $\Rightarrow$ (i).}
Given $h \in W_n$ with $f(h) = 0$, set $c = \mathbf{1} + h$, which is $n$-periodic, so $\alpha_h = \tilde{\alpha}\circ\beta'_h = \Ad[X'(c) Q]$ (Proposition~\ref{prop:indicator_form}). As at $n = 1$ (Proposition~\ref{prop:disentangler}), it suffices to build an $n$-periodic, finite-depth, diagonal circuit $U$ with
\begin{equation}
    \Ad(U) \circ \alpha_h \circ \Ad(U)^{-1} = \Ad\big(X'(c)\big).
    \label{eq:supercell_disentangling}
\end{equation}
As in Eq.~\eqref{eq:witness_state_def}, the state $\psi$ is defined on any local operator $O$ by $\psi(O) = \omega_+(U\,\ktMap[\groupAvg(O)]\,U^\dagger)$, written as $\psi = \omega_+\circ\Ad(U)\circ\ktMap\circ\groupAvg$ (Sec.~\ref{sec:bond_subalgebra}). Unlike $n = 1$, $X'(c)$ flips only the sites $A = \supp(c)$, so the phase calculation distinguishes flipped from unflipped sites.

\begin{remark}[Extension of Sec.~\ref{sm:thm1_suf} to $n$-site unit cells]
\label{rem:supercell_scope}
Although Lemmas~\ref{lem:witness_purity}--\ref{lem:schmidt_bound}, Proposition~\ref{prop:parent_comparison}, and Theorem~\ref{thm:thm1_ogata_cond6} are stated for $n = 1$ and $\polyG'(0) = 0$, their proofs carry over verbatim to $n$-site unit cells ($n \ge 1$, local dimension $d = 2^n$) without assuming $\polyG'(0) = 0$. For any $n$-periodic finite-depth diagonal circuit $U$ whose auxiliary state $\omega'_0 = \omega_+ \circ \Ad(U)$ is disjoint from $\omega'_0 \circ \beta'_k$ for all $k \in \symGroup \setminus \{0\}$, we obtain purity and diagonal string order parameters for $\psi = \omega'_0 \circ \ktMap \circ \groupAvg$ from Steps~2--3 of Lemma~\ref{lem:witness_purity} upon replacing $N$ by $N_{\mathrm{blk}} = \mathrm{lcm}(n, N)$. By Lemma~\ref{lem:schmidt_bound}, $\psi$ then satisfies the split property and admits an injective MPS representation on $n$-site unit cells of local dimension $d = 2^n$. Finally, for any pure, $\tau^n$-invariant, $\symGroup$- and $\kwDual$-symmetric injective MPS on $n$-site unit cells, we obtain a frustration-free self-dual parent Hamiltonian and infinite-volume uniqueness from Proposition~\ref{prop:parent_comparison} and Theorem~\ref{thm:thm1_ogata_cond6} upon replacing $\tau^j$ by $\tau^{nj}$, taking $I_*$ to be a block of consecutive $n$-site unit cells containing $\operatorname{supp}(\mathfrak{h}_0)$ and $\operatorname{supp}(\mathfrak{h}_1)$, and replacing $\log_2(\chi^2 + 1)$ by $\log_d(\chi^2 + 1)$.
\end{remark}

\paragraph*{General $n$-periodic disentangling circuit.}
Sites in $A = \supp(c)$ are called \emph{linked} if they are separated by some $d \in \mathcal{D}$. Let $B = \Z \setminus A$. Since $\polyEta * c = \polyEta * (\mathbf{1} + h) = \mathbf{1}$, every site satisfies
\begin{equation}
    c_j + \sum_{d\in \mathcal{D}}(c_{j-d} + c_{j+d}) \equiv 1 \pmod 2 \qquad (\forall\, j \in \Z),
    \label{eq:supercell_parity}
\end{equation}
meaning that every $b \in B$ is linked to an odd number of sites in $A$, and every $a \in A$ to an even number.

Write $\zeta(s) = e^{i\pi\vartheta(s)/4}$ with $\vartheta(s) = 2|s| + 4\sum_{d\in \mathcal{D}}\sum_k s_k s_{k+d}$, and take $U|s\rangle = e^{i\pi p_{\mathrm{dis}}(s)/4}|s\rangle$ for a multilinear integer polynomial $p_{\mathrm{dis}}(s) \bmod 8$ (of degree at most $1$ in each $s_j$), whose terms correspond to $T'$, $S'$, $\mathrm{CS}$, $\mathrm{CS}^\dagger$, $\mathrm{CZ}$, and $\mathrm{CCZ}$ gates. Then Eq.~\eqref{eq:supercell_disentangling} reduces to
\begin{equation}
    \Delta p_{\mathrm{dis}}(s) + \vartheta(s) \equiv \text{const} \pmod 8, \qquad \Delta F(s) := F(s + c) - F(s).
    \label{eq:supercell_cocycle}
\end{equation}
For $a, a', a'' \in A$ and $b, b' \in B$, expanding $s_a \mapsto 1 - s_a$ modulo $8$ gives
\begin{align*}
    \Delta s_a &= 1 - 2s_a, & \Delta(2s_a) &= 2 - 4s_a, \\
    \Delta(6s_as_b) &= 6s_b + 4s_as_b, & \Delta(4s_as_b) &= 4s_b, \\
    \Delta(4s_as_{a'}s_b) &= 4s_b + 4s_as_b + 4s_{a'}s_b, & \Delta(4s_as_bs_{b'}) &= 4s_bs_{b'},
\end{align*}
\begin{equation*}
    \Delta(4s_as_{a'}s_{a''}) = 4 + 4(s_a + s_{a'} + s_{a''}) + 4(s_as_{a'} + s_{a'}s_{a''} + s_as_{a''}).
\end{equation*}
Because the flip $s \mapsto s + c$ leaves $s_B$ unchanged, we cancel $\vartheta$ class by class according to the support in $B$.

\emph{Step 1. Terms $2s_a$ with $a \in A$.} Include $s_a$ in $p_{\mathrm{dis}}$, corresponding to $T'$ gates on $A$. Then $\Delta s_a$ cancels $2s_a$ up to a constant.

\emph{Step 2. Terms involving one $b \in B$.} These terms are $2s_b + 4\sum_{a \in \mathcal{N}(b)} s_as_b$, where the set $\mathcal{N}(b)$ of sites in $A$ linked to $b$ has odd size by Eq.~\eqref{eq:supercell_parity}. Choosing $a_b \in \mathcal{N}(b)$ and partitioning the remaining elements into pairs $\{a, a'\}$, including
\begin{equation*}
    6s_{a_b}s_b + \sum_{\text{pairs}} 4s_as_{a'}s_b \;\big(+\,4s_{a_b}s_b \text{ if the number of pairs is odd}\big)
\end{equation*}
in $p_{\mathrm{dis}}$ produces $\Delta = 6s_b + 4\sum_{a\in \mathcal{N}(b)}s_as_b \pmod 8$, canceling the class.

\emph{Step 3. Terms $4s_bs_{b'}$ with $b, b' \in B$.} For each linked pair in $B$, include $4s_as_bs_{b'}$ with an element $a \in A$ at bounded distance, chosen periodically across unit cells.

\emph{Step 4. Terms $4s_as_{a'}$ with $a, a' \in A$.} Order $A$ as $\dots < a_{-1} < a_0 < a_1 < \dots$. For each linked pair $(a_i, a_k)$ with $k \ge i + 2$, the sequence of triples $(a_i, a_t, a_{t+1})$ for $t = i+1, \dots, k-1$ gives
\begin{equation*}
    \sum_{t=i+1}^{k-1}\Delta(4s_{a_i}s_{a_t}s_{a_{t+1}}) \equiv 4s_{a_i}s_{a_k} + \sum_{t=i}^{k-1} 4s_{a_t}s_{a_{t+1}} + (\text{terms } 4s_a) + \text{const},
\end{equation*}
replacing every linked pair in $A$ by the nearest-neighbor chain in $A$ between its ends. Remaining $4s_a$ terms are canceled via $2s_a$, corresponding to $S'$ gates. What remains is $\sum_t 4e_t\,s_{a_t}s_{a_{t+1}}$, where $e_t \pmod 2$ counts linked pairs in $A$ crossing a cut between $a_t$ and $a_{t+1}$.

\emph{Step 5. Cut count modulo $2$.} Let $n_{\mathrm{cut}}(c) \pmod 2$ count linked pairs $(j, j+d)$ with $d \in \mathcal{D}$ that have both ends in $A$ on opposite sides of a cut. Moving the cut past $j_0 \in \Z$ changes $n_{\mathrm{cut}}(c)$ by the number of sites in $A$ linked to $j_0$ if $j_0 \in A$, which is even by Eq.~\eqref{eq:supercell_parity}, and by $0$ if $j_0 \in B$. Hence $n_{\mathrm{cut}}(c)$ is independent of the cut, every $e_t = n_{\mathrm{cut}}(c)$, and Eq.~\eqref{eq:supercell_cocycle} holds whenever $n_{\mathrm{cut}}(c) = 0$.

\emph{Step 6. Proof that $n_{\mathrm{cut}}(\mathbf{1} + h) = f(h)$.} Set $q_0(y) = \sum_{d\in \mathcal{D}}\sum_{j < 0 \le j+d} y_j y_{j+d} \bmod 2$, so $n_{\mathrm{cut}}(\mathbf{1} + h) = q_0(\mathbf{1} + h) = q_0(\mathbf{1}) + q_0(h) + \sum_{d\in \mathcal{D}}\sum_{j<0\le j+d}(h_j + h_{j+d})$. On $\symGroup$, $q_0$ is a quadratic refinement of $\casP$ [Eq.~\eqref{eq:defect_pairing_def}], so $h \mapsto q_0(\mathbf{1} + h) - q_0(\mathbf{1})$ is also a quadratic refinement of $\casP$. It is translation invariant because translating $h$ shifts the cut while $n_{\mathrm{cut}}$ is independent of the cut by Step~5, and hence equals $\qT$ by Lemma~\ref{lem:refinement_unique}. Since $q_0(\mathbf{1}) = \sum_{d\in \mathcal{D}} d \equiv \polyG'(0) \pmod 2$ by Proposition~\ref{prop:anomaly_index}(2),
\begin{equation}
    n_{\mathrm{cut}}(\mathbf{1} + h) = \polyG'(0) + \qT(h) = f(h).
    \label{eq:supercell_kappa_f}
\end{equation}
With $f(h) = 0$, choosing Steps~2--3 on one $n$-site unit cell and translating by $n\Z$ gives an $n$-periodic finite-depth circuit $U$ with gate range $\le 2m + n$. As in Step~3 of Proposition~\ref{prop:disentangler}, Eq.~\eqref{eq:supercell_cocycle} on rings of length $k n$ implies Eq.~\eqref{eq:supercell_disentangling} on the infinite chain.

\emph{Step 7. Purity.} Multiply $U$ by $\mathrm{diag}(1, e^{i\pi/8})$ on every site of $B$, which commutes with $X'(c)$ and preserves Eq.~\eqref{eq:supercell_disentangling}, and set $\omega'_0 := \omega_+ \circ \Ad(U)$ (Proposition~\ref{prop:witness_state}). For each site $j \in \Z$, let $\phi_{\mathrm{dis}}^{(j)}(s)$ be the sum of phase terms from gates of $U$ touching site $j$, combining $\pi p_{\mathrm{dis}}(s)/4$ with $(\pi/8)s_j$ when $j \in B$, and set $\delta_k^{(j)}(s) = \phi_{\mathrm{dis}}^{(j)}(s + k) - \phi_{\mathrm{dis}}^{(j)}(s)$ and $a_j = U^\dagger X'_j U$. Then $\omega'_0(a_j) = 1$ and $\omega'_0\circ\beta'_k(a_j) = 2^{-|J|}\sum_{s \in \{0,1\}^J} e^{-i[\delta_k^{(j)}(s + e_j) - \delta_k^{(j)}(s)]}$ over the finite interval $J = [j - 2m - n, j + 2m + n]$ containing all sites acted on by gates of $U$ touching site $j$, which differs from $1$ whenever the multilinear expansion of $\delta_k^{(j)}$ modulo $2\pi$ has a nonzero linear coefficient of $s_j$. If $k_b = 1$ for some $b \in B$, the coefficient of $s_b$ in $\delta_k^{(b)}$ is $-\pi/4 \pmod{\pi/2} \ne 0$. If $k \ne 0$ vanishes on $B$, gates touching $B$ preserve each $s_b$ ($b \in B$) and contribute no linear term in $s_a$ for $a \in A$, so for any $a \in \supp(k)$ the coefficient of $s_a$ in $\delta_k^{(a)} \pmod{2\pi}$ equals $-\pi/2$ from the Step~1 $T'$ gate plus an integer multiple of $\pi$ from Step~4 $S'$ and $\mathrm{CCZ}$ gates, and is again nonzero. Hence every $k \in \symGroup \setminus \{0\}$ has a site $j$ with $z_j := \omega'_0\circ\beta'_k(a_j) \ne 1$. With $N_{\mathrm{blk}} = \mathrm{lcm}(n, N)$, we have $\omega'_0\circ\beta'_k(a_{j + r N_{\mathrm{blk}}}) = z_j$ for all $r \in \Z$. If $\omega'_0$ and $\omega'_0 \circ \beta'_k$ were not disjoint, then $\omega'_0\circ\beta'_k(\cdot) = \langle\xi, \pi_{\omega'_0}(\cdot)\xi\rangle$ for a unit vector $\xi \in \mathcal{H}_{\omega'_0}$, and choosing a local operator $b \in \fullAlg'_{\mathrm{loc}}$ such that $\xi' = \pi_{\omega'_0}(b)\Omega_{\omega'_0}$ is a unit vector with $\|\xi - \xi'\| < |1 - z_j|/4$ gives $|z_j - \omega'_0(b^* a_{j'} b)| \le 2\|\xi - \xi'\| < |1 - z_j|/2$, contradicting $\omega'_0(b^* a_{j'} b) = \omega_+(U b^* b U^\dagger)\,\omega_+(X'_{j'}) = 1$ for $j' = j + r N_{\mathrm{blk}}$ outside the support of $U b U^\dagger$. Thus $\omega'_0$ and $\omega'_0 \circ \beta'_k$ are disjoint for all $k \in \symGroup \setminus \{0\}$. By Remark~\ref{rem:supercell_scope} (applying Lemmas~\ref{lem:witness_purity}--\ref{lem:schmidt_bound}, Proposition~\ref{prop:parent_comparison}, and Theorem~\ref{thm:thm1_ogata_cond6} on $n$-site unit cells), together with Corollary~\ref{cor:witness_string_order} and Lemma~\ref{lem:L1_summary}(1)--(2), $\psi$ is pure and split with $\stringOrderSet = \graphSet(\mathbf{1})$ and is the unique infinite-volume Bratteli--Robinson ground state of a finite-range, gapped, $\tau^n$-invariant, $\symGroup$-symmetric, frustration-free self-dual parent Hamiltonian, proving (ii)~$\Rightarrow$~(i).

For the contiguous clusters $Z_{j-m}\cdots Z_{j+m}$, the criterion reduces to $\gcd(n, \ell)$, as stated in the next proposition.

\begin{proposition}[Removing Obstructions via Unit-Cell Enlargement]
\label{prop:sublattice}
Let $\ell = 2m + 1 \ge 3$ be odd, $O_j = Z_{j-m}\cdots Z_{j+m}$, and keep the centered duality $\kwDual$ fixed. If $\ell \not\equiv \pm 1 \pmod 8$ and $\gcd(n, \ell) = 1$, no pure, split, $\tau^n$-invariant, $\symGroup$- and $\kwDual$-symmetric state exists, and hence no finite-range, $\tau^n$-invariant, $\symGroup$-symmetric self-dual Hamiltonian obeying $\kwDual(\mathfrak{h}_0) - \mathfrak{h}_0 \in (\tau^n - \mathbf{1})\bondAlg_{\mathrm{loc}}$ has a unique gapped ground state. If $\ell \equiv \pm 1 \pmod 8$, a featureless self-dual phase already exists under unit translation at $n = 1$ (Sec.~\ref{sm:thm1_suf}). If $\gcd(n,\ell) > 1$, a featureless $\tau^n$-invariant self-dual phase exists, realized by a frustration-free parent Hamiltonian (Proposition~\ref{prop:supercell_general}).

Accordingly, for $\ell \not\equiv \pm 1 \pmod 8$ the unit-cell sizes $n$ for which enlarging to an $n$-site unit cell removes the obstruction are exactly the multiples of the prime divisors of $\ell$, and the minimal such unit-cell size is the smallest prime divisor of $\ell$.
\end{proposition}

For example, the minimal unit-cell size removing the obstruction is $3$ for $\ell = 3$ and $\ell = 21$, and $5$ for $\ell = 5$, as summarized in Fig.~\ref{fig:mps_supercell}(b).

\begin{proof}
For odd $\ell$, the shifted cluster polynomial is $\polyEtaPoly_\ell(x) = (x^\ell - 1)/(x - 1)$. Over $\Ftwo$, $(x^\ell - 1)' = x^{\ell - 1}$ is coprime to $x^\ell - 1$, so $\polyEtaPoly_\ell$ is square-free. By $\tau$-invariance of $\casP$ (Lemma~\ref{lem:defect_pairing}), every $v \in W_n = \ker((\tau^n - \mathbf{1})|_{\symGroup})$ satisfies $\casP(v, (\tau^n - \mathbf{1})w) = \casP(\tau^{-n}v, w) + \casP(v, w) = 0$ for all $w \in \symGroup$. Since $\dim W_n + \dim \operatorname{im}((\tau^n - \mathbf{1})|_{\symGroup}) = \dim\symGroup$ and $\casP$ is nondegenerate, the $\casP$-orthogonal complement of $W_n$ is $W_n^\perp = \operatorname{im}((\tau^n - \mathbf{1})|_{\symGroup})$. Setting $d = \gcd(n, \ell)$, we have $p_1(x) := \gcd(\polyEtaPoly_\ell(x), x^n - 1) = (x^d - 1)/(x - 1)$ and $\polyEtaPoly_\ell = p_1 p_2$ with $\gcd(p_1, p_2) = 1$ by square-freeness. For any $v \in W_n \cap W_n^\perp$, we have $p_1(\tau)v = 0$ because both $\polyEtaPoly_\ell(\tau)v = 0$ and $(\tau^n - \mathbf{1})v = 0$, while $p_1 \mid x^n - 1$ implies $\polyEtaPoly_\ell = p_1 p_2 \mid p_2(x^n - 1)$ and hence $p_2(\tau)v = 0$ on $\operatorname{im}((\tau^n - \mathbf{1})|_{\symGroup})$. By B\'ezout's identity for $\gcd(p_1, p_2) = 1$, we obtain $v = 0$, so $W_n \cap W_n^\perp = \{0\}$ and $\casP|_{W_n}$ is nondegenerate. Moreover, $W_n = \ker(p_1(\tau))$ has dimension $\deg p_1 = d - 1$. When $d = \gcd(n, \ell) > 1$, we have $d \ge 3$ and $\dim W_n = d - 1 \ge 2$, so $W_n$ is non-isotropic under $\casP$, and a featureless $\tau^n$-invariant self-dual phase exists by Proposition~\ref{prop:supercell_general}.

Conversely, if $\gcd(n, \ell) = 1$, then $d = 1$ and $W_n = \{0\}$. Because $\tau^\ell = \mathbf{1}$ on $\symGroup$, $\tau$ is a power of $\tau^n$ on $\symGroup$, so the string-order homomorphism $\projIndex$, which commutes with $\tau^n$ by Lemma~\ref{lem:L1_summary}(2), commutes with $\tau$. By Step~9 of Lemma~\ref{lem:L1_summary}, we obtain $\projIndex = u \in \ringB$ [Eq.~\eqref{eq:B_def}] with $u^2 = 1$ [Lemma~\ref{lem:L1_summary}(4)]. If $\polyG = q^2 \tilde{p}$ in $\Ftwo[\coordW]$ with $r = \deg_\coordW q \ge 1$, then $\polyEtaPoly_\ell(x) = x^m\polyG(x + x^{-1}) = [x^r q(x + x^{-1})]^2\,[x^{m - 2r} \tilde{p}(x + x^{-1})]$ in $\Ftwo[x]$, contradicting the square-freeness of $\polyEtaPoly_\ell$, so $\polyG$ is square-free. Consequently, $\ringB$ is a product of fields of characteristic $2$ (Lemma~\ref{lem:primary_decomp}), where $(u + 1)^2 = 0$ implies $u = 1$. Every string-order set is therefore $\graphSet(\mathbf{1})$, and by Step~1 of Proposition~\ref{prop:supercell_general} with $W_n = \{0\}$ only $h = 0$ is allowed, contradicting $f(0) = \polyG'(0) = 1$ for $\ell \not\equiv \pm 1 \pmod 8$ (Proposition~\ref{prop:anomaly_index} and Theorem~\ref{thm:thm1_necessity}). Thus no pure, split, $\tau^n$-invariant, $\symGroup$- and $\kwDual$-symmetric state exists, and applying Lemma~\ref{lem:uniqueness_duality} with $\theta = \kwDual$ and unit-cell size $n$ rules out a unique gapped ground state for any finite-range, $\tau^n$-invariant, $\symGroup$-symmetric self-dual Hamiltonian obeying $\kwDual(\mathfrak{h}_0) - \mathfrak{h}_0 \in (\tau^n - \mathbf{1})\bondAlg_{\mathrm{loc}}$.
\end{proof}

\begin{remark}[Shifted Duality on a Two-Site Unit Cell]
\label{rem:relocated_duality}
The shifted duality $\kwDual_k = \tau^k \circ \kwDual$ obeys $\kwDual_k^2 = \tau^{2k}$ on $\bondAlg$ (Definition~\ref{def:centered_kw}), so invariance under $\tau^n$ and $\kwDual_k$ forces invariance under $\tau^{\gcd(2k, n)}$. Whenever $\tau^k \in \langle \tau^{2k}, \tau^n \rangle$, equivalently $\gcd(2k, n) = \gcd(k, n)$ (in particular for all odd $n$), invariance under $\tau^n$ and $\kwDual_k$ also forces invariance under $\tau^{\gcd(k, n)}$ and centered $\kwDual$, so shifting cannot remove an obstruction present under $\kwDual$ and can reintroduce one when $\gcd(k, n) < n$. For instance, at $\ell = 3$ with $n = 3$ and $k = 1$, centered $\kwDual$ allows a featureless phase by Proposition~\ref{prop:sublattice}, whereas invariance under $\tau^3$ and $\kwDual_1 = \tau \circ \kwDual$ forces invariance under $\tau$ and $\kwDual$, which is obstructed by Theorem~\ref{thm:thm1_necessity}. By contrast, when $\tau^k \notin \langle \tau^{2k}, \tau^n \rangle$, such as for even $n$ and odd $k$, shifting can remove the obstruction, reproducing the staggered two-site SPT phase of Ref.~\cite{SM-Li2024}. At $\ell = 3$, $n = 2$, and $k = 1$, centered $\kwDual$ is obstructed because $\gcd(2, 3) = 1$, whereas the commuting independent staggered stabilizers
\begin{equation}
    \widetilde{K}_j = (-1)^j Z_{j-1} Y_j Z_{j+1} = (-1)^j i X_j O_j
    \label{eq:relocated_witness}
\end{equation}
satisfy $\kwDual(\widetilde{K}_j) = -\widetilde{K}_j$ [from Eq.~\eqref{eq:K_phi_odd}] and $\tau(\widetilde{K}_j) = -\widetilde{K}_{j+1}$, hence $\tau\kwDual(\widetilde{K}_j) = \widetilde{K}_{j+1}$ and $\tau^2(\widetilde{K}_j) = \widetilde{K}_{j+2}$. Thus $H_{\mathrm{alt}} = -\sum_j \widetilde{K}_j$ has a unique gapped ground state with gap $\Delta = 2$ that is invariant under $\symGroup$, $\tau^2$, and $\tau\kwDual$, though not under $\kwDual$ or $\tau$. A general criterion for arbitrary even unit cells remains open.
\end{remark}
\section{Connecting the Lattice Criterion to Categorical Symmetries and Prior LSM Results}
\label{sm:prior_work}

In this section, we support the Main Text Discussion by relating Theorem~\ref{thm:main} to categorical Tambara--Yamagami (TY) and non-invertible anomaly analyses~\cite{SM-Tambara1998,SM-Tambara2000,SM-Chang2019,SM-Thorngren2019,SM-ZhangCordova2024,SM-Antinucci2023,SM-Apte2023}, lattice non-invertible dualities and microscopic quantum channels~\cite{SM-Aasen2020,SM-Lootens2023,SM-OkadaTachikawa2024,SM-SeibergShao2024,SM-Seifnashri2026b}, lattice non-invertible SPT phases~\cite{SM-Seifnashri2024,SM-Fechisin2025}, staggered duality constructions~\cite{SM-Li2024}, prior lattice Lieb--Schultz--Mattis (LSM) results~\cite{SM-Levin2020,SM-YaoOshikawa2021,SM-ChengSeiberg2023,SM-Aksoy2024,SM-Seiberg2024,SM-LiBi2026,SM-Li2024,SM-OgataTasaki2019,SM-OgataTachikawaTasaki2021}, modulated symmetries and their LSM obstructions~\cite{SM-Han2024,SM-Lam2024,SM-Pace2025,SM-Pace2026b,SM-Anakru2026,SM-Ning2026}, and anomaly criteria for self-dual qudit chains~\cite{SM-Cao2024,SM-Li2024}.

\paragraph*{Translation selection and categorical TY comparison.}
For any site-centered cluster with $\polyG(0) = 1$, the symmetry-twisted lifts $\alpha_h = \tilde{\alpha}\circ\beta'_h$ ($h \in \symGroup$) have anomaly exponent $f(h) = f(0) + \qT(h)$ with $f(0) = \polyG'(0) \equiv N_{\mathrm{odd}} \pmod 2$ by Proposition~\ref{prop:anomaly_index} (Sec.~\ref{sec:step3_levin_gu}). Without translation, an unobstructed label $h \in \symGroup$ with $f(h) = 0$ always exists. When $f(0) = 0$, the trivial label $h = 0$ suffices. When $f(0) = 1$, nondegeneracy of the cut pairing $\casP$ on $\symGroup \cong \Ftwo^{2m}$ ($m \ge 1$, Lemma~\ref{lem:defect_pairing}) yields $v, g \in \symGroup$ with $\casP(v, g) = 1$, so the relation $\qT(v + g) = \qT(v) + \qT(g) + 1$ forces $\qT = 1$, and hence $f = 0$, on at least one of $v$, $g$, and $v + g$. Every such label $h$ with $f(h) = 0$ is realized by an explicit $\kwDual$-symmetric SPT state on a sufficiently large unit cell where $h \in W_n$ via the constructive proof of Proposition~\ref{prop:supercell_general} (Sec.~\ref{sm:unit_cell}). Under unit translation $\tau$, the lift $\alpha_h$ shifts to $\alpha_{\tau h}$. Because $\tau - \mathbf{1}$ is invertible on $\symGroup$ (Lemma~\ref{lem:refinement_unique}), $\tau$ permutes all nonzero elements of $\symGroup$ without fixed points and leaves only $h = 0$ invariant. For example, at $\ell = 3$ unit translation cyclically permutes the three nonzero labels, matching the cyclic permutation of the three $\mathrm{Rep}(D_8)$ SPT phases in Ref.~\cite{SM-LiBi2026} and realized on three-site unit cells by Proposition~\ref{prop:sublattice}. Consequently, a $\tau$-invariant self-dual SPT phase exists if and only if $f(0) = \polyG'(0) \equiv N_{\mathrm{odd}} \equiv 0 \pmod 2$.

This lattice picture matches the categorical description of KW self-duality without translation in terms of a Tambara--Yamagami fusion category $\mathrm{TY}(A, \chi, \varepsilon)$~\cite{SM-Tambara1998,SM-Chang2019,SM-Thorngren2019,SM-ZhangCordova2024,SM-Antinucci2023}, specified by a finite abelian group $A$, a symmetric nondegenerate bicharacter $\chi$, and the Frobenius--Schur indicator $\varepsilon = \pm 1$~\cite[Eqs.~(3.8)--(3.9)]{SM-Thorngren2019}. A featureless phase corresponds to a fiber functor of this category~\cite{SM-Thorngren2019}. Taking $A = \symGroup \cong \Ftwo^{2m}$ [Eq.~\eqref{eq:G_kernel_def}], $\chi = (-1)^{\casP}$ [Eq.~\eqref{eq:defect_pairing_def}], and $\varepsilon = +1$, the category $\mathrm{TY}(\symGroup, (-1)^{\casP}, +1)$ always admits fiber functors~\cite[Thm.~3.5, Props.~5.4--5.5]{SM-Tambara2000},~\cite[Sec.~3.2.4]{SM-Thorngren2019} (and equivalently bosonic symmetric Frobenius algebras at $B = A$ in Ref.~\cite[Secs.~3.1, 3.3--3.4]{SM-Antinucci2023}). Specifically, there are $2^{m-1}(2^m + 1)$ fiber functors with trivial automorphism $\sigma = \mathrm{id}$, namely $3$ at $\ell = 3$, $10$ at $\ell = 5$, and $36$ at $\ell = 7$, together with additional fiber functors with $\sigma \neq \mathrm{id}$ for $m \ge 2$~\cite[Props.~5.4--5.5]{SM-Tambara2000}. Self-duality alone is therefore anomaly-free, and for site-centered clusters with a central $Z$ the LSM obstruction of Theorem~\ref{thm:main} arises only when $\kwDual$ is combined with unit translation, which selects the unique $\tau$-invariant label $h = 0$ and quadratic refinement $\qT$ above.

On finite lattices, non-invertible KW dualities can be formulated via topological defect lines and matrix product operator intertwiners~\cite{SM-Aasen2020,SM-Lootens2023}. On infinite spin chains, non-invertible symmetries act locally on operators as quantum operations~\cite{SM-OkadaTachikawa2024}, and concurrent work by Seifnashri and Shao~\cite[Sec.~3, App.~F]{SM-Seifnashri2026b} formalizes microscopic non-invertible symmetries as locality-preserving, dualizable, and pure unital completely positive quantum channels, expressing KW dualities (including the dipolar case) as automorphisms of the symmetric subalgebra (our bond algebra $\bondAlg$) composed with the conditional expectation $\groupAvg\colon \fullAlg \to \bondAlg$. Our self-dual LSM framework works directly on $\bondAlg$ and provides a general criterion for arbitrary finite-range modulated clusters.

\paragraph*{Short clusters and the $\ell = 3$ chain.}
By Proposition~\ref{prop:graph_state_g0}, the site-centered cluster $O_j = Z_{j-1}Z_{j+1}$ without a central $Z$, which has $\polyG = \coordW$ and $\polyG(0) = 0$, corresponds to the stabilizer graph-state Hamiltonian $-\sum_j Z_{j-1}X_jZ_{j+1}$, whose ground state was identified as a $\mathrm{Rep}(D_8)$ SPT phase by Seifnashri and Shao~\cite{SM-Seifnashri2024} and included in the family of Ref.~\cite{SM-LiBi2026} as the case $N = 2$, $\mu = 0$, which has no LSM obstruction (see also Ref.~\cite{SM-Fechisin2025} for group-based generalizations with non-invertible SPT order).

For the $\ell = 3$ chain with $O_j = Z_{j-1}Z_jZ_{j+1}$, $\polyG = 1 + \coordW$, and $\polyG(0) = \polyG'(0) = 1$, Li and Bi~\cite{SM-LiBi2026} derived an obstruction excluding a uniformly gapped phase with a unique ground state along periodic rings of commensurate lengths $L \in 3\Z$, showing that unit translation acts on $\symGroup \cong \Z_2^2$ [Eq.~\eqref{eq:G_kernel_def}] by an automorphism of order three and cyclically permutes the three $\mathrm{Rep}(D_8)$ SPT phases. This obstruction has its infinite-volume counterpart in the $m = 1$ case of Theorem~\ref{thm:main} (Sec.~\ref{sm:thm1_nec}), under which no unique gapped ground state exists, consistent with the gapless critical point of central charge $c \approx 1$ observed numerically in $H = -\sum_j (Z_{j-1}Z_jZ_{j+1} + X_j)$~\cite{SM-KolbPenson1986,SM-AlcarazBarber1987,SM-Udupa2023}. In terms of the anomaly exponent $f(h) = f(0) + \qT(h)$ (Lemma~\ref{lem:refinement_unique}, Proposition~\ref{prop:anomaly_index}), the cut pairing $\casP$ is the off-diagonal bilinear form on $\Z_2^2$ [Eq.~\eqref{eq:defect_pairing_def}]. Unit translation fixes the obstructed label $h = 0$ with $f(0) = 1$ and cyclically permutes the three unobstructed labels $h \neq 0$ with $f(h) = 0$, which correspond in the TY literature to the three fiber functors of $\mathrm{Rep}(D_8) = \mathrm{TY}(\Z_2^2, \chi_{\mathrm{off}}, +1)$~\cite[Sec.~3.2.5]{SM-Thorngren2019},~\cite{SM-Tambara2000}, matching the cyclic SPT permutation of Ref.~\cite{SM-LiBi2026}. Restricting translation symmetry to $\tau^2$ together with the shifted duality $\tau^{\pm 1}\circ\kwDual$ removes the obstruction via the staggered stabilizer Hamiltonian $H_{\mathrm{alt}} = -\sum_j (-1)^j Z_{j-1} Y_j Z_{j+1}$ of Li, Oshikawa, and Yan~\cite[Supplemental Material, Eqs.~(S3) and~(S19)]{SM-Li2024}, as analyzed in Remark~\ref{rem:relocated_duality} (Sec.~\ref{sm:unit_cell}). Reference~\cite{SM-LiBi2026} treats only $\ell = 3$ and $\polyG = \coordW$ for qubits and generalizes instead to three-site qudit dualities.

\paragraph*{Odd-span, on-site, and reflection LSM comparisons.}
For palindromic clusters of odd span $s = 2m + 1$, which cover every contiguous even $\ell = s + 1$ including the transverse-field Ising chain $\polyEta = 1 + x$, the bond-centered duality of Theorem~\ref{thm:odd_span_sm} (Sec.~\ref{sm:thm1_nec}) obeys $\kwDual^2 = \tau$. By Theorem~\ref{thm:odd_span_sm}, no unique gapped ground state exists for any shifted duality $\kwDual_k = \tau^k \circ \kwDual$ and any $n$-site unit cell with $n \ge 1$, because there is no invertible alternating form on $\Ftwo^s$. This agrees with the categorical result that Tambara--Yamagami fusion rules admit no fiber functor unless $|\symGroup|$ is a perfect square~\cite[Sec.~3.2]{SM-Thorngren2019}, since here $|\symGroup| = 2^s$ with $s$ odd. The comparison is only indirect, because $\kwDual^2$ contains a translation and the duality does not generate a fusion category by itself. At $\polyEta = 1 + x$, this provides the infinite-volume counterpart of the finite-ring Ising self-duality theorem of Levin~\cite[Cor.~1]{SM-Levin2020} within the even subspace of the Ising symmetry and the lattice argument of Seiberg, Seifnashri, and Shao~\cite[Sec.~4.2]{SM-Seiberg2024} (building on the non-invertible translation analysis of Ref.~\cite{SM-SeibergShao2024}). Among palindromic clusters with $s = 3$, the contiguous $\ell = 4$ cluster was analyzed on periodic rings of commensurate lengths $L \in 4\Z$ by Li, Oshikawa, and Yan~\cite[Supplemental Material, Example~2, Eqs.~(S45)--(S48)]{SM-Li2024}, who argued by contradiction for short-range entangled states that the four-spin duality excludes a unique gapped ground state under any symmetric perturbation.

Two further 1D LSM frameworks rely on on-site $\Z_2 \times \Z_2$ symmetry combined with translation by Ogata and Tasaki~\cite[Thm.~2.3]{SM-OgataTasaki2019} and on on-site $\Z_2 \times \Z_2$ (and general finite group) symmetry combined with translation or site-centered reflection by Ogata, Tachikawa, and Tasaki~\cite[Cors.~1--2, Thms.~4--5]{SM-OgataTachikawaTasaki2021}, while related twisted-boundary-condition and anomaly-matching frameworks connect lattice LSM obstructions to 't~Hooft anomalies and gauging-induced duality webs~\cite{SM-YaoOshikawa2021,SM-ChengSeiberg2023,SM-Aksoy2024}. By contrast, every modulated chain whose cluster has a central $Z$ [$\polyG(0) = 1$] (Definition~\ref{def:coord_ring_b}) obeys $\ker(\tau - \mathbf{1})|_{\symGroup} = \{0\}$ (Lemma~\ref{lem:refinement_unique}), so $\symGroup$ contains no nontrivial uniform spin flip, for example at $\ell = 3$ and $5$. Moreover, for any $\polyG$ with $\polyG(0) = 1$, no pure, $\tau$-invariant, $\symGroup$- and $\kwDual$-symmetric Pauli stabilizer state exists under unit translation (Sec.~\ref{sec:trivially_gapped_witness_branch}), so the classes with $\polyG(0) = 1$ that allow a featureless phase require non-stabilizer states, such as $\PsiSeven$, under unit translation (Sec.~\ref{sm:thm1_suf}, Proposition~\ref{prop:mps_inj_l7}).

\paragraph*{LSM obstructions for other modulated symmetries.}
Following the study and classification of 1D SPT phases protected by dipolar~\cite{SM-Lam2024} and more general modulated symmetries~\cite{SM-Han2024}, LSM obstructions for invertible modulated symmetries, without a self-duality, follow from the interplay of the symmetry with translation and have been derived from symmetry topological field theory (SymTFT) enriched by spacetime symmetries~\cite{SM-Pace2025}, stratified anomalies~\cite{SM-Pace2026b}, and matrix product states~\cite{SM-Anakru2026,SM-Ning2026}. For exponential symmetries of qudit chains, Refs.~\cite{SM-Pace2025,SM-Ning2026} also obtain LSM obstructions from a Kramers--Wannier self-duality combined with a spatial reflection. For qubits, exponential modulation is trivial because $1$ is the only nonzero element of $\Ftwo$. For every non-palindromic Pauli-$Z$ cluster, the corresponding obstruction under unit translation and reflection duality is established in Theorem~\ref{thm:main} (Proposition~\ref{prop:nonpalindromic_dr_proof}, Sec.~\ref{sm:thm1_nec}).

\paragraph*{Anomaly criteria for qudit dualities.}
Two earlier works give criteria for qudit chains without imposing unit translation as a separate symmetry. Cao, Li, and Yamazaki~\cite[Sec.~4.1]{SM-Cao2024} show that the Kramers--Wannier symmetry of the $\Z_N$ dipole chain is anomaly-free if and only if $x^2 \equiv -1 \pmod N$ has an integer solution. Li, Oshikawa, and Yan~\cite[Thm.~1]{SM-Li2024} prove the analogous statement modulo a prime $p$ for three-site dualities combined with a spatial reflection, where the characteristic polynomial is assumed to have both roots nonzero in $\Fp$. At $p = 2$, this assumption selects $1 + x^2$, namely the cluster $Z_{j-1}Z_{j+1}$, and excludes the $\ell = 3$ cluster. Both conditions hold automatically for qubits, where $-1 \equiv 1 \pmod 2$, in agreement with the self-dual SPT phase of the cluster chain. For the $\ell = 3$ duality, Li and Bi~\cite{SM-LiBi2026} argue that the permutation of the three phases under inversion symmetry, unlike the cyclic permutation under unit translation, produces no obstruction.
\section{VUMPS Numerical Details for the \texorpdfstring{$\ell = 7$}{l = 7} Self-Dual SPT Phase}
\label{sm:numerics}

In this section, we provide the numerical details supporting the End Matter and Main Text Fig.~\ref{fig:vumps}.
There we give the matrix product operator (MPO) bond dimensions, correlation length $\xi$, self-dual string order parameter $\mathcal{S}$, and eightfold Schmidt multiplet splitting $\delta_{\mathrm{deg}}$ along the self-dual path $H(t) = (1 - t)H_0^{(7)} + t\Hsym$ ($t \in [0, 1]$).
Here, $H_0^{(7)} = -\sum_j (O_j + X_j)$ and $\Hsym$ is the $\ell = 7$ frustration-free parent Hamiltonian of the exact $\chi = 40$ injective MPS $\PsiSeven$ (Proposition~\ref{prop:mps_inj_l7} and Eq.~\eqref{eq:H_sym_def} in Sec.~\ref{sm:thm1_suf}).
To represent $H(t)$ as a translation-invariant MPO for VUMPS, we decompose the $12$-site local projector $\mathbf{1} - \mathcal{P}_j$ and the corresponding $18$-site dual projector $\kwDual(\mathbf{1} - \mathcal{P}_j)$ into single-site MPO tensors by sequential singular value decomposition.
In this process, we discard numerically zero singular values below $10^{-13}$ relative to the largest singular value, without imposing an upper bound on the bond dimension.
We include the exact MPO representation of $H_0^{(7)}$ when $t < 1$.
With this MPO, the exact $\chi = 40$ ground state $\PsiSeven$ has energy density $|e| < 10^{-15}$, and independent term-by-term Pauli-string calculations on representative states agree with the MPO energies to within $3.2 \times 10^{-14}$.

\paragraph*{VUMPS parameters and convergence.}
We optimize uniform MPS of bond dimension $\chi$ directly in the thermodynamic limit using VUMPS~\cite{SM-ZaunerStauber2018} in the mixed-canonical gauge with left- and right-canonical tensors $A_L, A_R$ and center-site tensor $A_C$.
We use the normalized tangent-space gradient norm
\begin{equation}
    \epsilon_{\mathrm{res}} = \frac{\bigl\lVert (\mathbf{1} - A_L A_L^\dagger)\, H_{A_C}\, A_C \bigr\rVert}{\lVert A_C \rVert}
    \label{eq:vumps_res}
\end{equation}
where $H_{A_C}$ is the effective one-site Hamiltonian and $\mathbf{1} - A_L A_L^\dagger$ projects onto the left null space of $A_L$, together with the iterative energy-density range $\delta e_k$ over the final $k$ iterations to determine convergence.
A state is strictly converged when $\epsilon_{\mathrm{res}} \le 10^{-5}$ with $\delta e_{20} < 10^{-9}$ for $\chi = 64, 128$, or $\epsilon_{\mathrm{res}} \le 10^{-4}$ with $\delta e_{20} < 10^{-8}$ for $\chi = 256$.
At $\chi = 512$, VUMPS calculations with relaxed convergence tolerances reach $\delta e_{10} \le 2.7 \times 10^{-7}$ and $\delta e_{100} \le 4.2 \times 10^{-6}$ at $\epsilon_{\mathrm{res}} \in [1.08, 7.57] \times 10^{-3}$.
These iterative energy variations shift the interpolated crossing $t^*(512) = 0.6148$ by less than $10^{-5}$, which is much smaller than the finite-$\chi$ shift from $\chi = 256$ to $512$.
Accordingly, $\chi = 512$ states are used only for the energy-density crossings in Main Text Fig.~\ref{fig:vumps}(b) (diamonds) and the finite-$\chi$ analysis below.
Near the transition $t \in [0.60, 0.66]$, we obtain the $\symGroup$-SSB branch by sweeping upward in $t$ from an ordered initial state and the SPT branch by sweeping downward from $\PsiSeven$, using each state to initialize the next value of $t$.
At $t = 1$, VUMPS at $\chi = 64$ converges directly to $\PsiSeven$ with energy density $|e| < 10^{-15}$ and per-site fidelity within $10^{-14}$ of unity.
Because $\symGroup$ has period $7$ while our VUMPS ansatz enforces unit translation invariance, we also repeat the $t = 0.620$, $\chi = 128$ optimizations with a $7$-site unit cell ($n = 7$) to check whether there exists spontaneous translation symmetry breaking.
The energy densities obtained with $7$-site and single-site unit cells agree to $|\Delta e| \le 3.5 \times 10^{-13}$ on the SPT branch and $|\Delta e| = 2.0 \times 10^{-10}$ on the $\symGroup$-SSB branch.

In Main Text Fig.~\ref{fig:vumps}(a), we plot the order parameter $\mathcal{O}$ of strictly converged states at $\chi = 256$ (with the PM points shown as open circles obtained directly at $t = 0$ and from the $\symGroup$-SSB states by $\kwDual$ duality for $0 < t < t^*$), $\chi = 128$ at $t = 0.80$, and exact $\PsiSeven$ at $t = 1$.
In Main Text Fig.~\ref{fig:vumps}(b), we plot the energy-density difference $\Delta E$ ($\symGroup$-SSB minus SPT) of $\chi = 64, 128, 256$ across $t \in [0.60, 0.63]$ and $\chi = 512$ at $t \in \{0.610, 0.615, 0.620\}$.
In Main Text Fig.~\ref{fig:vumps}(c) and the End Matter, we use strictly converged states along the SPT branch at $\chi = 128$ in $t \in [0.60, 0.80]$ and $\chi = 256$ in $t \in [0.60, 0.70]$ (including the metastable states just below $t^*$), all satisfying $\epsilon_{\mathrm{res}} \le 5.4 \times 10^{-5}$, with the exact $\PsiSeven$ at $t = 1$ for the SPT diagnostics.
Separately, along the SPT branch, the eightfold Schmidt multiplet splitting $\delta_{\mathrm{deg}} = \max_{0 \le n < 4}(s_{8n+1} - s_{8n+8})/s_{8n+1}$ satisfies $\delta_{\mathrm{deg}} \le 1.4 \times 10^{-6}$ for $\chi = 128, 256$ and $\delta_{\mathrm{deg}} \le 9.5 \times 10^{-3}$ for $\chi = 64$.
In the inset of Main Text Fig.~\ref{fig:vumps}(c), the third and fourth eightfold Schmidt multiplets of $\PsiSeven$ coincide at $-\ln s_k^2 = 6\ln 2$, producing the plateau of $16$ levels at $k = 17, \dots, 32$.
To confirm that the SPT branch away from the exact point has the same $H^2(\symGroup, U(1))$ cohomology class as $\PsiSeven$, we extract the unitary virtual symmetry operators $V_a \in \mathbb{C}^{\chi \times \chi}$ of the six generators $g^{(a)} \in \symGroup$ ($a = 1, \dots, 6$) from the period-$7$ mixed transfer matrices in the left-canonical gauge~\cite{SM-Pollmann2012}.
These generators are defined by $g^{(a)}_j = 1$ for $j \equiv 0, a \pmod 7$ and $g^{(a)}_j = 0$ otherwise.
For the SPT-branch states used in Main Text Fig.~\ref{fig:vumps}(c) ($\chi = 128$ in $t \in [0.60, 0.80]$ and $\chi = 256$ in $t \in [0.60, 0.70]$) except $t = 0.660$ at $\chi = 256$ (where $\chi = 128$ satisfies the bound), as well as $\PsiSeven$ at $t = 1$, the virtual commutators obey $\sqrt{\operatorname{tr}(M^\dagger M)/\chi} \le 10^{-5}$ for $M = V_a V_b V_a^\dagger V_b^\dagger - \omega_{ab}\mathbf{1}_\chi$, with quantized signs $\omega_{ab} = (-1)^{\casP(g^{(a)}, g^{(b)})}$ matching the cut pairing [Eq.~\eqref{eq:defect_pairing_def}].

\paragraph*{Phase boundary and finite-$\chi$ behavior.}
At $t = 0$, independent VUMPS runs directly confirm PM--$\symGroup$-SSB coexistence up to $\chi = 1024$, with $|e_{\mathrm{PM}} - e_{\mathrm{SSB}}| = 6.4 \times 10^{-10}$ and $\mathcal{O} = \pm 0.6746$. Linear interpolation of $\Delta E$ yields crossings at $t^*(64) = 0.6186$, $t^*(128) = 0.6174$, $t^*(256) = 0.6164$, and $t^*(512) = 0.6148$, shifting slowly toward smaller $t$ as $\chi$ increases. Near the crossing ($t = 0.615$), the correlation lengths have not yet saturated at $\chi = 512$ ($\xi_{\mathrm{SSB}} = 10.19$ and $\xi_{\mathrm{SPT}} = 7.51$), while $\Delta E$ crosses zero with a finite slope and the $\symGroup$-SSB branch retains a finite order parameter ($\mathcal{O} = 0.112$ at $\chi = 256$ and $0.099$ at $\chi = 512$), consistent with a first-order transition around $t^* \approx 0.61$. Deeper inside the SPT phase, finite-$\chi$ effects become small, with the $\chi = 128$ and $\chi = 256$ curves agreeing within $1\%$ by $t = 0.70$ [Main Text Fig.~\ref{fig:vumps}(c)].

\makeatletter\def\bibsection{\section*{References}\@nobreaktrue}\makeatother
\begingroup
\renewcommand{\label}[1]{}
\endgroup


\begin{thebibliography}{85}%
\makeatletter
\providecommand \@ifxundefined [1]{%
 \@ifx{#1\undefined}
}%
\providecommand \@ifnum [1]{%
 \ifnum #1\expandafter \@firstoftwo
 \else \expandafter \@secondoftwo
 \fi
}%
\providecommand \@ifx [1]{%
 \ifx #1\expandafter \@firstoftwo
 \else \expandafter \@secondoftwo
 \fi
}%
\providecommand \natexlab [1]{#1}%
\providecommand \enquote  [1]{``#1''}%
\providecommand \bibnamefont  [1]{#1}%
\providecommand \bibfnamefont [1]{#1}%
\providecommand \citenamefont [1]{#1}%
\providecommand \href@noop [0]{\@secondoftwo}%
\providecommand \href [0]{\begingroup \@sanitize@url \@href}%
\providecommand \@href[1]{\@@startlink{#1}\@@href}%
\providecommand \@@href[1]{\endgroup#1\@@endlink}%
\providecommand \@sanitize@url [0]{\catcode `\\12\catcode `\$12\catcode
  `\&12\catcode `\#12\catcode `\^12\catcode `\_12\catcode `\%12\relax}%
\providecommand \@@startlink[1]{}%
\providecommand \@@endlink[0]{}%
\providecommand \url  [0]{\begingroup\@sanitize@url \@url }%
\providecommand \@url [1]{\endgroup\@href {#1}{\urlprefix }}%
\providecommand \urlprefix  [0]{URL }%
\providecommand \Eprint [0]{\href }%
\providecommand \doibase [0]{https://doi.org/}%
\providecommand \selectlanguage [0]{\@gobble}%
\providecommand \bibinfo  [0]{\@secondoftwo}%
\providecommand \bibfield  [0]{\@secondoftwo}%
\providecommand \translation [1]{[#1]}%
\providecommand \BibitemOpen [0]{}%
\providecommand \bibitemStop [0]{}%
\providecommand \bibitemNoStop [0]{.\EOS\space}%
\providecommand \EOS [0]{\spacefactor3000\relax}%
\providecommand \BibitemShut  [1]{\csname bibitem#1\endcsname}%
\let\auto@bib@innerbib\@empty
\bibitem [{\citenamefont {Lieb}\ \emph {et~al.}(1961)\citenamefont {Lieb},
  \citenamefont {Schultz},\ and\ \citenamefont {Mattis}}]{Lieb1961}%
  \BibitemOpen
  \bibfield  {author} {\bibinfo {author} {\bibfnamefont {E.}~\bibnamefont
  {Lieb}}, \bibinfo {author} {\bibfnamefont {T.}~\bibnamefont {Schultz}},\ and\
  \bibinfo {author} {\bibfnamefont {D.}~\bibnamefont {Mattis}},\ }\bibfield
  {title} {\bibinfo {title} {Two soluble models of an antiferromagnetic
  chain},\ }\href {https://doi.org/10.1016/0003-4916(61)90115-4} {\bibfield
  {journal} {\bibinfo  {journal} {Ann. Phys.}\ }\textbf {\bibinfo {volume}
  {16}},\ \bibinfo {pages} {407} (\bibinfo {year} {1961})}\BibitemShut
  {NoStop}%
\bibitem [{\citenamefont {Affleck}\ and\ \citenamefont
  {Lieb}(1986)}]{Affleck1986}%
  \BibitemOpen
  \bibfield  {author} {\bibinfo {author} {\bibfnamefont {I.}~\bibnamefont
  {Affleck}}\ and\ \bibinfo {author} {\bibfnamefont {E.~H.}\ \bibnamefont
  {Lieb}},\ }\bibfield  {title} {\bibinfo {title} {A proof of part of
  {Haldane}'s conjecture on spin chains},\ }\href
  {https://doi.org/10.1007/BF00400304} {\bibfield  {journal} {\bibinfo
  {journal} {Lett. Math. Phys.}\ }\textbf {\bibinfo {volume} {12}},\ \bibinfo
  {pages} {57} (\bibinfo {year} {1986})}\BibitemShut {NoStop}%
\bibitem [{\citenamefont {Oshikawa}(2000)}]{Oshikawa2000}%
  \BibitemOpen
  \bibfield  {author} {\bibinfo {author} {\bibfnamefont {M.}~\bibnamefont
  {Oshikawa}},\ }\bibfield  {title} {\bibinfo {title} {Commensurability,
  excitation gap, and topology in quantum many-particle systems on a periodic
  lattice},\ }\href {https://doi.org/10.1103/PhysRevLett.84.1535} {\bibfield
  {journal} {\bibinfo  {journal} {Phys. Rev. Lett.}\ }\textbf {\bibinfo
  {volume} {84}},\ \bibinfo {pages} {1535} (\bibinfo {year} {2000})},\ \Eprint
  {https://arxiv.org/abs/cond-mat/9911137} {arXiv:cond-mat/9911137}
  \BibitemShut {NoStop}%
\bibitem [{\citenamefont {Hastings}(2004)}]{Hastings2004}%
  \BibitemOpen
  \bibfield  {author} {\bibinfo {author} {\bibfnamefont {M.~B.}\ \bibnamefont
  {Hastings}},\ }\bibfield  {title} {\bibinfo {title}
  {{Lieb}--{Schultz}--{Mattis} in higher dimensions},\ }\href
  {https://doi.org/10.1103/PhysRevB.69.104431} {\bibfield  {journal} {\bibinfo
  {journal} {Phys. Rev. B}\ }\textbf {\bibinfo {volume} {69}},\ \bibinfo
  {pages} {104431} (\bibinfo {year} {2004})},\ \Eprint
  {https://arxiv.org/abs/cond-mat/0305505} {arXiv:cond-mat/0305505}
  \BibitemShut {NoStop}%
\bibitem [{\citenamefont {Ogata}\ and\ \citenamefont
  {Tasaki}(2019)}]{OgataTasaki2019}%
  \BibitemOpen
  \bibfield  {author} {\bibinfo {author} {\bibfnamefont {Y.}~\bibnamefont
  {Ogata}}\ and\ \bibinfo {author} {\bibfnamefont {H.}~\bibnamefont {Tasaki}},\
  }\bibfield  {title} {\bibinfo {title} {{Lieb}--{Schultz}--{Mattis} type
  theorems for quantum spin chains without continuous symmetry},\ }\href
  {https://doi.org/10.1007/s00220-019-03343-5} {\bibfield  {journal} {\bibinfo
  {journal} {Commun. Math. Phys.}\ }\textbf {\bibinfo {volume} {372}},\
  \bibinfo {pages} {951} (\bibinfo {year} {2019})},\ \Eprint
  {https://arxiv.org/abs/1808.08740} {arXiv:1808.08740 [math-ph]} \BibitemShut
  {NoStop}%
\bibitem [{\citenamefont {Ogata}\ \emph {et~al.}(2021)\citenamefont {Ogata},
  \citenamefont {Tachikawa},\ and\ \citenamefont
  {Tasaki}}]{OgataTachikawaTasaki2021}%
  \BibitemOpen
  \bibfield  {author} {\bibinfo {author} {\bibfnamefont {Y.}~\bibnamefont
  {Ogata}}, \bibinfo {author} {\bibfnamefont {Y.}~\bibnamefont {Tachikawa}},\
  and\ \bibinfo {author} {\bibfnamefont {H.}~\bibnamefont {Tasaki}},\
  }\bibfield  {title} {\bibinfo {title} {General {Lieb}--{Schultz}--{Mattis}
  type theorems for quantum spin chains},\ }\href
  {https://doi.org/10.1007/s00220-021-04116-9} {\bibfield  {journal} {\bibinfo
  {journal} {Commun. Math. Phys.}\ }\textbf {\bibinfo {volume} {385}},\
  \bibinfo {pages} {79} (\bibinfo {year} {2021})},\ \Eprint
  {https://arxiv.org/abs/2004.06458} {arXiv:2004.06458 [math-ph]} \BibitemShut
  {NoStop}%
\bibitem [{\citenamefont {Yao}\ and\ \citenamefont
  {Oshikawa}(2021)}]{YaoOshikawa2021}%
  \BibitemOpen
  \bibfield  {author} {\bibinfo {author} {\bibfnamefont {Y.}~\bibnamefont
  {Yao}}\ and\ \bibinfo {author} {\bibfnamefont {M.}~\bibnamefont {Oshikawa}},\
  }\bibfield  {title} {\bibinfo {title} {Twisted boundary condition and
  {Lieb}--{Schultz}--{Mattis} ingappability for discrete symmetries},\ }\href
  {https://doi.org/10.1103/PhysRevLett.126.217201} {\bibfield  {journal}
  {\bibinfo  {journal} {Phys. Rev. Lett.}\ }\textbf {\bibinfo {volume} {126}},\
  \bibinfo {pages} {217201} (\bibinfo {year} {2021})},\ \Eprint
  {https://arxiv.org/abs/2010.09244} {arXiv:2010.09244 [cond-mat.str-el]}
  \BibitemShut {NoStop}%
\bibitem [{\citenamefont {Cheng}\ \emph {et~al.}(2016)\citenamefont {Cheng},
  \citenamefont {Zaletel}, \citenamefont {Barkeshli}, \citenamefont
  {Vishwanath},\ and\ \citenamefont {Bonderson}}]{Cheng2016}%
  \BibitemOpen
  \bibfield  {author} {\bibinfo {author} {\bibfnamefont {M.}~\bibnamefont
  {Cheng}}, \bibinfo {author} {\bibfnamefont {M.}~\bibnamefont {Zaletel}},
  \bibinfo {author} {\bibfnamefont {M.}~\bibnamefont {Barkeshli}}, \bibinfo
  {author} {\bibfnamefont {A.}~\bibnamefont {Vishwanath}},\ and\ \bibinfo
  {author} {\bibfnamefont {P.}~\bibnamefont {Bonderson}},\ }\bibfield  {title}
  {\bibinfo {title} {Translational symmetry and microscopic constraints on
  symmetry-enriched topological phases: {A} view from the surface},\ }\href
  {https://doi.org/10.1103/PhysRevX.6.041068} {\bibfield  {journal} {\bibinfo
  {journal} {Phys. Rev. X}\ }\textbf {\bibinfo {volume} {6}},\ \bibinfo {pages}
  {041068} (\bibinfo {year} {2016})},\ \Eprint
  {https://arxiv.org/abs/1511.02263} {arXiv:1511.02263 [cond-mat.str-el]}
  \BibitemShut {NoStop}%
\bibitem [{\citenamefont {Cho}\ \emph {et~al.}(2017)\citenamefont {Cho},
  \citenamefont {Hsieh},\ and\ \citenamefont {Ryu}}]{Cho2017}%
  \BibitemOpen
  \bibfield  {author} {\bibinfo {author} {\bibfnamefont {G.~Y.}\ \bibnamefont
  {Cho}}, \bibinfo {author} {\bibfnamefont {C.-T.}\ \bibnamefont {Hsieh}},\
  and\ \bibinfo {author} {\bibfnamefont {S.}~\bibnamefont {Ryu}},\ }\bibfield
  {title} {\bibinfo {title} {Anomaly manifestation of
  {Lieb}--{Schultz}--{Mattis} theorem and topological phases},\ }\href
  {https://doi.org/10.1103/PhysRevB.96.195105} {\bibfield  {journal} {\bibinfo
  {journal} {Phys. Rev. B}\ }\textbf {\bibinfo {volume} {96}},\ \bibinfo
  {pages} {195105} (\bibinfo {year} {2017})},\ \Eprint
  {https://arxiv.org/abs/1705.03892} {arXiv:1705.03892 [cond-mat.str-el]}
  \BibitemShut {NoStop}%
\bibitem [{\citenamefont {Else}\ and\ \citenamefont
  {Thorngren}(2020)}]{ElseThorngren2020}%
  \BibitemOpen
  \bibfield  {author} {\bibinfo {author} {\bibfnamefont {D.~V.}\ \bibnamefont
  {Else}}\ and\ \bibinfo {author} {\bibfnamefont {R.}~\bibnamefont
  {Thorngren}},\ }\bibfield  {title} {\bibinfo {title} {Topological theory of
  {Lieb}--{Schultz}--{Mattis} theorems in quantum spin systems},\ }\href
  {https://doi.org/10.1103/PhysRevB.101.224437} {\bibfield  {journal} {\bibinfo
   {journal} {Phys. Rev. B}\ }\textbf {\bibinfo {volume} {101}},\ \bibinfo
  {pages} {224437} (\bibinfo {year} {2020})},\ \Eprint
  {https://arxiv.org/abs/1907.08204} {arXiv:1907.08204 [cond-mat.str-el]}
  \BibitemShut {NoStop}%
\bibitem [{\citenamefont {Cheng}\ and\ \citenamefont
  {Seiberg}(2023)}]{ChengSeiberg2023}%
  \BibitemOpen
  \bibfield  {author} {\bibinfo {author} {\bibfnamefont {M.}~\bibnamefont
  {Cheng}}\ and\ \bibinfo {author} {\bibfnamefont {N.}~\bibnamefont
  {Seiberg}},\ }\bibfield  {title} {\bibinfo {title}
  {{Lieb}--{Schultz}--{Mattis}, {Luttinger}, and 't~{Hooft} --- anomaly
  matching in lattice systems},\ }\href
  {https://doi.org/10.21468/SciPostPhys.15.2.051} {\bibfield  {journal}
  {\bibinfo  {journal} {SciPost Phys.}\ }\textbf {\bibinfo {volume} {15}},\
  \bibinfo {pages} {051} (\bibinfo {year} {2023})},\ \Eprint
  {https://arxiv.org/abs/2211.12543} {arXiv:2211.12543 [cond-mat.str-el]}
  \BibitemShut {NoStop}%
\bibitem [{\citenamefont {Aksoy}\ \emph {et~al.}(2024)\citenamefont {Aksoy},
  \citenamefont {Mudry}, \citenamefont {Furusaki},\ and\ \citenamefont
  {Tiwari}}]{Aksoy2024}%
  \BibitemOpen
  \bibfield  {author} {\bibinfo {author} {\bibfnamefont {{\"O}.~M.}\
  \bibnamefont {Aksoy}}, \bibinfo {author} {\bibfnamefont {C.}~\bibnamefont
  {Mudry}}, \bibinfo {author} {\bibfnamefont {A.}~\bibnamefont {Furusaki}},\
  and\ \bibinfo {author} {\bibfnamefont {A.}~\bibnamefont {Tiwari}},\
  }\bibfield  {title} {\bibinfo {title} {{Lieb}--{Schultz}--{Mattis} anomalies
  and web of dualities induced by gauging in quantum spin chains},\ }\href
  {https://doi.org/10.21468/SciPostPhys.16.1.022} {\bibfield  {journal}
  {\bibinfo  {journal} {SciPost Phys.}\ }\textbf {\bibinfo {volume} {16}},\
  \bibinfo {pages} {022} (\bibinfo {year} {2024})},\ \Eprint
  {https://arxiv.org/abs/2308.00743} {arXiv:2308.00743 [cond-mat.str-el]}
  \BibitemShut {NoStop}%
\bibitem [{\citenamefont {McGreevy}(2023)}]{McGreevy2023}%
  \BibitemOpen
  \bibfield  {author} {\bibinfo {author} {\bibfnamefont {J.}~\bibnamefont
  {McGreevy}},\ }\bibfield  {title} {\bibinfo {title} {Generalized symmetries
  in condensed matter},\ }\href
  {https://doi.org/10.1146/annurev-conmatphys-040721-021029} {\bibfield
  {journal} {\bibinfo  {journal} {Annu. Rev. Condens. Matter Phys.}\ }\textbf
  {\bibinfo {volume} {14}},\ \bibinfo {pages} {57} (\bibinfo {year} {2023})},\
  \Eprint {https://arxiv.org/abs/2204.03045} {arXiv:2204.03045
  [cond-mat.str-el]} \BibitemShut {NoStop}%
\bibitem [{\citenamefont {Shao}(2023)}]{Shao2023}%
  \BibitemOpen
  \bibfield  {author} {\bibinfo {author} {\bibfnamefont {S.-H.}\ \bibnamefont
  {Shao}},\ }\href@noop {} {\bibinfo {title} {What's done cannot be undone:
  {TASI} lectures on non-invertible symmetries}} (\bibinfo {year} {2023}),\
  \Eprint {https://arxiv.org/abs/2308.00747} {arXiv:2308.00747 [hep-th]}
  \BibitemShut {NoStop}%
\bibitem [{\citenamefont {Kramers}\ and\ \citenamefont
  {Wannier}(1941)}]{Kramers1941}%
  \BibitemOpen
  \bibfield  {author} {\bibinfo {author} {\bibfnamefont {H.~A.}\ \bibnamefont
  {Kramers}}\ and\ \bibinfo {author} {\bibfnamefont {G.~H.}\ \bibnamefont
  {Wannier}},\ }\bibfield  {title} {\bibinfo {title} {Statistics of the
  two-dimensional ferromagnet. {Part I}},\ }\href
  {https://doi.org/10.1103/PhysRev.60.252} {\bibfield  {journal} {\bibinfo
  {journal} {Phys. Rev.}\ }\textbf {\bibinfo {volume} {60}},\ \bibinfo {pages}
  {252} (\bibinfo {year} {1941})}\BibitemShut {NoStop}%
\bibitem [{\citenamefont {Seiberg}\ and\ \citenamefont
  {Shao}(2024)}]{SeibergShao2024}%
  \BibitemOpen
  \bibfield  {author} {\bibinfo {author} {\bibfnamefont {N.}~\bibnamefont
  {Seiberg}}\ and\ \bibinfo {author} {\bibfnamefont {S.-H.}\ \bibnamefont
  {Shao}},\ }\bibfield  {title} {\bibinfo {title} {{Majorana} chain and {Ising}
  model --- (non-invertible) translations, anomalies, and emanant symmetries},\
  }\href {https://doi.org/10.21468/SciPostPhys.16.3.064} {\bibfield  {journal}
  {\bibinfo  {journal} {SciPost Phys.}\ }\textbf {\bibinfo {volume} {16}},\
  \bibinfo {pages} {064} (\bibinfo {year} {2024})},\ \Eprint
  {https://arxiv.org/abs/2307.02534} {arXiv:2307.02534 [cond-mat.str-el]}
  \BibitemShut {NoStop}%
\bibitem [{\citenamefont {Seiberg}\ \emph {et~al.}(2024)\citenamefont
  {Seiberg}, \citenamefont {Seifnashri},\ and\ \citenamefont
  {Shao}}]{Seiberg2024}%
  \BibitemOpen
  \bibfield  {author} {\bibinfo {author} {\bibfnamefont {N.}~\bibnamefont
  {Seiberg}}, \bibinfo {author} {\bibfnamefont {S.}~\bibnamefont
  {Seifnashri}},\ and\ \bibinfo {author} {\bibfnamefont {S.-H.}\ \bibnamefont
  {Shao}},\ }\bibfield  {title} {\bibinfo {title} {Non-invertible symmetries
  and {LSM}-type constraints on a tensor product {Hilbert} space},\ }\href
  {https://doi.org/10.21468/SciPostPhys.16.6.154} {\bibfield  {journal}
  {\bibinfo  {journal} {SciPost Phys.}\ }\textbf {\bibinfo {volume} {16}},\
  \bibinfo {pages} {154} (\bibinfo {year} {2024})},\ \Eprint
  {https://arxiv.org/abs/2401.12281} {arXiv:2401.12281} \BibitemShut {NoStop}%
\bibitem [{\citenamefont {Levin}(2020)}]{Levin2020}%
  \BibitemOpen
  \bibfield  {author} {\bibinfo {author} {\bibfnamefont {M.}~\bibnamefont
  {Levin}},\ }\bibfield  {title} {\bibinfo {title} {Constraints on order and
  disorder parameters in quantum spin chains},\ }\href
  {https://doi.org/10.1007/s00220-020-03802-4} {\bibfield  {journal} {\bibinfo
  {journal} {Commun. Math. Phys.}\ }\textbf {\bibinfo {volume} {378}},\
  \bibinfo {pages} {1081} (\bibinfo {year} {2020})},\ \Eprint
  {https://arxiv.org/abs/1903.09028} {arXiv:1903.09028} \BibitemShut {NoStop}%
\bibitem [{\citenamefont {Chen}\ \emph
  {et~al.}(2011{\natexlab{a}})\citenamefont {Chen}, \citenamefont {Gu},\ and\
  \citenamefont {Wen}}]{ChenGuWen2011}%
  \BibitemOpen
  \bibfield  {author} {\bibinfo {author} {\bibfnamefont {X.}~\bibnamefont
  {Chen}}, \bibinfo {author} {\bibfnamefont {Z.-C.}\ \bibnamefont {Gu}},\ and\
  \bibinfo {author} {\bibfnamefont {X.-G.}\ \bibnamefont {Wen}},\ }\bibfield
  {title} {\bibinfo {title} {Classification of gapped symmetric phases in
  one-dimensional spin systems},\ }\href
  {https://doi.org/10.1103/PhysRevB.83.035107} {\bibfield  {journal} {\bibinfo
  {journal} {Phys. Rev. B}\ }\textbf {\bibinfo {volume} {83}},\ \bibinfo
  {pages} {035107} (\bibinfo {year} {2011}{\natexlab{a}})},\ \Eprint
  {https://arxiv.org/abs/1008.3745} {arXiv:1008.3745 [cond-mat.str-el]}
  \BibitemShut {NoStop}%
\bibitem [{\citenamefont {Pollmann}\ \emph {et~al.}(2010)\citenamefont
  {Pollmann}, \citenamefont {Turner}, \citenamefont {Berg},\ and\ \citenamefont
  {Oshikawa}}]{Pollmann2010}%
  \BibitemOpen
  \bibfield  {author} {\bibinfo {author} {\bibfnamefont {F.}~\bibnamefont
  {Pollmann}}, \bibinfo {author} {\bibfnamefont {A.~M.}\ \bibnamefont
  {Turner}}, \bibinfo {author} {\bibfnamefont {E.}~\bibnamefont {Berg}},\ and\
  \bibinfo {author} {\bibfnamefont {M.}~\bibnamefont {Oshikawa}},\ }\bibfield
  {title} {\bibinfo {title} {Entanglement spectrum of a topological phase in
  one dimension},\ }\href {https://doi.org/10.1103/PhysRevB.81.064439}
  {\bibfield  {journal} {\bibinfo  {journal} {Phys. Rev. B}\ }\textbf {\bibinfo
  {volume} {81}},\ \bibinfo {pages} {064439} (\bibinfo {year} {2010})},\
  \Eprint {https://arxiv.org/abs/0910.1811} {arXiv:0910.1811 [cond-mat.str-el]}
  \BibitemShut {NoStop}%
\bibitem [{\citenamefont {Seifnashri}\ and\ \citenamefont
  {Shao}(2024)}]{Seifnashri2024}%
  \BibitemOpen
  \bibfield  {author} {\bibinfo {author} {\bibfnamefont {S.}~\bibnamefont
  {Seifnashri}}\ and\ \bibinfo {author} {\bibfnamefont {S.-H.}\ \bibnamefont
  {Shao}},\ }\bibfield  {title} {\bibinfo {title} {Cluster state as a
  noninvertible symmetry-protected topological phase},\ }\href
  {https://doi.org/10.1103/PhysRevLett.133.116601} {\bibfield  {journal}
  {\bibinfo  {journal} {Phys. Rev. Lett.}\ }\textbf {\bibinfo {volume} {133}},\
  \bibinfo {pages} {116601} (\bibinfo {year} {2024})},\ \Eprint
  {https://arxiv.org/abs/2404.01369} {arXiv:2404.01369} \BibitemShut {NoStop}%
\bibitem [{\citenamefont {Li}\ and\ \citenamefont {Bi}(2026)}]{LiBi2026}%
  \BibitemOpen
  \bibfield  {author} {\bibinfo {author} {\bibfnamefont {L.}~\bibnamefont
  {Li}}\ and\ \bibinfo {author} {\bibfnamefont {Z.}~\bibnamefont {Bi}},\
  }\href@noop {} {\bibinfo {title} {Noninvertible {Lieb}--{Schultz}--{Mattis}
  constraints and deconfined criticality}} (\bibinfo {year} {2026}),\ \Eprint
  {https://arxiv.org/abs/2611.16249} {arXiv:2611.16249 [cond-mat.str-el]}
  \BibitemShut {NoStop}%
\bibitem [{\citenamefont {Li}\ \emph {et~al.}(2026)\citenamefont {Li},
  \citenamefont {Oshikawa},\ and\ \citenamefont {Yan}}]{Li2024}%
  \BibitemOpen
  \bibfield  {author} {\bibinfo {author} {\bibfnamefont {L.}~\bibnamefont
  {Li}}, \bibinfo {author} {\bibfnamefont {M.}~\bibnamefont {Oshikawa}},\ and\
  \bibinfo {author} {\bibfnamefont {H.}~\bibnamefont {Yan}},\ }\bibfield
  {title} {\bibinfo {title} {Generalized {Kramers}--{Wannier} duality from
  bilinear phase map},\ }\href {https://doi.org/10.1103/g1l7-bvtf} {\bibfield
  {journal} {\bibinfo  {journal} {Phys. Rev. Lett.}\ }\textbf {\bibinfo
  {volume} {136}},\ \bibinfo {pages} {240403} (\bibinfo {year} {2026})},\
  \Eprint {https://arxiv.org/abs/2403.16017} {arXiv:2403.16017} \BibitemShut
  {NoStop}%
\bibitem [{\citenamefont {Sala}\ \emph {et~al.}(2022)\citenamefont {Sala},
  \citenamefont {Lehmann}, \citenamefont {Rakovszky},\ and\ \citenamefont
  {Pollmann}}]{Sala2022}%
  \BibitemOpen
  \bibfield  {author} {\bibinfo {author} {\bibfnamefont {P.}~\bibnamefont
  {Sala}}, \bibinfo {author} {\bibfnamefont {J.}~\bibnamefont {Lehmann}},
  \bibinfo {author} {\bibfnamefont {T.}~\bibnamefont {Rakovszky}},\ and\
  \bibinfo {author} {\bibfnamefont {F.}~\bibnamefont {Pollmann}},\ }\bibfield
  {title} {\bibinfo {title} {Dynamics in systems with modulated symmetries},\
  }\href {https://doi.org/10.1103/PhysRevLett.129.170601} {\bibfield  {journal}
  {\bibinfo  {journal} {Phys. Rev. Lett.}\ }\textbf {\bibinfo {volume} {129}},\
  \bibinfo {pages} {170601} (\bibinfo {year} {2022})},\ \Eprint
  {https://arxiv.org/abs/2110.08302} {arXiv:2110.08302} \BibitemShut {NoStop}%
\bibitem [{\citenamefont {Han}\ \emph {et~al.}(2024)\citenamefont {Han},
  \citenamefont {Lake}, \citenamefont {Lam}, \citenamefont {Verresen},\ and\
  \citenamefont {You}}]{Han2024}%
  \BibitemOpen
  \bibfield  {author} {\bibinfo {author} {\bibfnamefont {J.~H.}\ \bibnamefont
  {Han}}, \bibinfo {author} {\bibfnamefont {E.}~\bibnamefont {Lake}}, \bibinfo
  {author} {\bibfnamefont {H.~T.}\ \bibnamefont {Lam}}, \bibinfo {author}
  {\bibfnamefont {R.}~\bibnamefont {Verresen}},\ and\ \bibinfo {author}
  {\bibfnamefont {Y.}~\bibnamefont {You}},\ }\bibfield  {title} {\bibinfo
  {title} {Topological quantum chains protected by dipolar and other modulated
  symmetries},\ }\href {https://doi.org/10.1103/PhysRevB.109.125121} {\bibfield
   {journal} {\bibinfo  {journal} {Phys. Rev. B}\ }\textbf {\bibinfo {volume}
  {109}},\ \bibinfo {pages} {125121} (\bibinfo {year} {2024})},\ \Eprint
  {https://arxiv.org/abs/2309.10036} {arXiv:2309.10036 [cond-mat.str-el]}
  \BibitemShut {NoStop}%
\bibitem [{\citenamefont {Lam}(2024)}]{Lam2024}%
  \BibitemOpen
  \bibfield  {author} {\bibinfo {author} {\bibfnamefont {H.~T.}\ \bibnamefont
  {Lam}},\ }\bibfield  {title} {\bibinfo {title} {Classification of dipolar
  symmetry-protected topological phases: Matrix product states, stabilizer
  {Hamiltonians}, and finite tensor gauge theories},\ }\href
  {https://doi.org/10.1103/PhysRevB.109.115142} {\bibfield  {journal} {\bibinfo
   {journal} {Phys. Rev. B}\ }\textbf {\bibinfo {volume} {109}},\ \bibinfo
  {pages} {115142} (\bibinfo {year} {2024})},\ \Eprint
  {https://arxiv.org/abs/2311.04962} {arXiv:2311.04962 [cond-mat.str-el]}
  \BibitemShut {NoStop}%
\bibitem [{\citenamefont {Pace}\ \emph {et~al.}(2026)\citenamefont {Pace},
  \citenamefont {Aksoy},\ and\ \citenamefont {Lam}}]{Pace2025}%
  \BibitemOpen
  \bibfield  {author} {\bibinfo {author} {\bibfnamefont {S.~D.}\ \bibnamefont
  {Pace}}, \bibinfo {author} {\bibfnamefont {{\"O}.~M.}\ \bibnamefont
  {Aksoy}},\ and\ \bibinfo {author} {\bibfnamefont {H.~T.}\ \bibnamefont
  {Lam}},\ }\bibfield  {title} {\bibinfo {title} {Spacetime symmetry-enriched
  {SymTFT}: {From} {LSM} anomalies to modulated symmetries and beyond},\ }\href
  {https://doi.org/10.21468/SciPostPhys.20.1.007} {\bibfield  {journal}
  {\bibinfo  {journal} {SciPost Phys.}\ }\textbf {\bibinfo {volume} {20}},\
  \bibinfo {pages} {007} (\bibinfo {year} {2026})},\ \Eprint
  {https://arxiv.org/abs/2507.02036} {arXiv:2507.02036} \BibitemShut {NoStop}%
\bibitem [{\citenamefont {Pace}\ \emph {et~al.}(2025)\citenamefont {Pace},
  \citenamefont {Delfino}, \citenamefont {Lam},\ and\ \citenamefont
  {Aksoy}}]{Pace2024}%
  \BibitemOpen
  \bibfield  {author} {\bibinfo {author} {\bibfnamefont {S.~D.}\ \bibnamefont
  {Pace}}, \bibinfo {author} {\bibfnamefont {G.}~\bibnamefont {Delfino}},
  \bibinfo {author} {\bibfnamefont {H.~T.}\ \bibnamefont {Lam}},\ and\ \bibinfo
  {author} {\bibfnamefont {{\"O}.~M.}\ \bibnamefont {Aksoy}},\ }\bibfield
  {title} {\bibinfo {title} {Gauging modulated symmetries: {Kramers}--{Wannier}
  dualities and non-invertible reflections},\ }\href
  {https://doi.org/10.21468/SciPostPhys.18.1.021} {\bibfield  {journal}
  {\bibinfo  {journal} {SciPost Phys.}\ }\textbf {\bibinfo {volume} {18}},\
  \bibinfo {pages} {021} (\bibinfo {year} {2025})},\ \Eprint
  {https://arxiv.org/abs/2406.12962} {arXiv:2406.12962} \BibitemShut {NoStop}%
\bibitem [{\citenamefont {Cao}\ \emph {et~al.}(2024)\citenamefont {Cao},
  \citenamefont {Li},\ and\ \citenamefont {Yamazaki}}]{Cao2024}%
  \BibitemOpen
  \bibfield  {author} {\bibinfo {author} {\bibfnamefont {W.}~\bibnamefont
  {Cao}}, \bibinfo {author} {\bibfnamefont {L.}~\bibnamefont {Li}},\ and\
  \bibinfo {author} {\bibfnamefont {M.}~\bibnamefont {Yamazaki}},\ }\bibfield
  {title} {\bibinfo {title} {Generating lattice non-invertible symmetries},\
  }\href {https://doi.org/10.21468/SciPostPhys.17.4.104} {\bibfield  {journal}
  {\bibinfo  {journal} {SciPost Phys.}\ }\textbf {\bibinfo {volume} {17}},\
  \bibinfo {pages} {104} (\bibinfo {year} {2024})},\ \Eprint
  {https://arxiv.org/abs/2406.05454} {arXiv:2406.05454 [cond-mat.str-el]}
  \BibitemShut {NoStop}%
\bibitem [{\citenamefont {Ning}\ \emph {et~al.}(2026)\citenamefont {Ning},
  \citenamefont {Ebisu},\ and\ \citenamefont {Lam}}]{Ning2026}%
  \BibitemOpen
  \bibfield  {author} {\bibinfo {author} {\bibfnamefont {S.-Q.}\ \bibnamefont
  {Ning}}, \bibinfo {author} {\bibfnamefont {H.}~\bibnamefont {Ebisu}},\ and\
  \bibinfo {author} {\bibfnamefont {H.~T.}\ \bibnamefont {Lam}},\ }\href@noop
  {} {\bibinfo {title} {Matrix product states for modulated topological phases:
  Crystalline equivalence principle and {Lieb}--{Schultz}--{Mattis}
  constraints}} (\bibinfo {year} {2026}),\ \Eprint
  {https://arxiv.org/abs/2603.19381} {arXiv:2603.19381 [cond-mat.str-el]}
  \BibitemShut {NoStop}%
\bibitem [{\citenamefont {Pace}\ and\ \citenamefont
  {Bulmash}(2026)}]{Pace2026b}%
  \BibitemOpen
  \bibfield  {author} {\bibinfo {author} {\bibfnamefont {S.~D.}\ \bibnamefont
  {Pace}}\ and\ \bibinfo {author} {\bibfnamefont {D.}~\bibnamefont {Bulmash}},\
  }\bibfield  {title} {\bibinfo {title} {{Lieb}--{Schultz}--{Mattis}
  constraints from stratified anomalies of modulated symmetries},\ }\href
  {https://doi.org/10.21468/SciPostPhys.21.6.151} {\bibfield  {journal}
  {\bibinfo  {journal} {SciPost Phys.}\ }\textbf {\bibinfo {volume} {21}},\
  \bibinfo {pages} {151} (\bibinfo {year} {2026})},\ \Eprint
  {https://arxiv.org/abs/2602.11266} {arXiv:2602.11266 [cond-mat.str-el]}
  \BibitemShut {NoStop}%
\bibitem [{\citenamefont {Anakru}\ \emph {et~al.}(2026)\citenamefont {Anakru},
  \citenamefont {Li}, \citenamefont {Srinivasan},\ and\ \citenamefont
  {Bi}}]{Anakru2026}%
  \BibitemOpen
  \bibfield  {author} {\bibinfo {author} {\bibfnamefont {A.}~\bibnamefont
  {Anakru}}, \bibinfo {author} {\bibfnamefont {L.}~\bibnamefont {Li}}, \bibinfo
  {author} {\bibfnamefont {S.}~\bibnamefont {Srinivasan}},\ and\ \bibinfo
  {author} {\bibfnamefont {Z.}~\bibnamefont {Bi}},\ }\href@noop {} {\bibinfo
  {title} {Matrix product states for modulated symmetries: {SPT}, {LSM}, and
  beyond}} (\bibinfo {year} {2026}),\ \Eprint
  {https://arxiv.org/abs/2603.19189} {arXiv:2603.19189 [cond-mat.str-el]}
  \BibitemShut {NoStop}%
\bibitem [{\citenamefont {Hein}\ \emph {et~al.}(2004)\citenamefont {Hein},
  \citenamefont {Eisert},\ and\ \citenamefont {Briegel}}]{Hein2004}%
  \BibitemOpen
  \bibfield  {author} {\bibinfo {author} {\bibfnamefont {M.}~\bibnamefont
  {Hein}}, \bibinfo {author} {\bibfnamefont {J.}~\bibnamefont {Eisert}},\ and\
  \bibinfo {author} {\bibfnamefont {H.~J.}\ \bibnamefont {Briegel}},\
  }\bibfield  {title} {\bibinfo {title} {Multiparty entanglement in graph
  states},\ }\href {https://doi.org/10.1103/PhysRevA.69.062311} {\bibfield
  {journal} {\bibinfo  {journal} {Phys. Rev. A}\ }\textbf {\bibinfo {volume}
  {69}},\ \bibinfo {pages} {062311} (\bibinfo {year} {2004})},\ \Eprint
  {https://arxiv.org/abs/quant-ph/0307130} {arXiv:quant-ph/0307130}
  \BibitemShut {NoStop}%
\bibitem [{\citenamefont {Zhang}\ \emph {et~al.}(2024)\citenamefont {Zhang},
  \citenamefont {Li},\ and\ \citenamefont {Ye}}]{Zhang2024}%
  \BibitemOpen
  \bibfield  {author} {\bibinfo {author} {\bibfnamefont {J.-Y.}\ \bibnamefont
  {Zhang}}, \bibinfo {author} {\bibfnamefont {M.-Y.}\ \bibnamefont {Li}},\ and\
  \bibinfo {author} {\bibfnamefont {P.}~\bibnamefont {Ye}},\ }\bibfield
  {title} {\bibinfo {title} {Higher-order cellular automata generated
  symmetry-protected topological phases and detection through multi point
  strange correlators},\ }\href {https://doi.org/10.1103/PRXQuantum.5.030342}
  {\bibfield  {journal} {\bibinfo  {journal} {PRX Quantum}\ }\textbf {\bibinfo
  {volume} {5}},\ \bibinfo {pages} {030342} (\bibinfo {year} {2024})},\ \Eprint
  {https://arxiv.org/abs/2401.00505} {arXiv:2401.00505 [cond-mat.str-el]}
  \BibitemShut {NoStop}%
\bibitem [{\citenamefont {Zhang}\ and\ \citenamefont {Ye}(2026)}]{Zhang2026}%
  \BibitemOpen
  \bibfield  {author} {\bibinfo {author} {\bibfnamefont {J.-Y.}\ \bibnamefont
  {Zhang}}\ and\ \bibinfo {author} {\bibfnamefont {P.}~\bibnamefont {Ye}},\
  }\bibfield  {title} {\bibinfo {title} {Fusion rules of mobility},\ }\href
  {https://doi.org/10.1103/jrdw-vvct} {\bibfield  {journal} {\bibinfo
  {journal} {Phys. Rev. B}\ }\textbf {\bibinfo {volume} {114}},\ \bibinfo
  {pages} {L171107} (\bibinfo {year} {2026})},\ \Eprint
  {https://arxiv.org/abs/2508.13961} {arXiv:2508.13961 [quant-ph]} \BibitemShut
  {NoStop}%
\bibitem [{\citenamefont {Haah}(2013)}]{Haah2013}%
  \BibitemOpen
  \bibfield  {author} {\bibinfo {author} {\bibfnamefont {J.}~\bibnamefont
  {Haah}},\ }\bibfield  {title} {\bibinfo {title} {Commuting {Pauli}
  {Hamiltonians} as maps between free modules},\ }\href
  {https://doi.org/10.1007/s00220-013-1810-2} {\bibfield  {journal} {\bibinfo
  {journal} {Commun. Math. Phys.}\ }\textbf {\bibinfo {volume} {324}},\
  \bibinfo {pages} {351} (\bibinfo {year} {2013})},\ \Eprint
  {https://arxiv.org/abs/1204.1063} {arXiv:1204.1063 [quant-ph]} \BibitemShut
  {NoStop}%
\bibitem [{\citenamefont {Bratteli}\ and\ \citenamefont
  {Robinson}(1987)}]{Bratteli1987}%
  \BibitemOpen
  \bibfield  {author} {\bibinfo {author} {\bibfnamefont {O.}~\bibnamefont
  {Bratteli}}\ and\ \bibinfo {author} {\bibfnamefont {D.~W.}\ \bibnamefont
  {Robinson}},\ }\href {https://doi.org/10.1007/978-3-662-02520-8} {\emph
  {\bibinfo {title} {Operator Algebras and Quantum Statistical Mechanics 1:
  {$C^*$}- and {$W^*$}-Algebras, Symmetry Groups, Decomposition of States}}},\
  \bibinfo {edition} {2nd}\ ed.\ (\bibinfo  {publisher} {Springer-Verlag},\
  \bibinfo {address} {Berlin Heidelberg},\ \bibinfo {year} {1987})\BibitemShut
  {NoStop}%
\bibitem [{\citenamefont {Bratteli}\ and\ \citenamefont
  {Robinson}(1997)}]{Bratteli1997}%
  \BibitemOpen
  \bibfield  {author} {\bibinfo {author} {\bibfnamefont {O.}~\bibnamefont
  {Bratteli}}\ and\ \bibinfo {author} {\bibfnamefont {D.~W.}\ \bibnamefont
  {Robinson}},\ }\href {https://doi.org/10.1007/978-3-662-03444-6} {\emph
  {\bibinfo {title} {Operator Algebras and Quantum Statistical Mechanics 2:
  {E}quilibrium States. {M}odels in Quantum Statistical Mechanics}}},\ \bibinfo
  {edition} {2nd}\ ed.\ (\bibinfo  {publisher} {Springer-Verlag},\ \bibinfo
  {address} {Berlin Heidelberg},\ \bibinfo {year} {1997})\BibitemShut {NoStop}%
\bibitem [{\citenamefont {Matsui}(2013)}]{Matsui2013}%
  \BibitemOpen
  \bibfield  {author} {\bibinfo {author} {\bibfnamefont {T.}~\bibnamefont
  {Matsui}},\ }\bibfield  {title} {\bibinfo {title} {Boundedness of
  entanglement entropy and split property of quantum spin chains},\ }\href
  {https://doi.org/10.1142/S0129055X13500177} {\bibfield  {journal} {\bibinfo
  {journal} {Rev. Math. Phys.}\ }\textbf {\bibinfo {volume} {25}},\ \bibinfo
  {pages} {1350017} (\bibinfo {year} {2013})},\ \Eprint
  {https://arxiv.org/abs/1109.5778} {arXiv:1109.5778} \BibitemShut {NoStop}%
\bibitem [{\citenamefont {Ogata}(2022)}]{Ogata2021}%
  \BibitemOpen
  \bibfield  {author} {\bibinfo {author} {\bibfnamefont {Y.}~\bibnamefont
  {Ogata}},\ }\bibfield  {title} {\bibinfo {title} {Classification of symmetry
  protected topological phases in quantum spin chains},\ }\href
  {https://doi.org/10.4310/CDM.2020.v2020.n1.a2} {\bibfield  {journal}
  {\bibinfo  {journal} {Curr. Dev. Math.}\ }\textbf {\bibinfo {volume}
  {2020}},\ \bibinfo {pages} {41} (\bibinfo {year} {2022})},\ \Eprint
  {https://arxiv.org/abs/2110.04671} {arXiv:2110.04671} \BibitemShut {NoStop}%
\bibitem [{SM()}]{SM}%
  \BibitemOpen
  \bibinfo {note} {See Supplemental Material for proofs, algebraic and
  non-Clifford constructions, unit-cell extensions, and VUMPS details,
  including
  Refs.~\cite{Schlingemann2008,Cobanera2011,Lootens2023,Lang2002,OkadaTachikawa2024,Seifnashri2026b,Fannes1994,Tambara1998,Tambara2000,Chang2019,Thorngren2019,ZhangCordova2024,Antinucci2023,Apte2023,Aasen2020,Fechisin2025}.}\BibitemShut
  {Stop}%
\bibitem [{\citenamefont {Turban}(1982)}]{Turban1982}%
  \BibitemOpen
  \bibfield  {author} {\bibinfo {author} {\bibfnamefont {L.}~\bibnamefont
  {Turban}},\ }\bibfield  {title} {\bibinfo {title} {Self-dual {Ising} chain in
  a transverse field with multispin interactions},\ }\href
  {https://doi.org/10.1088/0022-3719/15/4/006} {\bibfield  {journal} {\bibinfo
  {journal} {J. Phys. C: Solid State Phys.}\ }\textbf {\bibinfo {volume}
  {15}},\ \bibinfo {pages} {L65} (\bibinfo {year} {1982})}\BibitemShut
  {NoStop}%
\bibitem [{\citenamefont {Penson}\ \emph {et~al.}(1982)\citenamefont {Penson},
  \citenamefont {Jullien},\ and\ \citenamefont {Pfeuty}}]{Penson1982}%
  \BibitemOpen
  \bibfield  {author} {\bibinfo {author} {\bibfnamefont {K.~A.}\ \bibnamefont
  {Penson}}, \bibinfo {author} {\bibfnamefont {R.}~\bibnamefont {Jullien}},\
  and\ \bibinfo {author} {\bibfnamefont {P.}~\bibnamefont {Pfeuty}},\
  }\bibfield  {title} {\bibinfo {title} {Phase transitions in systems with
  multispin interactions},\ }\href {https://doi.org/10.1103/PhysRevB.26.6334}
  {\bibfield  {journal} {\bibinfo  {journal} {Phys. Rev. B}\ }\textbf {\bibinfo
  {volume} {26}},\ \bibinfo {pages} {6334} (\bibinfo {year}
  {1982})}\BibitemShut {NoStop}%
\bibitem [{\citenamefont {Kolb}\ and\ \citenamefont
  {Penson}(1986)}]{KolbPenson1986}%
  \BibitemOpen
  \bibfield  {author} {\bibinfo {author} {\bibfnamefont {M.}~\bibnamefont
  {Kolb}}\ and\ \bibinfo {author} {\bibfnamefont {K.~A.}\ \bibnamefont
  {Penson}},\ }\bibfield  {title} {\bibinfo {title} {Conformal invariance and
  the phase transition of a spin chain with three-spin interaction},\ }\href
  {https://doi.org/10.1088/0305-4470/19/13/005} {\bibfield  {journal} {\bibinfo
   {journal} {J. Phys. A: Math. Gen.}\ }\textbf {\bibinfo {volume} {19}},\
  \bibinfo {pages} {L779} (\bibinfo {year} {1986})}\BibitemShut {NoStop}%
\bibitem [{\citenamefont {Alcaraz}\ and\ \citenamefont
  {Barber}(1987)}]{AlcarazBarber1987}%
  \BibitemOpen
  \bibfield  {author} {\bibinfo {author} {\bibfnamefont {F.~C.}\ \bibnamefont
  {Alcaraz}}\ and\ \bibinfo {author} {\bibfnamefont {M.~N.}\ \bibnamefont
  {Barber}},\ }\bibfield  {title} {\bibinfo {title} {Conformal invariance and
  the critical behaviour of a quantum spin {Hamiltonian} with three-spin
  coupling},\ }\href {https://doi.org/10.1088/0305-4470/20/1/026} {\bibfield
  {journal} {\bibinfo  {journal} {J. Phys. A: Math. Gen.}\ }\textbf {\bibinfo
  {volume} {20}},\ \bibinfo {pages} {179} (\bibinfo {year} {1987})}\BibitemShut
  {NoStop}%
\bibitem [{\citenamefont {Udupa}\ \emph {et~al.}(2023)\citenamefont {Udupa},
  \citenamefont {Sur}, \citenamefont {Nandy}, \citenamefont {Sen},\ and\
  \citenamefont {Sen}}]{Udupa2023}%
  \BibitemOpen
  \bibfield  {author} {\bibinfo {author} {\bibfnamefont {A.}~\bibnamefont
  {Udupa}}, \bibinfo {author} {\bibfnamefont {S.}~\bibnamefont {Sur}}, \bibinfo
  {author} {\bibfnamefont {S.}~\bibnamefont {Nandy}}, \bibinfo {author}
  {\bibfnamefont {A.}~\bibnamefont {Sen}},\ and\ \bibinfo {author}
  {\bibfnamefont {D.}~\bibnamefont {Sen}},\ }\bibfield  {title} {\bibinfo
  {title} {Weak universality, quantum many-body scars, and anomalous
  infinite-temperature autocorrelations in a one-dimensional spin model with
  duality},\ }\href {https://doi.org/10.1103/PhysRevB.108.214430} {\bibfield
  {journal} {\bibinfo  {journal} {Phys. Rev. B}\ }\textbf {\bibinfo {volume}
  {108}},\ \bibinfo {pages} {214430} (\bibinfo {year} {2023})},\ \Eprint
  {https://arxiv.org/abs/2307.11161} {arXiv:2307.11161} \BibitemShut {NoStop}%
\bibitem [{\citenamefont {Igl\'{o}i}\ \emph {et~al.}(1986)\citenamefont
  {Igl\'{o}i}, \citenamefont {Kapor}, \citenamefont {\v{S}krinjar},\ and\
  \citenamefont {S\'{o}lyom}}]{Igloi1986}%
  \BibitemOpen
  \bibfield  {author} {\bibinfo {author} {\bibfnamefont {F.}~\bibnamefont
  {Igl\'{o}i}}, \bibinfo {author} {\bibfnamefont {D.~V.}\ \bibnamefont
  {Kapor}}, \bibinfo {author} {\bibfnamefont {M.}~\bibnamefont
  {\v{S}krinjar}},\ and\ \bibinfo {author} {\bibfnamefont {J.}~\bibnamefont
  {S\'{o}lyom}},\ }\bibfield  {title} {\bibinfo {title} {Series expansion study
  of first- and second-order phase transitions in a model with multispin
  coupling},\ }\href {https://doi.org/10.1088/0305-4470/19/7/020} {\bibfield
  {journal} {\bibinfo  {journal} {J. Phys. A: Math. Gen.}\ }\textbf {\bibinfo
  {volume} {19}},\ \bibinfo {pages} {1189} (\bibinfo {year}
  {1986})}\BibitemShut {NoStop}%
\bibitem [{\citenamefont {Angl\`{e}s~d'Auriac}\ and\ \citenamefont
  {Igl\'{o}i}(1998)}]{Angles1998}%
  \BibitemOpen
  \bibfield  {author} {\bibinfo {author} {\bibfnamefont {J.~C.}\ \bibnamefont
  {Angl\`{e}s~d'Auriac}}\ and\ \bibinfo {author} {\bibfnamefont
  {F.}~\bibnamefont {Igl\'{o}i}},\ }\bibfield  {title} {\bibinfo {title} {Level
  statistics of multispin-coupling models with first- and second-order phase
  transitions},\ }\href {https://doi.org/10.1103/PhysRevE.58.241} {\bibfield
  {journal} {\bibinfo  {journal} {Phys. Rev. E}\ }\textbf {\bibinfo {volume}
  {58}},\ \bibinfo {pages} {241} (\bibinfo {year} {1998})},\ \Eprint
  {https://arxiv.org/abs/cond-mat/9803020} {arXiv:cond-mat/9803020}
  \BibitemShut {NoStop}%
\bibitem [{\citenamefont {den Nijs}\ and\ \citenamefont
  {Rommelse}(1989)}]{denNijs1989}%
  \BibitemOpen
  \bibfield  {author} {\bibinfo {author} {\bibfnamefont {M.}~\bibnamefont {den
  Nijs}}\ and\ \bibinfo {author} {\bibfnamefont {K.}~\bibnamefont {Rommelse}},\
  }\bibfield  {title} {\bibinfo {title} {Preroughening transitions in crystal
  surfaces and valence-bond phases in quantum spin chains},\ }\href
  {https://doi.org/10.1103/PhysRevB.40.4709} {\bibfield  {journal} {\bibinfo
  {journal} {Phys. Rev. B}\ }\textbf {\bibinfo {volume} {40}},\ \bibinfo
  {pages} {4709} (\bibinfo {year} {1989})}\BibitemShut {NoStop}%
\bibitem [{\citenamefont {Kennedy}\ and\ \citenamefont
  {Tasaki}(1992{\natexlab{a}})}]{Kennedy1992}%
  \BibitemOpen
  \bibfield  {author} {\bibinfo {author} {\bibfnamefont {T.}~\bibnamefont
  {Kennedy}}\ and\ \bibinfo {author} {\bibfnamefont {H.}~\bibnamefont
  {Tasaki}},\ }\bibfield  {title} {\bibinfo {title} {Hidden {$\mathbb{Z}_2
  \times \mathbb{Z}_2$} symmetry breaking in {Haldane}-gap antiferromagnets},\
  }\href {https://doi.org/10.1103/PhysRevB.45.304} {\bibfield  {journal}
  {\bibinfo  {journal} {Phys. Rev. B}\ }\textbf {\bibinfo {volume} {45}},\
  \bibinfo {pages} {304} (\bibinfo {year} {1992}{\natexlab{a}})}\BibitemShut
  {NoStop}%
\bibitem [{\citenamefont {Kennedy}\ and\ \citenamefont
  {Tasaki}(1992{\natexlab{b}})}]{Kennedy1992b}%
  \BibitemOpen
  \bibfield  {author} {\bibinfo {author} {\bibfnamefont {T.}~\bibnamefont
  {Kennedy}}\ and\ \bibinfo {author} {\bibfnamefont {H.}~\bibnamefont
  {Tasaki}},\ }\bibfield  {title} {\bibinfo {title} {Hidden symmetry breaking
  and the {Haldane} phase in {$S=1$} quantum spin chains},\ }\href
  {https://doi.org/10.1007/BF02097239} {\bibfield  {journal} {\bibinfo
  {journal} {Commun. Math. Phys.}\ }\textbf {\bibinfo {volume} {147}},\
  \bibinfo {pages} {431} (\bibinfo {year} {1992}{\natexlab{b}})}\BibitemShut
  {NoStop}%
\bibitem [{\citenamefont {Pollmann}\ and\ \citenamefont
  {Turner}(2012)}]{Pollmann2012}%
  \BibitemOpen
  \bibfield  {author} {\bibinfo {author} {\bibfnamefont {F.}~\bibnamefont
  {Pollmann}}\ and\ \bibinfo {author} {\bibfnamefont {A.~M.}\ \bibnamefont
  {Turner}},\ }\bibfield  {title} {\bibinfo {title} {Detection of
  symmetry-protected topological phases in one dimension},\ }\href
  {https://doi.org/10.1103/PhysRevB.86.125441} {\bibfield  {journal} {\bibinfo
  {journal} {Phys. Rev. B}\ }\textbf {\bibinfo {volume} {86}},\ \bibinfo
  {pages} {125441} (\bibinfo {year} {2012})},\ \Eprint
  {https://arxiv.org/abs/1204.0704} {arXiv:1204.0704 [cond-mat.str-el]}
  \BibitemShut {NoStop}%
\bibitem [{\citenamefont {Li}\ \emph {et~al.}(2023)\citenamefont {Li},
  \citenamefont {Oshikawa},\ and\ \citenamefont {Zheng}}]{LiOshikawaZheng2023}%
  \BibitemOpen
  \bibfield  {author} {\bibinfo {author} {\bibfnamefont {L.}~\bibnamefont
  {Li}}, \bibinfo {author} {\bibfnamefont {M.}~\bibnamefont {Oshikawa}},\ and\
  \bibinfo {author} {\bibfnamefont {Y.}~\bibnamefont {Zheng}},\ }\bibfield
  {title} {\bibinfo {title} {Noninvertible duality transformation between
  symmetry-protected topological and spontaneous symmetry breaking phases},\
  }\href {https://doi.org/10.1103/PhysRevB.108.214429} {\bibfield  {journal}
  {\bibinfo  {journal} {Phys. Rev. B}\ }\textbf {\bibinfo {volume} {108}},\
  \bibinfo {pages} {214429} (\bibinfo {year} {2023})},\ \Eprint
  {https://arxiv.org/abs/2301.07899} {arXiv:2301.07899 [cond-mat.str-el]}
  \BibitemShut {NoStop}%
\bibitem [{\citenamefont {Chen}\ \emph
  {et~al.}(2011{\natexlab{b}})\citenamefont {Chen}, \citenamefont {Liu},\ and\
  \citenamefont {Wen}}]{Chen2011}%
  \BibitemOpen
  \bibfield  {author} {\bibinfo {author} {\bibfnamefont {X.}~\bibnamefont
  {Chen}}, \bibinfo {author} {\bibfnamefont {Z.-X.}\ \bibnamefont {Liu}},\ and\
  \bibinfo {author} {\bibfnamefont {X.-G.}\ \bibnamefont {Wen}},\ }\bibfield
  {title} {\bibinfo {title} {Two-dimensional symmetry-protected topological
  orders and their protected gapless edge excitations},\ }\href
  {https://doi.org/10.1103/PhysRevB.84.235141} {\bibfield  {journal} {\bibinfo
  {journal} {Phys. Rev. B}\ }\textbf {\bibinfo {volume} {84}},\ \bibinfo
  {pages} {235141} (\bibinfo {year} {2011}{\natexlab{b}})},\ \Eprint
  {https://arxiv.org/abs/1106.4752} {arXiv:1106.4752 [cond-mat.str-el]}
  \BibitemShut {NoStop}%
\bibitem [{\citenamefont {Levin}\ and\ \citenamefont {Gu}(2012)}]{Levin2012}%
  \BibitemOpen
  \bibfield  {author} {\bibinfo {author} {\bibfnamefont {M.}~\bibnamefont
  {Levin}}\ and\ \bibinfo {author} {\bibfnamefont {Z.-C.}\ \bibnamefont {Gu}},\
  }\bibfield  {title} {\bibinfo {title} {Braiding statistics approach to
  symmetry-protected topological phases},\ }\href
  {https://doi.org/10.1103/PhysRevB.86.115109} {\bibfield  {journal} {\bibinfo
  {journal} {Phys. Rev. B}\ }\textbf {\bibinfo {volume} {86}},\ \bibinfo
  {pages} {115109} (\bibinfo {year} {2012})},\ \Eprint
  {https://arxiv.org/abs/1202.3120} {arXiv:1202.3120} \BibitemShut {NoStop}%
\bibitem [{\citenamefont {Else}\ and\ \citenamefont
  {Nayak}(2014)}]{ElseNayak2014}%
  \BibitemOpen
  \bibfield  {author} {\bibinfo {author} {\bibfnamefont {D.~V.}\ \bibnamefont
  {Else}}\ and\ \bibinfo {author} {\bibfnamefont {C.}~\bibnamefont {Nayak}},\
  }\bibfield  {title} {\bibinfo {title} {Classifying symmetry-protected
  topological phases through the anomalous action of the symmetry on the
  edge},\ }\href {https://doi.org/10.1103/PhysRevB.90.235137} {\bibfield
  {journal} {\bibinfo  {journal} {Phys. Rev. B}\ }\textbf {\bibinfo {volume}
  {90}},\ \bibinfo {pages} {235137} (\bibinfo {year} {2014})},\ \Eprint
  {https://arxiv.org/abs/1409.5436} {arXiv:1409.5436} \BibitemShut {NoStop}%
\bibitem [{\citenamefont {Kapustin}\ and\ \citenamefont
  {Sopenko}(2025)}]{KapustinSopenko2025}%
  \BibitemOpen
  \bibfield  {author} {\bibinfo {author} {\bibfnamefont {A.}~\bibnamefont
  {Kapustin}}\ and\ \bibinfo {author} {\bibfnamefont {N.}~\bibnamefont
  {Sopenko}},\ }\bibfield  {title} {\bibinfo {title} {Anomalous symmetries of
  quantum spin chains and a generalization of the {Lieb}--{Schultz}--{Mattis}
  theorem},\ }\href {https://doi.org/10.1007/s00220-025-05422-2} {\bibfield
  {journal} {\bibinfo  {journal} {Commun. Math. Phys.}\ }\textbf {\bibinfo
  {volume} {406}},\ \bibinfo {pages} {238} (\bibinfo {year} {2025})},\ \Eprint
  {https://arxiv.org/abs/2401.02533} {arXiv:2401.02533 [math-ph]} \BibitemShut
  {NoStop}%
\bibitem [{\citenamefont {Affleck}\ \emph {et~al.}(1987)\citenamefont
  {Affleck}, \citenamefont {Kennedy}, \citenamefont {Lieb},\ and\ \citenamefont
  {Tasaki}}]{Affleck1987}%
  \BibitemOpen
  \bibfield  {author} {\bibinfo {author} {\bibfnamefont {I.}~\bibnamefont
  {Affleck}}, \bibinfo {author} {\bibfnamefont {T.}~\bibnamefont {Kennedy}},
  \bibinfo {author} {\bibfnamefont {E.~H.}\ \bibnamefont {Lieb}},\ and\
  \bibinfo {author} {\bibfnamefont {H.}~\bibnamefont {Tasaki}},\ }\bibfield
  {title} {\bibinfo {title} {Rigorous results on valence-bond ground states in
  antiferromagnets},\ }\href {https://doi.org/10.1103/PhysRevLett.59.799}
  {\bibfield  {journal} {\bibinfo  {journal} {Phys. Rev. Lett.}\ }\textbf
  {\bibinfo {volume} {59}},\ \bibinfo {pages} {799} (\bibinfo {year}
  {1987})}\BibitemShut {NoStop}%
\bibitem [{\citenamefont {Fannes}\ \emph {et~al.}(1992)\citenamefont {Fannes},
  \citenamefont {Nachtergaele},\ and\ \citenamefont {Werner}}]{Fannes1992}%
  \BibitemOpen
  \bibfield  {author} {\bibinfo {author} {\bibfnamefont {M.}~\bibnamefont
  {Fannes}}, \bibinfo {author} {\bibfnamefont {B.}~\bibnamefont
  {Nachtergaele}},\ and\ \bibinfo {author} {\bibfnamefont {R.~F.}\ \bibnamefont
  {Werner}},\ }\bibfield  {title} {\bibinfo {title} {Finitely correlated states
  on quantum spin chains},\ }\href {https://doi.org/10.1007/BF02099178}
  {\bibfield  {journal} {\bibinfo  {journal} {Commun. Math. Phys.}\ }\textbf
  {\bibinfo {volume} {144}},\ \bibinfo {pages} {443} (\bibinfo {year}
  {1992})}\BibitemShut {NoStop}%
\bibitem [{\citenamefont {P\'{e}rez-Garc\'{i}a}\ \emph
  {et~al.}(2007)\citenamefont {P\'{e}rez-Garc\'{i}a}, \citenamefont
  {Verstraete}, \citenamefont {Wolf},\ and\ \citenamefont
  {Cirac}}]{PerezGarcia2007}%
  \BibitemOpen
  \bibfield  {author} {\bibinfo {author} {\bibfnamefont {D.}~\bibnamefont
  {P\'{e}rez-Garc\'{i}a}}, \bibinfo {author} {\bibfnamefont {F.}~\bibnamefont
  {Verstraete}}, \bibinfo {author} {\bibfnamefont {M.~M.}\ \bibnamefont
  {Wolf}},\ and\ \bibinfo {author} {\bibfnamefont {J.~I.}\ \bibnamefont
  {Cirac}},\ }\bibfield  {title} {\bibinfo {title} {Matrix product state
  representations},\ }\href {https://doi.org/10.26421/QIC7.5-6-1} {\bibfield
  {journal} {\bibinfo  {journal} {Quantum Inf. Comput.}\ }\textbf {\bibinfo
  {volume} {7}},\ \bibinfo {pages} {401} (\bibinfo {year} {2007})},\ \Eprint
  {https://arxiv.org/abs/quant-ph/0608197} {arXiv:quant-ph/0608197}
  \BibitemShut {NoStop}%
\bibitem [{\citenamefont {Ogata}(2016)}]{Ogata2016}%
  \BibitemOpen
  \bibfield  {author} {\bibinfo {author} {\bibfnamefont {Y.}~\bibnamefont
  {Ogata}},\ }\bibfield  {title} {\bibinfo {title} {A class of asymmetric
  gapped {H}amiltonians on quantum spin chains and its characterization {I}},\
  }\href {https://doi.org/10.1007/s00220-016-2696-6} {\bibfield  {journal}
  {\bibinfo  {journal} {Commun. Math. Phys.}\ }\textbf {\bibinfo {volume}
  {348}},\ \bibinfo {pages} {847} (\bibinfo {year} {2016})},\ \Eprint
  {https://arxiv.org/abs/1510.07753} {arXiv:1510.07753 [math-ph]} \BibitemShut
  {NoStop}%
\bibitem [{\citenamefont {Ogata}(2017)}]{Ogata2017}%
  \BibitemOpen
  \bibfield  {author} {\bibinfo {author} {\bibfnamefont {Y.}~\bibnamefont
  {Ogata}},\ }\bibfield  {title} {\bibinfo {title} {A class of asymmetric
  gapped {H}amiltonians on quantum spin chains and its characterization
  {III}},\ }\href {https://doi.org/10.1007/s00220-016-2810-9} {\bibfield
  {journal} {\bibinfo  {journal} {Commun. Math. Phys.}\ }\textbf {\bibinfo
  {volume} {352}},\ \bibinfo {pages} {1205} (\bibinfo {year} {2017})},\ \Eprint
  {https://arxiv.org/abs/1606.05508} {arXiv:1606.05508 [math-ph]} \BibitemShut
  {NoStop}%
\bibitem [{\citenamefont {Michalakis}\ and\ \citenamefont
  {Zwolak}(2013)}]{Michalakis2013}%
  \BibitemOpen
  \bibfield  {author} {\bibinfo {author} {\bibfnamefont {S.}~\bibnamefont
  {Michalakis}}\ and\ \bibinfo {author} {\bibfnamefont {J.~P.}\ \bibnamefont
  {Zwolak}},\ }\bibfield  {title} {\bibinfo {title} {Stability of
  frustration-free {H}amiltonians},\ }\href
  {https://doi.org/10.1007/s00220-013-1762-6} {\bibfield  {journal} {\bibinfo
  {journal} {Commun. Math. Phys.}\ }\textbf {\bibinfo {volume} {322}},\
  \bibinfo {pages} {277} (\bibinfo {year} {2013})},\ \Eprint
  {https://arxiv.org/abs/1109.1588} {arXiv:1109.1588} \BibitemShut {NoStop}%
\bibitem [{\citenamefont {Nachtergaele}\ \emph {et~al.}(2022)\citenamefont
  {Nachtergaele}, \citenamefont {Sims},\ and\ \citenamefont
  {Young}}]{Nachtergaele2022}%
  \BibitemOpen
  \bibfield  {author} {\bibinfo {author} {\bibfnamefont {B.}~\bibnamefont
  {Nachtergaele}}, \bibinfo {author} {\bibfnamefont {R.}~\bibnamefont {Sims}},\
  and\ \bibinfo {author} {\bibfnamefont {A.}~\bibnamefont {Young}},\ }\bibfield
   {title} {\bibinfo {title} {Quasi-locality bounds for quantum lattice
  systems. {Part II}. {Perturbations} of frustration-free spin models with
  gapped ground states},\ }\href {https://doi.org/10.1007/s00023-021-01086-5}
  {\bibfield  {journal} {\bibinfo  {journal} {Ann. Henri Poincar\'{e}}\
  }\textbf {\bibinfo {volume} {23}},\ \bibinfo {pages} {393} (\bibinfo {year}
  {2022})},\ \Eprint {https://arxiv.org/abs/2010.15337} {arXiv:2010.15337}
  \BibitemShut {NoStop}%
\bibitem [{\citenamefont {Zauner-Stauber}\ \emph {et~al.}(2018)\citenamefont
  {Zauner-Stauber}, \citenamefont {Vanderstraeten}, \citenamefont {Fishman},
  \citenamefont {Verstraete},\ and\ \citenamefont
  {Haegeman}}]{ZaunerStauber2018}%
  \BibitemOpen
  \bibfield  {author} {\bibinfo {author} {\bibfnamefont {V.}~\bibnamefont
  {Zauner-Stauber}}, \bibinfo {author} {\bibfnamefont {L.}~\bibnamefont
  {Vanderstraeten}}, \bibinfo {author} {\bibfnamefont {M.~T.}\ \bibnamefont
  {Fishman}}, \bibinfo {author} {\bibfnamefont {F.}~\bibnamefont
  {Verstraete}},\ and\ \bibinfo {author} {\bibfnamefont {J.}~\bibnamefont
  {Haegeman}},\ }\bibfield  {title} {\bibinfo {title} {Variational optimization
  algorithms for uniform matrix product states},\ }\href
  {https://doi.org/10.1103/physrevb.97.045145} {\bibfield  {journal} {\bibinfo
  {journal} {Phys. Rev. B}\ }\textbf {\bibinfo {volume} {97}},\ \bibinfo
  {pages} {045145} (\bibinfo {year} {2018})},\ \Eprint
  {https://arxiv.org/abs/1701.07035} {arXiv:1701.07035 [quant-ph]} \BibitemShut
  {NoStop}%
\bibitem [{\citenamefont {Inamura}\ and\ \citenamefont
  {Ohyama}(2024)}]{InamuraOhyama2024}%
  \BibitemOpen
  \bibfield  {author} {\bibinfo {author} {\bibfnamefont {K.}~\bibnamefont
  {Inamura}}\ and\ \bibinfo {author} {\bibfnamefont {S.}~\bibnamefont
  {Ohyama}},\ }\href@noop {} {\bibinfo {title} {1+1d {SPT} phases with fusion
  category symmetry: interface modes and non-abelian {Thouless} pump}}
  (\bibinfo {year} {2024}),\ \Eprint {https://arxiv.org/abs/2408.15960}
  {arXiv:2408.15960 [cond-mat.str-el]} \BibitemShut {NoStop}%
\bibitem [{\citenamefont {Cao}\ \emph {et~al.}(2026)\citenamefont {Cao},
  \citenamefont {Yamazaki},\ and\ \citenamefont {Li}}]{Cao2026}%
  \BibitemOpen
  \bibfield  {author} {\bibinfo {author} {\bibfnamefont {W.}~\bibnamefont
  {Cao}}, \bibinfo {author} {\bibfnamefont {M.}~\bibnamefont {Yamazaki}},\ and\
  \bibinfo {author} {\bibfnamefont {L.}~\bibnamefont {Li}},\ }\bibfield
  {title} {\bibinfo {title} {Duality viewpoint of noninvertible
  symmetry-protected topological phases},\ }\href
  {https://doi.org/10.1103/4zfz-x9xh} {\bibfield  {journal} {\bibinfo
  {journal} {Phys. Rev. Lett.}\ }\textbf {\bibinfo {volume} {136}},\ \bibinfo
  {pages} {040402} (\bibinfo {year} {2026})},\ \Eprint
  {https://arxiv.org/abs/2502.20435} {arXiv:2502.20435 [cond-mat.str-el]}
  \BibitemShut {NoStop}%
\bibitem [{\citenamefont {Li}\ \emph {et~al.}(2025)\citenamefont {Li},
  \citenamefont {Huang},\ and\ \citenamefont {Cao}}]{LiHuangCao2025}%
  \BibitemOpen
  \bibfield  {author} {\bibinfo {author} {\bibfnamefont {L.}~\bibnamefont
  {Li}}, \bibinfo {author} {\bibfnamefont {R.-Z.}\ \bibnamefont {Huang}},\ and\
  \bibinfo {author} {\bibfnamefont {W.}~\bibnamefont {Cao}},\ }\bibfield
  {title} {\bibinfo {title} {Noninvertible symmetry-enriched quantum critical
  point},\ }\href {https://doi.org/10.1103/mz32-k1zk} {\bibfield  {journal}
  {\bibinfo  {journal} {Phys. Rev. B}\ }\textbf {\bibinfo {volume} {112}},\
  \bibinfo {pages} {L081113} (\bibinfo {year} {2025})},\ \Eprint
  {https://arxiv.org/abs/2411.19034} {arXiv:2411.19034 [cond-mat.str-el]}
  \BibitemShut {NoStop}%
\bibitem [{\citenamefont {You}\ \emph {et~al.}(2018)\citenamefont {You},
  \citenamefont {Devakul}, \citenamefont {Burnell},\ and\ \citenamefont
  {Sondhi}}]{You2018}%
  \BibitemOpen
  \bibfield  {author} {\bibinfo {author} {\bibfnamefont {Y.}~\bibnamefont
  {You}}, \bibinfo {author} {\bibfnamefont {T.}~\bibnamefont {Devakul}},
  \bibinfo {author} {\bibfnamefont {F.~J.}\ \bibnamefont {Burnell}},\ and\
  \bibinfo {author} {\bibfnamefont {S.~L.}\ \bibnamefont {Sondhi}},\ }\bibfield
   {title} {\bibinfo {title} {Subsystem symmetry protected topological order},\
  }\href {https://doi.org/10.1103/PhysRevB.98.035112} {\bibfield  {journal}
  {\bibinfo  {journal} {Phys. Rev. B}\ }\textbf {\bibinfo {volume} {98}},\
  \bibinfo {pages} {035112} (\bibinfo {year} {2018})},\ \Eprint
  {https://arxiv.org/abs/1803.02369} {arXiv:1803.02369 [cond-mat.str-el]}
  \BibitemShut {NoStop}%
\bibitem [{\citenamefont {Schlingemann}\ \emph {et~al.}(2008)\citenamefont
  {Schlingemann}, \citenamefont {Vogts},\ and\ \citenamefont
  {Werner}}]{Schlingemann2008}%
  \BibitemOpen
  \bibfield  {author} {\bibinfo {author} {\bibfnamefont {D.-M.}\ \bibnamefont
  {Schlingemann}}, \bibinfo {author} {\bibfnamefont {H.}~\bibnamefont
  {Vogts}},\ and\ \bibinfo {author} {\bibfnamefont {R.~F.}\ \bibnamefont
  {Werner}},\ }\bibfield  {title} {\bibinfo {title} {On the structure of
  {Clifford} quantum cellular automata},\ }\href
  {https://doi.org/10.1063/1.3005565} {\bibfield  {journal} {\bibinfo
  {journal} {J. Math. Phys.}\ }\textbf {\bibinfo {volume} {49}},\ \bibinfo
  {pages} {112104} (\bibinfo {year} {2008})},\ \Eprint
  {https://arxiv.org/abs/0804.4447} {arXiv:0804.4447} \BibitemShut {NoStop}%
\bibitem [{\citenamefont {Cobanera}\ \emph {et~al.}(2011)\citenamefont
  {Cobanera}, \citenamefont {Ortiz},\ and\ \citenamefont
  {Nussinov}}]{Cobanera2011}%
  \BibitemOpen
  \bibfield  {author} {\bibinfo {author} {\bibfnamefont {E.}~\bibnamefont
  {Cobanera}}, \bibinfo {author} {\bibfnamefont {G.}~\bibnamefont {Ortiz}},\
  and\ \bibinfo {author} {\bibfnamefont {Z.}~\bibnamefont {Nussinov}},\
  }\bibfield  {title} {\bibinfo {title} {The bond-algebraic approach to
  dualities},\ }\href {https://doi.org/10.1080/00018732.2011.619814} {\bibfield
   {journal} {\bibinfo  {journal} {Adv. Phys.}\ }\textbf {\bibinfo {volume}
  {60}},\ \bibinfo {pages} {679} (\bibinfo {year} {2011})},\ \Eprint
  {https://arxiv.org/abs/1103.2776} {arXiv:1103.2776 [cond-mat.stat-mech]}
  \BibitemShut {NoStop}%
\bibitem [{\citenamefont {Lootens}\ \emph {et~al.}(2023)\citenamefont
  {Lootens}, \citenamefont {Delcamp}, \citenamefont {Ortiz},\ and\
  \citenamefont {Verstraete}}]{Lootens2023}%
  \BibitemOpen
  \bibfield  {author} {\bibinfo {author} {\bibfnamefont {L.}~\bibnamefont
  {Lootens}}, \bibinfo {author} {\bibfnamefont {C.}~\bibnamefont {Delcamp}},
  \bibinfo {author} {\bibfnamefont {G.}~\bibnamefont {Ortiz}},\ and\ \bibinfo
  {author} {\bibfnamefont {F.}~\bibnamefont {Verstraete}},\ }\bibfield  {title}
  {\bibinfo {title} {Dualities in one-dimensional quantum lattice models:
  Symmetric {Hamiltonians} and matrix product operator intertwiners},\ }\href
  {https://doi.org/10.1103/PRXQuantum.4.020357} {\bibfield  {journal} {\bibinfo
   {journal} {PRX Quantum}\ }\textbf {\bibinfo {volume} {4}},\ \bibinfo {pages}
  {020357} (\bibinfo {year} {2023})},\ \Eprint
  {https://arxiv.org/abs/2112.09091} {arXiv:2112.09091 [quant-ph]} \BibitemShut
  {NoStop}%
\bibitem [{\citenamefont {Lang}(2002)}]{Lang2002}%
  \BibitemOpen
  \bibfield  {author} {\bibinfo {author} {\bibfnamefont {S.}~\bibnamefont
  {Lang}},\ }\href {https://doi.org/10.1007/978-1-4613-0041-0} {\emph {\bibinfo
  {title} {Algebra}}},\ \bibinfo {edition} {revised 3rd}\ ed.,\ \bibinfo
  {series} {Graduate Texts in Mathematics}, Vol.\ \bibinfo {volume} {211}\
  (\bibinfo  {publisher} {Springer-Verlag},\ \bibinfo {address} {New York},\
  \bibinfo {year} {2002})\BibitemShut {NoStop}%
\bibitem [{\citenamefont {Okada}\ and\ \citenamefont
  {Tachikawa}(2024)}]{OkadaTachikawa2024}%
  \BibitemOpen
  \bibfield  {author} {\bibinfo {author} {\bibfnamefont {M.}~\bibnamefont
  {Okada}}\ and\ \bibinfo {author} {\bibfnamefont {Y.}~\bibnamefont
  {Tachikawa}},\ }\bibfield  {title} {\bibinfo {title} {Noninvertible
  symmetries act locally by quantum operations},\ }\href
  {https://doi.org/10.1103/PhysRevLett.133.191602} {\bibfield  {journal}
  {\bibinfo  {journal} {Phys. Rev. Lett.}\ }\textbf {\bibinfo {volume} {133}},\
  \bibinfo {pages} {191602} (\bibinfo {year} {2024})},\ \Eprint
  {https://arxiv.org/abs/2403.20062} {arXiv:2403.20062 [hep-th]} \BibitemShut
  {NoStop}%
\bibitem [{\citenamefont {Seifnashri}\ and\ \citenamefont
  {Shao}(2026)}]{Seifnashri2026b}%
  \BibitemOpen
  \bibfield  {author} {\bibinfo {author} {\bibfnamefont {S.}~\bibnamefont
  {Seifnashri}}\ and\ \bibinfo {author} {\bibfnamefont {S.-H.}\ \bibnamefont
  {Shao}},\ }\href@noop {} {\bibinfo {title} {Non-invertible quantum cellular
  automata {I}: Microscopic definition of non-invertible symmetries}} (\bibinfo
  {year} {2026}),\ \Eprint {https://arxiv.org/abs/2611.22928} {arXiv:2611.22928
  [cond-mat.str-el]} \BibitemShut {NoStop}%
\bibitem [{\citenamefont {Fannes}\ \emph {et~al.}(1994)\citenamefont {Fannes},
  \citenamefont {Nachtergaele},\ and\ \citenamefont {Werner}}]{Fannes1994}%
  \BibitemOpen
  \bibfield  {author} {\bibinfo {author} {\bibfnamefont {M.}~\bibnamefont
  {Fannes}}, \bibinfo {author} {\bibfnamefont {B.}~\bibnamefont
  {Nachtergaele}},\ and\ \bibinfo {author} {\bibfnamefont {R.~F.}\ \bibnamefont
  {Werner}},\ }\bibfield  {title} {\bibinfo {title} {Finitely correlated pure
  states},\ }\href {https://doi.org/10.1006/jfan.1994.1041} {\bibfield
  {journal} {\bibinfo  {journal} {J. Funct. Anal.}\ }\textbf {\bibinfo {volume}
  {120}},\ \bibinfo {pages} {511} (\bibinfo {year} {1994})}\BibitemShut
  {NoStop}%
\bibitem [{\citenamefont {Tambara}\ and\ \citenamefont
  {Yamagami}(1998)}]{Tambara1998}%
  \BibitemOpen
  \bibfield  {author} {\bibinfo {author} {\bibfnamefont {D.}~\bibnamefont
  {Tambara}}\ and\ \bibinfo {author} {\bibfnamefont {S.}~\bibnamefont
  {Yamagami}},\ }\bibfield  {title} {\bibinfo {title} {Tensor categories with
  fusion rules of self-duality for finite {Abelian} groups},\ }\href
  {https://doi.org/10.1006/jabr.1998.7558} {\bibfield  {journal} {\bibinfo
  {journal} {J. Algebra}\ }\textbf {\bibinfo {volume} {209}},\ \bibinfo {pages}
  {692} (\bibinfo {year} {1998})}\BibitemShut {NoStop}%
\bibitem [{\citenamefont {Tambara}(2000)}]{Tambara2000}%
  \BibitemOpen
  \bibfield  {author} {\bibinfo {author} {\bibfnamefont {D.}~\bibnamefont
  {Tambara}},\ }\bibfield  {title} {\bibinfo {title} {Representations of tensor
  categories with fusion rules of self-duality for {Abelian} groups},\ }\href
  {https://doi.org/10.1007/BF02803515} {\bibfield  {journal} {\bibinfo
  {journal} {Israel J. Math.}\ }\textbf {\bibinfo {volume} {118}},\ \bibinfo
  {pages} {29} (\bibinfo {year} {2000})}\BibitemShut {NoStop}%
\bibitem [{\citenamefont {Chang}\ \emph {et~al.}(2019)\citenamefont {Chang},
  \citenamefont {Lin}, \citenamefont {Shao}, \citenamefont {Wang},\ and\
  \citenamefont {Yin}}]{Chang2019}%
  \BibitemOpen
  \bibfield  {author} {\bibinfo {author} {\bibfnamefont {C.-M.}\ \bibnamefont
  {Chang}}, \bibinfo {author} {\bibfnamefont {Y.-H.}\ \bibnamefont {Lin}},
  \bibinfo {author} {\bibfnamefont {S.-H.}\ \bibnamefont {Shao}}, \bibinfo
  {author} {\bibfnamefont {Y.}~\bibnamefont {Wang}},\ and\ \bibinfo {author}
  {\bibfnamefont {X.}~\bibnamefont {Yin}},\ }\bibfield  {title} {\bibinfo
  {title} {Topological defect lines and renormalization group flows in two
  dimensions},\ }\href {https://doi.org/10.1007/JHEP01(2019)026} {\bibfield
  {journal} {\bibinfo  {journal} {J. High Energy Phys.}\ }\textbf {\bibinfo
  {volume} {2019}}\bibfield  {number} {\bibinfo  {number} { (01)},\ \bibinfo
  {pages} {026}},\ }\Eprint {https://arxiv.org/abs/1802.04445}
  {arXiv:1802.04445 [hep-th]} \BibitemShut {NoStop}%
\bibitem [{\citenamefont {Thorngren}\ and\ \citenamefont
  {Wang}(2024)}]{Thorngren2019}%
  \BibitemOpen
  \bibfield  {author} {\bibinfo {author} {\bibfnamefont {R.}~\bibnamefont
  {Thorngren}}\ and\ \bibinfo {author} {\bibfnamefont {Y.}~\bibnamefont
  {Wang}},\ }\bibfield  {title} {\bibinfo {title} {Fusion category symmetry.
  {Part I}. {Anomaly} in-flow and gapped phases},\ }\href
  {https://doi.org/10.1007/JHEP04(2024)132} {\bibfield  {journal} {\bibinfo
  {journal} {J. High Energy Phys.}\ }\textbf {\bibinfo {volume}
  {2024}}\bibfield  {number} {\bibinfo  {number} { (04)},\ \bibinfo {pages}
  {132}},\ }\Eprint {https://arxiv.org/abs/1912.02817} {arXiv:1912.02817}
  \BibitemShut {NoStop}%
\bibitem [{\citenamefont {Zhang}\ and\ \citenamefont
  {C\'{o}rdova}(2024)}]{ZhangCordova2024}%
  \BibitemOpen
  \bibfield  {author} {\bibinfo {author} {\bibfnamefont {C.}~\bibnamefont
  {Zhang}}\ and\ \bibinfo {author} {\bibfnamefont {C.}~\bibnamefont
  {C\'{o}rdova}},\ }\bibfield  {title} {\bibinfo {title} {Anomalies of
  $(1+1)$-dimensional categorical symmetries},\ }\href
  {https://doi.org/10.1103/PhysRevB.110.035155} {\bibfield  {journal} {\bibinfo
   {journal} {Phys. Rev. B}\ }\textbf {\bibinfo {volume} {110}},\ \bibinfo
  {pages} {035155} (\bibinfo {year} {2024})},\ \Eprint
  {https://arxiv.org/abs/2304.01262} {arXiv:2304.01262 [cond-mat.str-el]}
  \BibitemShut {NoStop}%
\bibitem [{\citenamefont {Antinucci}\ \emph {et~al.}(2023)\citenamefont
  {Antinucci}, \citenamefont {Benini}, \citenamefont {Copetti}, \citenamefont
  {Galati},\ and\ \citenamefont {Rizi}}]{Antinucci2023}%
  \BibitemOpen
  \bibfield  {author} {\bibinfo {author} {\bibfnamefont {A.}~\bibnamefont
  {Antinucci}}, \bibinfo {author} {\bibfnamefont {F.}~\bibnamefont {Benini}},
  \bibinfo {author} {\bibfnamefont {C.}~\bibnamefont {Copetti}}, \bibinfo
  {author} {\bibfnamefont {G.}~\bibnamefont {Galati}},\ and\ \bibinfo {author}
  {\bibfnamefont {G.}~\bibnamefont {Rizi}},\ }\href@noop {} {\bibinfo {title}
  {Anomalies of non-invertible self-duality symmetries: fractionalization and
  gauging}} (\bibinfo {year} {2023}),\ \Eprint
  {https://arxiv.org/abs/2308.11707} {arXiv:2308.11707 [hep-th]} \BibitemShut
  {NoStop}%
\bibitem [{\citenamefont {Apte}\ \emph {et~al.}(2023)\citenamefont {Apte},
  \citenamefont {C\'{o}rdova},\ and\ \citenamefont {Lam}}]{Apte2023}%
  \BibitemOpen
  \bibfield  {author} {\bibinfo {author} {\bibfnamefont {A.}~\bibnamefont
  {Apte}}, \bibinfo {author} {\bibfnamefont {C.}~\bibnamefont {C\'{o}rdova}},\
  and\ \bibinfo {author} {\bibfnamefont {H.~T.}\ \bibnamefont {Lam}},\
  }\bibfield  {title} {\bibinfo {title} {Obstructions to gapped phases from
  noninvertible symmetries},\ }\href
  {https://doi.org/10.1103/PhysRevB.108.045134} {\bibfield  {journal} {\bibinfo
   {journal} {Phys. Rev. B}\ }\textbf {\bibinfo {volume} {108}},\ \bibinfo
  {pages} {045134} (\bibinfo {year} {2023})},\ \Eprint
  {https://arxiv.org/abs/2212.14605} {arXiv:2212.14605 [hep-th]} \BibitemShut
  {NoStop}%
\bibitem [{\citenamefont {Aasen}\ \emph {et~al.}(2020)\citenamefont {Aasen},
  \citenamefont {Fendley},\ and\ \citenamefont {Mong}}]{Aasen2020}%
  \BibitemOpen
  \bibfield  {author} {\bibinfo {author} {\bibfnamefont {D.}~\bibnamefont
  {Aasen}}, \bibinfo {author} {\bibfnamefont {P.}~\bibnamefont {Fendley}},\
  and\ \bibinfo {author} {\bibfnamefont {R.~S.~K.}\ \bibnamefont {Mong}},\
  }\href@noop {} {\bibinfo {title} {Topological defects on the lattice:
  Dualities and degeneracies}} (\bibinfo {year} {2020}),\ \Eprint
  {https://arxiv.org/abs/2008.08598} {arXiv:2008.08598 [cond-mat.stat-mech]}
  \BibitemShut {NoStop}%
\bibitem [{\citenamefont {Fechisin}\ \emph {et~al.}(2025)\citenamefont
  {Fechisin}, \citenamefont {Tantivasadakarn},\ and\ \citenamefont
  {Albert}}]{Fechisin2025}%
  \BibitemOpen
  \bibfield  {author} {\bibinfo {author} {\bibfnamefont {C.}~\bibnamefont
  {Fechisin}}, \bibinfo {author} {\bibfnamefont {N.}~\bibnamefont
  {Tantivasadakarn}},\ and\ \bibinfo {author} {\bibfnamefont {V.~V.}\
  \bibnamefont {Albert}},\ }\bibfield  {title} {\bibinfo {title} {Noninvertible
  symmetry-protected topological order in a group-based cluster state},\ }\href
  {https://doi.org/10.1103/PhysRevX.15.011058} {\bibfield  {journal} {\bibinfo
  {journal} {Phys. Rev. X}\ }\textbf {\bibinfo {volume} {15}},\ \bibinfo
  {pages} {011058} (\bibinfo {year} {2025})},\ \Eprint
  {https://arxiv.org/abs/2312.09272} {arXiv:2312.09272 [cond-mat.str-el]}
  \BibitemShut {NoStop}%
\end{thebibliography}

\begin{thebibliography}{63}%
\makeatletter
\providecommand \@ifxundefined [1]{%
 \@ifx{#1\undefined}
}%
\providecommand \@ifnum [1]{%
 \ifnum #1\expandafter \@firstoftwo
 \else \expandafter \@secondoftwo
 \fi
}%
\providecommand \@ifx [1]{%
 \ifx #1\expandafter \@firstoftwo
 \else \expandafter \@secondoftwo
 \fi
}%
\providecommand \natexlab [1]{#1}%
\providecommand \enquote  [1]{``#1''}%
\providecommand \bibnamefont  [1]{#1}%
\providecommand \bibfnamefont [1]{#1}%
\providecommand \citenamefont [1]{#1}%
\providecommand \href@noop [0]{\@secondoftwo}%
\providecommand \href [0]{\begingroup \@sanitize@url \@href}%
\providecommand \@href[1]{\@@startlink{#1}\@@href}%
\providecommand \@@href[1]{\endgroup#1\@@endlink}%
\providecommand \@sanitize@url [0]{\catcode `\\12\catcode `\$12\catcode
  `\&12\catcode `\#12\catcode `\^12\catcode `\_12\catcode `\%12\relax}%
\providecommand \@@startlink[1]{}%
\providecommand \@@endlink[0]{}%
\providecommand \url  [0]{\begingroup\@sanitize@url \@url }%
\providecommand \@url [1]{\endgroup\@href {#1}{\urlprefix }}%
\providecommand \urlprefix  [0]{URL }%
\providecommand \Eprint [0]{\href }%
\providecommand \doibase [0]{https://doi.org/}%
\providecommand \selectlanguage [0]{\@gobble}%
\providecommand \bibinfo  [0]{\@secondoftwo}%
\providecommand \bibfield  [0]{\@secondoftwo}%
\providecommand \translation [1]{[#1]}%
\providecommand \BibitemOpen [0]{}%
\providecommand \bibitemStop [0]{}%
\providecommand \bibitemNoStop [0]{.\EOS\space}%
\providecommand \EOS [0]{\spacefactor3000\relax}%
\providecommand \BibitemShut  [1]{\csname bibitem#1\endcsname}%
\let\auto@bib@innerbib\@empty
\bibitem [{\citenamefont {Pace}\ \emph {et~al.}(2025)\citenamefont {Pace},
  \citenamefont {Delfino}, \citenamefont {Lam},\ and\ \citenamefont
  {Aksoy}}]{SM-Pace2024}%
  \BibitemOpen
  \bibfield  {author} {\bibinfo {author} {\bibfnamefont {S.~D.}\ \bibnamefont
  {Pace}}, \bibinfo {author} {\bibfnamefont {G.}~\bibnamefont {Delfino}},
  \bibinfo {author} {\bibfnamefont {H.~T.}\ \bibnamefont {Lam}},\ and\ \bibinfo
  {author} {\bibfnamefont {{\"O}.~M.}\ \bibnamefont {Aksoy}},\ }\bibfield
  {title} {\bibinfo {title} {Gauging modulated symmetries: {Kramers}--{Wannier}
  dualities and non-invertible reflections},\ }\href
  {https://doi.org/10.21468/SciPostPhys.18.1.021} {\bibfield  {journal}
  {\bibinfo  {journal} {SciPost Phys.}\ }\textbf {\bibinfo {volume} {18}},\
  \bibinfo {pages} {021} (\bibinfo {year} {2025})},\ \Eprint
  {https://arxiv.org/abs/2406.12962} {arXiv:2406.12962} \BibitemShut {NoStop}%
\bibitem [{\citenamefont {Sala}\ \emph {et~al.}(2022)\citenamefont {Sala},
  \citenamefont {Lehmann}, \citenamefont {Rakovszky},\ and\ \citenamefont
  {Pollmann}}]{SM-Sala2022}%
  \BibitemOpen
  \bibfield  {author} {\bibinfo {author} {\bibfnamefont {P.}~\bibnamefont
  {Sala}}, \bibinfo {author} {\bibfnamefont {J.}~\bibnamefont {Lehmann}},
  \bibinfo {author} {\bibfnamefont {T.}~\bibnamefont {Rakovszky}},\ and\
  \bibinfo {author} {\bibfnamefont {F.}~\bibnamefont {Pollmann}},\ }\bibfield
  {title} {\bibinfo {title} {Dynamics in systems with modulated symmetries},\
  }\href {https://doi.org/10.1103/PhysRevLett.129.170601} {\bibfield  {journal}
  {\bibinfo  {journal} {Phys. Rev. Lett.}\ }\textbf {\bibinfo {volume} {129}},\
  \bibinfo {pages} {170601} (\bibinfo {year} {2022})},\ \Eprint
  {https://arxiv.org/abs/2110.08302} {arXiv:2110.08302} \BibitemShut {NoStop}%
\bibitem [{\citenamefont {Han}\ \emph {et~al.}(2024)\citenamefont {Han},
  \citenamefont {Lake}, \citenamefont {Lam}, \citenamefont {Verresen},\ and\
  \citenamefont {You}}]{SM-Han2024}%
  \BibitemOpen
  \bibfield  {author} {\bibinfo {author} {\bibfnamefont {J.~H.}\ \bibnamefont
  {Han}}, \bibinfo {author} {\bibfnamefont {E.}~\bibnamefont {Lake}}, \bibinfo
  {author} {\bibfnamefont {H.~T.}\ \bibnamefont {Lam}}, \bibinfo {author}
  {\bibfnamefont {R.}~\bibnamefont {Verresen}},\ and\ \bibinfo {author}
  {\bibfnamefont {Y.}~\bibnamefont {You}},\ }\bibfield  {title} {\bibinfo
  {title} {Topological quantum chains protected by dipolar and other modulated
  symmetries},\ }\href {https://doi.org/10.1103/PhysRevB.109.125121} {\bibfield
   {journal} {\bibinfo  {journal} {Phys. Rev. B}\ }\textbf {\bibinfo {volume}
  {109}},\ \bibinfo {pages} {125121} (\bibinfo {year} {2024})},\ \Eprint
  {https://arxiv.org/abs/2309.10036} {arXiv:2309.10036 [cond-mat.str-el]}
  \BibitemShut {NoStop}%
\bibitem [{\citenamefont {Lam}(2024)}]{SM-Lam2024}%
  \BibitemOpen
  \bibfield  {author} {\bibinfo {author} {\bibfnamefont {H.~T.}\ \bibnamefont
  {Lam}},\ }\bibfield  {title} {\bibinfo {title} {Classification of dipolar
  symmetry-protected topological phases: Matrix product states, stabilizer
  {Hamiltonians}, and finite tensor gauge theories},\ }\href
  {https://doi.org/10.1103/PhysRevB.109.115142} {\bibfield  {journal} {\bibinfo
   {journal} {Phys. Rev. B}\ }\textbf {\bibinfo {volume} {109}},\ \bibinfo
  {pages} {115142} (\bibinfo {year} {2024})},\ \Eprint
  {https://arxiv.org/abs/2311.04962} {arXiv:2311.04962 [cond-mat.str-el]}
  \BibitemShut {NoStop}%
\bibitem [{\citenamefont {Pace}\ \emph {et~al.}(2026)\citenamefont {Pace},
  \citenamefont {Aksoy},\ and\ \citenamefont {Lam}}]{SM-Pace2025}%
  \BibitemOpen
  \bibfield  {author} {\bibinfo {author} {\bibfnamefont {S.~D.}\ \bibnamefont
  {Pace}}, \bibinfo {author} {\bibfnamefont {{\"O}.~M.}\ \bibnamefont
  {Aksoy}},\ and\ \bibinfo {author} {\bibfnamefont {H.~T.}\ \bibnamefont
  {Lam}},\ }\bibfield  {title} {\bibinfo {title} {Spacetime symmetry-enriched
  {SymTFT}: {From} {LSM} anomalies to modulated symmetries and beyond},\ }\href
  {https://doi.org/10.21468/SciPostPhys.20.1.007} {\bibfield  {journal}
  {\bibinfo  {journal} {SciPost Phys.}\ }\textbf {\bibinfo {volume} {20}},\
  \bibinfo {pages} {007} (\bibinfo {year} {2026})},\ \Eprint
  {https://arxiv.org/abs/2507.02036} {arXiv:2507.02036} \BibitemShut {NoStop}%
\bibitem [{\citenamefont {Zhang}\ \emph {et~al.}(2024)\citenamefont {Zhang},
  \citenamefont {Li},\ and\ \citenamefont {Ye}}]{SM-Zhang2024}%
  \BibitemOpen
  \bibfield  {author} {\bibinfo {author} {\bibfnamefont {J.-Y.}\ \bibnamefont
  {Zhang}}, \bibinfo {author} {\bibfnamefont {M.-Y.}\ \bibnamefont {Li}},\ and\
  \bibinfo {author} {\bibfnamefont {P.}~\bibnamefont {Ye}},\ }\bibfield
  {title} {\bibinfo {title} {Higher-order cellular automata generated
  symmetry-protected topological phases and detection through multi point
  strange correlators},\ }\href {https://doi.org/10.1103/PRXQuantum.5.030342}
  {\bibfield  {journal} {\bibinfo  {journal} {PRX Quantum}\ }\textbf {\bibinfo
  {volume} {5}},\ \bibinfo {pages} {030342} (\bibinfo {year} {2024})},\ \Eprint
  {https://arxiv.org/abs/2401.00505} {arXiv:2401.00505 [cond-mat.str-el]}
  \BibitemShut {NoStop}%
\bibitem [{\citenamefont {Haah}(2013)}]{SM-Haah2013}%
  \BibitemOpen
  \bibfield  {author} {\bibinfo {author} {\bibfnamefont {J.}~\bibnamefont
  {Haah}},\ }\bibfield  {title} {\bibinfo {title} {Commuting {Pauli}
  {Hamiltonians} as maps between free modules},\ }\href
  {https://doi.org/10.1007/s00220-013-1810-2} {\bibfield  {journal} {\bibinfo
  {journal} {Commun. Math. Phys.}\ }\textbf {\bibinfo {volume} {324}},\
  \bibinfo {pages} {351} (\bibinfo {year} {2013})},\ \Eprint
  {https://arxiv.org/abs/1204.1063} {arXiv:1204.1063 [quant-ph]} \BibitemShut
  {NoStop}%
\bibitem [{\citenamefont {Li}\ \emph {et~al.}(2026)\citenamefont {Li},
  \citenamefont {Oshikawa},\ and\ \citenamefont {Yan}}]{SM-Li2024}%
  \BibitemOpen
  \bibfield  {author} {\bibinfo {author} {\bibfnamefont {L.}~\bibnamefont
  {Li}}, \bibinfo {author} {\bibfnamefont {M.}~\bibnamefont {Oshikawa}},\ and\
  \bibinfo {author} {\bibfnamefont {H.}~\bibnamefont {Yan}},\ }\bibfield
  {title} {\bibinfo {title} {Generalized {Kramers}--{Wannier} duality from
  bilinear phase map},\ }\href {https://doi.org/10.1103/g1l7-bvtf} {\bibfield
  {journal} {\bibinfo  {journal} {Phys. Rev. Lett.}\ }\textbf {\bibinfo
  {volume} {136}},\ \bibinfo {pages} {240403} (\bibinfo {year} {2026})},\
  \Eprint {https://arxiv.org/abs/2403.16017} {arXiv:2403.16017} \BibitemShut
  {NoStop}%
\bibitem [{\citenamefont {Schlingemann}\ \emph {et~al.}(2008)\citenamefont
  {Schlingemann}, \citenamefont {Vogts},\ and\ \citenamefont
  {Werner}}]{SM-Schlingemann2008}%
  \BibitemOpen
  \bibfield  {author} {\bibinfo {author} {\bibfnamefont {D.-M.}\ \bibnamefont
  {Schlingemann}}, \bibinfo {author} {\bibfnamefont {H.}~\bibnamefont
  {Vogts}},\ and\ \bibinfo {author} {\bibfnamefont {R.~F.}\ \bibnamefont
  {Werner}},\ }\bibfield  {title} {\bibinfo {title} {On the structure of
  {Clifford} quantum cellular automata},\ }\href
  {https://doi.org/10.1063/1.3005565} {\bibfield  {journal} {\bibinfo
  {journal} {J. Math. Phys.}\ }\textbf {\bibinfo {volume} {49}},\ \bibinfo
  {pages} {112104} (\bibinfo {year} {2008})},\ \Eprint
  {https://arxiv.org/abs/0804.4447} {arXiv:0804.4447} \BibitemShut {NoStop}%
\bibitem [{\citenamefont {Cobanera}\ \emph {et~al.}(2011)\citenamefont
  {Cobanera}, \citenamefont {Ortiz},\ and\ \citenamefont
  {Nussinov}}]{SM-Cobanera2011}%
  \BibitemOpen
  \bibfield  {author} {\bibinfo {author} {\bibfnamefont {E.}~\bibnamefont
  {Cobanera}}, \bibinfo {author} {\bibfnamefont {G.}~\bibnamefont {Ortiz}},\
  and\ \bibinfo {author} {\bibfnamefont {Z.}~\bibnamefont {Nussinov}},\
  }\bibfield  {title} {\bibinfo {title} {The bond-algebraic approach to
  dualities},\ }\href {https://doi.org/10.1080/00018732.2011.619814} {\bibfield
   {journal} {\bibinfo  {journal} {Adv. Phys.}\ }\textbf {\bibinfo {volume}
  {60}},\ \bibinfo {pages} {679} (\bibinfo {year} {2011})},\ \Eprint
  {https://arxiv.org/abs/1103.2776} {arXiv:1103.2776 [cond-mat.stat-mech]}
  \BibitemShut {NoStop}%
\bibitem [{\citenamefont {Lootens}\ \emph {et~al.}(2023)\citenamefont
  {Lootens}, \citenamefont {Delcamp}, \citenamefont {Ortiz},\ and\
  \citenamefont {Verstraete}}]{SM-Lootens2023}%
  \BibitemOpen
  \bibfield  {author} {\bibinfo {author} {\bibfnamefont {L.}~\bibnamefont
  {Lootens}}, \bibinfo {author} {\bibfnamefont {C.}~\bibnamefont {Delcamp}},
  \bibinfo {author} {\bibfnamefont {G.}~\bibnamefont {Ortiz}},\ and\ \bibinfo
  {author} {\bibfnamefont {F.}~\bibnamefont {Verstraete}},\ }\bibfield  {title}
  {\bibinfo {title} {Dualities in one-dimensional quantum lattice models:
  Symmetric {Hamiltonians} and matrix product operator intertwiners},\ }\href
  {https://doi.org/10.1103/PRXQuantum.4.020357} {\bibfield  {journal} {\bibinfo
   {journal} {PRX Quantum}\ }\textbf {\bibinfo {volume} {4}},\ \bibinfo {pages}
  {020357} (\bibinfo {year} {2023})},\ \Eprint
  {https://arxiv.org/abs/2112.09091} {arXiv:2112.09091 [quant-ph]} \BibitemShut
  {NoStop}%
\bibitem [{\citenamefont {Lang}(2002)}]{SM-Lang2002}%
  \BibitemOpen
  \bibfield  {author} {\bibinfo {author} {\bibfnamefont {S.}~\bibnamefont
  {Lang}},\ }\href {https://doi.org/10.1007/978-1-4613-0041-0} {\emph {\bibinfo
  {title} {Algebra}}},\ \bibinfo {edition} {revised 3rd}\ ed.,\ \bibinfo
  {series} {Graduate Texts in Mathematics}, Vol.\ \bibinfo {volume} {211}\
  (\bibinfo  {publisher} {Springer-Verlag},\ \bibinfo {address} {New York},\
  \bibinfo {year} {2002})\BibitemShut {NoStop}%
\bibitem [{\citenamefont {Kennedy}\ and\ \citenamefont
  {Tasaki}(1992{\natexlab{a}})}]{SM-Kennedy1992}%
  \BibitemOpen
  \bibfield  {author} {\bibinfo {author} {\bibfnamefont {T.}~\bibnamefont
  {Kennedy}}\ and\ \bibinfo {author} {\bibfnamefont {H.}~\bibnamefont
  {Tasaki}},\ }\bibfield  {title} {\bibinfo {title} {Hidden {$\mathbb{Z}_2
  \times \mathbb{Z}_2$} symmetry breaking in {Haldane}-gap antiferromagnets},\
  }\href {https://doi.org/10.1103/PhysRevB.45.304} {\bibfield  {journal}
  {\bibinfo  {journal} {Phys. Rev. B}\ }\textbf {\bibinfo {volume} {45}},\
  \bibinfo {pages} {304} (\bibinfo {year} {1992}{\natexlab{a}})}\BibitemShut
  {NoStop}%
\bibitem [{\citenamefont {Kennedy}\ and\ \citenamefont
  {Tasaki}(1992{\natexlab{b}})}]{SM-Kennedy1992b}%
  \BibitemOpen
  \bibfield  {author} {\bibinfo {author} {\bibfnamefont {T.}~\bibnamefont
  {Kennedy}}\ and\ \bibinfo {author} {\bibfnamefont {H.}~\bibnamefont
  {Tasaki}},\ }\bibfield  {title} {\bibinfo {title} {Hidden symmetry breaking
  and the {Haldane} phase in {$S=1$} quantum spin chains},\ }\href
  {https://doi.org/10.1007/BF02097239} {\bibfield  {journal} {\bibinfo
  {journal} {Commun. Math. Phys.}\ }\textbf {\bibinfo {volume} {147}},\
  \bibinfo {pages} {431} (\bibinfo {year} {1992}{\natexlab{b}})}\BibitemShut
  {NoStop}%
\bibitem [{\citenamefont {Li}\ \emph {et~al.}(2023)\citenamefont {Li},
  \citenamefont {Oshikawa},\ and\ \citenamefont {Zheng}}]{SM-LiOshikawaZheng2023}%
  \BibitemOpen
  \bibfield  {author} {\bibinfo {author} {\bibfnamefont {L.}~\bibnamefont
  {Li}}, \bibinfo {author} {\bibfnamefont {M.}~\bibnamefont {Oshikawa}},\ and\
  \bibinfo {author} {\bibfnamefont {Y.}~\bibnamefont {Zheng}},\ }\bibfield
  {title} {\bibinfo {title} {Noninvertible duality transformation between
  symmetry-protected topological and spontaneous symmetry breaking phases},\
  }\href {https://doi.org/10.1103/PhysRevB.108.214429} {\bibfield  {journal}
  {\bibinfo  {journal} {Phys. Rev. B}\ }\textbf {\bibinfo {volume} {108}},\
  \bibinfo {pages} {214429} (\bibinfo {year} {2023})},\ \Eprint
  {https://arxiv.org/abs/2301.07899} {arXiv:2301.07899 [cond-mat.str-el]}
  \BibitemShut {NoStop}%
\bibitem [{\citenamefont {Seifnashri}\ and\ \citenamefont
  {Shao}(2024)}]{SM-Seifnashri2024}%
  \BibitemOpen
  \bibfield  {author} {\bibinfo {author} {\bibfnamefont {S.}~\bibnamefont
  {Seifnashri}}\ and\ \bibinfo {author} {\bibfnamefont {S.-H.}\ \bibnamefont
  {Shao}},\ }\bibfield  {title} {\bibinfo {title} {Cluster state as a
  noninvertible symmetry-protected topological phase},\ }\href
  {https://doi.org/10.1103/PhysRevLett.133.116601} {\bibfield  {journal}
  {\bibinfo  {journal} {Phys. Rev. Lett.}\ }\textbf {\bibinfo {volume} {133}},\
  \bibinfo {pages} {116601} (\bibinfo {year} {2024})},\ \Eprint
  {https://arxiv.org/abs/2404.01369} {arXiv:2404.01369} \BibitemShut {NoStop}%
\bibitem [{\citenamefont {Li}\ and\ \citenamefont {Bi}(2026)}]{SM-LiBi2026}%
  \BibitemOpen
  \bibfield  {author} {\bibinfo {author} {\bibfnamefont {L.}~\bibnamefont
  {Li}}\ and\ \bibinfo {author} {\bibfnamefont {Z.}~\bibnamefont {Bi}},\
  }\href@noop {} {\bibinfo {title} {Noninvertible {Lieb}--{Schultz}--{Mattis}
  constraints and deconfined criticality}} (\bibinfo {year} {2026}),\ \Eprint
  {https://arxiv.org/abs/2611.16249} {arXiv:2611.16249 [cond-mat.str-el]}
  \BibitemShut {NoStop}%
\bibitem [{\citenamefont {Ogata}(2022)}]{SM-Ogata2021}%
  \BibitemOpen
  \bibfield  {author} {\bibinfo {author} {\bibfnamefont {Y.}~\bibnamefont
  {Ogata}},\ }\bibfield  {title} {\bibinfo {title} {Classification of symmetry
  protected topological phases in quantum spin chains},\ }\href
  {https://doi.org/10.4310/CDM.2020.v2020.n1.a2} {\bibfield  {journal}
  {\bibinfo  {journal} {Curr. Dev. Math.}\ }\textbf {\bibinfo {volume}
  {2020}},\ \bibinfo {pages} {41} (\bibinfo {year} {2022})},\ \Eprint
  {https://arxiv.org/abs/2110.04671} {arXiv:2110.04671} \BibitemShut {NoStop}%
\bibitem [{\citenamefont {Bratteli}\ and\ \citenamefont
  {Robinson}(1997)}]{SM-Bratteli1997}%
  \BibitemOpen
  \bibfield  {author} {\bibinfo {author} {\bibfnamefont {O.}~\bibnamefont
  {Bratteli}}\ and\ \bibinfo {author} {\bibfnamefont {D.~W.}\ \bibnamefont
  {Robinson}},\ }\href {https://doi.org/10.1007/978-3-662-03444-6} {\emph
  {\bibinfo {title} {Operator Algebras and Quantum Statistical Mechanics 2:
  {E}quilibrium States. {M}odels in Quantum Statistical Mechanics}}},\ \bibinfo
  {edition} {2nd}\ ed.\ (\bibinfo  {publisher} {Springer-Verlag},\ \bibinfo
  {address} {Berlin Heidelberg},\ \bibinfo {year} {1997})\BibitemShut {NoStop}%
\bibitem [{\citenamefont {Bratteli}\ and\ \citenamefont
  {Robinson}(1987)}]{SM-Bratteli1987}%
  \BibitemOpen
  \bibfield  {author} {\bibinfo {author} {\bibfnamefont {O.}~\bibnamefont
  {Bratteli}}\ and\ \bibinfo {author} {\bibfnamefont {D.~W.}\ \bibnamefont
  {Robinson}},\ }\href {https://doi.org/10.1007/978-3-662-02520-8} {\emph
  {\bibinfo {title} {Operator Algebras and Quantum Statistical Mechanics 1:
  {$C^*$}- and {$W^*$}-Algebras, Symmetry Groups, Decomposition of States}}},\
  \bibinfo {edition} {2nd}\ ed.\ (\bibinfo  {publisher} {Springer-Verlag},\
  \bibinfo {address} {Berlin Heidelberg},\ \bibinfo {year} {1987})\BibitemShut
  {NoStop}%
\bibitem [{\citenamefont {Matsui}(2013)}]{SM-Matsui2013}%
  \BibitemOpen
  \bibfield  {author} {\bibinfo {author} {\bibfnamefont {T.}~\bibnamefont
  {Matsui}},\ }\bibfield  {title} {\bibinfo {title} {Boundedness of
  entanglement entropy and split property of quantum spin chains},\ }\href
  {https://doi.org/10.1142/S0129055X13500177} {\bibfield  {journal} {\bibinfo
  {journal} {Rev. Math. Phys.}\ }\textbf {\bibinfo {volume} {25}},\ \bibinfo
  {pages} {1350017} (\bibinfo {year} {2013})},\ \Eprint
  {https://arxiv.org/abs/1109.5778} {arXiv:1109.5778} \BibitemShut {NoStop}%
\bibitem [{\citenamefont {Fannes}\ \emph {et~al.}(1992)\citenamefont {Fannes},
  \citenamefont {Nachtergaele},\ and\ \citenamefont {Werner}}]{SM-Fannes1992}%
  \BibitemOpen
  \bibfield  {author} {\bibinfo {author} {\bibfnamefont {M.}~\bibnamefont
  {Fannes}}, \bibinfo {author} {\bibfnamefont {B.}~\bibnamefont
  {Nachtergaele}},\ and\ \bibinfo {author} {\bibfnamefont {R.~F.}\ \bibnamefont
  {Werner}},\ }\bibfield  {title} {\bibinfo {title} {Finitely correlated states
  on quantum spin chains},\ }\href {https://doi.org/10.1007/BF02099178}
  {\bibfield  {journal} {\bibinfo  {journal} {Commun. Math. Phys.}\ }\textbf
  {\bibinfo {volume} {144}},\ \bibinfo {pages} {443} (\bibinfo {year}
  {1992})}\BibitemShut {NoStop}%
\bibitem [{\citenamefont {Fannes}\ \emph {et~al.}(1994)\citenamefont {Fannes},
  \citenamefont {Nachtergaele},\ and\ \citenamefont {Werner}}]{SM-Fannes1994}%
  \BibitemOpen
  \bibfield  {author} {\bibinfo {author} {\bibfnamefont {M.}~\bibnamefont
  {Fannes}}, \bibinfo {author} {\bibfnamefont {B.}~\bibnamefont
  {Nachtergaele}},\ and\ \bibinfo {author} {\bibfnamefont {R.~F.}\ \bibnamefont
  {Werner}},\ }\bibfield  {title} {\bibinfo {title} {Finitely correlated pure
  states},\ }\href {https://doi.org/10.1006/jfan.1994.1041} {\bibfield
  {journal} {\bibinfo  {journal} {J. Funct. Anal.}\ }\textbf {\bibinfo {volume}
  {120}},\ \bibinfo {pages} {511} (\bibinfo {year} {1994})}\BibitemShut
  {NoStop}%
\bibitem [{\citenamefont {P\'{e}rez-Garc\'{i}a}\ \emph
  {et~al.}(2007)\citenamefont {P\'{e}rez-Garc\'{i}a}, \citenamefont
  {Verstraete}, \citenamefont {Wolf},\ and\ \citenamefont
  {Cirac}}]{SM-PerezGarcia2007}%
  \BibitemOpen
  \bibfield  {author} {\bibinfo {author} {\bibfnamefont {D.}~\bibnamefont
  {P\'{e}rez-Garc\'{i}a}}, \bibinfo {author} {\bibfnamefont {F.}~\bibnamefont
  {Verstraete}}, \bibinfo {author} {\bibfnamefont {M.~M.}\ \bibnamefont
  {Wolf}},\ and\ \bibinfo {author} {\bibfnamefont {J.~I.}\ \bibnamefont
  {Cirac}},\ }\bibfield  {title} {\bibinfo {title} {Matrix product state
  representations},\ }\href {https://doi.org/10.26421/QIC7.5-6-1} {\bibfield
  {journal} {\bibinfo  {journal} {Quantum Inf. Comput.}\ }\textbf {\bibinfo
  {volume} {7}},\ \bibinfo {pages} {401} (\bibinfo {year} {2007})},\ \Eprint
  {https://arxiv.org/abs/quant-ph/0608197} {arXiv:quant-ph/0608197}
  \BibitemShut {NoStop}%
\bibitem [{\citenamefont {Ogata}(2016)}]{SM-Ogata2016}%
  \BibitemOpen
  \bibfield  {author} {\bibinfo {author} {\bibfnamefont {Y.}~\bibnamefont
  {Ogata}},\ }\bibfield  {title} {\bibinfo {title} {A class of asymmetric
  gapped {H}amiltonians on quantum spin chains and its characterization {I}},\
  }\href {https://doi.org/10.1007/s00220-016-2696-6} {\bibfield  {journal}
  {\bibinfo  {journal} {Commun. Math. Phys.}\ }\textbf {\bibinfo {volume}
  {348}},\ \bibinfo {pages} {847} (\bibinfo {year} {2016})},\ \Eprint
  {https://arxiv.org/abs/1510.07753} {arXiv:1510.07753 [math-ph]} \BibitemShut
  {NoStop}%
\bibitem [{\citenamefont {Ogata}(2017)}]{SM-Ogata2017}%
  \BibitemOpen
  \bibfield  {author} {\bibinfo {author} {\bibfnamefont {Y.}~\bibnamefont
  {Ogata}},\ }\bibfield  {title} {\bibinfo {title} {A class of asymmetric
  gapped {H}amiltonians on quantum spin chains and its characterization
  {III}},\ }\href {https://doi.org/10.1007/s00220-016-2810-9} {\bibfield
  {journal} {\bibinfo  {journal} {Commun. Math. Phys.}\ }\textbf {\bibinfo
  {volume} {352}},\ \bibinfo {pages} {1205} (\bibinfo {year} {2017})},\ \Eprint
  {https://arxiv.org/abs/1606.05508} {arXiv:1606.05508 [math-ph]} \BibitemShut
  {NoStop}%
\bibitem [{\citenamefont {Nachtergaele}\ \emph {et~al.}(2022)\citenamefont
  {Nachtergaele}, \citenamefont {Sims},\ and\ \citenamefont
  {Young}}]{SM-Nachtergaele2022}%
  \BibitemOpen
  \bibfield  {author} {\bibinfo {author} {\bibfnamefont {B.}~\bibnamefont
  {Nachtergaele}}, \bibinfo {author} {\bibfnamefont {R.}~\bibnamefont {Sims}},\
  and\ \bibinfo {author} {\bibfnamefont {A.}~\bibnamefont {Young}},\ }\bibfield
   {title} {\bibinfo {title} {Quasi-locality bounds for quantum lattice
  systems. {Part II}. {Perturbations} of frustration-free spin models with
  gapped ground states},\ }\href {https://doi.org/10.1007/s00023-021-01086-5}
  {\bibfield  {journal} {\bibinfo  {journal} {Ann. Henri Poincar\'{e}}\
  }\textbf {\bibinfo {volume} {23}},\ \bibinfo {pages} {393} (\bibinfo {year}
  {2022})},\ \Eprint {https://arxiv.org/abs/2010.15337} {arXiv:2010.15337}
  \BibitemShut {NoStop}%
\bibitem [{\citenamefont {Michalakis}\ and\ \citenamefont
  {Zwolak}(2013)}]{SM-Michalakis2013}%
  \BibitemOpen
  \bibfield  {author} {\bibinfo {author} {\bibfnamefont {S.}~\bibnamefont
  {Michalakis}}\ and\ \bibinfo {author} {\bibfnamefont {J.~P.}\ \bibnamefont
  {Zwolak}},\ }\bibfield  {title} {\bibinfo {title} {Stability of
  frustration-free {H}amiltonians},\ }\href
  {https://doi.org/10.1007/s00220-013-1762-6} {\bibfield  {journal} {\bibinfo
  {journal} {Commun. Math. Phys.}\ }\textbf {\bibinfo {volume} {322}},\
  \bibinfo {pages} {277} (\bibinfo {year} {2013})},\ \Eprint
  {https://arxiv.org/abs/1109.1588} {arXiv:1109.1588} \BibitemShut {NoStop}%
\bibitem [{\citenamefont {den Nijs}\ and\ \citenamefont
  {Rommelse}(1989)}]{SM-denNijs1989}%
  \BibitemOpen
  \bibfield  {author} {\bibinfo {author} {\bibfnamefont {M.}~\bibnamefont {den
  Nijs}}\ and\ \bibinfo {author} {\bibfnamefont {K.}~\bibnamefont {Rommelse}},\
  }\bibfield  {title} {\bibinfo {title} {Preroughening transitions in crystal
  surfaces and valence-bond phases in quantum spin chains},\ }\href
  {https://doi.org/10.1103/PhysRevB.40.4709} {\bibfield  {journal} {\bibinfo
  {journal} {Phys. Rev. B}\ }\textbf {\bibinfo {volume} {40}},\ \bibinfo
  {pages} {4709} (\bibinfo {year} {1989})}\BibitemShut {NoStop}%
\bibitem [{\citenamefont {Pollmann}\ and\ \citenamefont
  {Turner}(2012)}]{SM-Pollmann2012}%
  \BibitemOpen
  \bibfield  {author} {\bibinfo {author} {\bibfnamefont {F.}~\bibnamefont
  {Pollmann}}\ and\ \bibinfo {author} {\bibfnamefont {A.~M.}\ \bibnamefont
  {Turner}},\ }\bibfield  {title} {\bibinfo {title} {Detection of
  symmetry-protected topological phases in one dimension},\ }\href
  {https://doi.org/10.1103/PhysRevB.86.125441} {\bibfield  {journal} {\bibinfo
  {journal} {Phys. Rev. B}\ }\textbf {\bibinfo {volume} {86}},\ \bibinfo
  {pages} {125441} (\bibinfo {year} {2012})},\ \Eprint
  {https://arxiv.org/abs/1204.0704} {arXiv:1204.0704 [cond-mat.str-el]}
  \BibitemShut {NoStop}%
\bibitem [{\citenamefont {Pollmann}\ \emph {et~al.}(2010)\citenamefont
  {Pollmann}, \citenamefont {Turner}, \citenamefont {Berg},\ and\ \citenamefont
  {Oshikawa}}]{SM-Pollmann2010}%
  \BibitemOpen
  \bibfield  {author} {\bibinfo {author} {\bibfnamefont {F.}~\bibnamefont
  {Pollmann}}, \bibinfo {author} {\bibfnamefont {A.~M.}\ \bibnamefont
  {Turner}}, \bibinfo {author} {\bibfnamefont {E.}~\bibnamefont {Berg}},\ and\
  \bibinfo {author} {\bibfnamefont {M.}~\bibnamefont {Oshikawa}},\ }\bibfield
  {title} {\bibinfo {title} {Entanglement spectrum of a topological phase in
  one dimension},\ }\href {https://doi.org/10.1103/PhysRevB.81.064439}
  {\bibfield  {journal} {\bibinfo  {journal} {Phys. Rev. B}\ }\textbf {\bibinfo
  {volume} {81}},\ \bibinfo {pages} {064439} (\bibinfo {year} {2010})},\
  \Eprint {https://arxiv.org/abs/0910.1811} {arXiv:0910.1811 [cond-mat.str-el]}
  \BibitemShut {NoStop}%
\bibitem [{\citenamefont {Chen}\ \emph
  {et~al.}(2011{\natexlab{a}})\citenamefont {Chen}, \citenamefont {Gu},\ and\
  \citenamefont {Wen}}]{SM-ChenGuWen2011}%
  \BibitemOpen
  \bibfield  {author} {\bibinfo {author} {\bibfnamefont {X.}~\bibnamefont
  {Chen}}, \bibinfo {author} {\bibfnamefont {Z.-C.}\ \bibnamefont {Gu}},\ and\
  \bibinfo {author} {\bibfnamefont {X.-G.}\ \bibnamefont {Wen}},\ }\bibfield
  {title} {\bibinfo {title} {Classification of gapped symmetric phases in
  one-dimensional spin systems},\ }\href
  {https://doi.org/10.1103/PhysRevB.83.035107} {\bibfield  {journal} {\bibinfo
  {journal} {Phys. Rev. B}\ }\textbf {\bibinfo {volume} {83}},\ \bibinfo
  {pages} {035107} (\bibinfo {year} {2011}{\natexlab{a}})},\ \Eprint
  {https://arxiv.org/abs/1008.3745} {arXiv:1008.3745 [cond-mat.str-el]}
  \BibitemShut {NoStop}%
\bibitem [{\citenamefont {Chen}\ \emph
  {et~al.}(2011{\natexlab{b}})\citenamefont {Chen}, \citenamefont {Liu},\ and\
  \citenamefont {Wen}}]{SM-Chen2011}%
  \BibitemOpen
  \bibfield  {author} {\bibinfo {author} {\bibfnamefont {X.}~\bibnamefont
  {Chen}}, \bibinfo {author} {\bibfnamefont {Z.-X.}\ \bibnamefont {Liu}},\ and\
  \bibinfo {author} {\bibfnamefont {X.-G.}\ \bibnamefont {Wen}},\ }\bibfield
  {title} {\bibinfo {title} {Two-dimensional symmetry-protected topological
  orders and their protected gapless edge excitations},\ }\href
  {https://doi.org/10.1103/PhysRevB.84.235141} {\bibfield  {journal} {\bibinfo
  {journal} {Phys. Rev. B}\ }\textbf {\bibinfo {volume} {84}},\ \bibinfo
  {pages} {235141} (\bibinfo {year} {2011}{\natexlab{b}})},\ \Eprint
  {https://arxiv.org/abs/1106.4752} {arXiv:1106.4752 [cond-mat.str-el]}
  \BibitemShut {NoStop}%
\bibitem [{\citenamefont {Levin}\ and\ \citenamefont {Gu}(2012)}]{SM-Levin2012}%
  \BibitemOpen
  \bibfield  {author} {\bibinfo {author} {\bibfnamefont {M.}~\bibnamefont
  {Levin}}\ and\ \bibinfo {author} {\bibfnamefont {Z.-C.}\ \bibnamefont {Gu}},\
  }\bibfield  {title} {\bibinfo {title} {Braiding statistics approach to
  symmetry-protected topological phases},\ }\href
  {https://doi.org/10.1103/PhysRevB.86.115109} {\bibfield  {journal} {\bibinfo
  {journal} {Phys. Rev. B}\ }\textbf {\bibinfo {volume} {86}},\ \bibinfo
  {pages} {115109} (\bibinfo {year} {2012})},\ \Eprint
  {https://arxiv.org/abs/1202.3120} {arXiv:1202.3120} \BibitemShut {NoStop}%
\bibitem [{\citenamefont {Else}\ and\ \citenamefont
  {Nayak}(2014)}]{SM-ElseNayak2014}%
  \BibitemOpen
  \bibfield  {author} {\bibinfo {author} {\bibfnamefont {D.~V.}\ \bibnamefont
  {Else}}\ and\ \bibinfo {author} {\bibfnamefont {C.}~\bibnamefont {Nayak}},\
  }\bibfield  {title} {\bibinfo {title} {Classifying symmetry-protected
  topological phases through the anomalous action of the symmetry on the
  edge},\ }\href {https://doi.org/10.1103/PhysRevB.90.235137} {\bibfield
  {journal} {\bibinfo  {journal} {Phys. Rev. B}\ }\textbf {\bibinfo {volume}
  {90}},\ \bibinfo {pages} {235137} (\bibinfo {year} {2014})},\ \Eprint
  {https://arxiv.org/abs/1409.5436} {arXiv:1409.5436} \BibitemShut {NoStop}%
\bibitem [{\citenamefont {Kapustin}\ and\ \citenamefont
  {Sopenko}(2025)}]{SM-KapustinSopenko2025}%
  \BibitemOpen
  \bibfield  {author} {\bibinfo {author} {\bibfnamefont {A.}~\bibnamefont
  {Kapustin}}\ and\ \bibinfo {author} {\bibfnamefont {N.}~\bibnamefont
  {Sopenko}},\ }\bibfield  {title} {\bibinfo {title} {Anomalous symmetries of
  quantum spin chains and a generalization of the {Lieb}--{Schultz}--{Mattis}
  theorem},\ }\href {https://doi.org/10.1007/s00220-025-05422-2} {\bibfield
  {journal} {\bibinfo  {journal} {Commun. Math. Phys.}\ }\textbf {\bibinfo
  {volume} {406}},\ \bibinfo {pages} {238} (\bibinfo {year} {2025})},\ \Eprint
  {https://arxiv.org/abs/2401.02533} {arXiv:2401.02533 [math-ph]} \BibitemShut
  {NoStop}%
\bibitem [{\citenamefont {Tambara}\ and\ \citenamefont
  {Yamagami}(1998)}]{SM-Tambara1998}%
  \BibitemOpen
  \bibfield  {author} {\bibinfo {author} {\bibfnamefont {D.}~\bibnamefont
  {Tambara}}\ and\ \bibinfo {author} {\bibfnamefont {S.}~\bibnamefont
  {Yamagami}},\ }\bibfield  {title} {\bibinfo {title} {Tensor categories with
  fusion rules of self-duality for finite {Abelian} groups},\ }\href
  {https://doi.org/10.1006/jabr.1998.7558} {\bibfield  {journal} {\bibinfo
  {journal} {J. Algebra}\ }\textbf {\bibinfo {volume} {209}},\ \bibinfo {pages}
  {692} (\bibinfo {year} {1998})}\BibitemShut {NoStop}%
\bibitem [{\citenamefont {Tambara}(2000)}]{SM-Tambara2000}%
  \BibitemOpen
  \bibfield  {author} {\bibinfo {author} {\bibfnamefont {D.}~\bibnamefont
  {Tambara}},\ }\bibfield  {title} {\bibinfo {title} {Representations of tensor
  categories with fusion rules of self-duality for {Abelian} groups},\ }\href
  {https://doi.org/10.1007/BF02803515} {\bibfield  {journal} {\bibinfo
  {journal} {Israel J. Math.}\ }\textbf {\bibinfo {volume} {118}},\ \bibinfo
  {pages} {29} (\bibinfo {year} {2000})}\BibitemShut {NoStop}%
\bibitem [{\citenamefont {Chang}\ \emph {et~al.}(2019)\citenamefont {Chang},
  \citenamefont {Lin}, \citenamefont {Shao}, \citenamefont {Wang},\ and\
  \citenamefont {Yin}}]{SM-Chang2019}%
  \BibitemOpen
  \bibfield  {author} {\bibinfo {author} {\bibfnamefont {C.-M.}\ \bibnamefont
  {Chang}}, \bibinfo {author} {\bibfnamefont {Y.-H.}\ \bibnamefont {Lin}},
  \bibinfo {author} {\bibfnamefont {S.-H.}\ \bibnamefont {Shao}}, \bibinfo
  {author} {\bibfnamefont {Y.}~\bibnamefont {Wang}},\ and\ \bibinfo {author}
  {\bibfnamefont {X.}~\bibnamefont {Yin}},\ }\bibfield  {title} {\bibinfo
  {title} {Topological defect lines and renormalization group flows in two
  dimensions},\ }\href {https://doi.org/10.1007/JHEP01(2019)026} {\bibfield
  {journal} {\bibinfo  {journal} {J. High Energy Phys.}\ }\textbf {\bibinfo
  {volume} {2019}}\bibfield  {number} {\bibinfo  {number} { (01)},\ \bibinfo
  {pages} {026}},\ }\Eprint {https://arxiv.org/abs/1802.04445}
  {arXiv:1802.04445 [hep-th]} \BibitemShut {NoStop}%
\bibitem [{\citenamefont {Thorngren}\ and\ \citenamefont
  {Wang}(2024)}]{SM-Thorngren2019}%
  \BibitemOpen
  \bibfield  {author} {\bibinfo {author} {\bibfnamefont {R.}~\bibnamefont
  {Thorngren}}\ and\ \bibinfo {author} {\bibfnamefont {Y.}~\bibnamefont
  {Wang}},\ }\bibfield  {title} {\bibinfo {title} {Fusion category symmetry.
  {Part I}. {Anomaly} in-flow and gapped phases},\ }\href
  {https://doi.org/10.1007/JHEP04(2024)132} {\bibfield  {journal} {\bibinfo
  {journal} {J. High Energy Phys.}\ }\textbf {\bibinfo {volume}
  {2024}}\bibfield  {number} {\bibinfo  {number} { (04)},\ \bibinfo {pages}
  {132}},\ }\Eprint {https://arxiv.org/abs/1912.02817} {arXiv:1912.02817}
  \BibitemShut {NoStop}%
\bibitem [{\citenamefont {Zhang}\ and\ \citenamefont
  {C\'{o}rdova}(2024)}]{SM-ZhangCordova2024}%
  \BibitemOpen
  \bibfield  {author} {\bibinfo {author} {\bibfnamefont {C.}~\bibnamefont
  {Zhang}}\ and\ \bibinfo {author} {\bibfnamefont {C.}~\bibnamefont
  {C\'{o}rdova}},\ }\bibfield  {title} {\bibinfo {title} {Anomalies of
  $(1+1)$-dimensional categorical symmetries},\ }\href
  {https://doi.org/10.1103/PhysRevB.110.035155} {\bibfield  {journal} {\bibinfo
   {journal} {Phys. Rev. B}\ }\textbf {\bibinfo {volume} {110}},\ \bibinfo
  {pages} {035155} (\bibinfo {year} {2024})},\ \Eprint
  {https://arxiv.org/abs/2304.01262} {arXiv:2304.01262 [cond-mat.str-el]}
  \BibitemShut {NoStop}%
\bibitem [{\citenamefont {Antinucci}\ \emph {et~al.}(2023)\citenamefont
  {Antinucci}, \citenamefont {Benini}, \citenamefont {Copetti}, \citenamefont
  {Galati},\ and\ \citenamefont {Rizi}}]{SM-Antinucci2023}%
  \BibitemOpen
  \bibfield  {author} {\bibinfo {author} {\bibfnamefont {A.}~\bibnamefont
  {Antinucci}}, \bibinfo {author} {\bibfnamefont {F.}~\bibnamefont {Benini}},
  \bibinfo {author} {\bibfnamefont {C.}~\bibnamefont {Copetti}}, \bibinfo
  {author} {\bibfnamefont {G.}~\bibnamefont {Galati}},\ and\ \bibinfo {author}
  {\bibfnamefont {G.}~\bibnamefont {Rizi}},\ }\href@noop {} {\bibinfo {title}
  {Anomalies of non-invertible self-duality symmetries: fractionalization and
  gauging}} (\bibinfo {year} {2023}),\ \Eprint
  {https://arxiv.org/abs/2308.11707} {arXiv:2308.11707 [hep-th]} \BibitemShut
  {NoStop}%
\bibitem [{\citenamefont {Apte}\ \emph {et~al.}(2023)\citenamefont {Apte},
  \citenamefont {C\'{o}rdova},\ and\ \citenamefont {Lam}}]{SM-Apte2023}%
  \BibitemOpen
  \bibfield  {author} {\bibinfo {author} {\bibfnamefont {A.}~\bibnamefont
  {Apte}}, \bibinfo {author} {\bibfnamefont {C.}~\bibnamefont {C\'{o}rdova}},\
  and\ \bibinfo {author} {\bibfnamefont {H.~T.}\ \bibnamefont {Lam}},\
  }\bibfield  {title} {\bibinfo {title} {Obstructions to gapped phases from
  noninvertible symmetries},\ }\href
  {https://doi.org/10.1103/PhysRevB.108.045134} {\bibfield  {journal} {\bibinfo
   {journal} {Phys. Rev. B}\ }\textbf {\bibinfo {volume} {108}},\ \bibinfo
  {pages} {045134} (\bibinfo {year} {2023})},\ \Eprint
  {https://arxiv.org/abs/2212.14605} {arXiv:2212.14605 [hep-th]} \BibitemShut
  {NoStop}%
\bibitem [{\citenamefont {Aasen}\ \emph {et~al.}(2020)\citenamefont {Aasen},
  \citenamefont {Fendley},\ and\ \citenamefont {Mong}}]{SM-Aasen2020}%
  \BibitemOpen
  \bibfield  {author} {\bibinfo {author} {\bibfnamefont {D.}~\bibnamefont
  {Aasen}}, \bibinfo {author} {\bibfnamefont {P.}~\bibnamefont {Fendley}},\
  and\ \bibinfo {author} {\bibfnamefont {R.~S.~K.}\ \bibnamefont {Mong}},\
  }\href@noop {} {\bibinfo {title} {Topological defects on the lattice:
  Dualities and degeneracies}} (\bibinfo {year} {2020}),\ \Eprint
  {https://arxiv.org/abs/2008.08598} {arXiv:2008.08598 [cond-mat.stat-mech]}
  \BibitemShut {NoStop}%
\bibitem [{\citenamefont {Okada}\ and\ \citenamefont
  {Tachikawa}(2024)}]{SM-OkadaTachikawa2024}%
  \BibitemOpen
  \bibfield  {author} {\bibinfo {author} {\bibfnamefont {M.}~\bibnamefont
  {Okada}}\ and\ \bibinfo {author} {\bibfnamefont {Y.}~\bibnamefont
  {Tachikawa}},\ }\bibfield  {title} {\bibinfo {title} {Noninvertible
  symmetries act locally by quantum operations},\ }\href
  {https://doi.org/10.1103/PhysRevLett.133.191602} {\bibfield  {journal}
  {\bibinfo  {journal} {Phys. Rev. Lett.}\ }\textbf {\bibinfo {volume} {133}},\
  \bibinfo {pages} {191602} (\bibinfo {year} {2024})},\ \Eprint
  {https://arxiv.org/abs/2403.20062} {arXiv:2403.20062 [hep-th]} \BibitemShut
  {NoStop}%
\bibitem [{\citenamefont {Seiberg}\ and\ \citenamefont
  {Shao}(2024)}]{SM-SeibergShao2024}%
  \BibitemOpen
  \bibfield  {author} {\bibinfo {author} {\bibfnamefont {N.}~\bibnamefont
  {Seiberg}}\ and\ \bibinfo {author} {\bibfnamefont {S.-H.}\ \bibnamefont
  {Shao}},\ }\bibfield  {title} {\bibinfo {title} {{Majorana} chain and {Ising}
  model --- (non-invertible) translations, anomalies, and emanant symmetries},\
  }\href {https://doi.org/10.21468/SciPostPhys.16.3.064} {\bibfield  {journal}
  {\bibinfo  {journal} {SciPost Phys.}\ }\textbf {\bibinfo {volume} {16}},\
  \bibinfo {pages} {064} (\bibinfo {year} {2024})},\ \Eprint
  {https://arxiv.org/abs/2307.02534} {arXiv:2307.02534 [cond-mat.str-el]}
  \BibitemShut {NoStop}%
\bibitem [{\citenamefont {Seifnashri}\ and\ \citenamefont
  {Shao}(2026)}]{SM-Seifnashri2026b}%
  \BibitemOpen
  \bibfield  {author} {\bibinfo {author} {\bibfnamefont {S.}~\bibnamefont
  {Seifnashri}}\ and\ \bibinfo {author} {\bibfnamefont {S.-H.}\ \bibnamefont
  {Shao}},\ }\href@noop {} {\bibinfo {title} {Non-invertible quantum cellular
  automata {I}: Microscopic definition of non-invertible symmetries}} (\bibinfo
  {year} {2026}),\ \Eprint {https://arxiv.org/abs/2611.22928} {arXiv:2611.22928
  [cond-mat.str-el]} \BibitemShut {NoStop}%
\bibitem [{\citenamefont {Fechisin}\ \emph {et~al.}(2025)\citenamefont
  {Fechisin}, \citenamefont {Tantivasadakarn},\ and\ \citenamefont
  {Albert}}]{SM-Fechisin2025}%
  \BibitemOpen
  \bibfield  {author} {\bibinfo {author} {\bibfnamefont {C.}~\bibnamefont
  {Fechisin}}, \bibinfo {author} {\bibfnamefont {N.}~\bibnamefont
  {Tantivasadakarn}},\ and\ \bibinfo {author} {\bibfnamefont {V.~V.}\
  \bibnamefont {Albert}},\ }\bibfield  {title} {\bibinfo {title} {Noninvertible
  symmetry-protected topological order in a group-based cluster state},\ }\href
  {https://doi.org/10.1103/PhysRevX.15.011058} {\bibfield  {journal} {\bibinfo
  {journal} {Phys. Rev. X}\ }\textbf {\bibinfo {volume} {15}},\ \bibinfo
  {pages} {011058} (\bibinfo {year} {2025})},\ \Eprint
  {https://arxiv.org/abs/2312.09272} {arXiv:2312.09272 [cond-mat.str-el]}
  \BibitemShut {NoStop}%
\bibitem [{\citenamefont {Levin}(2020)}]{SM-Levin2020}%
  \BibitemOpen
  \bibfield  {author} {\bibinfo {author} {\bibfnamefont {M.}~\bibnamefont
  {Levin}},\ }\bibfield  {title} {\bibinfo {title} {Constraints on order and
  disorder parameters in quantum spin chains},\ }\href
  {https://doi.org/10.1007/s00220-020-03802-4} {\bibfield  {journal} {\bibinfo
  {journal} {Commun. Math. Phys.}\ }\textbf {\bibinfo {volume} {378}},\
  \bibinfo {pages} {1081} (\bibinfo {year} {2020})},\ \Eprint
  {https://arxiv.org/abs/1903.09028} {arXiv:1903.09028} \BibitemShut {NoStop}%
\bibitem [{\citenamefont {Yao}\ and\ \citenamefont
  {Oshikawa}(2021)}]{SM-YaoOshikawa2021}%
  \BibitemOpen
  \bibfield  {author} {\bibinfo {author} {\bibfnamefont {Y.}~\bibnamefont
  {Yao}}\ and\ \bibinfo {author} {\bibfnamefont {M.}~\bibnamefont {Oshikawa}},\
  }\bibfield  {title} {\bibinfo {title} {Twisted boundary condition and
  {Lieb}--{Schultz}--{Mattis} ingappability for discrete symmetries},\ }\href
  {https://doi.org/10.1103/PhysRevLett.126.217201} {\bibfield  {journal}
  {\bibinfo  {journal} {Phys. Rev. Lett.}\ }\textbf {\bibinfo {volume} {126}},\
  \bibinfo {pages} {217201} (\bibinfo {year} {2021})},\ \Eprint
  {https://arxiv.org/abs/2010.09244} {arXiv:2010.09244 [cond-mat.str-el]}
  \BibitemShut {NoStop}%
\bibitem [{\citenamefont {Cheng}\ and\ \citenamefont
  {Seiberg}(2023)}]{SM-ChengSeiberg2023}%
  \BibitemOpen
  \bibfield  {author} {\bibinfo {author} {\bibfnamefont {M.}~\bibnamefont
  {Cheng}}\ and\ \bibinfo {author} {\bibfnamefont {N.}~\bibnamefont
  {Seiberg}},\ }\bibfield  {title} {\bibinfo {title}
  {{Lieb}--{Schultz}--{Mattis}, {Luttinger}, and 't~{Hooft} --- anomaly
  matching in lattice systems},\ }\href
  {https://doi.org/10.21468/SciPostPhys.15.2.051} {\bibfield  {journal}
  {\bibinfo  {journal} {SciPost Phys.}\ }\textbf {\bibinfo {volume} {15}},\
  \bibinfo {pages} {051} (\bibinfo {year} {2023})},\ \Eprint
  {https://arxiv.org/abs/2211.12543} {arXiv:2211.12543 [cond-mat.str-el]}
  \BibitemShut {NoStop}%
\bibitem [{\citenamefont {Aksoy}\ \emph {et~al.}(2024)\citenamefont {Aksoy},
  \citenamefont {Mudry}, \citenamefont {Furusaki},\ and\ \citenamefont
  {Tiwari}}]{SM-Aksoy2024}%
  \BibitemOpen
  \bibfield  {author} {\bibinfo {author} {\bibfnamefont {{\"O}.~M.}\
  \bibnamefont {Aksoy}}, \bibinfo {author} {\bibfnamefont {C.}~\bibnamefont
  {Mudry}}, \bibinfo {author} {\bibfnamefont {A.}~\bibnamefont {Furusaki}},\
  and\ \bibinfo {author} {\bibfnamefont {A.}~\bibnamefont {Tiwari}},\
  }\bibfield  {title} {\bibinfo {title} {{Lieb}--{Schultz}--{Mattis} anomalies
  and web of dualities induced by gauging in quantum spin chains},\ }\href
  {https://doi.org/10.21468/SciPostPhys.16.1.022} {\bibfield  {journal}
  {\bibinfo  {journal} {SciPost Phys.}\ }\textbf {\bibinfo {volume} {16}},\
  \bibinfo {pages} {022} (\bibinfo {year} {2024})},\ \Eprint
  {https://arxiv.org/abs/2308.00743} {arXiv:2308.00743 [cond-mat.str-el]}
  \BibitemShut {NoStop}%
\bibitem [{\citenamefont {Seiberg}\ \emph {et~al.}(2024)\citenamefont
  {Seiberg}, \citenamefont {Seifnashri},\ and\ \citenamefont
  {Shao}}]{SM-Seiberg2024}%
  \BibitemOpen
  \bibfield  {author} {\bibinfo {author} {\bibfnamefont {N.}~\bibnamefont
  {Seiberg}}, \bibinfo {author} {\bibfnamefont {S.}~\bibnamefont
  {Seifnashri}},\ and\ \bibinfo {author} {\bibfnamefont {S.-H.}\ \bibnamefont
  {Shao}},\ }\bibfield  {title} {\bibinfo {title} {Non-invertible symmetries
  and {LSM}-type constraints on a tensor product {Hilbert} space},\ }\href
  {https://doi.org/10.21468/SciPostPhys.16.6.154} {\bibfield  {journal}
  {\bibinfo  {journal} {SciPost Phys.}\ }\textbf {\bibinfo {volume} {16}},\
  \bibinfo {pages} {154} (\bibinfo {year} {2024})},\ \Eprint
  {https://arxiv.org/abs/2401.12281} {arXiv:2401.12281} \BibitemShut {NoStop}%
\bibitem [{\citenamefont {Ogata}\ and\ \citenamefont
  {Tasaki}(2019)}]{SM-OgataTasaki2019}%
  \BibitemOpen
  \bibfield  {author} {\bibinfo {author} {\bibfnamefont {Y.}~\bibnamefont
  {Ogata}}\ and\ \bibinfo {author} {\bibfnamefont {H.}~\bibnamefont {Tasaki}},\
  }\bibfield  {title} {\bibinfo {title} {{Lieb}--{Schultz}--{Mattis} type
  theorems for quantum spin chains without continuous symmetry},\ }\href
  {https://doi.org/10.1007/s00220-019-03343-5} {\bibfield  {journal} {\bibinfo
  {journal} {Commun. Math. Phys.}\ }\textbf {\bibinfo {volume} {372}},\
  \bibinfo {pages} {951} (\bibinfo {year} {2019})},\ \Eprint
  {https://arxiv.org/abs/1808.08740} {arXiv:1808.08740 [math-ph]} \BibitemShut
  {NoStop}%
\bibitem [{\citenamefont {Ogata}\ \emph {et~al.}(2021)\citenamefont {Ogata},
  \citenamefont {Tachikawa},\ and\ \citenamefont
  {Tasaki}}]{SM-OgataTachikawaTasaki2021}%
  \BibitemOpen
  \bibfield  {author} {\bibinfo {author} {\bibfnamefont {Y.}~\bibnamefont
  {Ogata}}, \bibinfo {author} {\bibfnamefont {Y.}~\bibnamefont {Tachikawa}},\
  and\ \bibinfo {author} {\bibfnamefont {H.}~\bibnamefont {Tasaki}},\
  }\bibfield  {title} {\bibinfo {title} {General {Lieb}--{Schultz}--{Mattis}
  type theorems for quantum spin chains},\ }\href
  {https://doi.org/10.1007/s00220-021-04116-9} {\bibfield  {journal} {\bibinfo
  {journal} {Commun. Math. Phys.}\ }\textbf {\bibinfo {volume} {385}},\
  \bibinfo {pages} {79} (\bibinfo {year} {2021})},\ \Eprint
  {https://arxiv.org/abs/2004.06458} {arXiv:2004.06458 [math-ph]} \BibitemShut
  {NoStop}%
\bibitem [{\citenamefont {Pace}\ and\ \citenamefont
  {Bulmash}(2026)}]{SM-Pace2026b}%
  \BibitemOpen
  \bibfield  {author} {\bibinfo {author} {\bibfnamefont {S.~D.}\ \bibnamefont
  {Pace}}\ and\ \bibinfo {author} {\bibfnamefont {D.}~\bibnamefont {Bulmash}},\
  }\bibfield  {title} {\bibinfo {title} {{Lieb}--{Schultz}--{Mattis}
  constraints from stratified anomalies of modulated symmetries},\ }\href
  {https://doi.org/10.21468/SciPostPhys.21.6.151} {\bibfield  {journal}
  {\bibinfo  {journal} {SciPost Phys.}\ }\textbf {\bibinfo {volume} {21}},\
  \bibinfo {pages} {151} (\bibinfo {year} {2026})},\ \Eprint
  {https://arxiv.org/abs/2602.11266} {arXiv:2602.11266 [cond-mat.str-el]}
  \BibitemShut {NoStop}%
\bibitem [{\citenamefont {Anakru}\ \emph {et~al.}(2026)\citenamefont {Anakru},
  \citenamefont {Li}, \citenamefont {Srinivasan},\ and\ \citenamefont
  {Bi}}]{SM-Anakru2026}%
  \BibitemOpen
  \bibfield  {author} {\bibinfo {author} {\bibfnamefont {A.}~\bibnamefont
  {Anakru}}, \bibinfo {author} {\bibfnamefont {L.}~\bibnamefont {Li}}, \bibinfo
  {author} {\bibfnamefont {S.}~\bibnamefont {Srinivasan}},\ and\ \bibinfo
  {author} {\bibfnamefont {Z.}~\bibnamefont {Bi}},\ }\href@noop {} {\bibinfo
  {title} {Matrix product states for modulated symmetries: {SPT}, {LSM}, and
  beyond}} (\bibinfo {year} {2026}),\ \Eprint
  {https://arxiv.org/abs/2603.19189} {arXiv:2603.19189 [cond-mat.str-el]}
  \BibitemShut {NoStop}%
\bibitem [{\citenamefont {Ning}\ \emph {et~al.}(2026)\citenamefont {Ning},
  \citenamefont {Ebisu},\ and\ \citenamefont {Lam}}]{SM-Ning2026}%
  \BibitemOpen
  \bibfield  {author} {\bibinfo {author} {\bibfnamefont {S.-Q.}\ \bibnamefont
  {Ning}}, \bibinfo {author} {\bibfnamefont {H.}~\bibnamefont {Ebisu}},\ and\
  \bibinfo {author} {\bibfnamefont {H.~T.}\ \bibnamefont {Lam}},\ }\href@noop
  {} {\bibinfo {title} {Matrix product states for modulated topological phases:
  Crystalline equivalence principle and {Lieb}--{Schultz}--{Mattis}
  constraints}} (\bibinfo {year} {2026}),\ \Eprint
  {https://arxiv.org/abs/2603.19381} {arXiv:2603.19381 [cond-mat.str-el]}
  \BibitemShut {NoStop}%
\bibitem [{\citenamefont {Cao}\ \emph {et~al.}(2024)\citenamefont {Cao},
  \citenamefont {Li},\ and\ \citenamefont {Yamazaki}}]{SM-Cao2024}%
  \BibitemOpen
  \bibfield  {author} {\bibinfo {author} {\bibfnamefont {W.}~\bibnamefont
  {Cao}}, \bibinfo {author} {\bibfnamefont {L.}~\bibnamefont {Li}},\ and\
  \bibinfo {author} {\bibfnamefont {M.}~\bibnamefont {Yamazaki}},\ }\bibfield
  {title} {\bibinfo {title} {Generating lattice non-invertible symmetries},\
  }\href {https://doi.org/10.21468/SciPostPhys.17.4.104} {\bibfield  {journal}
  {\bibinfo  {journal} {SciPost Phys.}\ }\textbf {\bibinfo {volume} {17}},\
  \bibinfo {pages} {104} (\bibinfo {year} {2024})},\ \Eprint
  {https://arxiv.org/abs/2406.05454} {arXiv:2406.05454 [cond-mat.str-el]}
  \BibitemShut {NoStop}%
\bibitem [{\citenamefont {Kolb}\ and\ \citenamefont
  {Penson}(1986)}]{SM-KolbPenson1986}%
  \BibitemOpen
  \bibfield  {author} {\bibinfo {author} {\bibfnamefont {M.}~\bibnamefont
  {Kolb}}\ and\ \bibinfo {author} {\bibfnamefont {K.~A.}\ \bibnamefont
  {Penson}},\ }\bibfield  {title} {\bibinfo {title} {Conformal invariance and
  the phase transition of a spin chain with three-spin interaction},\ }\href
  {https://doi.org/10.1088/0305-4470/19/13/005} {\bibfield  {journal} {\bibinfo
   {journal} {J. Phys. A: Math. Gen.}\ }\textbf {\bibinfo {volume} {19}},\
  \bibinfo {pages} {L779} (\bibinfo {year} {1986})}\BibitemShut {NoStop}%
\bibitem [{\citenamefont {Alcaraz}\ and\ \citenamefont
  {Barber}(1987)}]{SM-AlcarazBarber1987}%
  \BibitemOpen
  \bibfield  {author} {\bibinfo {author} {\bibfnamefont {F.~C.}\ \bibnamefont
  {Alcaraz}}\ and\ \bibinfo {author} {\bibfnamefont {M.~N.}\ \bibnamefont
  {Barber}},\ }\bibfield  {title} {\bibinfo {title} {Conformal invariance and
  the critical behaviour of a quantum spin {Hamiltonian} with three-spin
  coupling},\ }\href {https://doi.org/10.1088/0305-4470/20/1/026} {\bibfield
  {journal} {\bibinfo  {journal} {J. Phys. A: Math. Gen.}\ }\textbf {\bibinfo
  {volume} {20}},\ \bibinfo {pages} {179} (\bibinfo {year} {1987})}\BibitemShut
  {NoStop}%
\bibitem [{\citenamefont {Udupa}\ \emph {et~al.}(2023)\citenamefont {Udupa},
  \citenamefont {Sur}, \citenamefont {Nandy}, \citenamefont {Sen},\ and\
  \citenamefont {Sen}}]{SM-Udupa2023}%
  \BibitemOpen
  \bibfield  {author} {\bibinfo {author} {\bibfnamefont {A.}~\bibnamefont
  {Udupa}}, \bibinfo {author} {\bibfnamefont {S.}~\bibnamefont {Sur}}, \bibinfo
  {author} {\bibfnamefont {S.}~\bibnamefont {Nandy}}, \bibinfo {author}
  {\bibfnamefont {A.}~\bibnamefont {Sen}},\ and\ \bibinfo {author}
  {\bibfnamefont {D.}~\bibnamefont {Sen}},\ }\bibfield  {title} {\bibinfo
  {title} {Weak universality, quantum many-body scars, and anomalous
  infinite-temperature autocorrelations in a one-dimensional spin model with
  duality},\ }\href {https://doi.org/10.1103/PhysRevB.108.214430} {\bibfield
  {journal} {\bibinfo  {journal} {Phys. Rev. B}\ }\textbf {\bibinfo {volume}
  {108}},\ \bibinfo {pages} {214430} (\bibinfo {year} {2023})},\ \Eprint
  {https://arxiv.org/abs/2307.11161} {arXiv:2307.11161} \BibitemShut {NoStop}%
\bibitem [{\citenamefont {Zauner-Stauber}\ \emph {et~al.}(2018)\citenamefont
  {Zauner-Stauber}, \citenamefont {Vanderstraeten}, \citenamefont {Fishman},
  \citenamefont {Verstraete},\ and\ \citenamefont
  {Haegeman}}]{SM-ZaunerStauber2018}%
  \BibitemOpen
  \bibfield  {author} {\bibinfo {author} {\bibfnamefont {V.}~\bibnamefont
  {Zauner-Stauber}}, \bibinfo {author} {\bibfnamefont {L.}~\bibnamefont
  {Vanderstraeten}}, \bibinfo {author} {\bibfnamefont {M.~T.}\ \bibnamefont
  {Fishman}}, \bibinfo {author} {\bibfnamefont {F.}~\bibnamefont
  {Verstraete}},\ and\ \bibinfo {author} {\bibfnamefont {J.}~\bibnamefont
  {Haegeman}},\ }\bibfield  {title} {\bibinfo {title} {Variational optimization
  algorithms for uniform matrix product states},\ }\href
  {https://doi.org/10.1103/physrevb.97.045145} {\bibfield  {journal} {\bibinfo
  {journal} {Phys. Rev. B}\ }\textbf {\bibinfo {volume} {97}},\ \bibinfo
  {pages} {045145} (\bibinfo {year} {2018})},\ \Eprint
  {https://arxiv.org/abs/1701.07035} {arXiv:1701.07035 [quant-ph]} \BibitemShut
  {NoStop}%
\end{thebibliography}
\end{document}